%% file: voynich_markov_rules_journal.tex
\documentclass[10pt,reqno]{amsart}
\usepackage{times}
\usepackage{iftex}
\ifPDFTeX
  \usepackage[utf8]{inputenc}
  \usepackage[T1]{fontenc}
\else
  \usepackage[no-math]{fontspec}
\fi

\usepackage{amsmath,amssymb,amsthm,bm}

\usepackage{geometry}
\usepackage{graphicx}
\usepackage{booktabs}
\usepackage{multirow}
\usepackage{longtable}
\usepackage{float}
\usepackage{placeins}
\usepackage{needspace}
\usepackage{caption}
\usepackage{subcaption}
\usepackage[table]{xcolor}
\usepackage{tikz}
\usetikzlibrary{positioning}
\usepackage{booktabs}

\usepackage{makecell}
\usepackage{array}

\usepackage[
    colorlinks=true,
    linkcolor=blue,
    citecolor=blue,
    urlcolor=blue
]{hyperref}
\usepackage{url}

\usepackage[numbers,sort&compress]{natbib}

\usepackage{alltt}

\usepackage{etoolbox}
\patchcmd{\section}{\scshape}{\bfseries}{}{\PackageError{manuscript}{Section font patch failed}{Check the document class.}}
\patchcmd{\subsubsection}{\itshape}{\bfseries}{}{\PackageError{manuscript}{Subsubsection font patch failed}{Check the document class.}}
\patchcmd{\paragraph}{\normalfont}{{\normalfont\itshape}}{}{\PackageError{manuscript}{Paragraph font patch failed}{Check the document class.}}
\makeatletter
\patchcmd{\subsection}{\z@}{\parindent}{}{\PackageError{manuscript}{Subsection indent patch failed}{Check the document class.}}
\patchcmd{\subsubsection}{\z@}{\parindent}{}{\PackageError{manuscript}{Subsubsection indent patch failed}{Check the document class.}}
\patchcmd{\paragraph}{\z@}{\parindent}{}{\PackageError{manuscript}{Paragraph indent patch failed}{Check the document class.}}
\makeatother

\usetikzlibrary{shapes, arrows.meta, positioning, calc, backgrounds, fit, shadows}

\definecolor{innovationColor}{HTML}{D1E8FF} % Soft blue
\definecolor{copyColor}{HTML}{FFEBCC}       % Soft orange
\definecolor{outputColor}{HTML}{D4EDDA}     % Soft green
\definecolor{decisionColor}{HTML}{FFF3CD}   % Soft yellow
\definecolor{borderColor}{HTML}{6C757D}     % Muted gray

\newcommand{\vx}{\mathbf{x}}

\newcommand{\half}{h_{\text{1/2}}}
\newcommand{\Gen}[1]{Gen#1}
\newcommand{\pitrain}{\pi_{\mathrm{train}}}

\newcommand{\piexactheld}{\pi^{h}_{\mathrm{exact}}}
\newcommand{\pieditheld}{\pi^{h}_{\mathrm{edit}}}
\newcommand{\pitotalheld}{\pi^{h}_{\mathrm{tot}}}
\newcommand{\pibgheld}{\pi^{h}_{\mathrm{bg}}}

\definecolor{synthColor}{HTML}{D1E8FF}     % light blue
\definecolor{voynichColor}{HTML}{E6D9FF}   % light violet
\definecolor{natlangColor}{HTML}{D4EDDA}   % light green

\newcolumntype{S}{>{\columncolor{synthColor}}c}
\newcolumntype{V}{>{\columncolor{voynichColor}}c}
\newcolumntype{N}{>{\columncolor{natlangColor}}c}

\input{custom_colors.tex}
\input{useful_data/auto_key_numbers}

\input{useful_data/auto_rule_analysis_macros}

\input{useful_data/printed_examples}
  \newfontfamily\arabicTextFont[Script=Arabic,Scale=MatchLowercase]{Amiri-Regular.ttf}
  \newfontfamily\hebrewTextFont[Script=Hebrew,Scale=MatchLowercase]{DavidCLM-Medium.otf}
  \newcommand{\arabictext}[1]{{\arabicTextFont #1}}
  \newcommand{\hebrewtext}[1]{{\hebrewTextFont #1}}

\usepackage{xcolor}
\usepackage{seqsplit}

\title[Copy-Transform Rule Mining for the Voynich Manuscript]{Unsupervised Copy-Transform Rule Mining for the Voynich Manuscript: Quantitative Comparison with Natural-Language Baselines}
\author{Petr Chunaev}
\hypersetup{pdfauthor={Petr Chunaev},pdftitle={Unsupervised Copy-Transform Rule Mining for the Voynich Manuscript: Quantitative Comparison with Natural-Language Baselines}}
\address{KairosHelix, Inc., USA (working remotely from Serbia)}
\email{petr.chunaev@kairoshelix.ai}
\thanks{KairosHelix, Inc., USA (working remotely from Serbia). Correspondence: \href{mailto:petr.chunaev@kairoshelix.ai}{petr.chunaev@kairoshelix.ai}. ORCID: \href{https://orcid.org/0000-0001-8169-8436}{0000-0001-8169-8436}.}
\date{}

\begin{document}

\begin{abstract}
We introduce an unsupervised method for mining copy-transform rules in the Voynich manuscript. It scores exact and edited copies of nearby words against a character Markov background. Three synthetic controls yielded 95.6--99.0\% frequency-weighted rule recall. In a \numCorpora{}-corpus study, unrestricted bigram fits to the EVA and v101 transcriptions retained \rulesEVAboTwo{} and \rulesVoneBoTwo{} rules, including exact copying. The rules reproduced medial filler edits and prefix changes. Families described by Timm, Stolfi and others carried \ruleLitCoverageEVAboTwo{} and \ruleLitCoverageVoneBoTwo{} of edit weight. Edited copies received 34.7\% and 24.5\% of held-out weight, versus 1.5--8.9\% in eleven natural-language texts. Word-internal edits carried 49.6\% and 48.1\% of edit weight, versus at most 14.0\%. Both contrasts persisted with trigrams and stroke-based encoding. The Naibbe cipher of Latin shared both patterns. Across three surrogate models, 35--128 of 199 draws per model matched or exceeded its bigram score gain, versus none for either unrestricted transcription or Timm's generator. Holm-adjusted block bootstrap tests linked the dynamic copy-transform profile to scribal hand and illustration topic ($p<0.05$), in line with work by Davis and by Sterneck, Polish and Bowern. Copy weight was higher at folio ends than at starts. Its decline at line edges accords with Currier's view of lines as functional units. Copy simulations exaggerated spatial keyword clustering. These results constrain copying and cipher hypotheses.
\end{abstract}

\maketitle


%\tableofcontents

\section{Introduction}

\subsection{Background and motivation}

\begin{figure}[ht]
\centering
\setlength{\tabcolsep}{4pt}
\begin{tabular}{cccc}
\textbf{f3v} & \textbf{f4r} & \textbf{f4v} & \textbf{f5r} \\
\includegraphics[width=0.23\textwidth]{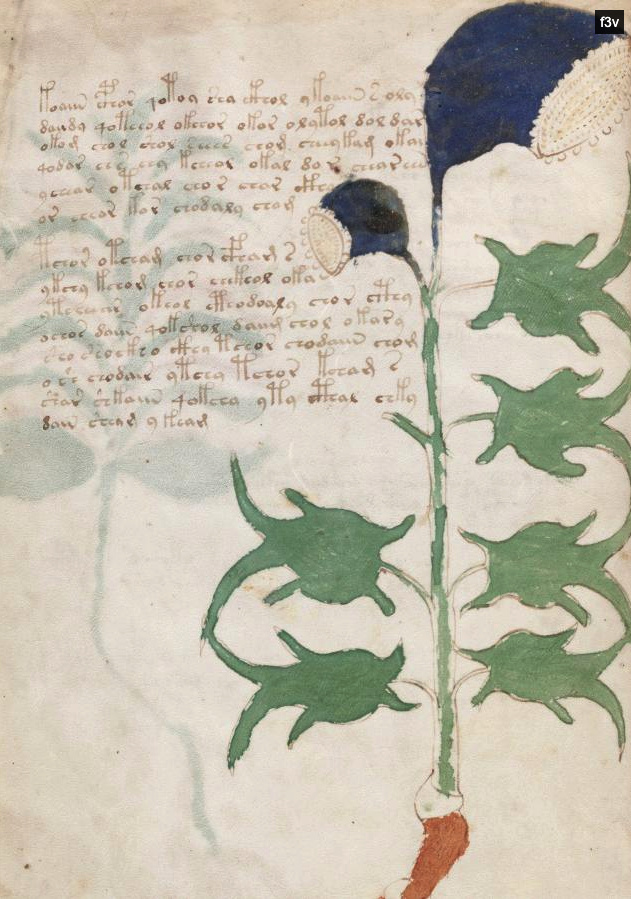} &
\includegraphics[width=0.23\textwidth]{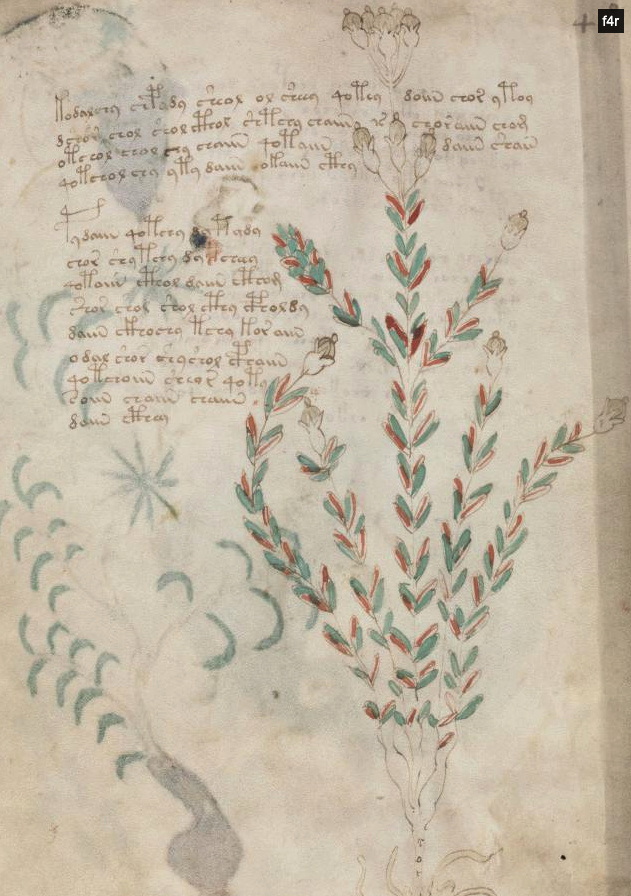} &
\includegraphics[width=0.23\textwidth]{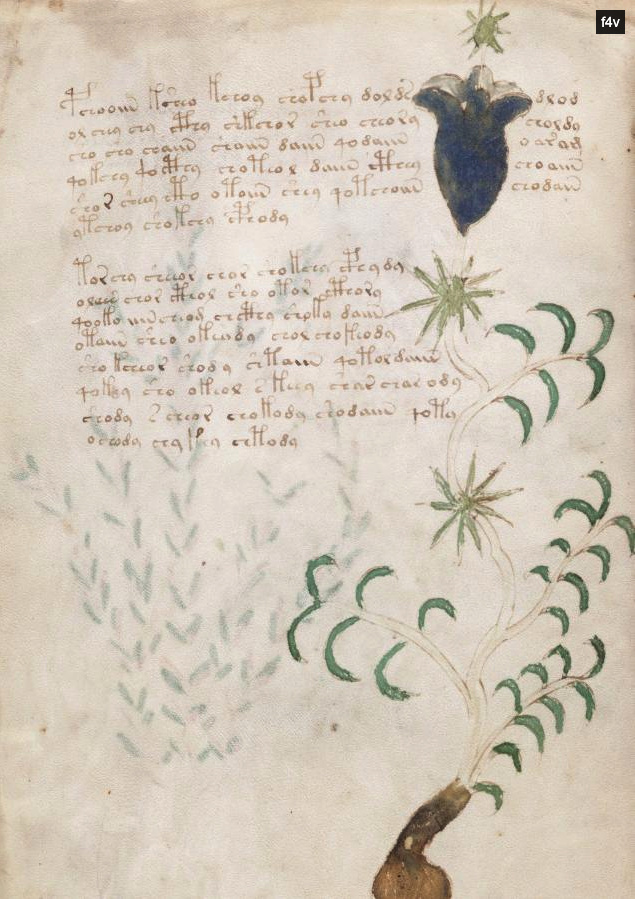} &
\includegraphics[width=0.23\textwidth]{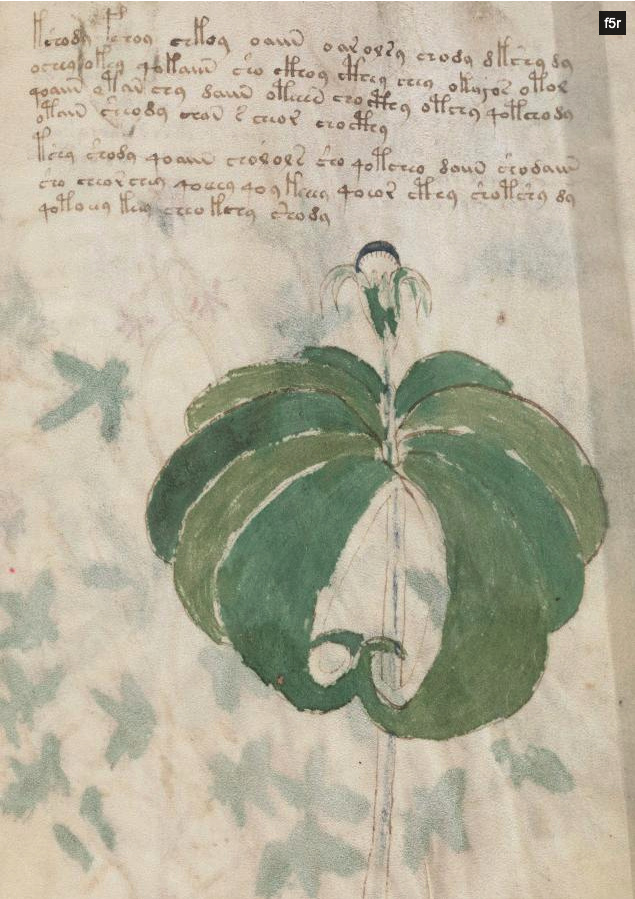}
\end{tabular}
\caption{Voynich manuscript folios 3v, 4r, 4v, and 5r (r = recto, v = verso), written with an unknown script and accompanied by botanical illustrations. Images: Beinecke Rare Book \& Manuscript Library, Yale University, MS 408 (public-domain digitization) \citep{BeineckeMS408}, accessed via the \texttt{voynichese.com} interface.}
\label{fig:folio_images}
\end{figure}

The Voynich manuscript is an undeciphered 15th-century codex comprising approximately 240 vellum pages filled with an unknown script, accompanied by botanical, astronomical, and cosmological illustrations, see the folio examples in Fig.~\ref{fig:folio_images}.
Radiocarbon dating of the parchment (University of Arizona accelerator-mass-spectrometry measurements, 2009) places the vellum between 1404 and 1438 CE at 95\% confidence \citep{Clemens2016}, yet the manuscript's linguistic structure, purpose, and authorship remain unresolved despite centuries of study.
The text contains roughly 8{,}000 unique word types and around 40{,}000 word tokens \citep{ReddyKnight2011}, written in a script whose common transliteration alphabets distinguish 20-30 core glyphs (fine-grained systems such as v101 distinguish additional shape variants; Section~\ref{sec:related}) and that has not been securely identified with a known writing system.

% Figure 1: Folio images only

Throughout this paper we use \emph{Voynichese} to denote the manuscript's text (irrespective of a linguistic interpretation) and distinguish three levels of representation: \emph{glyphs} on the manuscript page, \emph{characters} in a transcription alphabet, and whitespace-delimited \emph{tokens} (``{\it words}'').
We analyze two widely used transcriptions, Voynich EVA (the Extensible Voynich Alphabet, the community-standard transliteration) and Voynich v101 (Glen Claston's finer-grained transliteration), both reviewed in Section~\ref{sec:related}, and report results for both to probe transcription sensitivity and reduce transcription-specific artifacts \citep{Zandbergen2022TransliterationVoynich,Zandbergen2025Transcr}; figures and tables use these labels throughout.
Because they encode the same manuscript, their agreement is a sensitivity check, not independent replication.
We also include an auxiliary \emph{Curve-Line (CL) stroke-code representation} as a derived diagnostic for sub-glyph regularity, not as an independent primary transcription.

How Voynichese was produced remains an open question in historical cryptology and computational linguistics. Many commonly reported statistics (character frequencies, word-length distributions, or low-order $n$-grams) are compatible with multiple hypotheses (natural language, possibly enciphered; constructed language; or procedural generation) and therefore need to be interpreted against explicit generative and encipherment baselines rather than in isolation \citep{DImperio1978,Schinner2007,GaskellBowern2022}.
 For example, classical analyses established that Voynichese is non-random yet unusually constrained: it shows heavy-tailed (Zipf-like) word-frequency distributions \citep{Landini2001,ReddyKnight2011}, but also low conditional character entropy and highly predictable word structure \citep{Bennett1976,ReddyKnight2011,Stolfi2000}.
Two statistically distinct varieties (``languages'' A and B) were also identified, distributed unevenly across the manuscript \citep{Currier1976}, and subsequent work partly relates these shifts to palaeographic hands and illustration-based sections \citep{Davis2020,FarrugiaScribes,ZandbergenDescription,BowernLinguistics}.
At the same time, long-range co-occurrence structure and section-specific ``keywords'' have been reported \citep{Montemurro2013}, suggesting that local regularities coexist with manuscript-scale organization.

In this paper, we focus on hypotheses that emphasize an \emph{iterative generative procedure}: how a scribe could generate a large text that is both heterogeneous and locally conservative. One prominent procedural family is \emph{copying with transformation} (copy-transform/``self-citation''), which assumes that frequent reuse of recent tokens with small edits can lower character-level uncertainty while producing clusters of related word forms and template-like structure \citep{Timm2014,TimmSchinner2020,RuggTaylor2017}.
Explicit copy-and-modify and self-citation mechanisms predate this work: \citet{Timm2014,TimmSchinner2020} proposed Voynich-style generators and compared their output statistics (character and word frequencies, word-length distributions, similarity networks) with Voynichese. Their rules were designed manually from prior descriptive analysis of the manuscript. Here the contribution is unsupervised inference and comparative quantification: we estimate the allocation to compatible exact and edited matches statistically, under a common scoring procedure, rather than proposing a new historical copying hypothesis.

We learn copy-transform rules from the Voynich text and statistically compare their explanatory contribution with that in natural-language texts and controls, using bigram and trigram character Markov backgrounds (\emph{background orders} BO=2 and BO=3; Section~\ref{sec:background-models}).

\subsection{Our approach}

The intuition behind the copy-transform mechanism is that, in a given text, many tokens ({\it targets}) may be explained by copying a nearby past token ({\it source}) and applying a small local edit ({\it rule}). Exact repetition with no edit is itself admitted as a rule (the explicit \texttt{copy\_full} rule introduced below). Figure~\ref{fig:rule_name_anatomy} (Section~\ref{sec:edit_rules}) shows how such a rule is derived from a source-target pair. For example, in the case of Voynich EVA, if the text contains token ``\texttt{daiin}'' [\vmsExample{33}{daiin}]\footnote{Here and below, tokens are given in Latin transcription letters (EVA, v101, or the CL stroke code of Section~\ref{sec:experiments}) and, in square brackets, in the corresponding Voynichese or CL font.} at position $j$, a later token at position $t>j$ might be ``\texttt{daiir}'' [\vmsExample{162}{daiir}] (obtained via substitution of final \texttt{n} [\vmsExample{97}{n}] by \texttt{r} [\vmsExample{98}{r}]) or ``\texttt{daiiny}'' [\vmsExample{163}{daiiny}] (obtained by insertion of \texttt{y} [\vmsExample{88}{y}] at the end).
In token examples, bracketed glyphs use the corresponding EVA or v101 Voynich font. Table~\ref{tab:copy_transform_examples_eva_f5r} gives observed examples; Figure~\ref{fig:generative_process_schematic} shows how the model scores them.

To formalize this intuition, we compare two channels of explanation: reuse of an earlier token through exact copying or one local edit, and a character-background explanation. The copy score combines a fitted \emph{gate} $\pi$ (the weight of the copy-transform channel, with $1-\pi$ for the character-background channel), normalized \emph{rule weights} $\phi_r$ for rules $r$, and an \emph{exponential distance kernel}. The \emph{half-life} $\half$ is the additional distance in tokens that halves a candidate source's weight within the search window. Because mining and scoring condition on the observed target, the implemented objective is an \emph{explanation score} rather than a normalized next-token probability (Section~\ref{sec:score}).

Exact-token repetition is represented by the explicit \texttt{copy\_full} transform rule, so we report \emph{exact-copy} and \emph{edited-copy} components separately. The model is fitted first, by expectation-maximization (EM) style re-estimation on the training split; the held-out quantities are then computed on the test split with the fitted parameters and the retained rule inventory frozen. The fitted gate and the held-out channel masses are defined in Section~\ref{sec:model}.

To make inference tractable at whole-text scale, we mine single-block rule candidates within a fixed token window and fit channel and rule weights by EM-style re-estimation with complexity-weighted smoothing and pruning. This yields an interpretable weighted rule inventory, fitted gate and distance parameters, and normalized responsibilities that can be summarized by manuscript region. For unrestricted EVA and v101, block-bootstrap intervals describe refitting within the retained rule set.

Our central empirical question is whether Voynich sources exhibit copy-transform dynamics that are substantially stronger in edited-copy structure than natural-language baselines under the same model family and fitting protocol. To answer this, we apply the same pipeline to \numCorpora{} corpora spanning standard Voynich transcriptions, an auxiliary CL representation, natural-language baselines, a ciphertext control, and synthetic positive controls (detailed in Section~\ref{sec:experiments}).

\subsection{Contributions and paper organization}

The contribution is the combination of local rule mining, exact/edit decomposition, cross-corpus evaluation, weighted inventories, and regional and surrogate diagnostics:
\begin{enumerate}
    \item \textbf{Comparative scoring procedure.} Unsupervised longest-common-prefix/suffix (LCP/LCS) mining and EM-style estimation quantify compatible exact and edited matches against bigram and trigram character backgrounds (BO=2 and BO=3) across \numCorpora{} corpora, with corpus-specific configurations and held-out log scores (Section~\ref{sec:evaluation_metrics}).
    \item \textbf{Surrogate comparisons and bootstrap intervals.} For each selected configuration, we compare full-score gain with 199 draws each from a token shuffle, a 200-token block shuffle and a first-order token-Markov model. For unrestricted EVA and v101, block-bootstrap intervals describe conditional variation in the fitted gate and half-life (Section~\ref{sec:null_bootstrap_methods}).
    \item \textbf{Elevated edited-match responsibility in the Voynich transcriptions.} Unrestricted EVA and v101 retain substantially more held-out edited responsibility than the tested natural-language corpora under both background orders; in the segment-partitioned comparison only EVA does. In both unrestricted transcriptions, medial edits carry the largest share of fitted edit weight.
    \item \textbf{Weighted rule inventories and regional diagnostics.} The retained edits permit post-hoc comparison with Stolfi's descriptions and Timm's substitution families; folio-level inference and cross-representation checks characterize variation in the fitted explanations.
    \item \textbf{Spatial clustering diagnostic.} Fitted-component copy surrogates overproduce one spatial keyword-clustering statistic while failing to match the manuscript's vocabulary concentration.
\end{enumerate}

These measurements provide benchmarks for proposed generators; they do not identify meaning, encipherment, or authorship (Section~\ref{sec:limitations}).

The remainder of this paper is organized as follows.
Section~\ref{sec:related} reviews related work on Voynich analysis, edit distance algorithms, and probabilistic sequence models.
Section~\ref{sec:model} presents the scoring model and EM-style fitting procedure.
Section~\ref{sec:experiments} describes the experimental setup, corpora, and validation methodology.
Section~\ref{sec:results} reports cross-corpus comparisons and detailed Voynich findings.
Section~\ref{sec:rule_inventories} examines the weighted rule inventories and their relation to earlier descriptions of Voynichese.
Section~\ref{sec:discussion} discusses implications for the ``language vs.\ hoax'' debate, connects the BO=2 and BO=3 results to prior Voynich hypotheses, and compares the discovered rule architecture with procedural-generation accounts.
Section~\ref{sec:limitations} discusses the limits of inference, and Section~\ref{sec:conclusion} concludes.
Appendix~\ref{appendix:supplementary} presents supplementary figures and diagnostics. The remaining appendices give prior and algorithmic details, preprocessing and generator specifications, the sensitivity grids, the held-out comparisons, and the mined rule inventories.

\section{Related Work}
\label{sec:related}

We review linguistic and procedural accounts of Voynichese, transcription and stratification studies, and the edit-distance and probabilistic methods used in our approach.

\subsection{Linguistic hypotheses (enciphered or constructed language)}

The Voynich manuscript has been studied extensively since its modern rediscovery in 1912. Early cryptanalytic work by Tiltman \citep{Tiltman1967} (conducted around 1951, published in 1967) identified repeating roots and suffixes and considered an artificial-language interpretation, but did not specify a copy-transform mechanism. Currier \citep{Currier1976} identified two statistically distinct ``languages'' (A and B), with different character-frequency profiles across manuscript sections, and documented the unusual predictability of Voynichese word structure. D'Imperio's monograph \citep{DImperio1978} reviewed early research and the difficulties encountered by conventional cryptanalysis, including simple substitution and known polyalphabetic systems.
William and Elizebeth Friedman \citep{FriedmanFriedman1959} also favoured a constructed-language interpretation. After decades of study, they recorded their conclusion, deposited as a sealed anagram and later published in a philological footnote, that the manuscript represents an early attempt at an artificial or universal language of the a-priori type \citep{FriedmanFriedman1959,DImperio1978}.
Tiltman likewise discussed constructed-language possibilities \citep{Tiltman1967}. These proposals provide historical context for component-based descriptions, but they neither establish procedural copying nor exclude linguistic structure.

Stolfi \citep{Stolfi1997} proposed that most Voynich words decompose into a constrained prefix-midfix-suffix structure with limited combinatorics, suggesting paradigmatic positional templates rather than free morphological composition, and later formalized a complementary concentric ``crust-mantle-core'' word grammar organized by glyph classes \citep{Stolfi2000}. These observations motivated subsequent work on word-structure analysis and glyph families.
More recently, Zattera \citep{Zattera2022} used a new transliteration alphabet to give a modern formalization of positional word structure and slot alphabets, reporting additional evidence for multiple statistically distinct ``languages.''
Using a distributional approach, \citet{Matlach2022SymbolRolesRevisited} study context-dependent ``roles'' of symbols, showing that many glyphs exhibit strong positional and neighborhood asymmetries; such role asymmetries are consistent with the broader view that Voynichese regularities are partly driven by constrained local generation rather than free combinatorics.

Later computational studies examined Voynichese using information-theoretic measures and statistical tests. Reddy and Knight \citep{ReddyKnight2011} reported Zipfian word-frequency distributions resembling those of natural languages, alongside unusually low character entropy and high predictability of word structure. Lindemann and Bowern \citep{LindemannBowernEntropy} compared the manuscript's character entropy with a broad sample of historical and modern texts to assess it against natural-language variation. Montemurro and Zanette \citep{Montemurro2013} found long-range word organization compatible with natural language. They identified ``keywords'' whose frequencies vary by manuscript section, suggesting topic-like structure. Landini \citep{Landini2001} reported language-like long-range structure using spectral analysis. Hauer and Kondrak \citep{HauerKondrak2016} treated the manuscript as a language-identification and decoding problem, ranking candidate source languages and testing an inconclusive Hebrew-anagram hypothesis. Amancio et al.\ \citep{Amancio2013} used network analysis and statistical measures, comparing Voynichese to many natural languages and shuffled baselines. On many network connectivity metrics, they found Voynichese closer to natural-language texts than to the tested random baselines.

A different line of work, represented by \citet{Zelinka2023SoftcomputingOriginVoynich}, uses supervised similarity models to compare Voynich characters (as transcribed) with external alphabets and scripts, applying deep-learning and related ``softcomputing'' methods to character-shape and alphabet-set similarity questions.
While such approaches are sensitive to transcription and to the representation of glyph shapes, they offer a comparison with our model by targeting cross-script resemblance rather than within-text generative dynamics.
Acedo \citep{Acedo2019} applied hidden Markov models (HMMs) to analyze Voynichese as a character sequence, reporting latent-state structure compatible with broad vowel/consonant-like classes; this echoes the much earlier algorithmic result of Guy \citep{Guy1991}, who applied Sukhotin's vowel-identification algorithm to Voynich folios and likewise recovered a small vowel-like class, an early example of unsupervised structure discovery in Voynichese.

Bowern and Lindemann's review \citep{BowernLinguistics} argues for a linguistic interpretation: Voynichese word structure is internally consistent and template-like in ways compatible with natural-language morphotactics, and its type/token statistics and topic-conditioned word distributions resemble those of meaningful corpora \citep{Montemurro2013,SterneckBowernTopics}. On this reading, the manuscript's anomalies (low character entropy, rigid word structure) could in principle reflect an unusual orthography or cipher layer over a real language rather than absence of meaning.
Timm and Schinner \citep{TimmSchinner2021ReviewBowernLindemann} challenged this assessment, arguing that it gives too little weight to self-citation evidence. Our measurements of local copying and editing bear on this unresolved debate, which we revisit in Section \ref{sec:discussion}.

Recent work also revisits the extent to which encipherment can produce ``Voynich-like'' surface statistics.
In particular, Greshko \citep{Greshko2025NaibbeCipher,GreshkoNaibbeCipherRepo} introduces the ``Naibbe'' cipher, a verbose homophonic substitution cipher that respaces plaintext into unigrams and bigrams and encodes them as Voynichese-like strings through card-weighted substitution tables. Greshko argues that encrypting Latin and Italian with this scheme can produce ciphertext with visual and statistical similarities to Voynich transcriptions. The scheme belongs to the verbose-cipher family long discussed for Voynichese \citep{Pelling2006Curse}.
This is relevant as a modern encipherment baseline: even when a plaintext exists, the resulting ciphertext can inherit strong local constraints, so tests that only distinguish ``language-like'' from ``random'' are insufficient.

Many decipherments have been proposed, but none is generally accepted.
Newbold's micrographic ``solution'' \citep{Newbold1928} is a cautionary example. Manly refuted it, showing that the alleged shorthand marks were ink cracks and that the method could produce arbitrary readings \citep{Manly1931}. Later proposals include Roger-Bacon cipher readings \citep{Brumbaugh1978}, a Cathar liturgical reading \citep{Levitov1987}, partial phonetic decodings \citep{Bax2014}, medieval-Latin abbreviation readings \citep{Gibbs2017TLS}, a Nahuatl hypothesis \citep{JanickTucker2018}, and a ``proto-Romance'' system \citep{Cheshire2019}. Their interpretation remains disputed, with methodological objections reviewed in \citep{BowernLinguistics}.
We do not assess proposed decipherments. The Newbold-Manly case is an illustration of why a plausible reading is insufficient. Indeed, any proposed mechanism needs falsifiable tests against explicit nulls and baselines.

These studies show that Voynichese is non-random and exhibits both language-like heavy-tailed distributions and unusually strong predictability at the character and word-structure level.
These properties have motivated hypotheses about \emph{mechanism}, that is, how the text was produced, as well as studies of surface statistics.

\subsection{Procedural-generation and hoax hypotheses}

Procedural accounts ask whether a process could produce text designed to \emph{resemble} language without an underlying semantic message.
Two claims should be kept apart here, as Timm and Schinner themselves emphasize \citep{TimmSchinner2024}: the \emph{mechanism} claim that the text was produced by a generative procedure, and the \emph{intent} claim that it was produced to deceive (``hoax''); a procedural origin is compatible with several non-fraudulent purposes, and the evidence discussed below bears on mechanism, not intent.
Timm \citep{Timm2014} catalogued families of interchangeable glyphs and proposed that new words are generated by copying and modifying existing words through systematic glyph substitutions, insertions, and deletions.
Timm and Schinner \citep{Timm2016CoOccurrence,TimmSchinner2020} developed a generation algorithm and documented local co-occurrence and near-repeat networks consistent with copy-transform dynamics.
Their work \citep{TimmSchinner2020} presented a concrete ``self-citation process'' algorithm executable by a medieval scribe, showing that such a mechanism can reproduce Zipf-like distributions and other statistical features of the manuscript; this is a claim about a plausible \emph{production mechanism}, which we treat as separate from the question of whether the resulting text is meaningful (cf.\ \citep{TimmSchinner2024}).
More recently, Timm and Schinner \citep{TimmSchinner2024} discussed text creation hypotheses examining arguments for meaningful versus meaningless text, the two-languages hypothesis, and topic modeling approaches.
They emphasize the dense local families of exact repeats and near-neighbours linked by small edits, which motivate copy-transform models \citep{Timm2014,TimmSchinner2020}. 
Alternative hoax hypotheses emphasize low-entropy procedural generation.
Schinner \citep{Schinner2007} used random-walk and token-repetition analyses to argue that Voynichese is more consistent with quasi-stochastic generation than with meaningful plaintext. Rugg \citep{Rugg2004} first argued a low-technology Cardan-grille method could hoax Voynich statistics; Rugg and Taylor \citep{RuggTaylor2017} later showed that a refined table-and-grille method (plausibly executable in the 15th century) can replicate key statistical features including Zipfian word-frequency distributions and non-homogeneous word distributions, suggesting that relatively simple mechanical procedures could produce some observed patterns without a conventional plaintext. Gaskell and Bowern \citep{GaskellBowern2022} tested human-generated gibberish against Voynich statistics. They found that voluntary gibberish can replicate many Voynich-like features (Zipf's law, low entropy, word adjacency patterns). This illustrates that statistical regularity alone does not entail semantic content.

A related refinement of mechanical-generation hypotheses is the extended Cardan-grille analysis by \citet{Zandbergen2021CardanGrilleNextLevel}, which revisits the plausibility of grille-based procedures (including more generic variants) and discusses which Voynich-specific constraints are and are not captured by such mechanisms.
A distinct table-based family is represented by Hermes \citep{Hermes2022Polygraphia}, who shows that Trithemius's sixteenth-century \emph{Polygraphia~III} codebook method, in which each plaintext letter is replaced by a pseudo-word assembled from tabulated stems and endings, produces text that mimics several Voynichese statistics; this is another historically documented generator against which the same structural measurements can be compared.

Fasano offers a different linguistic perspective, arguing (in a publicly available manuscript) for analyzing Voynichese as a structured but non-stochastic ``glossolalia''-like system \citep{Fasano2024Glossolalia}. Glossolalia denotes fluent, speech-like vocalization that follows phonological patterns without a lexicon or grammar; the analogy is to a text with strong internal structure but no conventional word meanings.
On that account, a constrained generative process can yield strong structure without conventional lexical semantics.

These studies show that copy-transform and other low-technology procedures can reproduce several Voynich-like statistics. Quantitative models can then measure the strength and range of these effects against explicit baselines.

\subsection{Transcriptions and stratifications}

Computational work on Voynichese relies on transliterations that map uncertain manuscript glyphs to discrete symbol inventories. Conclusions can therefore depend on transcription conventions, character granularity, and how ambiguous or composite glyphs are handled. 
\citet{Zandbergen2022TransliterationVoynich} reviews the main transliteration systems and their tradeoffs, including EVA and the finer-grained v101 system.

EVA (Extensible Voynich Alphabet), developed by Landini and Zandbergen and widely used in complete transliterations such as Takahashi's, provides a compact representation for comparative text analysis.
Glen Claston's v101 distinguishes hundreds of character shapes to record finer palaeographic detail. This may capture subtle scribal variation, but can also increase sparsity and complicate comparisons across studies \citep{Zandbergen2022TransliterationVoynich,Zandbergen2025Transcr}.

Voynichese also exhibits strong internal stratification. Currier's ``languages'' A and B capture systematic distributional differences across sections \citep{Currier1976,ZandbergenCurrierExt}, and later work relates part of this variation to scribal hands and to illustration-defined topics/sections \citep{Davis2020,SterneckBowernTopics}.
Stratification operates below the section level as well, at the level of individual lines and paragraphs. Currier already observed that ``the line is a functional entity'' \citep{Currier1976}, and words at line boundaries have atypical glyph inventories and lengths, with first words of paragraphs longer and overwhelmingly carrying an extra ``gallows'' glyph (one of the tall, loop-topped characters, EVA \texttt{k} [\vmsExample{84}{k}], \texttt{t} [\vmsExample{85}{t}], \texttt{p} [\vmsExample{107}{p}], \texttt{f} [\vmsExample{108}{f}]) \citep{ReddyKnight2011}. Vogt quantified variation in word length with position within a line \citep{Vogt2012Line}. Steckley and Steckley found significant shifts in token distributions with both intrinsic position (line and paragraph boundaries) and extrinsic layout (proximity to illustrations) \citep{Steckley2024}.
Because the model uses local neighbourhoods, we examine transcription sensitivity (EVA vs.\ v101) and variation by Currier variety, hand, topic, and line position. The two transcriptions encode the same manuscript in different ways; therefore, they test robustness to representation rather than provide independent replication.

A third representation used in this paper is derived rather than transcribed. The CL system of \citet{Cham2014CurveLineSystem} describes Voynich glyphs as combinations of two base shapes, a curve and a line, with a small set of modifiers; it was proposed as a descriptive account of glyph families and substitution-like variability at a sub-glyph level, not as a transliteration scheme. We adopt this idea and extend it into a deterministic stroke code that additionally records horizontal components and stroke start and trajectory (Appendix~\ref{appendix:curve_line_transcription}, Table~\ref{tab:curve_line_mapping}). For example, the first token of folio f5r is \texttt{kchody} [\,\vmsExample{1}{kchody}] in EVA and \texttt{h2o89} [\,\vmsExample{164}{h2o89}] in v101, whereas the CL code spells out strokes: EVA \texttt{daiin} [\vmsExample{33}{daiin}] becomes \texttt{deiiii,/} [\vmsExample{165}{deiiii,/}], with \texttt{a} written as a curve plus a line (\texttt{ei}) and \texttt{n} as a line with a bottom-start upward stroke (\texttt{i,/}) (Section~\ref{sec:experiments}). Because it is reconstructed from EVA, it serves as a representation-sensitivity diagnostic rather than as an independent reading of the manuscript.

\subsection{Methodological foundations}
\label{sec:related_methods}

\subsubsection{Edit distance and sequence alignment}

Classical edit distance \citep{Levenshtein1966,WagnerFischer1974} identifies how tokens differ through insertions, deletions, and substitutions.
In Voynich research, this idea appears in discussions of ``word families'' and near-repetitions \citep{Timm2014,TimmSchinner2020}. Applying it across a corpus poses two problems: all-pairs comparisons scale poorly, and unrestricted alignments can link unrelated tokens through many-step edits.

A restricted alternative comes from string algorithms. In string algorithms and computational biology \citep{Gusfield1997AlgorithmsOS}, the \emph{longest common prefix} (LCP) and \emph{longest common suffix} (LCS) are standard primitives used to align sequences and identify conserved substructures. They are computed in time linear in the token length and locate the material shared by two strings, which makes them a convenient tool for the automatic comparison of tokens and for the inference of edit rules (Section~\ref{sec:edit_rules}) without all-pairs alignment.

Stochastic edit models \citep{RistadYianilos1998} learn probabilistic edit operations from aligned string pairs (often via EM) and are widely used in natural language processing (NLP) for morphology and string transduction tasks \citep{Cotterell2016SIGMORPHON}.
However, Voynichese offers neither gold source-target pairs nor a stable notion of morphological ``base form,'' and transcription uncertainty further blurs alignment structure.
To our knowledge, these edit-distance and stochastic-edit tools have not previously been applied to Voynichese as an unsupervised rule-mining procedure: prior Voynich work uses edit similarity descriptively, to delimit word families \citep{Timm2014,TimmSchinner2020}, rather than to infer a weighted rule inventory from the running text.

\subsubsection{Probabilistic sequence models and EM}

EM \citep{Dempster1977EM} is a standard method for maximum-likelihood estimation with latent structure and underlies classical sequence models such as HMMs \citep{Rabiner1989} as well as mixture and hierarchical models \citep{Bishop2006}.
Latent-variable estimation also appears in unsupervised decipherment: \citet{Knight2006Decipherment} combine substitution channels with character-language models, and \citet{HauerKondrak2016} apply decipherment-style inference to Voynichese; in both cases the latent structure is a substitution key rather than a rule inventory.
Cache and repetition language models normalize a predictive next-token distribution from the preceding history \citep{KuhnDeMori1990,GraveJoulinUsunier2017}; they model repetition of whole tokens, not edited reuse.

\subsection{Motivation from prior work}
\label{sec:related_motivation}

As a general conclusion from the work reviewed above, four observations motivate our model and shape its design:
\begin{itemize}
    \item the self-citation generator of Timm and Schinner, based on systematic insertions, deletions, and substitutions, together with the empirical observation that many Voynich tokens form dense local families of exact repeats and near-neighbors within short textual neighborhoods \citep{Timm2014,TimmSchinner2020}. This motivates a copy channel that explains a target token by a source within a bounded window of preceding tokens, with exact copy and single-block edits as the admitted rules.
    \item the presence of strong positional regularities in Voynich token structure, described in terms of constrained templates and substitution families (e.g., Stolfi's prefix-midfix-suffix templates and Timm's substitution families) \citep{Stolfi1997,Stolfi2000,Timm2014}. This motivates recording the position class (beginning, middle, end) of every mined rule, so that the fitted inventory can be compared post hoc with those descriptions.
    \item the need for a common \emph{dynamic} and \emph{unsupervised} framework that infers local explanatory rules directly from the running text and compares their strength across natural-language and synthetic controls. This motivates EM-style fitting of channel and rule weights against explicit character-background models, with the same pipeline applied to every corpus.
    \item LCP/LCS computation as a convenient tool for the automatic comparison of tokens and for rule inference. This motivates deriving every candidate rule from the common prefix and suffix of a source-target pair, so that rules are mined directly from the running text.
\end{itemize}
We also compare our results with prior findings on Currier languages, scribal hands, topics, and keyword clustering: regional and stratified results are examined in Sections~\ref{sec:regional_results} and~\ref{sec:keyword_results}, and rule-level correspondence with catalogued regularities in Sections~\ref{sec:rule_literature_correspondence} and~\ref{sec:rule_context}.
The tools reviewed in Section~\ref{sec:related_methods} enter our model in a deliberately restricted form. Edit distance and LCP/LCS comparison serve as a rule-mining substrate rather than as a similarity measure, and EM contributes only its alternating explanation/re-estimation idea. Unlike cache and repetition language models, the model compares explanations of an observed target rather than predicting the next token. Section~\ref{sec:model} defines the model.

\section{Model Description}
\label{sec:model}

This section specifies the model that the observations collected in Section~\ref{sec:related_motivation} motivate.

\subsection{Generative process intuition}

Following Timm and Schinner's empirical observations \citep{Timm2014,TimmSchinner2020}, many Voynich tokens in both transcriptions may be obtained from preceding near-neighbors through simple transformations. Examples include the following (see Figure~\ref{fig:copy_transform_intuition_eva} for EVA and Figure~\ref{fig:copy_transform_intuition_v101} in Appendix~\ref{appendix:supp_model} for v101):
\begin{itemize}
    \item Target f5r:1\footnote{Here and in what follows, this indicates the folio and the token's number therein, for example, here folio f5r, token 1.} \texttt{kchody} [\,\vmsExample{1}{kchody}] in Voynich EVA can be obtained from Source \texttt{kchoy} [\vmsExample{2}{kchoy}] (EVA f4v:3) at distance 82 tokens by {\it inserting} \texttt{d} [\vmsExample{110}{d}] in the middle of the token.

    \item Target f5r:28 \texttt{otain} [\vmsExample{166}{otain}] in Voynich EVA can be obtained from Source \texttt{otan} [\vmsExample{31}{otan}] at f5r:21 via {\it inserting} \texttt{i} [\vmsExample{95}{i}] in the middle of the token, i.e., via intra-folio copy-transformation.

    \item Target f5r:1 \texttt{h2o89} [\,\vmsExample{164}{h2o89}] in Voynich v101 can be obtained from Source \texttt{2o89} [\vmsExample{167}{2o89}] (f4v:75) at distance 10 tokens by {\it inserting} \texttt{h} [\vmsExample{86}{h}] at the beginning of the token.

    \item Target f5r:15 \texttt{kc9} [\vmsExample{168}{kc9}] in Voynich v101 can be obtained from Source \texttt{4okc9} [\vmsExample{169}{4okc9}] (f4r:6) at distance 158 tokens by {\it deleting} the beginning \texttt{4o} [\vmsExample{81}{4o}].

    \item Target f5r:16 \texttt{1c9} [\vmsExample{170}{1c9}] in Voynich v101 can be obtained from Source \texttt{2c9} [\vmsExample{171}{2c9}] (f4v:30) at distance 70 tokens by {\it substituting} the initial \texttt{2} [\vmsExample{140}{2}] with \texttt{1} [\vmsExample{119}{1}].
\end{itemize}
The distance from the source and the simple one-block rule may vary, but many tokens can be obtained in this way. For some tokens, the character background receives the highest responsibility. We call these \emph{innovation} tokens. Examples include
\begin{itemize}
    \item \texttt{fchoy} [\,\vmsExample{3}{fchoy}] f5r:2 or \texttt{oar} [\vmsExample{8}{oar}] f5r:5 in EVA; 
    \item \texttt{g1o9} [\,\vmsExample{172}{g1o9}] f5r:2 or \texttt{oay} [\vmsExample{173}{oay}] f5r:5 in v101.
\end{itemize}

Table~\ref{tab:copy_transform_examples_eva_f5r} makes this intuition concrete for the opening of EVA folio f5r: it lists the first 25 tokens with their strongest explanations: the inferred rule, source token, source folio, and source distance for copy-transform tokens.

\begin{figure}[htbp]
\centering
\includegraphics[width=\textwidth]{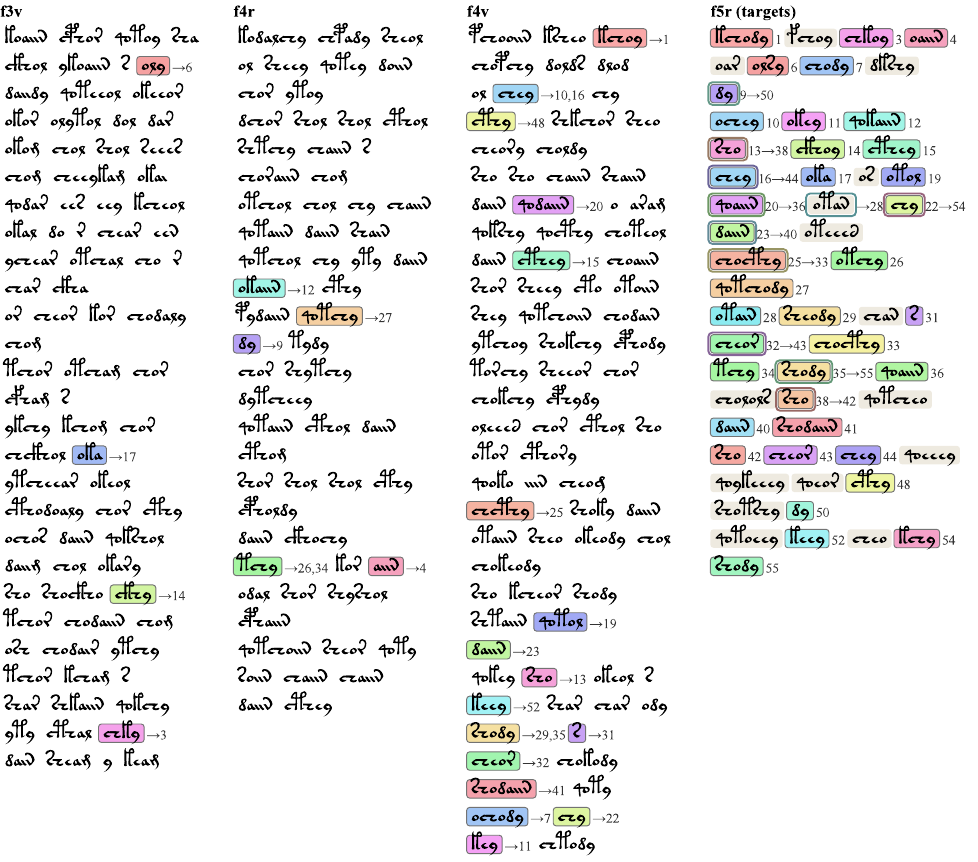}
\caption{EVA transliterations for folios f3v, f4r, f4v, and f5r with copy-transform color coding. In the f5r column, each of the 55 tokens is colored according to its unrestricted BO=2 highest-responsibility channel: \protect\colorbox[HTML]{EEEAE0}{beige} = innovation scores highest (15 tokens), colored = copy-transform scores highest (40 tokens). Matching colors link targets to the candidate predecessors receiving the highest fitted explanation responsibility. The small number after a target is its position in f5r; the arrow after a source gives the positions of its targets. For example, \protect\colorbox[HTML]{FAA8A8}{\scalebox{0.65}{\strut\vmsExample{1}{kchody}}}\,1 and \protect\colorbox[HTML]{FAA8A8}{\scalebox{0.65}{\strut\vmsExample{2}{kchoy}}}\,$\rightarrow$1 form an \texttt{ins\_mid\_d} candidate pair. Some pairs are intra-folio; an f5r token that is also a source has a ring in the color of its target (e.g., \protect\colorbox[HTML]{8CEBF0}{\scalebox{0.65}{\strut\vmsExample{166}{otain}}}\,28 and the earlier f5r token \protect\fcolorbox[HTML]{579195}{EEEAE0}{\scalebox{0.65}{\strut\vmsExample{31}{otan}}}\,$\rightarrow$28 under \texttt{ins\_mid\_i}). The colors visualize a candidate-conditioned score; they do not identify historical source-target events. Source counts for transform-argmax targets are f3v (4), f4r (6), f4v (19), and f5r itself (11).}
\label{fig:copy_transform_intuition_eva}
\end{figure}

\input{useful_data/auto_copy_transform_examples_eva_f5r.tex}

These observations motivate a two-channel procedural model. A scribe or generative process either introduces a new token (``\emph{innovation}'') or chooses a recent source token (from the same or a previous folio) and either copies it or applies a known edit rule. In our case we constrain the process to a single-block contiguous insertion, deletion, or substitution.\footnote{Exact token repetition is represented by the explicit \texttt{copy\_full} transform rule and contributes to the transform channel; multi-site edits remain outside the single-block family. See Section~\ref{sec:discussion}.} This is a modelling hypothesis about local sequential structure, not an assertion about the manuscript's historical production method.

\begin{figure}[htbp]
\centering
\begin{subfigure}{\linewidth}
\centering
\includegraphics[width=\linewidth]{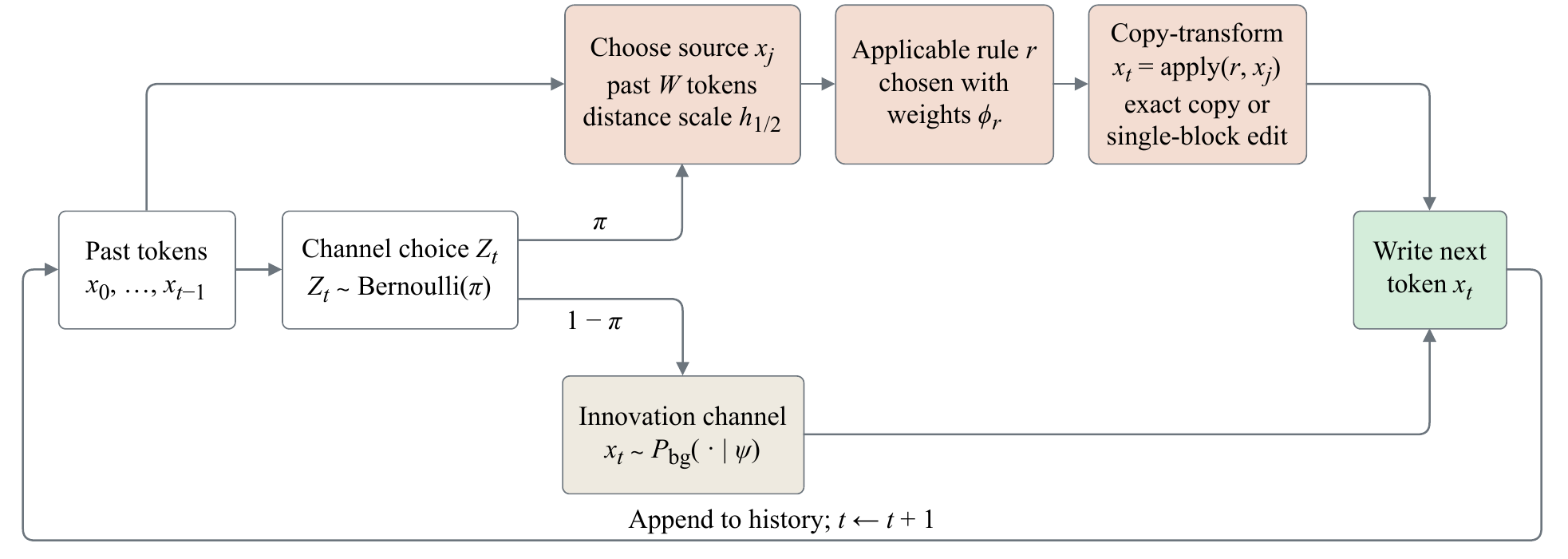}
\caption{Iterative two-channel generative process, starting from a seed history.}
\end{subfigure}

\medskip
\begin{subfigure}{\linewidth}
\centering
\includegraphics[width=0.868\linewidth]{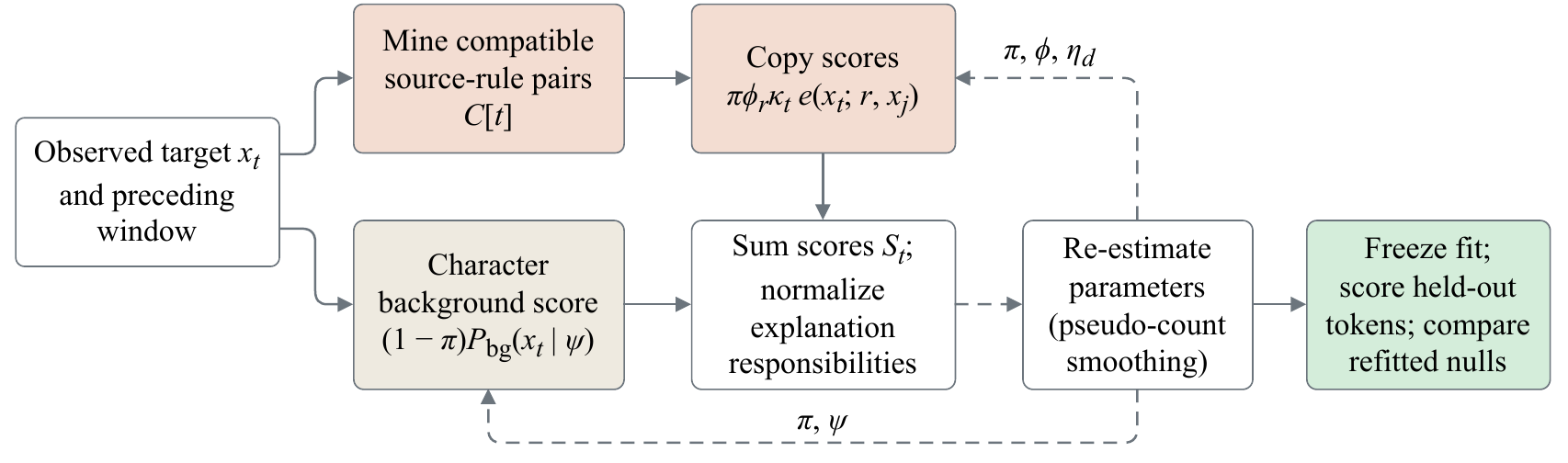}
\caption{Candidate-conditioned scoring and fitting of an observed sequence.}
\end{subfigure}
\caption{Generative-process hypothesis and fitted analysis. (a) The indicator $Z_t$ selects copy-transform ($Z_t=1$) with probability $\pi$ and innovation ($Z_t=0$) otherwise. The history window covers up to $W$ earlier tokens. The copy-transform channel applies an exact-copy or single-block edit rule to a recent source token; the innovation channel draws from the character background. Source selection uses recency, and rule weights are normalized over applicable rules. This schematic summarizes the procedural hypothesis; the separate surrogate sampler specifies its additional constraints in Section~\ref{sec:keyword_methods}. (b) In the fitted analysis, the observed target determines compatible candidates. Each copy score uses a source weight $\kappa_t$ and a match score $e$. We divide by the total score $S_t$ to normalize over explanations for the observed token (Section~\ref{sec:score}). Dashed arrows show the EM-style training loop; held-out scoring freezes its parameters and retained rules.}
\label{fig:generative_process_schematic}
\end{figure}

The fitted analysis compares candidate copy-transform explanations with an innovation explanation drawn from a character background. The innovation channel can account for repeated and novel strings; assignment to it is not proof that a token was historically invented. Copy scores combine source distance, rule weight, and the channel gate. Figure~\ref{fig:generative_process_schematic} summarizes the generative-process hypothesis and the implemented inference workflow; its formal score is defined next.

\subsection{Formal definition}
Let $\vx=(x_0,\ldots,x_{T-1})$ be a sequence of $T$ tokens. For the target $x_t$ at position $t$, mining retains a set $C[t]$ of \emph{copy-transform candidates}. Each pair $(j,r)$ identifies an earlier token $x_j$ and a rule $r$ that produces $x_t$ from it. The fitted parameters are $\theta=(\pi,\phi,\eta_d,\psi)$: a copy-transform channel mixing weight, or gate, $\pi$ (the innovation weight is $1-\pi$), normalized rule weights $\phi$, distance-decay parameter $\eta_d$, and innovation-channel (character-background) parameters $\psi$.

To avoid overloading notation, we write $\pitrain$ for the EM-style fitted training-set channel weight (plain $\pi$ in the model equations denotes this fitted quantity) and, on the held-out test split (Section~\ref{sec:evaluation_metrics}), $\piexactheld$ for mean normalized explanation mass assigned to the exact-copy rule, $\pieditheld$ for mean normalized explanation mass assigned to edited transform rules, $\pitotalheld=\piexactheld+\pieditheld$ for aggregate transform mass, and $\pibgheld=1-\pitotalheld$ for background (innovation) mass. These held-out quantities are normalized responsibility summaries, not historical copying frequencies.

The procedural intuition motivates a \emph{candidate-conditioned mixture score}, rather than a normalized generative probability over all possible next tokens. Both $C[t]$ and its source set depend on the observed target; the emission function is a \emph{compatibility score} with floor $\varepsilon$:
\[
 e(x_t;r,x_j)=\begin{cases}1-\varepsilon,&\text{if applying }r\text{ to }x_j\text{ gives }x_t,\\
 \varepsilon,&\text{otherwise.}\end{cases}
\]
All retained candidates already satisfy the exact rule signature, so only $1-\varepsilon$ enters their reported scores. The floor does not admit near-matching candidates or model transcription errors. Normalization gives responsibilities conditional on the available candidate set; it does not normalize the score over alternative target strings. Accordingly, we use \emph{log score} and \emph{explanation mass} below. The separate surrogate sampler in Section~\ref{sec:keyword_methods} implements a generative procedure inspired by these fitted components.

The candidate source search ranges over a finite preceding window. ``Markov'' here refers to the character background (BO=2, bigram; BO=3, trigram), not to a first-order token-chain assumption for the complete copy process.

\subsection{Character-background specification}
\label{sec:background-models}
The background scores each token without reference to preceding tokens, using smoothed character $n$-grams \citep{ChenGoodman1999,ManningSchuetze1999}. Before splitting or resampling, we fix the character alphabet to all characters observed in the comparison sample, including those seen only in the held-out portion. We estimate counts on training tokens alone. Distinct start and end markers (STX and ETX) are reserved outside the data alphabet. The start marker supplies context only, and the end marker joins the data characters in the predicted vocabulary $V$. We add a pseudocount of $\alpha_{\mathrm{bg}}=0.25$ per outcome to the training counts.
\[
 P_{\mathrm{bg}}(c\mid h)=\frac{\mathrm{count}(h,c)+\alpha_{\mathrm{bg}}}{\mathrm{count}(h)+\alpha_{\mathrm{bg}}|V|}.
\]
Here $c$ is the next character or end marker, $h$ is its within-token context and $|V|$ is the size of the predicted vocabulary. The background pseudocount $\alpha_{\mathrm{bg}}$ is distinct from the total rule-prior pseudo-mass. BO=2 conditions on one preceding character (bigram), and BO=3 on two (trigram). BO=1 would make characters independent conditional on their marginal frequencies; it does not make different character strings equally probable. We do not use BO=1 as a main background because it is nearly order-free: it sees only letter frequencies and none of the spelling regularities between neighbouring characters, so a copy explanation would gain against it too easily, and such a gain would reflect the weakness of the background rather than copy structure. BO=2 and BO=3 already encode local character order, so their comparison is the informative one.

BO=2 and BO=3 capture increasingly detailed local spelling regularities. Their comparison tests whether copy explanations persist under a richer background score; higher order need not monotonically improve every fitted metric. Both backgrounds are reported together, with source-specific configuration choices documented in Section~\ref{sec:parameter_sensitivity}.
For intuition, a unigram background weights the characters of EVA \texttt{daiin} [\vmsExample{33}{daiin}] separately; a bigram also represents successive pairs such as \texttt{da} [\vmsExample{174}{da}] and \texttt{ai} [\vmsExample{175}{ai}], and a trigram represents triples such as \texttt{dai} [\vmsExample{176}{dai}].

\subsection{Single-block edit rules}\label{sec:edit_rules}

\paragraph{Rule structure}
Rules operate on single tokens via one contiguous edit operation for simplicity.
We distinguish three operation types, \emph{insertion} (\texttt{ins}), \emph{deletion} (\texttt{del}), and \emph{substitution} (\texttt{sub}), and the following three position categories determined by the Longest Common Prefix (LCP) and Longest Common Suffix (LCS) metrics:
\begin{itemize}
    \item \textbf{Beginning (beg)}: No matching prefix ($\text{LCP}=0$). The edit occurs at position 0 of the token. Example: \texttt{daiin} [\vmsExample{33}{daiin}] $\to$ \texttt{aiin} [\vmsExample{7}{aiin}] is deletion of initial `\texttt{d}' [\vmsExample{110}{d}] (\texttt{del\_beg\_d}); \texttt{daiin} [\vmsExample{33}{daiin}] $\to$ \texttt{odaiin} [\vmsExample{177}{odaiin}] is insertion of initial `\texttt{o}' [\vmsExample{82}{o}] (\texttt{ins\_beg\_o}).
    
    \item \textbf{Middle (mid)}: Matching prefix and suffix both present ($\text{LCP}>0$, $\text{LCS}>0$). The edit is surrounded by identical characters at both ends. Example: \texttt{daiin} [\vmsExample{33}{daiin}] $\to$ \texttt{daiiin} [\vmsExample{178}{daiiin}] is insertion of middle `\texttt{i}' [\vmsExample{95}{i}] (\texttt{ins\_mid\_i}); \texttt{daiin} [\vmsExample{33}{daiin}] $\to$ \texttt{dain} [\vmsExample{103}{dain}] is deletion of middle `\texttt{i}' [\vmsExample{95}{i}] (\texttt{del\_mid\_i}).
    
    \item \textbf{End (end)}: Matching prefix present but no suffix ($\text{LCP}>0$, $\text{LCS}=0$). The edit occurs after the common prefix. Example: \texttt{daiin} [\vmsExample{33}{daiin}] $\to$ \texttt{daiir} [\vmsExample{162}{daiir}] is substitution of final `\texttt{n}' [\vmsExample{97}{n}] with `\texttt{r}' [\vmsExample{98}{r}] (\texttt{sub\_end\_n\_to\_r}).
\end{itemize}
We employ LCP and LCS to efficiently categorize edits. For two tokens $x_{\text{source}} $ and $x_{\text{target}} $, we first find their longest common prefix, then the longest common suffix of the remaining, non-overlapping parts.
By computing these two values, we can deterministically isolate the pair's distinct middle region. The remaining segments define a single-block insertion, deletion, or substitution and its position class. This convention selects one deterministic alignment; it does not establish a unique historical edit. This avoids full edit-distance alignment for every candidate pair.

\begin{figure}[htbp]
\centering
\includegraphics[width=0.819\linewidth]{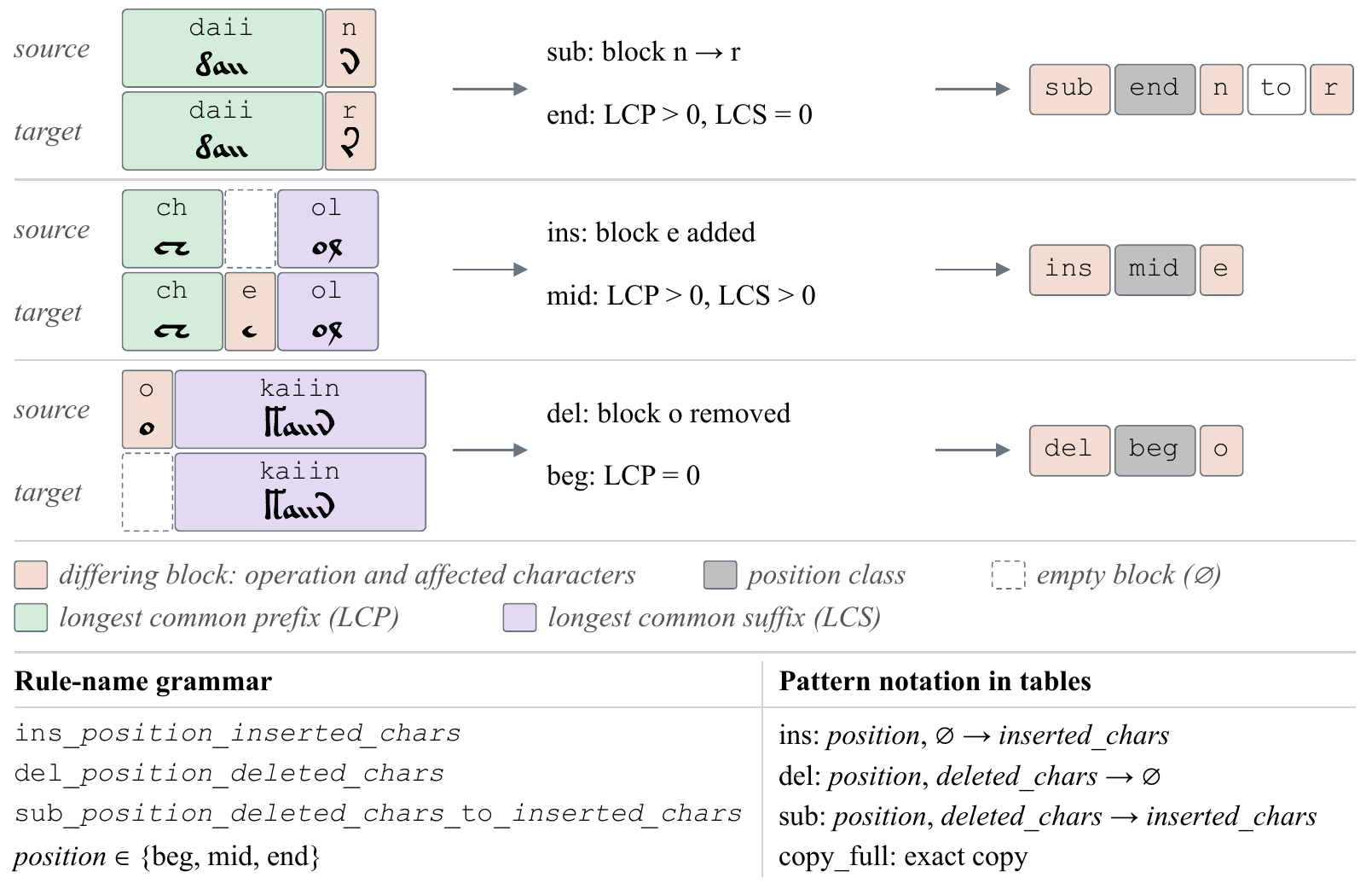}
\caption{How a rule name is formed from a source and a target token, shown in EVA letters and Voynich glyphs. The longest common prefix (green) and longest common suffix (lilac) are aligned; the remaining differing block (rust) fixes the operation (\texttt{ins}, \texttt{del}, \texttt{sub}) and the affected characters. The position class follows from the aligned parts: \texttt{beg} if $\mathrm{LCP}=0$, \texttt{end} if $\mathrm{LCP}>0$ and $\mathrm{LCS}=0$, \texttt{mid} if both are non-empty. The rule name concatenates operation, position, and affected characters, with \texttt{\_to\_} separating the removed and inserted blocks of a substitution. The panel below the three worked rows collects the complete notation: the full rule names (\texttt{ins\_}, \texttt{del\_}, \texttt{sub\_} with position, affected characters, and \texttt{\_to\_}) and the pattern notation used in the tables, where $\varnothing$ marks an empty block.}
\label{fig:rule_name_anatomy}
\end{figure}

Rule names, in the full form and in the short form used in the tables, encode the operation, the position class, and the affected characters; Figure~\ref{fig:rule_name_anatomy} defines both notations and shows how a name is formed from a source-target pair: the aligned common prefix and suffix fix the position class, and the differing block fixes the operation and the affected characters.

\paragraph{Rule candidate mining and filtering}
For each target token at position $t$, mining searches source tokens in a sliding window of $W$ preceding positions for a single-block transformation that maps source to target.
The search tests ${\sim}\,T \cdot W$ candidate pairs. For computational tractability, we use the following filters:
\begin{enumerate}
    \item \textbf{Length filter}: Discard pairs whose token-length difference exceeds ED, the one-block edit bound defined below. The subsequent signature check rejects edits if either the block-edit cost (the maximum of deleted and inserted substring lengths) exceeds ED or their sum exceeds BL, the bound on combined block length.
    \item \textbf{Character $q$-gram filter}: Exact copies bypass this filter. For distinct tokens, we use character bigrams ($q=2$). We retain a pair if its Jaccard similarity, the number of distinct bigrams shared by the tokens divided by the number in their union, is at least $0.15$.
    \item \textbf{Signature detection}: Use LCP/LCS-based signature detection to identify a single contiguous edit block and classify its position (\texttt{beg}, \texttt{mid}, \texttt{end}); reject candidates whose inferred block lengths violate ED or BL.
\end{enumerate}

Here ED is the one-block signature bound (the maximum of deleted and inserted substring lengths), not unrestricted Levenshtein distance; BL bounds their combined length.

These filters reduce the candidate space before scoring. Section~\ref{sec:synthetic-validation} assesses how well the complete procedure recovers embedded single-block transformations in the synthetic controls.

\paragraph{Selection of corpus-specific configurations}
For the main experiments, we use source-specific mining parameters selected in the sensitivity analysis (Section~\ref{sec:parameter_sensitivity}). For each source and background order, the best configuration is selected by median log-score gain with penalties for window size and candidate density on the source-specific selection blocks. The held-out evaluation protocol is described in Section~\ref{sec:evaluation_protocol}, and the selected configurations are given in Section~\ref{sec:parameter_sensitivity} (Table~\ref{tab:parameter_sensitivity_best}, Appendix~\ref{sec:sensitivity_appendix}).

\subsection{Candidate-conditioned score and distance half-life}
\label{sec:score}
Let $J[t]=\{j:(j,r)\in C[t]\}$ be the distinct retained source positions. The score uses the distance $d=t-j$ in tokens between source and target.
\[
 S_t(\theta)=(1-\pi)P_{\mathrm{bg}}(x_t\mid\psi)
 +\pi\sum_{(j,r)\in C[t]}\phi_r\kappa_t(t-j)e(x_t;r,x_j),
\]
\[
 \kappa_t(d)=\frac{\exp(-\eta_d d)}{\sum_{j'\in J[t]}\exp(-\eta_d(t-j'))}.
\]
Here $\pi$ is the channel gate; $P_{\mathrm{bg}}(x_t\mid\psi)$ is the character-background score of the target under the background parameters $\psi$; $\phi_r$ is the weight of rule $r$; $e(x_t;r,x_j)$ is the compatibility score of Section~\ref{sec:model}; $\kappa_t(t-j)$ is the recency weight of source $j$ at distance $t-j$, with decay rate $\eta_d$; and $C[t]$ and $J[t]$ are the retained source-rule pairs and source positions for target $x_t$. If $C[t]$ is empty, the copy term is zero. The kernel is normalized over retained source positions, not every preceding token. Thus the score measures relative support among explanations compatible with the observed target. The training criterion is the summed $\log S_t$, with the smoothing and kernel regularization described below. Because target-compatible mining changes the normalizer with $x_t$, this criterion is not a proper token log-likelihood; its values cannot be interpreted as predictive cross-entropy or perplexity.
We choose an exponential kernel as a one-parameter recency assumption: it smoothly reduces the weight of more distant sources and gives an interpretable half-life. This is a parsimonious modelling choice, not an established law of scribal memory or a comparison proving exponential decay superior to other kernels.

The unnormalized distance weight halves at
\[
 \half=\frac{\ln 2}{\eta_d}.
\]
This measures decay within the configured window $W$, not an unconstrained historical copying distance. Estimates at the allowed upper bound are reported as \emph{at-bound fits}; when $\half$ exceeds $W$, the data chiefly indicate weak decay over the searched window.

\subsection{Pseudo-count smoothing and regularization}
The updates use Beta- and Dirichlet-inspired pseudo-count smoothers. They have the algebraic form of posterior means in a conventional complete-data mixture, but the candidate-conditioned objective does not establish a Bayesian posterior over historical copying events. Pseudo-counts are needed for three practical reasons: with finite samples, raw expected counts are unstable, especially for rarely used rules; a rule or channel with zero expected support would otherwise receive exactly zero weight and could never regain support in later iterations; and strictly positive weights keep the logarithms in the score numerically safe.

\paragraph{Channel weight}
Let $\gamma_t(j,r)$ be the share of the score for $x_t$ assigned to source $j$ and rule $r$, and let $n_{\mathrm{copy}}=\sum_t\sum_{(j,r)\in C[t]}\gamma_t(j,r)$ be the total over copy-transform candidates. The update is $\pi=(a+n_{\mathrm{copy}})/(a+b+T)$, with $a=b=1$. These pseudo-counts weakly stabilize the estimate. The reference $\mathrm{Beta}(1,1)$ distribution is uniform and has no unique mode; it does not itself favour central values.

\paragraph{Rule weights}
For the expected support $n_r=\sum_t\sum_{j:(j,r)\in C[t]}\gamma_t(j,r)$ of rule $r$ (responsibilities of the next subsection summed over its candidates), the implemented additive smoother is
\begin{equation}
 \phi_r=\frac{n_r+\alpha w_r}{\sum_{r'}n_{r'}+\alpha},\qquad
 w_r=\frac{\exp(-\lambda L_r)}{\sum_{r'}\exp(-\lambda L_{r'})},
 \label{eq:phi_update}
\end{equation}
where $\alpha=0.5$ is the total pseudo-mass, $w_r$ is the fraction assigned to rule $r$, $L_r$ is the sum of deleted and inserted character counts (zero for exact copy), and $\lambda\ge0$ is the \emph{complexity coefficient}: $\lambda=0$ spreads the pseudo-mass uniformly over rules, and larger $\lambda$ concentrates it on short edits. The coefficient is fixed within a fit and chosen per source (Section~\ref{sec:parameter_sensitivity}). The complexity factor allocates this small pseudo-mass toward shorter edits; it neither multiplies nor penalizes observed support. The connection to a minimum-description-length preference is motivational \citep{Rissanen1978,Grunwald2007MDL}, not an implemented sparsity penalty. Support pruning and the active-weight threshold produce the reported compact inventory.

\paragraph{Distance regularization}
The kernel update maximizes its responsibility-weighted log score plus a log-normal-shaped regularizer on half-life: $-\tfrac12[(\log\half-\log\half^{(0)})/\sigma]^2$, with reference half-life $\half^{(0)}=50$ tokens and log-scale width $\sigma=1$. Optimization is constrained to $\half\in[2,500]$ tokens. The distance parameter is weakly identified, because several source distances are often about equally compatible with a target, so an unregularized fit can drift to extreme half-lives. The regularizer acts as a weak prior on the logarithmic scale: it is centred at 50 tokens and, with $\sigma=1$, tolerates a factor-of-$e$ deviation at a penalty of one half. It thus stabilizes the fit; an at-bound estimate is not a measured copying range beyond the searched window. Appendix~\ref{sec:algo} gives the update details.

\subsection{EM-style inference with candidate pruning}
Fitting alternates two steps. In the first, every token is softly assigned among its possible explanations, namely the background or one of its mined source-rule pairs; the weight of an explanation is its share of the token's total score, called its \emph{responsibility}; responsibilities summed or averaged over tokens give the \emph{explanation mass} reported in Section~\ref{sec:evaluation_metrics}. In the second, the parameters are re-estimated from these shares while the shares are held fixed. For a mined pair and the background option, respectively,
\[
 \gamma_t(j,r)=\frac{\pi\phi_r\kappa_t(t-j)e(x_t;r,x_j)}{S_t(\theta)},
 \qquad
 \gamma_t(\emptyset)=\frac{(1-\pi)P_{\mathrm{bg}}(x_t\mid\psi)}{S_t(\theta)}.
\]
Here $\gamma_t(j,r)$ is the responsibility of source $j$ and rule $r$ for target $x_t$, and $\gamma_t(\emptyset)$ is that of the background. These responsibilities sum to one over $C[t]$ and the background. Every mined candidate is scored.

With the responsibilities frozen, re-estimation updates in turn the pseudo-count-smoothed channel weight $\pi$, the rule weights of Eq.~\eqref{eq:phi_update}, the decay rate $\eta_d$ (a one-dimensional regularized maximization), and the background character counts, weighted by responsibility. Alternating the two steps follows the pattern of EM for latent-variable estimation \citep{Dempster1977EM}, hence \emph{EM-style}. It is not a textbook EM: the candidate sets depend on the observed targets and pseudo-counts are added, so the optimized quantity is not a proper likelihood and monotonic ascent is not guaranteed. As a safeguard, the implementation monitors the training score and retains the preceding state when an update decreases it.

Fitting runs in two stages, a coarse one followed by a fine one, which differ only in the \emph{emission floor} $\varepsilon$ of the compatibility score (values in Section~\ref{sec:evaluation_protocol}). The coarse stage gives a first estimate on the full candidate set at a conservative scale of the copy scores, after which pruning removes rules with little support; the fine stage then refits the retained inventory with the copy scores rescaled close to their exact-match limit. Because all mined rules exactly match their targets, the schedule changes the scale of copy scores relative to background scores without changing relative candidate weights at fixed parameters. It is not entropy-temperature annealing and does not guarantee escape from local optima. The source-specific complexity parameter $\lambda$ remains fixed.

Pruning follows the coarse stage, retaining rules above the active-weight threshold and with expected responsibility support at least
\[
 c_{\min}=\max(5,\min(\lfloor0.001T\rfloor,\lfloor1.25\bar{s}\rfloor)),
\]
where $\bar{s}$ is the mean raw mined occurrence count per rule. Final-stage pruning uses $c_{\min}=0$ together with the active-rule weight threshold. An \emph{active rule} is finally retained with unrounded $\phi>0.001$; raw occurrence count, expected responsibility support, and fitted $\phi$ are distinct quantities. Thus support pruning and reporting thresholds, rather than additive smoothing alone, produce the compact reported inventory. Table~\ref{tab:em_hyperparameters} (Appendix~\ref{appendix:supp_model}) and Appendices~\ref{sec:prior-specs}-\ref{sec:algo} give the implementation settings.

\begin{figure}[htbp]
\centering
\includegraphics[width=0.979\linewidth]{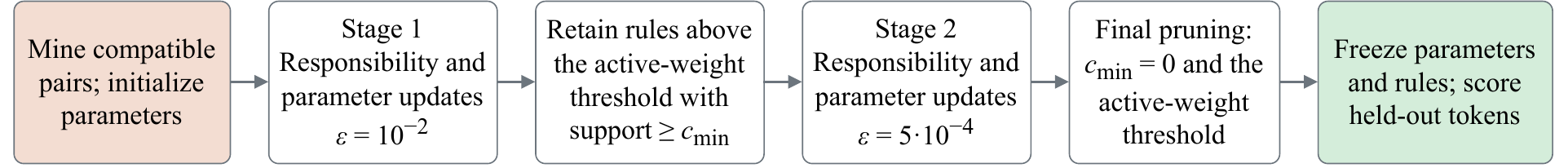}
\caption{Fitting stages and evaluation, read left to right. The complexity coefficient $\lambda$ stays fixed. Both stages iterate the same updates; changing $\varepsilon$ rescales the copy scores. Null comparisons repeat mining and fitting on each surrogate stream.}
\label{fig:fitting_stages}
\end{figure}

Figure~\ref{fig:fitting_stages} places these operations in order. Both fitting stages repeat the responsibility and parameter updates shown in Figure~\ref{fig:generative_process_schematic}; pruning occurs between stages and after the final stage.

\subsection{Surrogate comparisons and bootstrap intervals}
\label{sec:null_bootstrap_methods}
A positive held-out log-score gain (Section~\ref{sec:evaluation_metrics}) is informative only relative to what the same pipeline produces when the structure of interest is absent. We therefore repeat mining, pruning, and fitting on surrogate streams and compare the resulting statistic with its value on the observed stream. The statistic is the held-out gain of the complete score, including exact repetition. Three surrogate models probe different aspects of sequential structure. The \emph{IID token shuffle} is a uniform random permutation of the observed tokens. It preserves each token count while randomizing order. The \emph{block shuffle} changes the order of consecutive blocks while preserving token order within each block. The \emph{token-Markov surrogate} resamples a sequence from first-order token transitions, using the estimated transition distribution. The comparisons probe sensitivity to order without uniquely identifying the dependence responsible for a gain.

Each comparison uses 199 draws without early stopping. Each draw retains the observed character support and the selected refit settings, including the complexity coefficient $\lambda$. We count draws whose held-out gain equals or exceeds the observed gain. Selection is not repeated within draws, so the counts describe the selected configurations and do not establish calibrated rejection probabilities.

We compute parameter intervals only for unrestricted EVA and v101. Each bootstrap resample rematches candidates within the retained rule inventory, refits the parameters and reapplies pruning, so the surviving rules can change. These intervals omit uncertainty from initial rule discovery. We omit the bootstrap for segment-restricted fits because the resampling procedure would discard their segment identifiers.

\section{Experimental Setup}
\label{sec:experiments}

\subsection{Corpora}

We analyze \numCorpora{} preprocessed tokenized (one token per line) corpora, comprising two standard Voynich transcriptions, one auxiliary CL representation, three embedded-rule controls, an iterated-learning control, a self-citation control, one Naibbe ciphertext control, and \numNatlangBaselines{} natural-language baselines spanning multiple genres, scripts, and historical periods. Table~\ref{tab:corpora_overview} summarizes all \numCorpora{} corpora with their source editions, token counts, and roles in the comparison. To limit differences in sample size, we use at most \tokenCap{} tokens per source after preprocessing. Sources below the cap (including the Naibbe ciphertext, its Latin2 plaintext, and the CL representation) are used in full.

\begin{table}[htbp]
\centering
\footnotesize
\setlength{\tabcolsep}{3pt}
\renewcommand{\arraystretch}{1.08}
\caption{Corpus overview, grouped by source family. IVTFF denotes the Intermediate Voynich Transliteration File Format and OCR denotes optical character recognition. The families (Voynich, Procedural, Cipher, Synthetic, European, and Semitic) are comparison groups, with linguistic baselines split by region or language family. ``Tokens'' gives the token count used in capped-source rows; an entry of the form used\,/\,available marks a source capped at \tokenCap{} tokens.}\label{tab:corpora_overview}
\begin{tabular}{@{}l >{\raggedright\arraybackslash}p{5.6cm} r >{\raggedright\arraybackslash}p{3.3cm}@{}}
\toprule
Corpus & Source text and edition & Tokens & Role / notes \\
\midrule
\multicolumn{4}{@{}l}{\textit{Voynich}} \\
Voynich EVA & Zandbergen-Landini transliteration, ZL release 3a, IVTFF 2.0, EVA encoding \citep{ZandbergenLandiniIVTFF,LandiniZandbergen1998} & \tokensEVA{} & primary transcription \\
Voynich v101 & Glen Claston's v101 transliteration, GC release 2a, IVTFF 2.0 \citep{CurrierTranscription} & \tokensVone{} & primary transcription \\
Curve-Line & our stroke-code extension of the Curve-Line approach (Appendix~\ref{appendix:curve_line_transcription}) \citep{Cham2014CurveLineSystem} & \tokensCurveLine{} & representation-sensitivity diagnostic \\
\addlinespace
\multicolumn{4}{@{}l}{\textit{Procedural}} \\
Timm & SelfCitationTextgenerator \citep{TimmSelfCitationTextgenerator,Timm2014} & \tokensTimm{} & self-citation control \\
\addlinespace
\multicolumn{4}{@{}l}{\textit{Cipher}} \\
Naibbe & Naibbe cipher of the Latin2 plaintext \citep{Greshko2025NaibbeCipher,GreshkoNaibbeCipherRepo} & \tokensNaibbe{} & encipherment control \\
\addlinespace
\multicolumn{4}{@{}l}{\textit{Synthetic}} \\
Gen10/50/90 & embedded-rule generator, $\pi_{\mathrm{gen}}\in\{0.10,0.50,0.90\}$ (Appendix~\ref{sec:synthetic-details}) & $3\times40{,}000$ & ground-truth positive controls \\
IterLearn & iterated-learning simulator \citep{Kirby2001,GriffithsKalish2007} & \tokensIterLearn{} & frequency-based transmission control \\
\addlinespace
\multicolumn{4}{@{}l}{\textit{European}} \\
English & World English Bible \citep{WorldEnglishBible,EBibleWEB} & \tokenCap{}\,/\,\srcTokensEng{} & Biblical prose, modern \\
English2 & \textit{Leechbook, no.~1} \citep{NLMLeechbookNo1} & \tokenCap{}\,/\,\srcTokensEngTwo{} & medieval medical/herbal \\
German & Lutherbibel 1912 \citep{LutherBible1912} & \tokenCap{}\,/\,\srcTokensGer{} & Biblical prose \\
German2 & Jelinek, \textit{Mittelhochdeutsches W\"orterbuch}, 1911 \citep{Jelinek1911MHDWorterbuch} & \tokenCap{}\,/\,\srcTokensGerTwo{} & dictionary OCR control \\
Latin & Clementine Vulgate, Hetzenauer 1914 \citep{VulgateHetzenauer1914} & \tokenCap{}\,/\,\srcTokensLat{} & Biblical prose \\
Latin2 & Pliny, \textit{Naturalis Historia}, Liber XVI \citep{PlinyNH16Wikisource} & \tokensLatinTwo{} & Naibbe plaintext \\
Italian & Martini Bible, 1828 edition \citep{Martini1828BibbiaSacra} & \tokenCap{}\,/\,\srcTokensIta{} & Biblical prose \\
Italian2 & Dante, \textit{Divina Commedia} \citep{DanteDivinaCommediaWikisource} & \tokenCap{}\,/\,\srcTokensItaTwo{} & medieval verse \\
Old French & Froissart, \textit{Chroniques}, Book~I \citep{GutenbergFrench44453} & \tokenCap{}\,/\,\srcTokensFre{} & medieval historical prose \\
\addlinespace
\multicolumn{4}{@{}l}{\textit{Semitic}} \\
Arabic & Quranic Arabic text (edition unverified; Appendix~\ref{sec:preprocessing-details}) & \tokenCap{}\,/\,\srcTokensArab{} & Semitic, prefixal morphology \\
Hebrew & Open Scriptures Hebrew Bible (Westminster Leningrad Codex) \citep{OSHB} & \tokenCap{}\,/\,\srcTokensHeb{} & Semitic, prefixal morphology \\
\bottomrule
\end{tabular}
\end{table}

The two primary Voynich rows are alternative transliterations of the same pages. EVA maps Voynich glyphs to Roman letters by visual similarity (e.g., \textit{o} [\vmsExample{82}{o}], \textit{l} [\vmsExample{99}{l}], \textit{ch} [\vmsExample{104}{ch}], \textit{sh} [\vmsExample{106}{sh}]) and is the community-standard system for computational analysis. In the fitted EVA analysis, \texttt{ch} [\vmsExample{104}{ch}], \texttt{sh} [\vmsExample{106}{sh}], \texttt{cth} [\vmsExample{127}{cth}], \texttt{ckh} [\vmsExample{125}{ckh}], \texttt{cph} [\vmsExample{179}{cph}], and \texttt{cfh} [\vmsExample{180}{cfh}] remain sequences of transcription characters rather than atomic units. It records alternative readings for ambiguous glyphs (e.g., \texttt{[a:b]}), from which we deterministically select the first. Claston's v101 preserves case; its digits and retained punctuation are symbolic character identities, while punctuation used as delimiters is removed. The same manuscript word therefore looks different in the two systems: the first token of folio f5r is \texttt{kchody} [\,\vmsExample{1}{kchody}] in EVA and \texttt{h2o89} [\,\vmsExample{164}{h2o89}] in v101, the second is \texttt{fchoy} [\,\vmsExample{3}{fchoy}] and \texttt{g1o9} [\,\vmsExample{172}{g1o9}], and the seventh is \texttt{chody} [\vmsExample{11}{chody}] and \texttt{1o89} [\vmsExample{181}{1o89}]. The CL row is our derived stroke-code representation, approximately reconstructible from EVA by the deterministic mapping in Appendix~\ref{appendix:curve_line_transcription}. For example, EVA \texttt{daiin} (\vmsExample{33}{daiin}) is scanned as \texttt{d}, \texttt{a}, \texttt{i}, \texttt{i}, \texttt{n}, which map to \texttt{d}, \texttt{ei}, \texttt{i}, \texttt{i}, and \texttt{i,/}, based on the e/i shapes used as strokes; the CL token is therefore \texttt{deiiii,/}, shown in the CL font as \vmsExample{165}{deiiii,/}. It serves as a representation-sensitivity diagnostic, separately from the primary EVA/v101 claims.

Preprocessing for the standard Voynich sources (EVA and v101) involves parsing the IVTFF sources to extract a continuous token stream. We filter out all metadata tags (folio numbers, line coordinates) and resolve transcription ambiguities deterministically: for bracketed readings such as \texttt{[a:b]}, we systematically retain the first alternative (`a') to ensure a reproducible canonical sequence. Alternative ambiguity resolutions were not evaluated; their effect on the inferred rule inventory remains unmeasured. Question marks marking uncertain characters are removed, and the text is split on periods, commas, and whitespace. The preprocessing steps are specified in Appendix~\ref{sec:preprocessing-details}.

\paragraph{Synthetic positive controls}
The Gen10/50/90 corpora (``synth'') are generated by a stochastic process with a known, fixed inventory of single-block transformation rules. At each step, with probability $\pi_{\mathrm{gen}}$ (0.10, 0.50, or 0.90), the generator selects a recent token and applies a rule from the embedded list; otherwise, it samples uniformly from a fixed vocabulary. The three retained embedded-rule corpora each contain up to \tokenCap{} generated tokens. These ground-truth controls test recovery of embedded rules and changes in held-out edited-copy mass with generation rate.

\paragraph{Frequency-based transmission and self-citation controls}
The IterLearn corpus is a frequency-based transmission control inspired by iterated-learning models \citep{Kirby2001, GriffithsKalish2007}. Each generation learns from the entire preceding generation and applies eight preset transformation biases with increasing strength. It tests detection of a constructed transformation process, rather than the emergence of regularity from a finite-subset transmission bottleneck or unconstrained learning. The Timm generator is a procedural positive control for self-citation-style dynamics, producing Voynich-like output based on Timm's transform families \citep{Timm2014} and subsequent generation work \citep{Timm2016CoOccurrence,TimmSchinner2020}. Full generator specifications are given in Appendix~\ref{sec:synthetic-details}.

\paragraph{Ciphertext control}
The Naibbe corpus is the ciphertext of Greshko's recent verbose homophonic substitution cipher \citep{Greshko2025NaibbeCipher}, taken directly from the reference implementation and datasets \citep{GreshkoNaibbeCipherRepo}. It encrypts the respaced Latin2 plaintext (Pliny, \textit{Naturalis Historia}, Liber XVI) and tests whether the mining+EM pipeline detects strong copy-transform structure in Voynich-like ciphertext generated from real Latin.

\paragraph{Natural-language baselines}
The \numNatlangBaselines{} natural-language rows of Table~\ref{tab:corpora_overview} cover several dimensions relevant to the comparison: four Biblical prose texts in different languages (English, German, Latin, Italian) supply long, formulaic, and internally repetitive corpora (the regime most favourable to exact-copy structure); the second tier (English2, Latin2, Italian2, Old French) adds medical, natural-historical, literary, and historical texts, including a medical/herbal text relevant to the manuscript's presumed subject matter; and the Arabic and Hebrew rows add Semitic, prefixal morphology as a typological counterpoint to the suffixal European baselines. German2 is included as a dictionary digitized by optical character recognition (OCR), a source type distinct from continuous prose.

For the natural-language baselines (Biblical and non-Biblical), preprocessing aims to approximate the ``raw'' state of the Voynich token stream by suppressing orthographic cues that would trivially aid the background model. We convert text to lowercase, normalize Unicode (including diacritics removal where applicable), remove punctuation and numeric/verse markers, and tokenize on whitespace. The preprocessing steps are specified in detail in Appendix~\ref{sec:preprocessing-details}.

\subsection{Evaluation metrics}\label{sec:evaluation_metrics}
For a held-out set of $T_{\mathrm{test}}$ tokens, we report the mean \emph{log-score gain} over a separately fitted character-background baseline:
\[
 \Delta\mathcal L_{\mathrm{test}}/T_{\mathrm{test}}
 =\frac{1}{T_{\mathrm{test}}}\sum_{t\in\mathrm{test}}
 \left[\log S_t(\theta)-\log P_{\mathrm{bg,baseline}}(x_t)\right].
\]
Here $T_{\mathrm{test}}$ is the number of held-out tokens, $S_t(\theta)$ is the candidate-conditioned explanation score of token $x_t$ under the fitted parameters $\theta$, and $P_{\mathrm{bg,baseline}}(x_t)$ is the probability of $x_t$ under the separately fitted character-level background model. Natural logarithms give gains in nats per token. A positive value favours the candidate-conditioned explanation score in this pipeline; it is not a calibrated reduction in predictive surprise. The supplementary relative improvement is $(H_{\mathrm{bg}}-H_S)/H_{\mathrm{bg}}$, where $H_S=-T_{\mathrm{test}}^{-1}\sum_t\log S_t$ and $H_{\mathrm{bg}}=-T_{\mathrm{test}}^{-1}\sum_t\log P_{\mathrm{bg,baseline}}(x_t)$ over the held-out tokens; $H_{\mathrm{bg}}$ is the background cross-entropy, whereas $H_S$ is a negative mean log score because the candidate set depends on the target.

Held-out exact-copy, edited-copy, and background components average normalized responsibilities. In particular, $\piexactheld$ sums exact-copy explanations and $\pieditheld$ sums non-identity edits; $\pitotalheld=\piexactheld+\pieditheld$ and $\pibgheld=1-\pitotalheld$. These are model- and candidate-conditioned explanation masses. Their shares within the copy channel separate literal repetition from editing. The training mixing weight $\pitrain$ and fitted rule weights $\phi$ are distinct quantities.

\subsection{Sampling, splits, and evaluation protocol}
\label{sec:evaluation_protocol}
Selection uses the first 80\% of each uncapped source (the training and selection portions of a chronological 60/20/20 plan). For held-out evaluation, samples from sources exceeding the cap are assembled by concatenating deterministic, evenly spaced blocks of 5,000 tokens and truncating at \tokenCap{} tokens. Shorter sources retain their available tokens. We refit on the first 80\% of this stream and hold out the final 20\% for scoring ($T_{\mathrm{test}}$ tokens, Section~\ref{sec:evaluation_metrics}). Because selection and evaluation can use different samples of the original text, some evaluation tokens may have contributed to configuration selection. The two fitting stages of Section~\ref{sec:model} use emission floors $\varepsilon=10^{-2}$ and $\varepsilon=5\cdot10^{-4}$, with pruning between them.

Evaluation proceeds sequentially: earlier held-out tokens can supply context for later held-out targets, while fitted parameters and the retained rule inventory remain frozen. This is \emph{prequential scoring} of observed tokens. The more restrictive regime is \emph{segment-partitioned}: a Voynich segment combines folio, Currier label, hand, topic, and paragraph, and candidates cannot cross segment boundaries. For capped corpora assembled from sampled blocks, each sampled block supplies a segment ID; otherwise non-Voynich corpora use a source-wide ID rather than chapter boundaries. The headline \emph{unrestricted} EVA/v101 rows allow candidate windows to cross folio and paragraph boundaries; these crossings are a limitation of that regime. Voynich segments are short (median about 40 tokens, below the mining window), while each sampled block holds 5,000 tokens, so the unrestricted rows are closer to the comparator corpora in candidate availability and the segment-partitioned rows are the more restrictive comparison. The segment-partitioned and regional analyses distinguish panel and composite labels in the IVTFF sources (Appendix~\ref{sec:folio-context-mapping}).

Three surrogate models rerun mining and fitting under different assumptions. IID token shuffle preserves token counts while removing order. Block shuffle permutes 200-token blocks while preserving their internal order; with $W=250$ or 400, candidate windows can cross artificial block adjacencies, so this is an order-perturbation null rather than a clean test beyond 200 tokens. The first-order \emph{token} Markov surrogate samples a new sequence of the input length: its initial token is drawn from observed preterminal token occurrences, each successor from observed transition occurrences, and a dead end from the full observed token list. The transitions are fitted to the entire observed stream, including the held-out portion. Token counts may change. In these full-score comparisons, IID and block shuffles move segment labels with tokens, which can change the eligible source--target pairs. Token-Markov draws retain the original label at each position.

Tables~\ref{tab:cross_corpus_bo12} and~\ref{tab:cross_corpus_bo12_b} report exceedance counts in IID, block and token-Markov order. Table~\ref{tab:full_canonical_source_table} gives each count separately. Every denominator is 199, with no sequential looks. Of the 132 comparisons including the segment-partitioned EVA and v101 fits, 120 use new draws. The other 12 use the first 199 archived draws for English and Arabic at BO=3 and IterLearn at both orders, with matching settings. Zero exceedances do not imply a zero tail probability \citep{PhipsonSmyth2010}.

For each unrestricted EVA and v101 fit, the parameter bootstrap uses 200 circular resamples of training tokens in 200-token blocks. Each refit starts from the retained inventory and repeats pruning without segment identifiers, with the intermediate support threshold $c_{\min}$ capped at one. Intervals for $\pitrain$ and $\half$ omit uncertainty from initial rule discovery and are sensitive to optimization instability and skew \citep{EfronTibshirani1993,Good2005Permutation}. Regional inference uses a separate folio-level procedure (Section~\ref{sec:regional_methods}).

\subsection{Parameter sensitivity analysis}
\label{sec:parameter_sensitivity}

To assess robustness and select configurations, we ran a sensitivity stage on five chronological blocks from the uncapped training-plus-selection prefix. Each block contained 4,100 tokens except for Latin2, whose shorter prefix yielded five blocks of 1,434 tokens each. The retained grid varied $W\in\{100,250,400\}$, $\lambda\in\{0.25,1,3\}$, and BO$\in\{2,3\}$; selected edit-distance and block-length limits are ED=3 and BL=6. Selection used no surrogate draws or bootstrap resamples. Within each source and background order, selection combined min-max-normalized median log-score gain with penalties of $0.5$ for normalized window size and $0.25$ for normalized candidate density. An edit-aware diagnostic also rewarded edit share and penalized exact dominance. We retain the selected settings for the subsequent surrogate comparisons.

\paragraph{Key findings of parameter sensitivity analysis}
The selected window and complexity settings vary by source, while ED=3 and BL=6 remain fixed. The sensitivity grids distinguish large exact-copy components from persistent editing. Both the screen and the subsequent surrogate comparisons are descriptive. Table~\ref{tab:parameter_sensitivity_best} reports every selected source/order configuration; Appendix~\ref{sec:sensitivity_appendix} gives the grid provenance. Source-specific tuning tests each corpus under a bounded detection procedure, but $W$, candidate availability, and smoothing can affect cross-source contrast. The final comparison in Tables~\ref{tab:cross_corpus_bo12} and~\ref{tab:cross_corpus_bo12_b} reports the selected window $W$ alongside effects and exceedance counts.

\input{useful_data/auto_parameter_sensitivity_best.tex}

\subsection{Folio-level regional inference}
\label{sec:regional_methods}
Recall that Currier's languages A and B \citep{Currier1976,ZandbergenCurrierExt}, scribal hands \citep{Davis2020}, and illustration-defined topic sections \citep{SterneckBowernTopics} partition the manuscript differently and overlap. With the fitted parameters and rules held fixed, we ask whether explanation mass varies with these partitions or with position within folios and lines, beyond smooth folio-order trends. For each EVA, v101, and CL fit at BO=2 and BO=3, we score tokens and aggregate $1-\gamma_t(\emptyset)$ to equal-weight summaries by IVTFF folio label. A label can denote a panel or a composite page. Currier, hand, and topic associations are fitted separately, each with centered linear and quadratic folio order as covariates. Reduced models contain only the order terms; full models add partition indicators. We report the adjusted Currier B$-$A coefficient and omnibus partial $R^2$ for hand and topic. The latter measures the fraction of variation left after adjusting for folio order that each partition explains in its own model. Unknown labels are excluded, and levels with fewer than five folio labels remain descriptive.

Within each folio label, paired contrasts compare end with beginning and middle with the mean of both edges. Initial$-$medial and final$-$medial line contrasts are calculated within identified lines, then averaged within a folio label. Folio token count, mean token length, and the coarse text-only/illustrated partition are separate alternative-association checks. Nonsignificance of these checks does not validate another association.

Inference uses 9,999 non-circular moving-block bootstrap replicates of reduced-model residuals, with seed 42. Blocks comprise consecutive retained folio labels and never wrap from the manuscript end to its beginning. The selected block length is $L=\min(\lfloor n/4\rfloor,\max(3,3k))$, where $n$ is the number of folio labels retained for that test and $k$ is the first reduced-residual autocorrelation lag with absolute value below $0.1$; half and double lengths provide sensitivity checks. Full-model residual resampling gives unadjusted 95\% intervals. We use $p_H$ for the Holm-adjusted $p$-value across all ten tests in each of six transcription/background settings (60 tests jointly). We use the archived unrestricted EVA fits and the refitted v101 and CL models for the regional and alignment analyses. Fresh unrestricted EVA fits recovered the same rules at both orders with total held-out gain differences below $10^{-4}$ nats. EVA BO=2 is primary. Table~\ref{tab:regional_inference_full} gives complete effects, eligible counts, and block sensitivity. These tests concern conditional association, not independent causal contributions of the overlapping labels.

\subsection{Spatial keyword clustering in fitted-component surrogates}
\label{sec:keyword_methods}
We use a finite-shuffle Monte Carlo implementation of the Montemurro-Zanette spatial keyword statistic \citep{MontemurroZanette2010,Montemurro2013}: the frequency-weighted reduction in word-location entropy across $P$ equal stream partitions, corrected by shuffled-token expectations. The statistic indicates how unevenly a word type is spread across partitions: topic-bound words concentrate in particular regions, whereas function words spread more evenly. Comparing the manuscript with surrogate streams asks whether a generator without lexical semantics can produce comparable clustering; the statistic is a diagnostic of spatial organization, not a semantic test. The retained EVA experiment uses 39,131 tokens, $P=2,4,8,\ldots,256$, 24 shuffle references, and five generated streams per condition. For each $P$, the statistic and all 24 shuffle references use exactly the first $P\lfloor n/P\rfloor$ tokens of the same stream of length $n$. We discard the tail before shuffling, preserving every retained word count. The conditions are shuffled text, a character-background-only stream, homogeneous copying, and copying with topic-reweighted rules.

The sampler uses the archived unrestricted EVA BO=2 gate, rule weights, distance parameter, and window, but refits the character background on the whole source. It renormalizes over applicable rules, constrains source selection, and initializes generation from the first 500 source tokens with a 50-token burn-in. Topic-specific rule multipliers are clipped at three. These choices define a separate fitted-component generative diagnostic, not sampling from the target-conditioned score of Section~\ref{sec:score} or held-out validation. We summarize the five runs with means and between-stream standard deviations; no equivalence test is performed.
\section{Copy-Transform Dynamics Results}
\label{sec:results}

\subsection{Key results at a glance}
\label{sec:results_overview}

Under both background orders, unrestricted EVA and v101 have higher held-out edited-copy mass than every tested natural-language baseline. Only EVA remains above that range when matches must stay within segments. Medial edits carry the largest share of fitted edited-rule weight in both transcriptions.

\paragraph{Exact and edited responsibility}
Several natural-language baselines have high total transform responsibility: English reaches $\heldoutPiTotalEngBoTwo$ with fitted gate $\pitrain\approx\piEngBoTwo$. The cross-corpus contrast is clearer in the edited component: EVA $\heldoutPiEditEVAboTwo$, v101 $\heldoutPiEditVoneBoTwo$, and CL $\heldoutPiEditCurveLineBoTwo$ versus English $\heldoutPiEditEngBoTwo$, German $\heldoutPiEditGerBoTwo$, and Latin $\heldoutPiEditLatBoTwo$. Naibbe also has substantial edited responsibility ($\heldoutPiEditNaibbeBoTwo$), so this quantity alone is not specific to Voynich. The surrogate comparisons describe order sensitivity of the complete transform score separately (Section~\ref{sec:permutation_results}).

\begin{enumerate}
    \item \textbf{EVA, v101, and CL retain substantial exact and edited responsibility at BO=2 and BO=3.} Under BO=2, unrestricted EVA has held-out exact-copy mass $\heldoutPiExactEVAboTwo$ and edited-copy mass $\heldoutPiEditEVAboTwo$ (total $\heldoutPiTotalEVAboTwo$, fitted $\pitrain\approx\piEVAboTwo$); under BO=3, the corresponding masses are $\heldoutPiExactEVAboThree/\heldoutPiEditEVAboThree$. Unrestricted v101 has exact/edit masses $\heldoutPiExactVoneBoTwo/\heldoutPiEditVoneBoTwo$ at BO=2 and $\heldoutPiExactVoneBoThree/\heldoutPiEditVoneBoThree$ at BO=3. CL has exact/edit masses $\heldoutPiExactCurveLineBoTwo/\heldoutPiEditCurveLineBoTwo$ at BO=2 and $\heldoutPiExactCurveLineBoThree/\heldoutPiEditCurveLineBoThree$ at BO=3; this derived stroke-code representation provides a sensitivity check rather than an independent transcription. By comparison, the BO=2 edited-copy mass is $\heldoutPiEditTimmBoTwo$ for Timm, $\heldoutPiEditNaibbeBoTwo$ for Naibbe, $\heldoutPiEditGenTenBoTwo$, $\heldoutPiEditGenFiftyBoTwo$, and $\heldoutPiEditGenNinetyBoTwo$ for \Gen{10}, \Gen{50}, and \Gen{90}, $\heldoutPiEditIterLearnBoTwo$ for IterLearn, and between $\heldoutPiEditFreBoTwo$ (Old French) and $\heldoutPiEditHebBoTwo$ (Hebrew) for the natural-language baselines (Tables~\ref{tab:cross_corpus_bo12} and~\ref{tab:cross_corpus_bo12_b}). Both unrestricted transcriptions have zero exceedances for all three surrogates at both orders. Most block shuffles reach the observed gain under segment partitioning (Section~\ref{sec:permutation_results}). Under segment-partitioned mining, EVA has held-out edited-copy mass 0.184 at BO=2 and 0.147 at BO=3, above every natural-language baseline, while v101 has 0.088 and 0.070, within the natural-language range at both orders.
    \item \textbf{Naibbe provides a ciphertext comparator with substantial edited responsibility.} Its edited component persists from $\heldoutPiEditNaibbeBoTwo$ at BO=2 to $\heldoutPiEditNaibbeBoThree$ at BO=3 although its total responsibility and gain decrease (from $\heldoutPiTotalNaibbeBoTwo$ to $\heldoutPiTotalNaibbeBoThree$ and from $\gainTokNaibbeBoTwo$ to $\gainTokNaibbeBoThree$ nats/token). Naibbe has 29 to 128 exceedances per comparison, whereas Timm's self-citation control, with BO=2 exact/edit masses $\heldoutPiExactTimmBoTwo/\heldoutPiEditTimmBoTwo$, has zero for all three surrogates at both orders (Table~\ref{tab:cross_corpus_bo12}).
    \item \textbf{Synthetic controls recover frequent embedded rules without calibrating the fitted gate or distance parameter.} Embedded-rule generators concentrate fitted weight on their known transformations as generator strength increases (rule-weight mass $\phiMassGenTen$, $\phiMassGenFifty$, and $\phiMassGenNinety$ for \Gen{10}, \Gen{50}, and \Gen{90}; Table~\ref{tab:synthetic_validation}), but the fitted gate and half-life do not recover their generating values (Section~\ref{sec:synthetic-validation}).
    \item \textbf{Medial edits carry the largest positional share of Voynich edited-rule weight.} At BO=2 the medial share is \editMassMidEVAboTwo{} for EVA, \editMassMidVoneBoTwo{} for v101, and \editMassMidCurveLineBoTwo{} for CL, whereas the tested European baselines place most edited weight at word ends (Figure~\ref{fig:canonical_position_class_edit_mass}). Voynich retains a larger inventory than the tested natural-language baselines. Inverse-rule pairs and the post-hoc Stolfi/Timm correspondence describe its content; fitted rule weights are distinct from held-out responsibilities (Section~\ref{sec:rule_inventories}).
    \item \textbf{Regional contrasts persist across representations and background orders.} Folio-end and line-boundary contrasts in explanation mass recur in all six settings (Table~\ref{tab:regional_inference}). In separate models, hand and topic pass the Holm threshold in each setting, while Currier does not. Descriptive rule recruitment varies across these partitions (Sections~\ref{sec:regional_results} and~\ref{sec:rule_context}).
    \item \textbf{Copy surrogates overproduce spatial keyword clustering.} The tested fitted-component generators exceed the manuscript's clustering, by factors of \mzRatioMin{}-\mzRatioMax{} for the homogeneous surrogates on the Montemurro-Zanette keyword statistic (Table~\ref{tab:montemurro_surrogates}), while producing a less concentrated vocabulary. This preserves a quantitative challenge for generation models without treating clustering as proof of lexical meaning (Section~\ref{sec:keyword_results}).
\end{enumerate}

\subsection{Synthetic data validation}
\label{sec:synthetic-validation}
The embedded-rule controls \Gen{10}, \Gen{50}, and \Gen{90} use known generation rates $\pi_{\mathrm{gen}}\in\{0.10,0.50,0.90\}$. The rule-recovery analysis uses the fit selected for each source and background order in Section~\ref{sec:cross_corpus} (Table~\ref{tab:cross_corpus_bo12}): Table~\ref{tab:synthetic_validation} reports BO=2 and BO=3, with $W$ and $\lambda$ listed per row, and Figure~\ref{fig:synthetic_validation_figs} (Appendix~\ref{appendix:supp_synthetic}; calibration and recovery panels~\ref{fig:synthetic_calibration} and~\ref{fig:synthetic_rule_recovery}) shows BO=2; only the IterLearn row comes from a separate BO=2 validation stage with one common configuration ($W=400$, $\lambda=3$).

Recall is the fraction of embedded rules recovered exactly. Precision is the fraction of reported rules that match an embedded rule. Frequency-weighted recall weights each embedded rule by its use in generation. At BO=2, mining recalls approximately $\miningRecGenTen$-$\miningRecGenNinety$ of exact ground-truth rules; its low precision reflects incidental near-matches. Re-estimation and pruning raise exact-rule precision to $\emPrecGenTen$, $\emPrecGenFifty$, and $\emPrecGenNinety$. Frequency-weighted recall remains $\freqRecGenTen$, $\freqRecGenFifty$, and $\freqRecGenNinety$, showing that the retained inventory captures the most frequently used embedded transformations. Fitted rule-weight mass on the correctly detected embedded ground-truth rules $\mathcal D$, $\sum_{r\in\mathcal D}\phi_r$, rises from $\phiMassGenTen$ through $\phiMassGenFifty$ to $\phiMassGenNinety$; this measures concentration on known rules, not held-out edited-copy mass.

The fitted gate substantially exceeds the nominal generation rate at low embedding density, because unrelated background tokens can also admit compatible copy explanations. The fitted half-lives also substantially exceed the known generating half-life of 15 tokens and sometimes reach the fitting bound in the corpus-specific fits (Table~\ref{tab:cross_corpus_bo12}). These controls validate sensitivity to embedded edit structure, especially frequent-rule recovery, but do not calibrate $\pitrain$, held-out responsibilities, or $\half$ as historical event rates or source-selection distances. The corpus-specific decomposition and surrogate comparisons describe how the complete pipeline responds to stronger embedded editing. Mining recovery is unchanged at BO=3 for these controls; the \Gen{10} post-EM exact-rule precision is $\emPrecGenTenBoThree$ and its true-rule weight is $\phiMassGenTenBoThree$, and the remaining recovery entries are unchanged at the displayed precision.

\subsection{Cross-corpus comparison}
\label{sec:cross_corpus}

Before the full run, the preliminary per-source parameter mining (the sensitivity stage) selects one mining configuration for each source and background order; the selected configurations are reported in Section~\ref{sec:parameter_sensitivity} (Table~\ref{tab:parameter_sensitivity_best}; Appendix~\ref{sec:sensitivity_appendix}; EVA and CL select $W=250$ and v101 $W=400$ at both orders), and the $W$ column of Tables~\ref{tab:cross_corpus_bo12} and~\ref{tab:cross_corpus_bo12_b} repeats the selected window. For each source and background order (BO=2,3), we then run the full procedure under these source-specific best mining configurations: candidate mining with length bucketing and $q$-gram filtering, exact-copy plus single-block edit extraction, EM-style fitting with staged scaling and pruning, and surrogate comparisons. Only unrestricted fits receive parameter intervals. The source tables report the retained capped-source values for all sources. Tables~\ref{tab:cross_corpus_bo12} and~\ref{tab:cross_corpus_bo12_b} summarize the metrics and, in their final column, the three exceedance counts; Appendix~\ref{sec:full_null_sweep} gives the 120 main comparisons (Table~\ref{tab:full_canonical_source_table}). Section~\ref{sec:permutation_results} reports 12 additional comparisons with segment-restricted searches in EVA and v101.

Cross-corpus values therefore use the corpus-specific configurations selected in this preliminary parameter mining. They describe each corpus under the detection protocol rather than a fully configuration-matched effect-size comparison.

\input{useful_data/auto_cross_corpus_bo12_table.tex}

The Counts column distinguishes superficially similar scores. At both background orders, the three Voynich rows and Timm show 0/0/0. Naibbe shows 42/35/128 at BO=2 and 39/29/105 at BO=3. For IterLearn, all 199 draws in each comparison reach the observed gain despite its size. Latin2 shows 0/14/28 and 0/4/16. Thus gain magnitude alone cannot establish order-specific structure. Section~\ref{sec:permutation_results} interprets these counts and Table~\ref{tab:full_canonical_source_table} gives the individual comparisons.

\subsection{Candidate rule volumes and inferred inventories}

\paragraph{Candidate mining density}
The candidate-rule density (distinct mined rule types per training token) is highest for the two standard Voynich transcriptions, as shown across sources in Figure~\ref{fig:candidates_total} (collected with the rule-count panel in Figure~\ref{fig:rules}). Measured instead by raw candidate matches (source-target pairs surviving the mining filters), the highest volumes in the BO=2 rows are Timm ($\approx$\candVolTimm{}), the auxiliary CL representation ($\approx$\candVolCurveLine{}), and the unrestricted Voynich transcriptions (EVA $\approx$\candVolEVA{}, v101 $\approx$\candVolVone{}). These candidate volumes are unchanged at BO=3 for Timm, CL, EVA, and v101, whose selected mining windows are the same at both orders. This density reflects local self-similarity: many single-block edits are plausible before statistical filtering.

The natural-language baselines do not form a single low band, however: longer, repetitive corpora such as English ($\approx$\candVolEng{}), English2 ($\approx$\candVolEngTwo{}), and Italian ($\approx$\candVolIta{}) reach candidate volumes comparable to the Voynich rows, while others fall lower (e.g., Arabic $\approx$\candVolArab{}, Hebrew $\approx$\candVolHeb{}, and the short Latin2 corpus $\approx$\candVolLatTwo{}). The embedded-rule generators Gen10/50/90 produce moderate volumes ($\approx$\candVolGenTen{}-\candVolGenNinety{}), and the IterLearn corpus is similar. Because each source is mined with its own selected window $W$ (Section~\ref{sec:parameter_sensitivity}), candidate counts reflect both corpus properties and the source-specific configuration and are not directly comparable across sources.

Candidate density does not clearly separate the source groups. Voynich and the procedural self-citation control (Timm) are among the densest candidate spaces, but high candidate density by itself is a property of any sufficiently long and repetitive corpus, including several natural-language baselines, and is not on its own evidence of a copy-transform mechanism. Held-out edited-copy mass and edit position distinguish the unrestricted Voynich fits from the language baselines. The surrogate counts describe how the full score responds to changes in token order. Together, these results give explicit source-rule-target explanations for local families of similar word forms, connecting the neighbouring-word similarities reported by \citet{ReddyKnight2011} to the near-neighbour and self-citation accounts of \citet{Timm2016CoOccurrence,TimmSchinner2020}. This is a fitted explanation of local form relationships, distinct from the spatial clustering of repeated word types tested in Section~\ref{sec:keyword_results}.

\paragraph{Rule volumes at both background orders}
Figure~\ref{fig:rule_count} shows the number of distinct candidate rules mined for each source at BO=2 and BO=3.
Literal repetition also generates candidate matches, so large candidate counts need not imply frequent editing. The fitted inventories remain compact at both orders: EVA retains \rulesEVAboTwo\ active rules at BO=2 and \rulesEVAboThree\ at BO=3, v101 retains \rulesVoneBoTwo\ and \rulesVoneBoThree, and the auxiliary CL representation retains \rulesCurveLineBoTwo\ and \rulesCurveLineBoThree.

\paragraph{Interpretation of candidate counts}
Candidate counts describe available matches before fitting. The retained inventories, responsibility decomposition, and surrogate comparisons assess different properties of those matches; none of them alone identifies a historical copy-transform mechanism.

\subsection{Fitted gate weight, held-out channel mass, and half-life}

\begin{figure}[htbp]
\centering
\includegraphics[width=\linewidth]{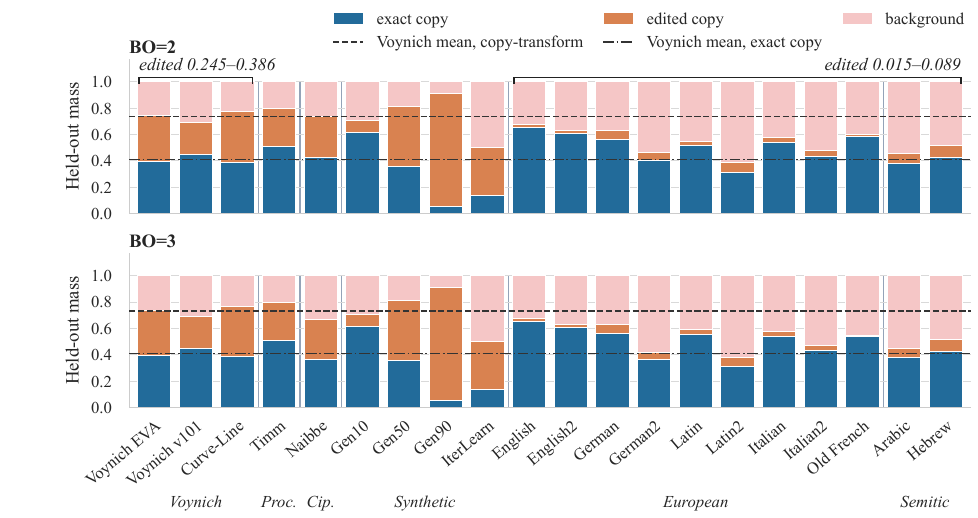}
\caption{Held-out exact/edit/background channel decomposition across all sources at BO=2 and BO=3. Exact-copy and edited-copy are separated because high total transform mass can arise from literal repetition alone; the surrogate counts concern the full score. Dashed and dash-dotted lines mark, in each panel, the mean held-out total transform mass and the mean exact-copy mass over the three Voynich representations (EVA, v101, and CL). The EVA and v101 rows are the unrestricted fits; CL uses a single source-wide segment. Brackets above the BO=2 panel give the smallest and largest held-out edited-copy mass over the Voynich rows and over the European and Semitic rows. Group labels: Proc. = Procedural, Cip. = Cipher.}
\label{fig:canonical_exact_edit_background}
\end{figure}

We estimate the copy-transform gate $\pitrain$ and the distance half-life $h_{1/2}$ on the training tokens. Held-out responsibility masses $\piexactheld$, $\pieditheld$, $\pitotalheld$, and $\pibgheld$ provide the evaluation-time channel decomposition. The fitted-parameter summaries, including 95\% conditional bootstrap intervals for unrestricted EVA and v101, are visualized in Figures~\ref{fig:pi} and~\ref{fig:half} (Appendix~\ref{appendix:supp_volumes}), while the held-out decomposition is reported in Tables~\ref{tab:cross_corpus_bo12}, \ref{tab:cross_corpus_bo12_b} and~\ref{tab:full_canonical_source_table} and visualized in Figure~\ref{fig:canonical_exact_edit_background}.

\paragraph{Fitted gate and held-out allocation}
Figure~\ref{fig:pi} shows the fitted train gate $\pitrain$, not the held-out exact/edit decomposition; the corresponding BO=2 held-out components for EVA and v101 are those quoted in Section~\ref{sec:results_overview}, with fitted train gates $\pitrain\approx\piEVAboTwo$ and $\pitrain\approx\piVoneBoTwo$.

The auxiliary CL representation has the same broad high-transform profile, with BO=2 held-out exact/edit masses $\heldoutPiExactCurveLineBoTwo/\heldoutPiEditCurveLineBoTwo$ and BO=3 total mass $\heldoutPiTotalCurveLineBoThree$.
In contrast, several control sources allocate transform mass differently: formulaic and morphologically repetitive baselines can show substantial exact-copy mass, while the higher-density embedded-rule controls (\Gen{50} and \Gen{90}) concentrate more strongly in the edited-copy component and \Gen{10} remains exact-weighted. This component split is essential for interpretation; a high total held-out transform mass is most informative when read together with exact/edit shares, held-out gain, and the surrogate exceedance counts in Table~\ref{tab:full_canonical_source_table}.

Tables~\ref{tab:cross_corpus_bo12} and~\ref{tab:cross_corpus_bo12_b} place the six Voynich-family rows beside every comparator, with exact/edit shares, window sizes, half-lives, and both background orders. Two facts are easy to read off this view. The channel split changes little across background orders within each Voynich representation, whereas the log-score gain decreases. The three representations differ mainly in where the transform mass sits between exact and edited copying, with v101 more exact-weighted and CL more edit-weighted. At BO=2, held-out transform mass splits almost evenly between exact and edited copying for EVA (exact share \exactShareEVAboTwo, edit share \editShareEVAboTwo) and CL (\exactShareCurveLineBoTwo/\editShareCurveLineBoTwo), while v101 is more exact-weighted (\exactShareVoneBoTwo/\editShareVoneBoTwo).

\paragraph{Fitted distance weighting}
The BO=2 distance half-life estimates are \halflifeEVAboTwo\ tokens for EVA and \halflifeVoneBoTwo\ tokens for v101 (Figure~\ref{fig:half}; Table~\ref{tab:cross_corpus_bo12}).
These values indicate relatively flat distance weighting among target-compatible candidates within the mining window, compared with representative English and German BO=2 estimates (\halflifeEngBoTwo\ and \halflifeGerBoTwo\ tokens). Italian and Italian2 have comparable estimates (\halflifeItaBoTwo\ and \halflifeItaTwoBoTwo\ tokens), and the conditional bootstrap intervals for EVA and v101 lie below their estimates (Figure~\ref{fig:half}).
The finite window limits this interpretation to the retained candidates. The synthetic controls do not recover their known generating half-life of 15 tokens, so $\half$ is not calibrated as an estimate of historical source-selection distance.

\paragraph{Interpretation: near-flat kernel over the mining window}
For the unnormalized exponential weight $w(d)=2^{-d/h_{1/2}}$, a BO=2 EVA source token 250 positions back has $2^{-249/\halflifeEVAboTwo}$ times the weight of an immediately preceding token; for v101 the corresponding ratio is $2^{-249/\halflifeVoneBoTwo}$. Normalization over the retained source positions preserves these ratios.
The fitted candidate-source kernel is therefore relatively flat over the modeled window rather than concentrated at the immediately preceding positions.

\paragraph{Natural-language responsibility profiles}

English, German, Latin, Hebrew, and Arabic retain substantial total transform responsibility and have zero exceedances under all three surrogates at BO=2. Exact repeats dominate their BO=2 mass, while their edited components are 2.7 to 17 times smaller than the unrestricted EVA and v101 values at BO=2 (Section~\ref{sec:results_overview}; Tables~\ref{tab:cross_corpus_bo12} and~\ref{tab:cross_corpus_bo12_b}; Figure~\ref{fig:canonical_exact_edit_background}). Both Voynich transcriptions retain a larger edited component under BO=2 and BO=3. The exceedance counts refer to the aggregate score gain.

EVA shares the largest selected complexity coefficient, $\lambda=3$, with English, English2, German, and Italian (Table~\ref{tab:parameter_sensitivity_best}), yet retains substantially greater edited-copy mass (Tables~\ref{tab:cross_corpus_bo12} and~\ref{tab:cross_corpus_bo12_b}); differing windows and other source properties still limit a matched comparison.

\begin{figure}[htbp]
\centering
\includegraphics[width=\linewidth]{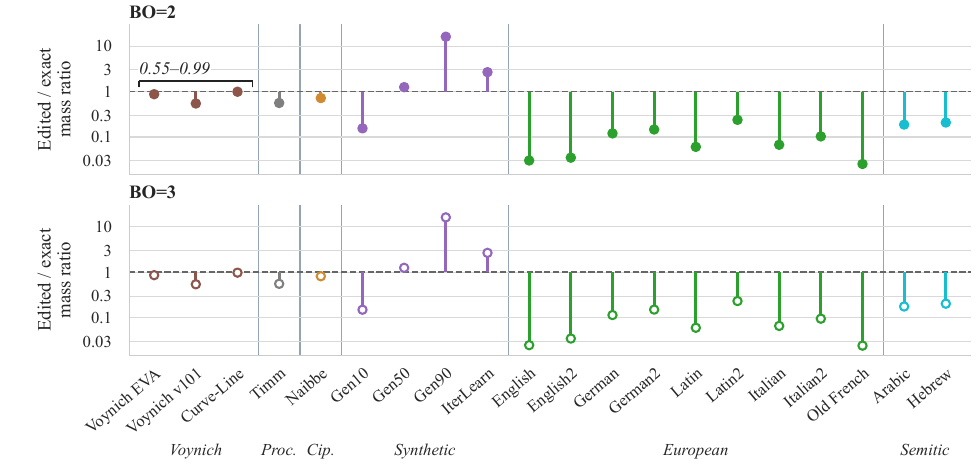}
\caption{Held-out edited-to-exact explanation-mass ratio by source at BO=2 and BO=3. Read ratios with the absolute channel masses in Figure~\ref{fig:canonical_exact_edit_background} and the surrogate counts in Tables~\ref{tab:cross_corpus_bo12} and~\ref{tab:cross_corpus_bo12_b}; a small exact-copy denominator can yield a large ratio. The bracket in the BO=2 panel gives the ratio range of the three Voynich representations.}
\label{fig:canonical_edit_mass_ranked}
\end{figure}

\paragraph{Editing relative to exact repetition}
Absolute edited-copy masses in Tables~\ref{tab:cross_corpus_bo12} and~\ref{tab:cross_corpus_bo12_b} and Figure~\ref{fig:canonical_exact_edit_background} quantify the cross-corpus contrast under the reported configurations. Figure~\ref{fig:canonical_edit_mass_ranked} complements them with the edited-to-exact ratio $\pieditheld/\piexactheld$ at both background orders. A large ratio can arise from a small denominator, so it is interpreted alongside absolute mass. The synthetic controls and Naibbe show that substantial edited responsibility is not specific to Voynich.

\subsection{Log-score gain and robustness}

Held-out log-score gains and relative score improvement compare copy-transform explanation scores (Tables~\ref{tab:cross_corpus_bo12} and~\ref{tab:cross_corpus_bo12_b}; Figure~\ref{fig:cross_comparison_additional}, Appendix~\ref{appendix:supp_gain}). Several natural-language baselines have strong aggregate BO=2 gains, so gain alone does not separate Voynich from ordinary text. The comparison instead combines gain with the held-out exact/edit split and exceedance counts. Both Voynich transcriptions retain large edited-copy masses under BO=2 and remain high under BO=3.

\paragraph{Robustness to background order (BO=2 versus BO=3)}
The comparison between BO=2 and BO=3 is a robustness probe rather than a monotonic baseline progression. Stronger backgrounds absorb more local character-transition probability, requiring transform mass to be interpreted through the held-out component decomposition. The unrestricted Voynich rows remain high under both backgrounds (Figure~\ref{fig:canonical_exact_edit_background}), with surrogate counts reported separately below. Exact-copy mass is substantial in both transcriptions, but edited-copy mass also remains large: edited copies receive \editShareEVAboTwo{} (EVA) and \editShareVoneBoTwo{} (v101) of the held-out transform mass at BO=2.

\subsubsection{Full-score surrogate comparisons}
\label{sec:permutation_results}

We ask how often the gain from the observed order is matched or exceeded after the same mining, EM, pruning and evaluation procedure is applied to a surrogate stream.
Tables~\ref{tab:cross_corpus_bo12} and~\ref{tab:cross_corpus_bo12_b} report counts for three comparisons. Token shuffle removes token order, block shuffle retains order within 200-token blocks, and a first-order token-Markov surrogate samples from empirical one-step transitions. The token-Markov surrogate is a first-order Markov chain over whole tokens that generates a null stream; it is a different model from the character-level $n$-gram background $P_{\mathrm{bg}}$ used for scoring, and the two should not be conflated. Section~\ref{sec:evaluation_protocol} defines their construction and the fixed draw budget, and Table~\ref{tab:full_canonical_source_table} in Appendix~\ref{sec:full_null_sweep} gives the counts for the 120 main comparisons. Figure~\ref{fig:permutation_test} shows the counts across sources and background orders.
Because the transform score contains both exact and edited candidates, the counts describe the order sensitivity of the aggregate score. They do not isolate the incremental score contribution of editing beyond exact copying.

\paragraph{Order sensitivity and boundary-policy dependence}
For unrestricted capped-source EVA and v101, none of the 199 draws for any of the three surrogates reaches the observed gain at either order (Table~\ref{tab:full_canonical_source_table}). In the 12 additional segment-restricted comparisons, 174 of 199 block shuffles reach it for EVA at BO=2 and 168 at BO=3. For v101, all 199 reach it at each order. IID and token-Markov counts remain zero for both transcriptions. Because windows can extend beyond the 200-token shuffled blocks and shuffling can change which pairs are eligible, the counts cannot isolate dependence beyond 200 tokens.
Single-segment CL and the embedded \textbf{\Gen{90}/\Gen{50}} controls also have zero exceedances for each surrogate at both orders.

\paragraph{Background-order dependence and component interpretation}
Ten of the eleven natural-language baselines likewise have zero exceedances for all three surrogates at both orders (Table~\ref{tab:full_canonical_source_table}). Exact repetition and formulaic sequential structure can contribute to their gains.
Effect-size interpretation therefore uses four quantities jointly (exact-copy mass, edited-copy mass, held-out gain, and surrogate counts), as in Section~\ref{sec:results_overview}.

\paragraph{High-density and weak-effect cases}
For \textbf{IterLearn}, all 199 gains in each comparison match or exceed the observed gain despite its size and the substantial fitted $\pitrain$.
This illustrates a limitation of order perturbations for dense, locally repetitive vocabularies \citep{Good2005Permutation}: if many tokens are mutually similar, a target token may find a plausible source even after shuffling.
In that regime, the existence of copy candidates is robust to permutation, even if the historical source-target derivation is broken.
For Latin2 the IID count is zero at both orders. Block-shuffle and token-Markov counts are 14 and 28 at BO=2, and 4 and 16 at BO=3. Its edited-copy mass remains below the unrestricted Voynich range.
Figure~\ref{fig:permutation_test} (Appendix~\ref{appendix:supp_gain}) plots these descriptive counts across sources and background orders.

\subsection{Regional structure and cross-representation stability}
\label{sec:regional_results}
Scoring the fixed fitted model along the manuscript locates changes in explanation mass. Figure~\ref{fig:canonical_eva_folio_channel} maps EVA scores against folio, Currier, hand, and illustration metadata; corresponding v101 and CL maps appear in Figures~\ref{fig:canonical_v101_folio_channel} and~\ref{fig:canonical_curve_line_folio_channel} (Appendix~\ref{appendix:canonical_bo2_figures}). These all-token descriptive scores differ from the source table's held-out averages. The sequence density panel (Figure~\ref{fig:canonical_assignment_density_all_sources}, Appendix~\ref{appendix:supp_stratification}) shows editing across many passages rather than a single local cluster.

Regional inference uses IVTFF folio labels as the resampling units and holds the model parameters fixed (Section~\ref{sec:regional_methods}). We retain 227 labels for EVA and CL and 226 for v101. Table~\ref{tab:regional_inference} reports effects and intervals for both backgrounds and all representations; Appendix~\ref{sec:folio-context-mapping} documents metadata transfer. Separate Currier, hand, and topic associations are conditional on folio order, and the overlapping labels cannot identify independent causal effects or a Currier-hand interaction. Within-folio contrasts address line and folio position without treating thousands of dependent tokens as independent replicates.

\input{useful_data/auto_regional_inference_table.tex}

\paragraph{Positional contrasts and regional associations}
In primary unrestricted EVA BO=2, explanation mass is higher at the end than at the beginning of a folio ($+0.053$, 95\% interval $[0.034,0.070]$). Line-initial and line-final tokens have lower mass than line-medial tokens ($-0.122$ and $-0.162$, with intervals $[-0.140,-0.102]$ and $[-0.181,-0.141]$). Each of these three contrasts has $p_H=0.006$ after Holm adjustment. Across all six settings and the tested block lengths, the folio end-minus-beginning contrast remains positive and both line-edge contrasts remain negative. These results connect the local reuse score to the long-described functional role of manuscript lines \citep{Currier1976,ReddyKnight2011,Vogt2012Line,Steckley2024}, without establishing why line boundaries differ.

In primary EVA BO=2, hand and topic pass the Holm-adjusted threshold of $0.05$ (partial $R^2=0.204$ and $0.241$, $p_H=0.0105$ and $0.0432$, respectively). The Currier B$-$A contrast does not pass ($+0.043$, raw $p=0.0057$, $p_H=0.1026$). The same pattern holds across the six settings. In the primary analysis, folio token count and mean token length also show adjusted associations ($+0.039$ and $-0.029$ per standard deviation, $p_H=0.0312$ and $0.0074$). Neither the folio middle versus the mean of both edges ($+0.004$, 95\% interval $[-0.007,+0.014]$) nor the text-only versus illustrated contrast passes the threshold (both $p_H=1.000$). These checks do not rule out confounding. Descriptive differences in individual rule recruitment are reported separately in Section~\ref{sec:rule_context}.

\begin{figure}[htbp]
\centering
\begin{subfigure}{\linewidth}
\centering
\includegraphics[width=\linewidth]{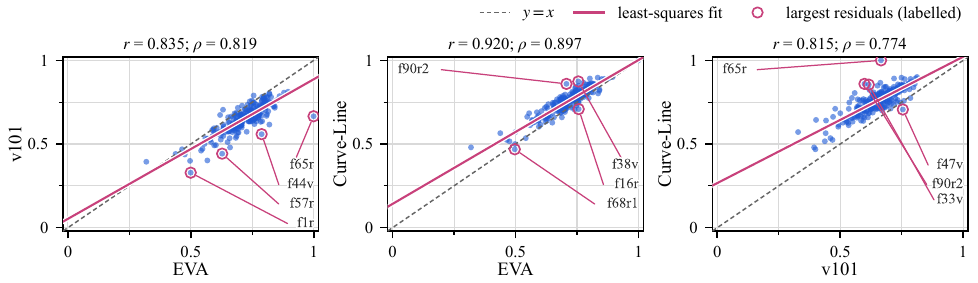}
\caption{Folio means}
\end{subfigure}
\par\medskip
\begin{subfigure}{\linewidth}
\centering
\includegraphics[width=\linewidth]{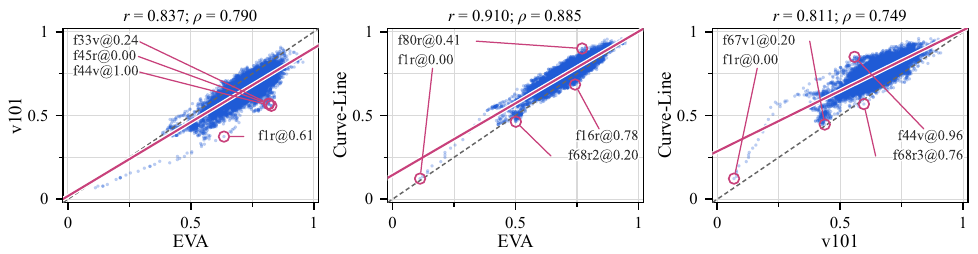}
\caption{Smoothed token grid, 50 points per folio}
\end{subfigure}
\caption{Copy-transform responsibility at BO=2. Panel~(a) compares unsmoothed means over 226, 227, and 226 common folio labels for EVA-v101, EVA-Curve-Line, and v101-Curve-Line, respectively. Panel~(b) excludes labels with fewer than five tokens in either representation and interpolates the smoothed scores at 50 positions per label (225 labels and 11,250 points per pair). Pearson's $r$ measures linear association and Spearman's $\rho$ measures rank association. In the same pair order, Pearson's $r$ in (a)/(b) is $0.835/0.837$, $0.920/0.910$, and $0.815/0.811$. Labels mark the largest absolute residuals from each fitted line. In (b), the number after @ gives the position within the folio label from 0 (start) to 1 (end).}
\label{fig:canonical_voynich_three_way_correlation}
\end{figure}

\paragraph{Transcription sensitivity}
Figure~\ref{fig:canonical_voynich_three_way_correlation} compares folio means and aligned local scores. Folio-level Pearson/Spearman correlations are $0.835/0.819$ (EVA-v101), $0.920/0.897$ (EVA-CL), and $0.815/0.774$ (v101-CL). The lower-left tails in panel~(b) come from the opening of f1r. The first token has no earlier source, so its copy responsibility is zero. The moving average repeats that zero at the edge, accentuating the tails. Omitting the 50 grid points for f1r from each pair changes each token-grid Pearson correlation by less than $0.01$.

The representations also differ locally. At the end of f44v, for example, responsibility is $0.558$ in v101 and $0.827$ in EVA (Appendix~\ref{appendix:canonical_bo2_figures}). The cause of this difference is unknown. Smoothing and interpolation make nearby points dependent. CL is partly reconstructable from EVA, so the correlations describe agreement across representations without providing independent replication. Figure~\ref{fig:canonical_exact_edit_background} separately compares the aggregate channel split at BO=2 and BO=3.

\subsection{Spatial keyword clustering and vocabulary concentration}
\label{sec:keyword_results}
Table~\ref{tab:montemurro_surrogates} compares the manuscript with the fitted-component surrogates defined in Section~\ref{sec:keyword_methods}. The statistic measures non-uniform recurrence of word types across text partitions, one component of the language-compatible long-range organization described by \citet{Montemurro2013}. At $P=8$, all eight parts contain 4,891 tokens. The observed statistic and its shuffle references thus use the same 39,128 tokens. Shuffled text and the tested character-background stream lie near the keyword-information floor. Homogeneous copy surrogates exceed the real text at every tested scale by factors of \mzRatioMin{}-\mzRatioMax{}; at $P=8$, their mean is \mzCtHomPEight{} versus \mzRealPEight{} millibits/token. For this statistic, the tested generator produces at least as much spatial clustering without conditioning on lexical meaning, while failing to match the manuscript quantitatively. A plausible mechanism is local inheritance: repeatedly selecting recent forms and applying small edits can concentrate their repetitions and descendants in successive regions. This interpretation does not establish that the surrogates reproduce the separate word co-occurrence networks analysed by \citet{Montemurro2013}.

Topic-reweighted copying gives a similar mean at $P=8$ (\mzCtTopicPEight{} millibits/token), but five streams per condition, 24 shuffle references, and overlapping descriptive variation do not establish equivalence or absence of a topic effect. The real stream also has a more concentrated global vocabulary: its top 100 types cover \mzRealTopShare{} of tokens, versus \mzCtTopShare{} for homogeneous surrogates, with \mzRealTypes{} versus \mzCtTypes{} types. These aggregate summaries motivate a vocabulary-retention hypothesis; they do not by themselves show that the same types recur throughout the manuscript.
\input{useful_data/auto_montemurro_surrogate_table.tex}

\section{Rule Inventories and Structural Patterns Results}
\label{sec:rule_inventories}

The BO=2 and BO=3 rule inventories are summarized here and reported in full in Appendix~\ref{appendix:rule_inventory_diagnostics}: the complete per-source BO=2 inventories in Tables~\ref{tab:canonical_bo2_rules_voynicheva}-\ref{tab:canonical_bo2_rules_iteratedlearning}, the BO=3 robustness inventories in Tables~\ref{tab:canonical_bo3_rules_voynicheva}-\ref{tab:canonical_bo3_rules_iteratedlearning}, and the CL inventories in Tables~\ref{tab:canonical_bo2_rules_voynich_curve_line_clean} and~\ref{tab:canonical_bo3_rules_voynich_curve_line_clean}.
At BO=2 the unrestricted Voynich rows retain \rulesEVAboTwo\ active EVA rules and \rulesVoneBoTwo\ active v101 rules; at BO=3 they retain \rulesEVAboThree\ and \rulesVoneBoThree\ rules, respectively.
The leading rule in both transcriptions is the explicit exact-repeat rule \texttt{copy\_full}, which is why the held-out exact-copy component is reported separately from edited-copy mass throughout the source tables.

The appendix tables also show cross-source differences in inventory size and content.
After the common mining, fitting, and pruning procedure with source-specific settings, the natural-language baselines retain small inventories (English \rulesEngBoTwo{} active rules, Old French \rulesFreBoTwo{}, Italian \rulesItaBoTwo{}, Latin \rulesLatBoTwo{}, German \rulesGerBoTwo{}, Hebrew \rulesHebBoTwo{}, with Arabic the largest at \rulesArabBoTwo{}), dominated by boundary operations consistent with suffixal morphology in the European corpora and prefixal or proclitic structure in Arabic and Hebrew (Tables~\ref{tab:canonical_bo2_rules_english}-\ref{tab:canonical_bo2_rules_hebrew}; Section~\ref{sec:results}).
The Voynich representations retain inventories of EVA \rulesEVAboTwo{}, v101 \rulesVoneBoTwo{}, and CL \rulesCurveLineBoTwo{} active rules, exceeding all European inventories (7--39 rules) and, for EVA and CL, approaching twice the size of Arabic's inventory; these counts are comparable only to the procedural and cipher controls (Timm \rulesTimmBoTwo{}, Naibbe \rulesNaibbeBoTwo{}). Their largest edited-weight share is medial rather than final.
The rule-inventory contrast complements the held-out decomposition: the Voynich fits retain a larger and differently distributed repertoire of active edits, alongside greater held-out edited responsibility mass. Both comparisons are conditional on the chosen candidate family, source settings, and pruning threshold.

Table~\ref{tab:top_canonical_vms_rules} shows the individual rules underlying the aggregate source table.
The rule weights have two main features.
First, exact copying is the single largest transform rule in both transcriptions: \texttt{copy\_full} has weight \copyFullWeightEVAboTwo{} in EVA and \copyFullWeightVoneBoTwo{} in v101.
Second, the edited mass is not diffuse.
It is concentrated in a small number of reversible local operations: the EVA edited inventory is led by the medial \vmsExample{77}{e} insertion/deletion pair, while v101 is led by the corresponding medial \vmsExample{78}{c} insertion/deletion pair.
The next tier contains boundary operations, especially insertion/deletion of initial \vmsExample{82}{o}/\vmsExample{83}{o} in the two standard transcriptions and deletion of v101 initial \vmsExample{118}{4}.

\input{useful_data/auto_top_canonical_vms_rules.tex}

The auxiliary CL row shows that the same broad exact/edit architecture is visible after stroke-code recoding, with exact copy followed by medial \texttt{e} insertion/deletion and stroke-level substitutions such as \texttt{sub\_end\_\textbackslash{}\_to\_/}.

The BO=3 inventories show that this architecture persists with a trigram background (full BO=3 active inventories in Appendix~\ref{appendix:canonical_bo3_rule_inventories}).
The top BO=3 rules preserve the same ordering: EVA has \texttt{copy\_full} at weight \copyFullWeightEVAboThree{} followed by \texttt{ins\_mid\_e} (0.045), \texttt{del\_mid\_e} (0.036), \texttt{ins\_beg\_o} (0.015), and \texttt{del\_beg\_o} (0.012); v101 has \texttt{copy\_full} at weight \copyFullWeightVoneBoThree{} followed by \texttt{ins\_mid\_c} (0.034), \texttt{del\_mid\_c} (0.025), \texttt{del\_beg\_o} (0.014), and \texttt{ins\_beg\_o} (0.013).
The leading rules and their fitted weights are stable across the tested BO=2 and BO=3 backgrounds, so the inventory is not specific to one of these two orders. This comparison does not exclude limitations shared by both low-order backgrounds.

These rule families can be compared with longstanding descriptions of Voynich token templates. The retained candidate relations preserve much of a token's transcriptional form while changing one local region. Medial edits leave matching material on both sides; boundary edits preserve only one side. The exact/edit decomposition distinguishes these fitted relations from literal repetition.

\subsection{LCP/LCS edit positions and Stolfi's descriptions}

Stolfi's descriptive template analysis treats Voynich words as constrained combinations of prefix-like, core/midfix-like, and suffix-like material \citep{Stolfi1997}.
Our rule miner does not assume this template; it only records the position of a single edited block by longest common prefix/suffix alignment.
Within the predefined LCP/LCS position categories, the highest-weight inferred edits correspond to several positional regularities described by Stolfi.
Table~\ref{tab:stolfi_style_layers} summarizes the correspondence in a Stolfi-style layout; the complete positional grids over all active edited rules, from which these entries are drawn, are Appendix Tables~\ref{tab:canonical_bo2_stolfi_grid_voynicheva} (EVA) and~\ref{tab:canonical_bo2_stolfi_grid_voynich101} (v101).

\begin{table}[htbp]
\centering
\footnotesize
\renewcommand{\arraystretch}{1.1}
\caption{BO=2 unrestricted Voynich rules arranged for comparison with Stolfi's positional descriptions. Beginning, middle, and end are predefined LCP/LCS categories; the concrete edits and their fitted weights are inferred. Full positional grids are reported in Appendix~\ref{appendix:canonical_bo2_stolfi_grids}.}\label{tab:stolfi_style_layers}
\begin{tabular}{l l l}
\toprule
Layer & EVA BO=2 rules & v101 BO=2 rules \\
\midrule
Prefix / beginning &
\makecell[tl]{\texttt{ins\_beg\_o} (0.015)\\ \texttt{del\_beg\_o} (0.012)\\ \texttt{del\_beg\_q} (0.009)\\ \texttt{ins\_beg\_d} (0.009)\\ plus lower-weight \texttt{qok}/\texttt{che}/\texttt{she}\\ boundary families} &
\makecell[tl]{\texttt{del\_beg\_o} (0.014)\\ \texttt{ins\_beg\_o} (0.013)\\ \texttt{del\_beg\_4} (0.012)\\ \texttt{ins\_beg\_9} (0.008)\\ \texttt{ins\_beg\_4oh} (0.008)} \\
\midrule
Core / middle &
\makecell[tl]{\texttt{ins\_mid\_e} (0.045)\\ \texttt{del\_mid\_e} (0.036)\\ \texttt{sub\_mid\_k\_to\_t} (0.011)\\ \texttt{ins\_mid\_k} (0.009)\\ \texttt{del\_mid\_d} (0.009)} &
\makecell[tl]{\texttt{ins\_mid\_c} (0.034)\\ \texttt{del\_mid\_c} (0.025)\\ \texttt{ins\_mid\_1} (0.009)\\ \texttt{ins\_mid\_8} (0.008)} \\
\midrule
Suffix / end &
\makecell[tl]{\texttt{del\_end\_y} (0.008)\\ \texttt{ins\_end\_y} (0.008)\\ \texttt{sub\_end\_y\_to\_ar} (0.005)\\ \texttt{sub\_end\_y\_to\_ol} (0.004)\\ \texttt{sub\_end\_dy\_to\_s} (0.004)} &
\makecell[tl]{\texttt{ins\_end\_9} (0.009)\\ \texttt{del\_end\_9} (0.008)\\ \texttt{ins\_end\_89} (0.003)\\ \texttt{del\_end\_e} (0.003)\\ \texttt{sub\_end\_9\_to\_ay} (0.003)} \\
\bottomrule
\end{tabular}
\end{table}

Here ``medial'' means that non-empty conserved material occurs on both sides of the aligned edit. It need not denote a linguistic morpheme or the geometric middle of a token.

The correspondence has built-in and data-dependent parts. Beginning, middle, and end are predeclared LCP/LCS alignment categories, not positions discovered from the manuscript. Mining determines which concrete edits occupy them and how much fitted weight each receives. Their content and concentration can then be compared post hoc with Stolfi's manually described components \citep{Stolfi1997,Stolfi2000}; the three-way layout itself is not independent evidence for his grammar.

\begin{figure}[htbp]
\centering
\includegraphics[width=\linewidth]{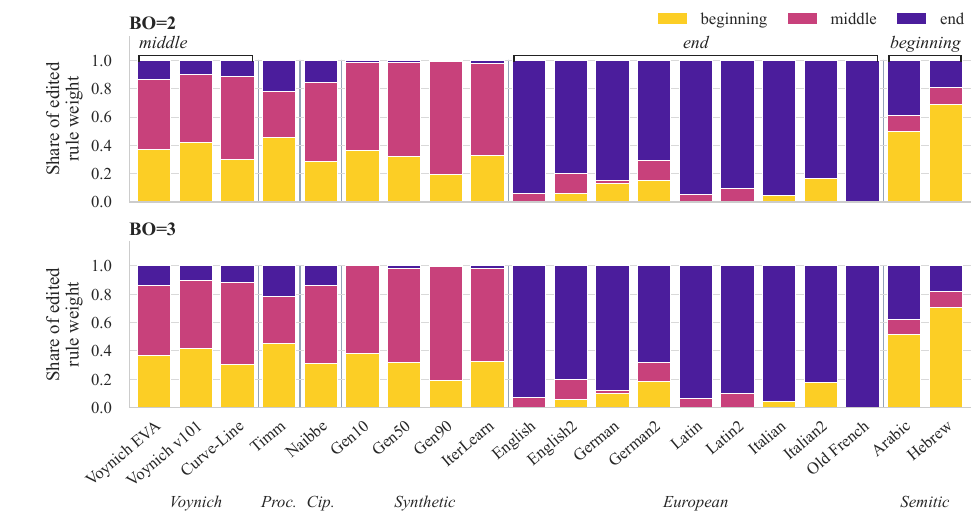}
\caption{BO=2 and BO=3 positional composition of fitted edited rule-weight mass (excluding exact copy): the within-corpus share of edited $\phi$-mass at beginning, middle, and end positions, in the ordering of Figure~\ref{fig:canonical_exact_edit_background}. The largest share is medial for EVA, v101, and Curve-Line, final for the tested European baselines, and initial for Arabic and Hebrew. Brackets above the BO=2 panel name the position class that has the largest share in every row of the Voynich, European, and Semitic groups. These are alignment categories, not identified morphemes.}
\label{fig:canonical_position_class_edit_mass}
\end{figure}

\paragraph{Positional mass contrast with natural-language baselines}
The table above is qualitative; partitioning the fitted edited rule-weight mass (excluding the exact-copy rule) by edit position makes the contrast with natural language quantitative. Both Voynich transcriptions place their largest edited share on \emph{medial} edits (EVA \editMassMidEVAboTwo{}, v101 \editMassMidVoneBoTwo{}), with substantial beginning-position mass (EVA \editMassBegEVAboTwo{}, v101 \editMassBegVoneBoTwo{}) and comparatively little end-position mass (EVA \editMassEndEVAboTwo{}, v101 \editMassEndVoneBoTwo{}); the auxiliary CL representation is even more medially concentrated (\editMassMidCurveLineBoTwo{}). Representative natural-language baselines invert this pattern: English, German, and Latin place the overwhelming majority of their (much smaller) edited mass on \emph{end}-position edits (English \editMassEndEngBoTwo{}, German \editMassEndGerBoTwo{}, Latin \editMassEndLatBoTwo{}), with near-zero medial mass and, for English and Latin, zero beginning-position edited rules. The word-final edits are consistent with suffixal morphology, although the model does not identify morphemes. The Voynichese pattern does not fit that reading; its largest positional share is medial, alongside substantial beginning-position weight, consistent with Stolfi's midfix/core slot and Timm's medial filler families, which is not straightforwardly read as suffixal inflection \citep{Stolfi1997,Zattera2022}. This is a positional-\emph{signature} difference, not merely a difference in overall edited-mass magnitude. Figure~\ref{fig:canonical_position_class_edit_mass} shows this positional composition across sources, and it refines the contrast beyond a simple Voynich-versus-suffixal split: while the tested European baselines are end-dominated, the Arabic and Hebrew baselines are instead \emph{beginning}-dominated, consistent with Semitic prefixal and proclitic morphology. Voynichese differs from these tested natural-language patterns, with the largest edited share in the medial position in all three representations. One caveat is specific to the position classes: when two tokens share a nonempty prefix, an edit immediately before a shared suffix ($\mathrm{LCS}>0$) of frequent Voynich terminal glyphs (e.g., \vmsExample{88}{y}, \vmsExample{97}{n}, \vmsExample{131}{iin}, \vmsExample{14}{dy}) is classified as medial even when it sits near the word end, so part of the medial concentration may reflect Voynich's terminal-glyph inventory rather than the geometric or morphological centre of a token. We therefore report the positional contrast as descriptive and do not use it to localize a specific morphological mechanism. The comparison should still be read qualitatively: the natural-language rows are shares of a much smaller edited mass, and the per-source complexity coefficient $\lambda$ differs across sources (as discussed in Section~\ref{sec:limitations}), so the position \emph{pattern} rather than the exact shares is the robust observation.

\paragraph{A glyph-family grouping inspired by Stolfi}
Stolfi's later crust-mantle-core grammar uses glyph classes and their context within a word \citep{Stolfi2000}. Table~\ref{tab:stolfi_layer_mass} uses a simplified operational grouping inspired by that description: gallows form the core group, \vmsExample{77}{e}-strings and benches (EVA \texttt{ch} and \texttt{sh}) the mantle, and circles, minims (short vertical strokes), and finals the crust. The table partitions edited $\phi$-mass by the characters inserted, deleted, or substituted; it does not implement Stolfi's contextual grammar.
Fitted edited rule weight occupies all three operational groups: roughly half is allocated to crust material (\stolfiLayerCrustEVAboTwo{} at BO=2), between a quarter and a third on the mantle (\stolfiLayerMantleEVAboTwo{}, led by the medial \vmsExample{77}{e} family), and about one part in eight on the gallows core (\stolfiLayerCoreEVAboTwo{}, led by the \vmsExample{84}{k}$\leftrightarrow$\vmsExample{85}{t} interchange), with the remainder spanning layers. The shares are essentially unchanged at BO=3, so this allocation is not a bigram-background artifact. The grouping quantifies which glyph families occur in fitted edits; it is a post-hoc comparison with Stolfi's grammar rather than an independent recovery of its contextual layers. The gallows core receives the smallest share of fitted edited rule weight; without normalization for glyph abundance or edit opportunity, this does not establish relative conservation. The same picture extends to Zattera's slot alphabet \citep{Zattera2022}. His ``slot machine'' formalizes which glyphs may co-occupy adjacent slots. Several prominent mined edits have a compatible form: boundary edits attach or remove whole slot-fillers (\vmsExample{80}{qo}-, \vmsExample{82}{o}-, \vmsExample{88}{y}-material), while medial edits exchange glyphs within a slot class (gallows with gallows, \vmsExample{77}{e}-material with \vmsExample{77}{e}-material) rather than across classes. The word-paradigm tabulations at voynich.nu document the same co-occurrence discipline descriptively \citep{ZandbergenA3}.
\input{useful_data/auto_stolfi_layer_mass.tex}

\subsection{Rule-by-rule correspondence with catalogued regularities}
\label{sec:rule_literature_correspondence}

The Stolfi-style analyses above compare the mined inventory with prior descriptions at the level of positions and layers.
Table~\ref{tab:rule_literature_map} compares individual rule families with catalogued Voynich regularities and records matches and absences under the current rule encoding.
\input{useful_data/auto_rule_literature_map.tex}
Three points qualify this comparison. First, the rules and weights are mined without supervision, but their \emph{alignment} to the literature is a post-hoc curated mapping: several fitted edit relations can be mapped to independently described Voynich families. Second, coverage is assessed in both directions.
The ten mapped edited families (the eleven rows above the residual include exact repetition, which carries no edited weight) account for \ruleLitCoverageEVAboTwo{} of EVA's and \ruleLitCoverageVoneBoTwo{} of v101's edited $\phi$-mass; the residual row shows that what remains unmapped is a long tail of individually small rules (largest single unmapped EVA rule $\phi<0.01$), although the unmapped rules may still matter collectively.
Conversely, no active rule is literally encoded as the \vmsExample{107}{p}/\vmsExample{108}{f} gallows interchange or a direct medial \vmsExample{104}{ch}$\leftrightarrow$\vmsExample{106}{sh} substitution. LCP/LCS alignment can encode a \texttt{ch}/\texttt{sh} difference as the shorter \texttt{c}/\texttt{s} substitution when the following \texttt{h} is conserved; label-level absence therefore does not establish absence of related source-target pairs. Other bench-related operations are retained, including \vmsExample{77}{e}$\to$\vmsExample{104}{ch} and boundary bench insertions. No cause of absence after pruning is established here.
Third, the fitted weights quantify edit families associated with the minim series and final-\vmsExample{88}{y} alternations. The weights refer to operations across tokens, not to transitions between particular words.

\subsection{Comparison with Timm's self-citation model and the Naibbe cipher}

Timm and Naibbe provide two Voynich-like controls with different known construction mechanisms: procedural copying and encipherment of Latin, respectively. Table~\ref{tab:timm_canonical_comparison} places their BO=2 profiles beside the manuscript; Table~\ref{tab:cross_corpus_bo12} supplies both BO=2 and BO=3, including surrogate counts.

The Timm generator is the most direct procedural comparison because it instantiates a self-citation mechanism by design \citep{Timm2014,TimmSchinner2020,TimmSelfCitationTextgenerator}; these explicit copy-and-modify proposals predate the present unsupervised inference and cross-corpus quantification. Its fitted BO=2 inventory is Appendix Table~\ref{tab:canonical_bo2_rules_timm}.
The BO=2 comparison shows similarities and differences. Timm and Voynich produce dense candidate spaces, compact active inventories, high exact-copy weights, and recurrent insertion/deletion/substitution families. Timm, however, is an explicit positive control with manually designed rules; the Voynich inventories are inferred without supplying those rules in advance. Table~\ref{tab:timm_canonical_comparison} gives the quantitative comparison.

\begin{table}[H]
\centering
\footnotesize
\caption{BO=2 comparison with the Timm self-citation generator and Naibbe cipher. Values come from the held-out comparisons and fitted rule sets, with unrestricted searches for EVA and v101.}\label{tab:timm_canonical_comparison}
\newcommand{\ragcell}[1]{\multicolumn{1}{>{\raggedright\arraybackslash}p{0.19\linewidth}}{#1}}
\begin{tabular}{@{}lrrrr@{}}
\toprule
Quantity & Voynich EVA & Voynich v101 & Timm & Naibbe \\
\midrule
Fitted $\pitrain$ & $\piEVAboTwo$ & $\piVoneBoTwo$ & $\piTimmBoTwo$ & $\piNaibbeBoTwo$ \\
Held-out exact & $\heldoutPiExactEVAboTwo$ & $\heldoutPiExactVoneBoTwo$ & $\heldoutPiExactTimmBoTwo$ & $\heldoutPiExactNaibbeBoTwo$ \\
Held-out edit & $\heldoutPiEditEVAboTwo$ & $\heldoutPiEditVoneBoTwo$ & $\heldoutPiEditTimmBoTwo$ & $\heldoutPiEditNaibbeBoTwo$ \\
Held-out total & $\heldoutPiTotalEVAboTwo$ & $\heldoutPiTotalVoneBoTwo$ & $\heldoutPiTotalTimmBoTwo$ & $\heldoutPiTotalNaibbeBoTwo$ \\
Active rules & \rulesEVAboTwo & \rulesVoneBoTwo & \rulesTimmBoTwo & \rulesNaibbeBoTwo \\
Top edited rules & \ragcell{\texttt{ins\_mid\_e}, \texttt{del\_mid\_e}, \texttt{ins\_beg\_o}} & \ragcell{\texttt{ins\_mid\_c}, \texttt{del\_mid\_c}, \texttt{del\_beg\_o}} & \ragcell{\texttt{ins\_beg\_o}, \texttt{ins\_beg\_y}, \texttt{del\_mid\_i}} & \ragcell{Appendix Table~\ref{tab:canonical_bo2_rules_naibbe}} \\
\bottomrule
\end{tabular}
\end{table}

Naibbe is a useful ciphertext comparator because its edited responsibility persists at BO=3 ($\heldoutPiEditNaibbeBoThree$). Its BO=3 counts are 39/29/105, compared with 0/0/0 for unrestricted EVA and v101 (Table~\ref{tab:cross_corpus_bo12}). These within-source comparisons do not directly test the difference between corpora. This single constructed cipher shows that substantial fitted edited responsibility can arise under encipherment, but cannot represent the range of possible ciphers.

This comparison connects the fitted results to earlier self-citation work.
Timm's model demonstrates that a procedural copy-transform generator can create Voynich-like surface statistics.
When the same unsupervised mining and EM-style procedure is applied to the manuscript, the fitted results share several broad features: high exact-copy explanation mass, nontrivial edited-copy mass, dense candidate neighborhoods, and a heavy-tailed rule inventory.
But the details differ.
The manuscript's strongest edited rules emphasize medial EVA \vmsExample{77}{e}/v101 \vmsExample{78}{c} insertion-deletion and boundary operations, whereas Timm's BO=2 selected rules place more edited mass on boundary insertions and medial \texttt{i} deletion/insertion.
These similarities are compatible with Timm and Schinner's mechanism, but do not identify it as the manuscript's production process.

Literal rule-name overlap with Timm's selected BO=2 inventory quantifies this partial agreement (Appendix Table~\ref{tab:canonical_bo2_timm_eva_rule_match}). Rules also present in that inventory carry \timmRuleOverlapEditMassEVAboTwo{} (about two-thirds) of EVA's fitted edited rule-weight mass, indicating substantial but partial agreement among named insertion/deletion/substitution operations. The v101 overlap is much lower, \timmRuleOverlapEditMassVoneBoTwo{}, but literal names are not directly comparable across alphabets: Timm output and EVA share an encoding, whereas v101 uses Claston's distinct symbol set. No cross-alphabet mechanism difference is inferred from this overlap. Unsupervised inference recovers rule families related to, but not identical with, Timm and Schinner's hand-designed self-citation rule set \citep{Timm2014,TimmSchinner2020}. The inventory was mined without supplying Timm's rule list, but the comparison is not independent of the generator's design: that design was itself based on Voynich regularities.

The \emph{mismatches} in Appendix Table~\ref{tab:canonical_bo2_timm_eva_rule_match} localize where the manuscript's fitted inventory differs from the generator's fitted inventory. The clearest case concerns word endings.
Timm's active inventory carries a block of bare final \emph{appends} (\texttt{ins\_end\_ar}, \texttt{ins\_end\_ol}, \texttt{ins\_end\_al}, \texttt{ins\_end\_or}, and further \texttt{ins\_end} variants), none of which is active in the EVA fit; EVA's active final insertions are only \texttt{ins\_end\_y}, \texttt{ins\_end\_dy}, and \texttt{ins\_end\_s}.
The manuscript expresses the same ending families instead as \emph{substitutions of a default terminator}: \texttt{sub\_end\_y\_to\_ar}, \texttt{sub\_end\_y\_to\_ol}, \texttt{sub\_end\_y\_to\_al}, \texttt{sub\_end\_y\_to\_or}, \texttt{sub\_end\_y\_to\_am} (Section~\ref{sec:rule_literature_correspondence}).
The selected EVA inventory therefore favours final-\vmsExample{88}{y} substitutions over bare appends for these ending families. This is compatible with the descriptive interpretation of \vmsExample{88}{y} as a default terminator alternating with fuller \vmsExample{96}{a}-series endings \citep{Stolfi1997,ZandbergenA3}; it does not estimate how often a scribe performed either operation.

The methods also differ. Currier's A/B division, Stolfi's prefix-midfix-suffix template, and Timm's self-citation families encode an analyst's reading of the manuscript and, for Timm, generate text from it. The present framework instead infers comparable structure without a supplied template or rule list, attaches fitted weights and support summaries, compares held-out log-score gain with three sets of surrogates, and applies the same mining-and-fitting protocol across Voynichese and every comparator. The same procedure could compare other proposals, including grille-based encoding schemes \citep{Rugg2004,RuggTaylor2017}, on common terms. Recovering similarly shaped structure and, for Timm, substantially overlapping content is compatible with those accounts; it does not establish that either hand-built rule list generated the manuscript.

Whether these rule families are used uniformly across the manuscript or concentrate in particular Currier languages, hands, or illustration topics is examined in the stratification diagnostics of Sections~\ref{sec:regional_results} and~\ref{sec:rule_context} and Appendix~\ref{appendix:hypothesis_diagnostics}.

\subsection{Regional recruitment of shared rule families}
\label{sec:rule_context}

\begin{figure}[htbp]
\centering
\includegraphics[width=\linewidth]{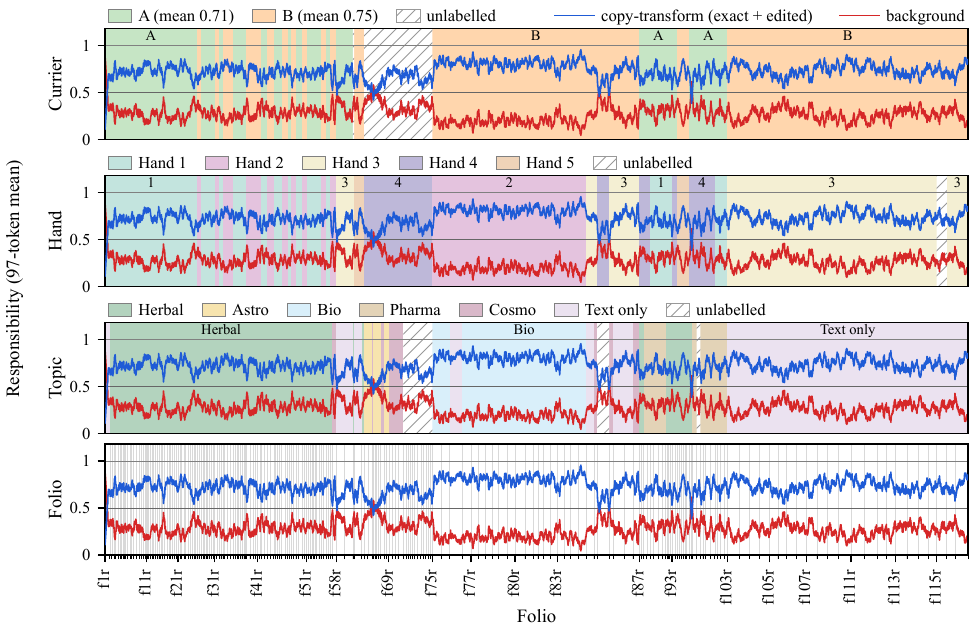}
\caption{BO=2 copy-transform and background responsibilities over Voynich EVA (centred 97-token moving average; the two sum to 1), with folio boundaries and Currier-language, scribal-hand, and topic bands. Thin grey lines and short ticks in the Folio panel mark each folio start. These curves show local responsibility mass assigned to the copy-transform and background channels along the sequence; they are distinct from the fitted train gate and the source-table held-out components. This is a descriptive map, not a separate regional significance test. The Currier legend gives the mean copy-transform responsibility of the tokens of each variety, here and in the corresponding v101 and CL figures.}
\label{fig:canonical_eva_folio_channel}
\end{figure}
The following descriptive shares use the IVTFF folio labels of Appendix~\ref{sec:folio-context-mapping}. Table~\ref{tab:rule_usage_by_currier} gives the 45 highest-weight EVA BO=2 edited rules and each rule's share of all expected edited uses within Currier A and B. The dominant medial \vmsExample{77}{e} insertion/deletion pair contributes similar shares (A \abMedialEPairShareA{}, B \abMedialEPairShareB{}), while boundary and \vmsExample{110}{d}-related operations differ: \texttt{ins\_beg\_y} is A-weighted (\abInsBegYShareA{} versus \abInsBegYShareB{}), whereas \texttt{del\_beg\_q} and \texttt{del\_mid\_d} are B-weighted (\abDelBegQShareA{} versus \abDelBegQShareB{}; \abDelMidDShareA{} versus \abDelMidDShareB{}). The exact-copy share of all transform explanations is also similar (\abExactTransformShareA{} versus \abExactTransformShareB{}). Thus descriptive differences in rule recruitment can coexist with similar shares for the most common edits and similar aggregate responsibility. The extended ranking includes whole-block \texttt{qo-}, \texttt{-dy}, \texttt{ol}, and \texttt{or} operations, linking the table to both B-rich and A-rich forms described in the literature \citep{Currier1976,BowernLinguistics,ZandbergenCurrierExt}. These are distinct comparisons: the \texttt{ins\_beg\_qo} and \texttt{ins\_end\_dy} shares are higher in A, despite the corresponding forms being more frequent in B. Conditional rule recruitment need not follow the prevalence of the forms an operation creates or removes.

\begin{figure}[htbp]
\centering
\includegraphics[width=\linewidth]{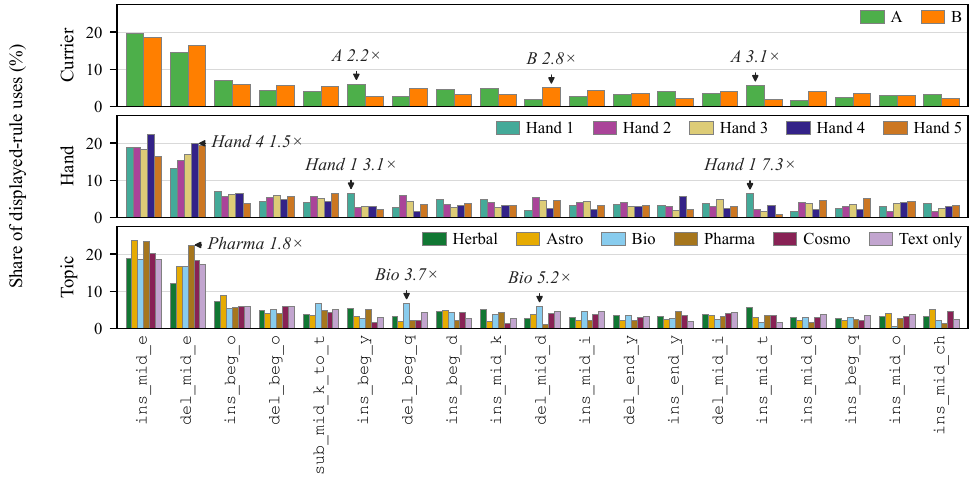}
\caption{BO=2 expected usage of the top EVA rules by manuscript context. Bars give each rule's share of the expected uses of the 19 highest-weight edit rules (exact copy excluded) within each Currier language, hand, or topic. In each panel, arrows mark up to 3 rules with the largest gap between the highest and the lowest category share, among rules where these differ by a factor of at least 1.5; labels give the highest category and the ratio (${>}10\times$ above 10). The arrows are descriptive marks, not tests.}
\label{fig:canonical_eva_rule_context}
\end{figure}

These are conditional usage shares, not tests of individual rule differences. Figure~\ref{fig:canonical_eva_rule_context} normalizes over the 19 displayed rules within each Currier variety, hand, or topic. Corresponding v101 and CL panels are Figures~\ref{fig:canonical_v101_rule_context} and~\ref{fig:canonical_curve_line_rule_context} in Appendix~\ref{appendix:canonical_bo2_figures}. BO=3 counterparts for EVA and v101 are Figures~\ref{fig:canonical_eva_bo3_rule_context} and~\ref{fig:canonical_v101_bo3_rule_context}. Their interpretation is bounded by the overlap of manuscript partitions and the folio-level inference in Section~\ref{sec:regional_results}.
\input{useful_data/auto_rule_usage_by_currier.tex}

\subsection{Inverse-rule symmetry of the fitted inventory}
\label{sec:rule_symmetry}

The single-block rule family is closed under inversion: every insertion has a matching deletion of the same block at the same position (for example \texttt{ins\_mid\_e} and \texttt{del\_mid\_e}), and every substitution has a reverse that swaps its removed and inserted blocks (for example \texttt{sub\_end\_n\_to\_r} and \texttt{sub\_end\_r\_to\_n}). Treating rules directionally therefore shows how much of the edited fitted inventory is carried by \emph{reversible pairs}, a rule and its exact inverse both active above threshold, rather than by one-directional edits. Table~\ref{tab:rule_symmetry} reports the BO=2 results.

Reversible pairs account for the majority of edited fitted mass in the Voynich inventories. In EVA, \symNumPairsEVAboTwo\ reversible pairs account for \symPairMassEVAboTwo\% of the fitted edited rule-weight mass; in v101, \symNumPairsVoneBoTwo\ pairs account for \symPairMassVoneBoTwo\%; and in CL, \symNumPairsCurveLineBoTwo\ pairs account for \symPairMassCurveLineBoTwo\%. In each representation a clear majority of the edited mass is spent on operations that have an active inverse. The heaviest pairs are the reversible insertion and deletion of a medial filler (\texttt{ins\_mid\_e}/\texttt{del\_mid\_e} in EVA and \texttt{ins\_mid\_c}/\texttt{del\_mid\_c} in v101), together with reversible boundary \texttt{o}-insertion/deletion and, in CL, a set of reversible stroke substitutions.

\input{useful_data/auto_symmetry_table.tex}

The reversible-pair \emph{fraction} is not diagnostic by itself: several inflected natural languages score as high or higher (Latin \symPairMassLatBoTwo\%, Hebrew \symPairMassHebBoTwo\%), since boundary material can be both added and dropped. Two properties separate Voynichese. First, its absolute reversible mass is far larger: \symRevMassEVAboTwo\ (EVA), \symRevMassVoneBoTwo\ (v101), and \symRevMassCurveLineBoTwo\ (CL) of fitted rule-weight mass, versus at most \symRevMassHebBoTwo\ among the five natural-language baselines in Table~\ref{tab:rule_symmetry} (Hebrew) and \symRevMassLatBoTwo\ for Latin. Second, the operations occupy different positions. In the tested European baselines, reversible pairs are mainly word-final, as in \texttt{del\_end\_s} and \texttt{ins\_end\_s}, consistent with reversible inflection; the most heavily weighted Voynich pairs insert or delete a medial filler while preserving the token's prefix and suffix.

The procedural and cipher comparators are, if anything, less reversible than the manuscript itself: the Timm self-citation generator places \symPairMassTimmBoTwo\% and the Naibbe cipher \symPairMassNaibbeBoTwo\% of their fitted edited rule weight in reversible pairs, below the \symPairMassEVAboTwo-\symPairMassCurveLineBoTwo\% of the three Voynich representations. Within a pair, the mean \emph{weight balance}, the ratio of the weaker to the stronger direction, is \symBalanceEVAboTwo\ (EVA), \symBalanceVoneBoTwo\ (v101), and \symBalanceCurveLineBoTwo\ (CL), so the two directions receive broadly comparable fitted weights. This balance does not measure production frequencies.

A large share of fitted edited weight therefore belongs to inverse operations around conserved token frames. This is symmetry of the fitted rule inventory, not evidence for temporal reversibility or stationarity. The pattern can be compared with Timm's interchangeable glyph families \citep{Timm2014,TimmSchinner2020} and Stolfi's optional template slots \citep{Stolfi1997,Stolfi2000}. The inverse-pair shares and weight balances provide additional descriptive benchmarks for candidate generators.

Three caveats bound this reading: the reversible-pair fraction alone does not distinguish Voynichese from inflected language, so the relevant measures are absolute reversible mass and its medial concentration; the medial label inherits the LCP/LCS caveat noted for the positional contrast above; and the per-source complexity coefficient $\lambda$ again shapes the edited inventory (Section~\ref{sec:limitations}), so the reversible \emph{pattern}, rather than the exact shares, is the robust observation.

\subsection{Concentration of fitted rule weights}
A small subset of rules carries much of the fitted copy-channel weight, while many retained rules have small weights. Figure~\ref{fig:zipf_rules} and Table~\ref{tab:zipf_analysis} give descriptive log-log ordinary least squares (OLS) fits to ranked BO=2 rule weights (Appendix~\ref{appendix:supp_zipf}). The fitted exponents for EVA, v101 and Curve-Line (0.70, 0.82 and 0.82) imply a shallower decline than the classical inverse-rank relation. These slopes summarize concentration; they neither establish a power-law distribution by formal model comparison nor demonstrate Zipf's law for generated word frequencies \citep{newman2005power}.
\section{Discussion}
\label{sec:discussion}
Several natural-language baselines retain substantial exact-repeat mass and strong aggregate BO=2 gains (for example, English has held-out exact-copy mass $\heldoutPiExactEngBoTwo$ and gain $\gainTokEngBoTwo$ nats/token; Table~\ref{tab:cross_corpus_bo12_b}). A comparison with Voynichese therefore needs to separate exact copying from editing.
Across the \numCorpora{} corpora, two features distinguish unrestricted EVA and v101 from all eleven natural-language texts. Both transcriptions assign more held-out weight to edited copies, and a larger share of fitted edit weight to word-internal changes. Both contrasts persist with a trigram background and in the Curve-Line representation. Full-score gains alone are less distinctive. They include exact repeats, and ten of the eleven language texts also show zero exceedances under all three surrogate models.

\paragraph{Relation to previous research}
The unrestricted bigram fits retain \rulesEVAboTwo{} rules for EVA and \rulesVoneBoTwo{} for v101, including the exact-copy rule in each. The method learned the remaining rules without a list of Voynich transformations. On the three synthetic texts with known transformations, it recovered rules accounting for 95.6--99.0\% of embedded rule applications (Table~\ref{tab:synthetic_validation}). This frequency-weighted recall measures how well the method recovers common operations. It does not estimate the historical frequency of copying.
A post-hoc comparison with earlier descriptions links \ruleLitCoverageEVAboTwo{} of EVA's and \ruleLitCoverageVoneBoTwo{} of v101's fitted edit weight to known families (Table~\ref{tab:rule_literature_map}). For example, both inventories include insertion and deletion of a medial filler and of an initial \texttt{o}. These operations correspond to optional positions in Stolfi's word template and to transformation families in Timm's account of local copying \citep{Stolfi1997,Stolfi2000,Timm2014,TimmSchinner2020}. The correspondence extends earlier observations on local word forms \citep{ReddyKnight2011,Timm2016CoOccurrence}. Held-out weights and surrogate comparisons assess whole texts, not the historical use of individual rules.

\paragraph{Why the Naibbe comparator matters}
The Naibbe cipher of Latin \citep{Greshko2025NaibbeCipher} shares both features. Its edited-copy mass lies between the unrestricted EVA and v101 values at BO=2 and BO=3 ($\heldoutPiEditNaibbeBoTwo$ and $\heldoutPiEditNaibbeBoThree$, respectively, Table~\ref{tab:cross_corpus_bo12}), and medial edits carry the largest share of fitted edit weight (Figure~\ref{fig:canonical_position_class_edit_mass}).
The contrast emerges when word order is perturbed. At BO=2, gains matched or exceeded Naibbe's observed full-score gain in 42 of 199 token shuffles, 35 of 199 block shuffles and 128 of 199 token-Markov draws. For unrestricted EVA, v101 and Timm's self-citation generator the corresponding counts were all zero. The same qualitative contrast holds at BO=3. Under segment restrictions, however, most block shuffles reach the Voynich gain. These counts describe sensitivity to order at the selected settings. They neither test a difference between corpora directly nor distinguish all ciphers from copying mechanisms.

\paragraph{The positional composition of fitted edits}
Within the tested corpora, Voynich's medial concentration (BO=2 medial share of fitted edited rule weight \editMassMidEVAboTwo{} for EVA, \editMassMidVoneBoTwo{} for v101, and \editMassMidCurveLineBoTwo{} for CL; Figure~\ref{fig:canonical_position_class_edit_mass}) contrasts with the predominantly boundary edits of the natural-language baselines and is compatible with template-slot variation, including Stolfi's optional internal material and Timm's interchangeable families \citep{Stolfi2000,TimmSchinner2020}. Zattera's slot alphabet offers a related positional account \citep{Zattera2022}; the fitted edits quantify variation within a token frame but do not prove that the frame encodes linguistic morphology. The position is defined by LCP/LCS alignment in the transcription: an edit immediately before a conserved final glyph is labelled medial, so the result does not localize a linguistic morpheme. The pattern provides a benchmark for candidate accounts; limited typological coverage and possible orthographic or cipher effects preclude a general exclusion of natural language.

Reversible fitted rules carry \symPairMassEVAboTwo\%, \symPairMassVoneBoTwo\%, and \symPairMassCurveLineBoTwo\% of the fitted edited rule weight in EVA, v101, and CL (Table~\ref{tab:rule_symmetry}) and describe internal variation, although inflected-language inventories also contain reversible rules. Fitted $\phi$ mass, its position, and the balance of the two directions are informative together (Section~\ref{sec:rule_symmetry}). Balanced insertion/deletion weights describe inverse-rule symmetry; they do not establish temporal reversibility or stationarity.

\paragraph{Local reuse and manuscript-scale organization} The distance kernel gives relatively similar weights to nearby and more distant candidates within the search window. The BO=2 half-lives are \halflifeEVAboTwo\ tokens for EVA and \halflifeVoneBoTwo\ for v101 (Table~\ref{tab:cross_corpus_bo12}). The synthetic controls do not calibrate these estimates as historical copying distances.

The dynamic copy-transform profile tracks the combined weight of exact and edited copies across folio and topic boundaries with the fitted rules held fixed (Figure~\ref{fig:canonical_eva_folio_channel}). Copy weight is higher at folio ends than at beginnings and lower at both line edges than in line interiors. The line contrasts accord with Currier's observation that the line functions as a unit \citep{Currier1976,ReddyKnight2011,Vogt2012Line,Steckley2024}. All three positional contrasts survive Holm correction in all six settings (Table~\ref{tab:regional_inference}).

Folio-level block bootstrap tests also link the profile to scribal hand and illustration-defined topic. In primary EVA BO=2, the adjusted $p$-values are $0.0105$ for hand, $0.0432$ for topic and $0.1026$ for Currier's A/B division. These results complement Davis's palaeographic analysis and the correspondence between page clusters, scribes and subjects reported by Sterneck, Polish and Bowern \citep{Davis2020,SterneckBowernTopics}. The tests compare overlapping groups in separate models. They do not locate topic boundaries or separate scribal from topical effects.

Of the 226 EVA folio labels with a numerical hand assignment, 32 have a conflicting hand number in the transcription comments. The main analysis gives precedence to the comments (Appendix~\ref{sec:folio-context-mapping}). As a sensitivity check, we repeated the 60 tests using only the IVTFF header tags for hand, which follow Davis's classification, and left all other labels unchanged. The hand association passed the Holm threshold at both orders in EVA ($p_H=0.0288$ at BO=2) and Curve-Line, but no longer passed in v101 ($p_H=0.0980$ and $0.0770$).

The tested copy surrogates overproduce spatial keyword clustering, by factors of \mzRatioMin{}-\mzRatioMax{} for the homogeneous surrogates, despite lacking lexical semantics (Table~\ref{tab:montemurro_surrogates}; Section~\ref{sec:keyword_results}). The keyword experiment extends the comparison to the manuscript-scale organization studied by \citet{Montemurro2013}. This component of the earlier evidence is therefore compatible with procedural generation. These clustering results do not establish that the surrogates reproduce the separate co-occurrence networks or the page clusters obtained by topic modelling \citep{Montemurro2013,SterneckBowernTopics}. The overshoot is not evidence against semantics. The experiment neither tests semantics directly nor establishes equivalence with the manuscript. Similar means under topic reweighting do not rule out an effect of topic-dependent rule recruitment.

The surrogate vocabulary is less concentrated than the manuscript's: the top 100 types cover \mzCtTopShare{} of tokens in the homogeneous surrogates against \mzRealTopShare{} of the real stream (Section~\ref{sec:keyword_results}). Vocabulary drift may explain the overshoot and lower concentration of surrogate vocabulary. A persistent repertoire, periodic reseeding, or language-like function-word recurrence could retain common forms. Each possibility requires direct tests of type persistence across regions; global top-type shares do not establish such persistence. The background-only floor shows that the tested character generator is insufficient, not that every generator requires copying.

\paragraph{A mechanistic hypothesis, not a completed generative explanation}
Exact copying and single-block edits together receive held-out explanation mass of $\heldoutPiTotalEVAboTwo$ for EVA and $\heldoutPiTotalVoneBoTwo$ for v101 at BO=2 (Table~\ref{tab:cross_corpus_bo12}), and copying with small edits offers a plausible route to low character uncertainty and families of related token types, a combination emphasized in earlier work \citep{ReddyKnight2011,TimmSchinner2020}. The rule-weight Zipf fits measure concentration of fitted rules, not Zipf's law for generated word frequencies. Neither these fits nor held-out explanation mass show that the model jointly reproduces low character uncertainty and a Zipf-like distribution of word frequencies. Global paradigms, line and paragraph phenomena, and strong vocabulary recurrence remain targets for generation-based validation. Grille constructions and human-produced gibberish also reproduce selected Voynich-like regularities \citep{RuggTaylor2017,GaskellBowern2022}; their performance on the present joint exact/edit, positional, and surrogate comparisons remains untested. These measurements provide benchmarks for comparing generators; meaning, intent, and authorship remain unresolved.

\section{Limitations}
\label{sec:limitations}
\paragraph{Score interpretation and estimation}
Candidate sets and source normalizers depend on the observed target. The objective is therefore an explanation score, not a normalized token likelihood. The fitted gate and responsibilities are not calibrated copying-event rates, and the synthetic controls do not calibrate the distance parameter. With pseudo-count smoothing, pruning, and only a single fitted trajectory per configuration, a global optimum is not guaranteed. Staged emission scaling is not deterministic annealing. Only unrestricted EVA and v101 receive a parameter bootstrap, which repeats pruning within the retained inventory. Its intervals exclude uncertainty from initial rule discovery.

\paragraph{Sampling and source-specific configurations}
For long corpora, we join deterministic, evenly spaced blocks. Unrestricted windows can cross manuscript folio and paragraph boundaries. The chronological holdout is defined on this assembled stream. Its independence from configuration selection on the uncapped source has not been established. Source-specific choices of $W$ and $\lambda$ improve detection opportunities but confound pure source comparisons. Complexity weights redistribute only a small additive pseudo-mass, not a direct penalty on observed rule counts. Using the same configuration across sources would separate source properties from configuration effects more directly. A shared-configuration comparison remains future work.

\paragraph{Rule family and representation}
The rule class is restricted to one contiguous insertion, deletion, or substitution (plus explicit exact copy). Multi-site edits, for example simultaneous prefix deletion and suffix substitution, fall outside this family. They are either absorbed into the background channel or approximated by a nearer single-block source. The inventory therefore captures only a restricted part of copy-transform structure. LCP/LCS positions are transcription-relative and need not correspond to morphemes. EVA and v101 are alternative readings of the same manuscript; CL is our auxiliary stroke-code representation, with approximate rather than exact reconstruction from EVA. Agreement between these representations bears on representation sensitivity, not independent historical replication.

\paragraph{Inference and regional confounding}
Each surrogate count uses 199 draws conditional on the selected configuration. For EVA and v101 the block-shuffle counts change markedly when segment boundaries are enforced. Folio-level resampling reduces token pseudoreplication. The inference still depends on fixed fits, folio ordering, and assumptions about residual dependence. Currier, hand, and topic labels overlap; the separate association analyses do not identify independent causes or test a Currier-hand interaction. Sparse or unknown labels further constrain regional conclusions.

\paragraph{Controls and generative scope}
We tested a limited set of languages and editions and one Naibbe cipher. Grille and codebook controls, broader morphology, and alternative ciphers remain untested. Only the IterLearn rule-recovery row uses a distinct BO=2 validation configuration. The keyword sampler refits its background on the full source and modifies rule applicability. It therefore provides a descriptive fitted-component experiment, rather than held-out generation from the score model. Five streams per condition do not justify equivalence claims.

A procedural interpretation does not imply modern forgery or deceptive intent; the material dating and the mechanism of text production are separate questions \citep{Clemens2016,Davis2024Multispectral}.

\section{Conclusion}
\label{sec:conclusion}
Separating exact repetition from editing reveals two consistent features of unrestricted Voynich text. In the bigram fits, edited copies receive 34.7\% of held-out weight in EVA and 24.5\% in v101, compared with 1.5--8.9\% in eleven natural-language texts. Medial edits carry nearly half the fitted edit weight in each transcription, compared with at most 14.0\% in those texts. Both contrasts persist with trigrams and in Curve-Line. With segment-restricted search, only EVA remains above the language texts in edited-copy weight.

The unsupervised procedure recovers frequent embedded transformations in synthetic texts. Its \rulesEVAboTwo{} EVA and \rulesVoneBoTwo{} v101 bigram rules include familiar insertions, deletions and substitutions. Families described by Timm, Stolfi and others account for roughly half the edit weight. The Naibbe cipher shares both editing patterns but differs in its response to changes in word order. At each background order, all three surrogate models sometimes matched or exceeded Naibbe's observed gain. For unrestricted EVA and v101 and for Timm's generator, the corresponding count was zero out of 199 in every comparison. These comparisons include exact copying and do not isolate the gain from editing alone.

The dynamic copy-transform profile varies with scribal hand and illustration-defined topic, with some sensitivity to hand labels. Its higher weight at folio ends and lower weight at line edges persist across all six settings. The line effect supports Currier's observation about line structure even though the A/B contrast does not pass the Holm threshold. Copy simulations produce stronger spatial keyword clustering than the manuscript without matching its vocabulary concentration. These local and manuscript-wide patterns give complementary benchmarks for proposed copying and cipher mechanisms.

Further work should compare corpora under shared configurations, test exact-copy-only against exact-plus-edit scores, calibrate source-distance estimates across synthetic settings, and examine vocabulary persistence. A normalized generative source-selection model, block lengths exceeding the search window, direct Voynich-Naibbe contrasts, and edit-position comparisons adjusted for available edit opportunities would address remaining inferential limits. Richer edit families and broader cipher, grille, codebook, and linguistic controls would extend these comparisons. The present measurements characterize local form and order sensitivity under a defined scoring procedure; they do not determine meaning, encipherment, authorship, or the historical production mechanism.

\section*{Funding}
The author received no specific funding for this work.

\section*{Disclosure statement}
The author reports no competing interests.

\section*{Declaration of generative AI use}
Over the past 18 months, the author used Claude Code 2.x (Anthropic) with Claude models including Fable, Opus and Sonnet (5.x and earlier), and Codex 0.1xx (OpenAI) with GPT models including Astra, Sol and Terra (5.x, 6.x and earlier).

The author used these tools to write and optimize code, run computational experiments and improve the clarity and precision of the text. The author developed the central ideas and made the methodological decisions.

The author reviewed, tested and edited the outputs, verified the originality and accuracy of the work and checked each tool's terms to confirm its suitability for publication. The author takes full responsibility for the article, including its references.

\section*{Data and code availability}
Code, retained data and reproduction instructions are documented at \href{https://gitlab.com/aipetr/markov_rule_mining}{gitlab.com/aipetr/markov\_rule\_mining}. Corpus sources and preprocessing procedures are described in Appendix~\ref{sec:preprocessing-details}. The repository gives the reproduction instructions and identifies the retained artifacts, effective configurations, and gaps in historical provenance; a complete fresh end-to-end reproduction has not yet been verified.

\FloatBarrier
\renewcommand{\bibfont}{\linespread{0.992}\selectfont}
\bibliographystyle{plainnat}
\bibliography{references}

% Affiliation and e-mail are printed here, before the appendices.
\makeatletter
\enddoc@text
\let\enddoc@text\relax
\makeatother

\appendix

% Objects in the appendices carry appendix-aware numbers (Figure A.1, Table B.2, ...).
\counterwithin{figure}{section}
\counterwithin{table}{section}
\renewcommand{\theHfigure}{\theHsection.\arabic{figure}}
\renewcommand{\theHtable}{\theHsection.\arabic{table}}
% Keep floats with their appendix headings. [htbp] dumped A.2-A.6 to empty
% title stacks and leaked Figure A.* into Appendices B-C.
% Appendices follow one another without a forced page break; the barrier
% keeps each appendix's floats before the next heading.
\preto\section{\FloatBarrier}

\section{Supplementary figures and reference tables}
\label{appendix:supplementary}

Table~\ref{tab:em_hyperparameters} lists the fitting parameters. The remaining tables and figures report synthetic rule recovery, cross-corpus comparisons, regional variation and the distribution of rule weights.

\FloatBarrier
\subsection{Model illustration and reference}
\label{appendix:supp_model}

\begingroup
\footnotesize
\setlength{\LTcapwidth}{\linewidth}
\renewcommand{\arraystretch}{1.34}
\begin{longtable}{lcp{7.6cm}}
\caption{EM training hyperparameters and convergence criteria. All values are fixed across experiments unless otherwise noted (see Section~\ref{sec:parameter_sensitivity} for sensitivity analysis).}
\label{tab:em_hyperparameters}
\\
\toprule
Parameter & Value & Description \\
\midrule
\endfirsthead
\multicolumn{3}{c}{\tablename~\thetable\ (continued)}\\
\toprule
Parameter & Value & Description \\
\midrule
\endhead
\bottomrule
\endfoot
\endlastfoot
\multicolumn{3}{l}{\textit{EM Algorithm}} \\*
\texttt{MAX\_EM\_ITERS} & 25 & Maximum EM iterations per fitting stage \\
Per-token convergence & $10^{-4}$ & Absolute log-score change per token for early stopping \\
\texttt{ANNEALING\_STEPS} & 2 & Number of fitting stages \\
\texttt{B} & 50 & Top-candidate beam size (optional E-step fallback; \emph{disabled}, as all candidates are scored) \\
\texttt{ANNEAL} $(\varepsilon)$ & $10^{-2}\to 5\cdot 10^{-4}$ & Emission-scaling schedule (stage~1 $\to$ stage~2); $\lambda$ is not annealed \\
\addlinespace
\multicolumn{3}{l}{\textit{Pseudo-count Smoothing and Regularization}} \\*
$\alpha$ (\texttt{ALPHA}) & 0.5 & Total Dirichlet-reference pseudo-mass for rule weights $\phi$, distributed across rules by complexity weights (Eq.~\eqref{eq:phi_update}) \\
$(a,b)$ & (1.0, 1.0) & Beta-reference pseudo-counts for channel weight $\pi$ \\
\texttt{LAMBDA\_COMPLEXITY} & 0.25 & Base coefficient for complexity-weighted pseudo-counts; held fixed across fitting stages. Main experiments use source-specific $\lambda\in\{0.25,1.0,3.0\}$ (Section~\ref{sec:parameter_sensitivity}) \\
\addlinespace
\multicolumn{3}{l}{\textit{Emission, Distance Kernel, and Pruning}} \\*
\texttt{EPSILON\_EMISSION} & $5\cdot10^{-4}$ & Effective terminal emission scale (the terminal scale actually used; the nominal base $10^{-3}$ is overridden by \texttt{ANNEAL}) \\
$h_{1/2}^{(0)}$ (\texttt{HALF\_LIFE\_INIT}) & \hpHalfLifeInit & Initial half-life and centre of the half-life regularizer (tokens) \\
\texttt{ETA\_PRIOR\_SIGMA} ($\sigma$) & 1.0 & Scale of the log-normal-shaped half-life regularizer (disabling it leaves the unregularized kernel objective) \\
Half-life bounds & $[2,500]$ & Box constraint on $h_{1/2}$ during $\eta_d$ optimization (tokens) \\
Kernel type & Exponential & Distance decay kernel: $\kappa_t(d) \propto \exp(-\eta_d d)$ \\
\texttt{C\_MIN\_FRACTION} & 0.001 & Token-based pruning floor used to compute $c_{\min}$ \\
\texttt{C\_MIN\_SUPPORT\_MULTIPLIER} & 1.25 & Support-based pruning term used to compute $c_{\min}$ \\
\texttt{C\_MIN\_MIN\_THRESH} & 5 & Absolute minimum for $c_{\min}$ \\
$c_{\min}$ & Adaptive & $c_{\min}=\max(5,\min(\lfloor 0.001\,T\rfloor,\lfloor 1.25\cdot \bar{s}\rfloor))$ (computed on training split) \\
\texttt{RULES\_THRESHOLD} & $10^{-3}$ & Final pruning threshold on $\phi_r$ for reporting ``active'' rules \\
\addlinespace
\multicolumn{3}{l}{\textit{Background Model}} \\*
\texttt{BACKGROUND\_ORDER} & 1/2/3 & Character $n$-gram order (reported as BO in tables) \\
\texttt{SMOOTHING\_ALPHA} & 0.25 & Additive smoothing for background model \\
\addlinespace
\multicolumn{3}{l}{\textit{Statistical Validation}} \\*
\texttt{BOOTSTRAP\_REPS} & Stage-specific & 200 for unrestricted EVA and v101 only, 100 for the separate IterLearn validation stage, 0 for the selection grid \\
\texttt{PERMUTATION\_REPS} & Stage-specific & 199 fixed draws per full-score comparison, 499 for the separate IterLearn validation stage, 0 for the selection grid \\
\texttt{PERMUTATION\_BLOCK\_LEN} & \hpPermBlockLen & Block length for block shuffles and parameter bootstrap (tokens) \\
\bottomrule
\end{longtable}
\endgroup

\begin{figure}[H]
\centering
\includegraphics[width=\textwidth]{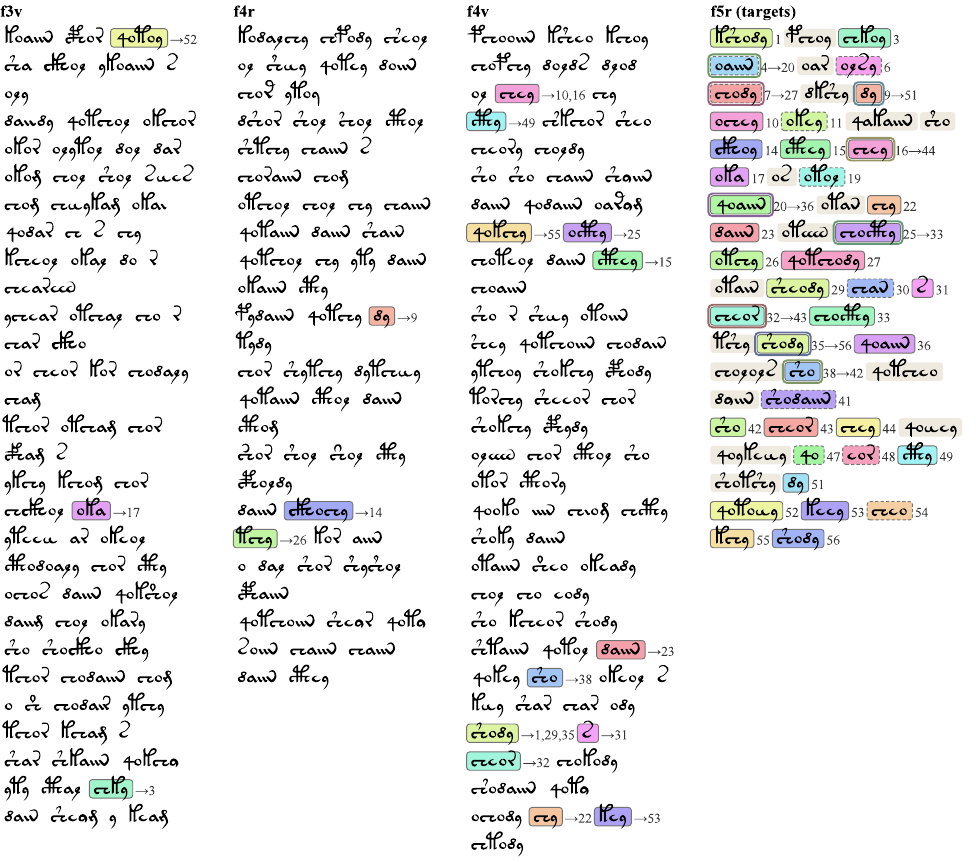}
\caption{v101 counterpart of Figure~\ref{fig:copy_transform_intuition_eva}: v101 transliterations for folios f3v, f4r, f4v, and f5r with copy-transform color coding. In the f5r column, each of the 56 tokens is colored according to its unrestricted BO=2 highest-responsibility channel: \protect\colorbox[HTML]{EEEAE0}{beige} = innovation argmax (16 tokens), colored = copy-transform argmax (40 tokens: 23 exact copies and 17 edited copies). Matching colors link targets to the candidate predecessors receiving the highest fitted explanation responsibility. Some pairs are intra-folio (earlier f5r tokens). The colors visualize a candidate-conditioned score; they do not identify historical source-target events. Source counts for transform-argmax targets are f3v (3), f4r (3), f4v (15), and f5r itself (9); the remaining 10 targets, drawn with a dashed outline, have sources in the earlier folios f2v (2) and f3r (8), which are not shown. Position numbers and rings are as in Figure~\ref{fig:copy_transform_intuition_eva}.}
\label{fig:copy_transform_intuition_v101}
\end{figure}

\FloatBarrier
\needspace{.55\textheight}
\subsection{Synthetic-validation detail}
\label{appendix:supp_synthetic}

\input{useful_data/auto_synthetic_validation_table.tex}

\begin{center}\begin{minipage}{\linewidth}
\centering
\captionsetup{type=figure}
\begin{subfigure}[t]{0.49\linewidth}
  \centering
  \includegraphics[width=\linewidth]{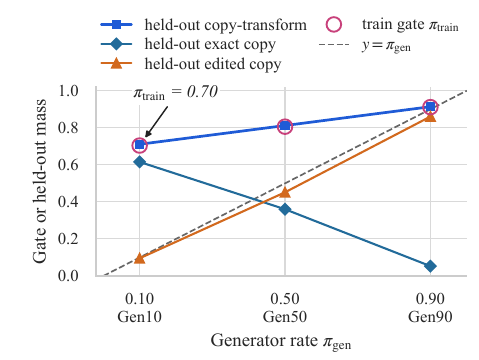}
  \caption{Fitted train gate $\pitrain$ and held-out exact/edit/total explanation responsibility versus the generator rate $\pi_{\mathrm{gen}}$, with the $y=\pi_{\mathrm{gen}}$ identity line. These quantities are not calibrated event-rate estimates. The arrow gives the fitted gate at $\pi_{\mathrm{gen}}=0.10$.}
  \label{fig:synthetic_calibration}
\end{subfigure}\hfill
\begin{subfigure}[t]{0.49\linewidth}
  \centering
  \includegraphics[width=\linewidth]{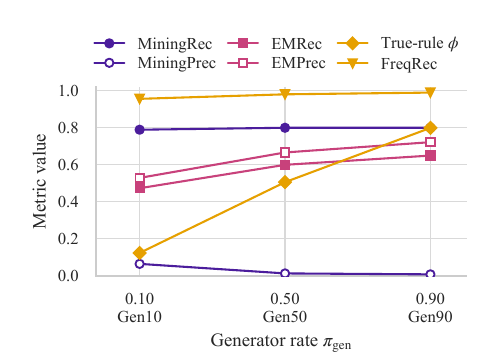}
  \caption{Rule-recovery metrics versus $\pi_{\mathrm{gen}}$: mining recall/precision, post-EM precision/recall, ground-truth $\phi$-mass recovery, and frequency-weighted recall.}
  \label{fig:synthetic_rule_recovery}
\end{subfigure}
\caption{Synthetic procedural positive control across generator strengths $\pi_{\mathrm{gen}}\in\{0.10,0.50,0.90\}$ (\Gen{10}/\Gen{50}/\Gen{90}). Panel (a) compares fitted quantities with the configured generator rate; panel (b) shows rule-inventory recovery, with numerical recovery values in Table~\ref{tab:synthetic_validation}. Both panels show the BO=2 fit selected for each source. The known generator half-life is 15 tokens, whereas the fitted half-lives reported for the synthetic rows in Table~\ref{tab:cross_corpus_bo12} are much larger and can reach the configured bound. These controls support frequent-rule recovery more strongly than calibration of the fitted gate or distance parameter.}
\label{fig:synthetic_validation_figs}
\end{minipage}\end{center}

\FloatBarrier
\needspace{0.62\textheight}
\subsection{Candidate volumes and fitted parameters}
\label{appendix:supp_volumes}

\begin{center}\begin{minipage}{\linewidth}
\centering
\captionsetup{type=figure}
\begin{subfigure}[b]{\linewidth}
  \centering
  \includegraphics[width=\linewidth]{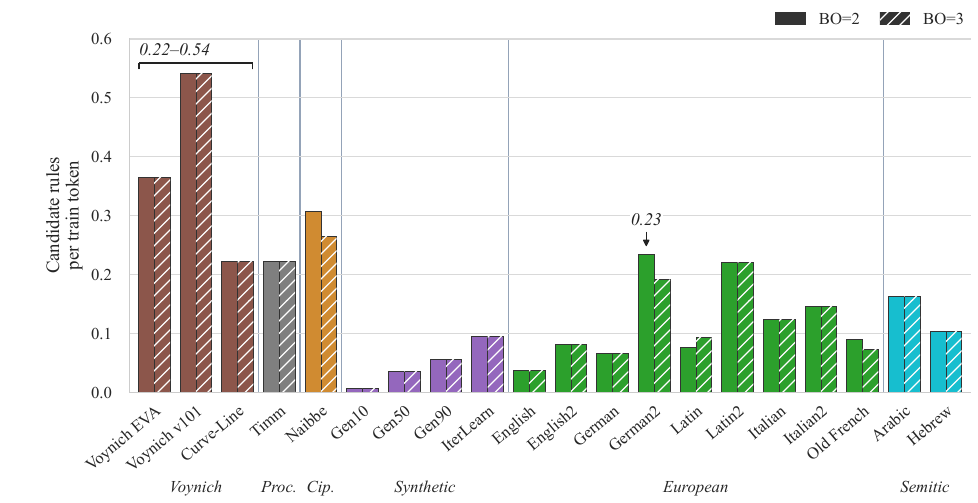}
  \caption{Candidate-rule density (distinct mined rule types per training token) across sources, BO=2 and BO=3.}
  \label{fig:candidates_total}
\end{subfigure}

\vspace{0.5cm}

\begin{subfigure}[b]{\linewidth}
  \centering
  \includegraphics[width=\linewidth]{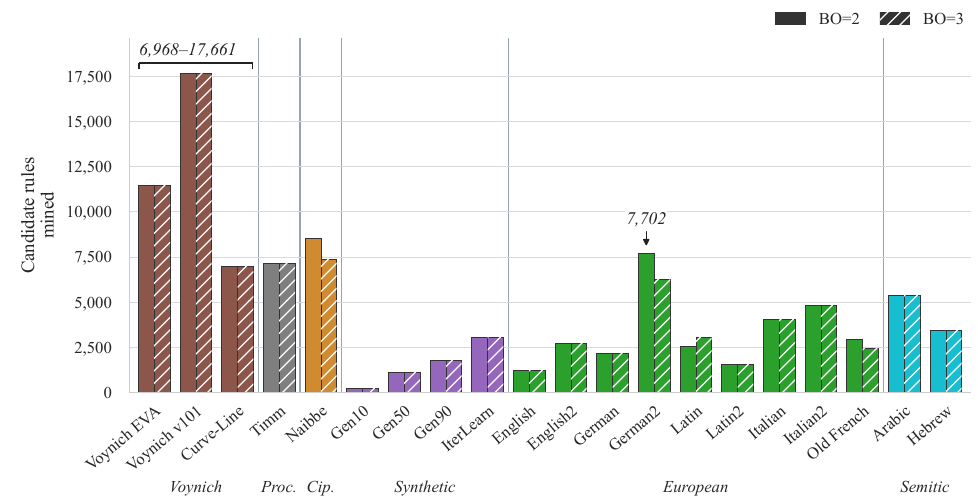}
  \caption{Candidate-rule counts from the BO=2 and BO=3 rows.}
  \label{fig:rule_count}
\end{subfigure}
\caption{BO=2 and BO=3 rule-mining statistics; BO=3 bars are hatched. The bracket over the Voynich columns gives the range of their BO=2 values. An arrow (one column) or a bracket (adjacent columns) marks each European or Semitic text whose BO=2 value lies in that range, with its value or their range; when more than 3 texts do, one bracket gives their count.}
\label{fig:rules}
\end{minipage}\end{center}

\begin{center}\begin{minipage}{\linewidth}
\centering
\captionsetup{type=figure}
\begin{subfigure}[b]{\linewidth}
  \centering
  \includegraphics[width=\linewidth]{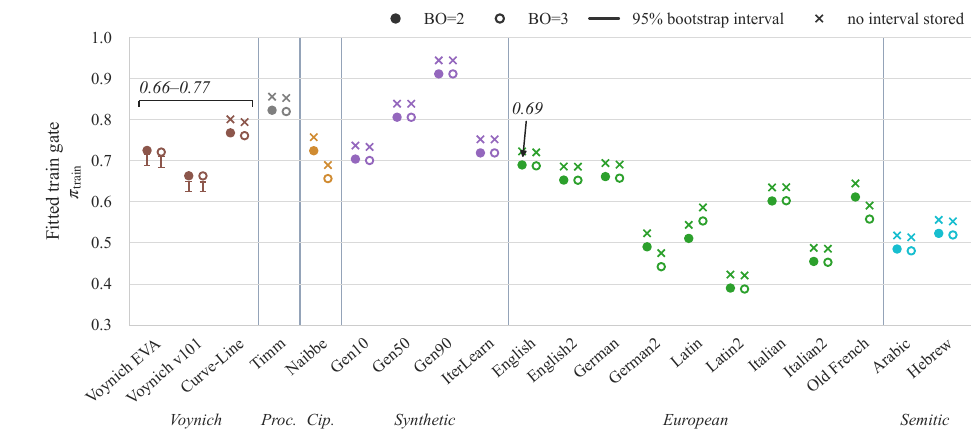}
  \caption{EM-fitted training-set copy-transform gate $\pitrain$. Only unrestricted EVA and v101 have 95\% bootstrap intervals.}
  \label{fig:pi}
\end{subfigure}
\vspace{0.5cm}

\begin{subfigure}[b]{\linewidth}
  \centering
  \includegraphics[width=\linewidth]{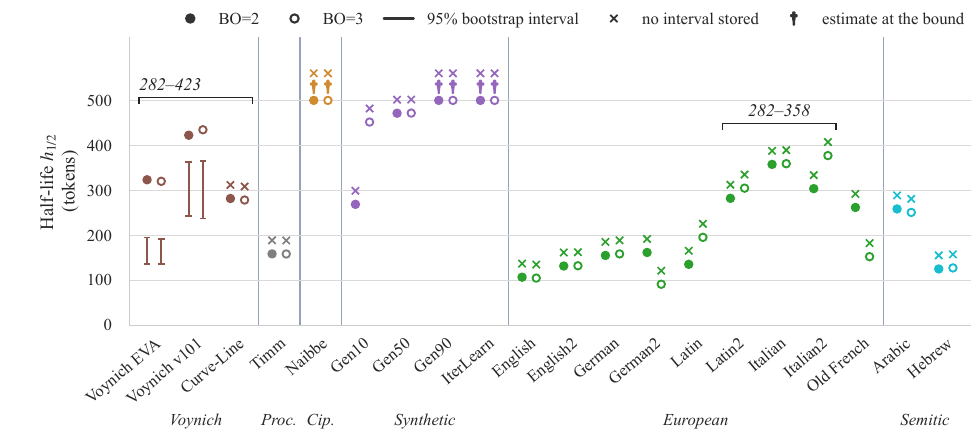}
  \caption{Distance half-life. Only unrestricted EVA and v101 have 95\% bootstrap intervals.}
  \label{fig:half}
\end{subfigure}
\caption{Cross-source fitted-parameter comparison. Points are estimates (filled: BO=2; open: BO=3). For unrestricted EVA and v101, vertical bars give 95\% percentile intervals from 200 circular resamples of training tokens in 200-token blocks, with pruning repeated within the retained inventory. All four intervals for each parameter lie below the corresponding estimate. A cross marks an interval omitted for a segment-restricted fit. (a) EM-fitted training-set copy-transform gate $\pitrain$. This is distinct from held-out exact/edit responsibility masses in Tables~\ref{tab:cross_corpus_bo12}, \ref{tab:cross_corpus_bo12_b} and~\ref{tab:full_canonical_source_table}. (b) Distance half-life $h_{1/2}$ of the exponential copy kernel, where larger values give more weight to distant eligible sources; short half-life concentrates copy weight on the nearest eligible sources. A dagger marks an estimate at the 500-token bound. Brackets and arrows mark the Voynich BO=2 range and the language texts inside it, as in Figure~\ref{fig:rules}.}
\end{minipage}\end{center}

\FloatBarrier
\needspace{0.62\textheight}
\subsection{Log-score gain and surrogate comparisons}
\label{appendix:supp_gain}

\vspace{-12pt}
\begin{center}\begin{minipage}{\linewidth}
\centering
\captionsetup{type=figure,skip=4pt}
\begin{subfigure}[b]{\linewidth}
  \centering
  \includegraphics[width=\linewidth]{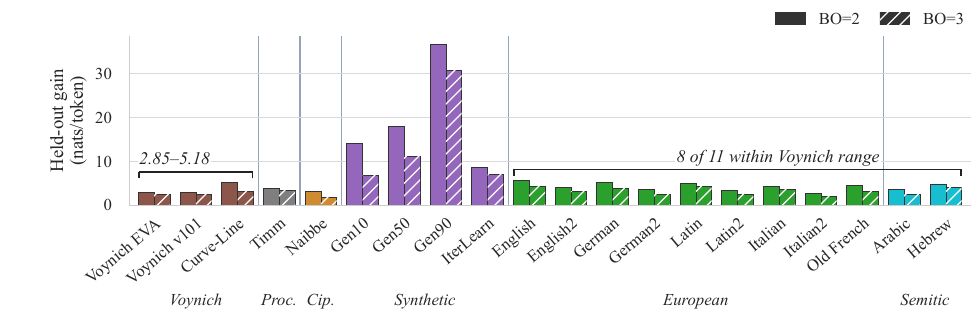}
  \caption{Held-out log-score gain per token}
\end{subfigure}\\[-2pt]
\begin{subfigure}[b]{\linewidth}
\includegraphics[width=\linewidth]{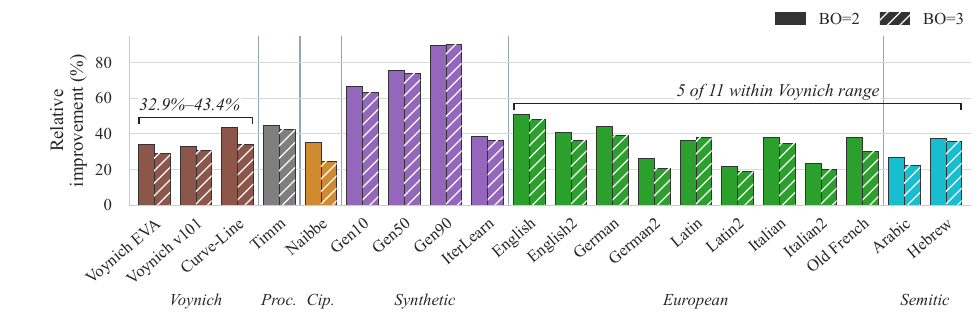}
\caption{Relative log-score improvement over the background baseline.}
\end{subfigure}
\caption{Extended cross-source comparison. (a) Held-out log-score gain over the background-only baseline (higher means a larger candidate-conditioned score relative to background).  (b) Relative log-score improvement over the background baseline. The panels compare the fitted BO=2 and BO=3 models; interpretation should use exact/edit decomposition alongside these aggregate gain summaries. Brackets follow Figure~\ref{fig:rules}.}
\label{fig:cross_comparison_additional}
\end{minipage}

\vspace{-2pt}
\begin{minipage}{\linewidth}
\centering
\captionsetup{type=figure,skip=4pt}
\includegraphics[width=\linewidth]{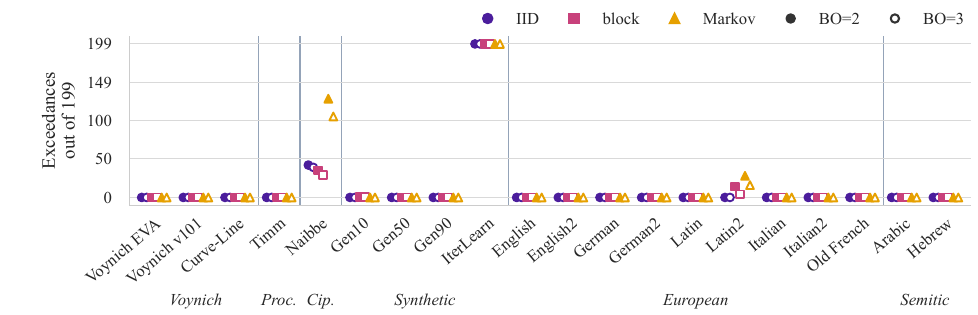}
\caption{Number of gains at least as large as the observed full-score gain in 199 draws per comparison under IID token shuffle, 200-token block shuffle and first-order token-Markov sampling (Tables~\ref{tab:cross_corpus_bo12} and~\ref{tab:cross_corpus_bo12_b}). Counts describe the selected fits. The \Gen{10} block count is one at both orders, visually close to zero. EVA and v101 use unrestricted windows.}
\label{fig:permutation_test}
\end{minipage}\end{center}

\FloatBarrier
\needspace{0.62\textheight}
\subsection{Stratification diagnostic figures}
\label{appendix:supp_stratification}

\begin{center}\begin{minipage}{\linewidth}
\centering
\captionsetup{type=figure}
\includegraphics[width=\linewidth]{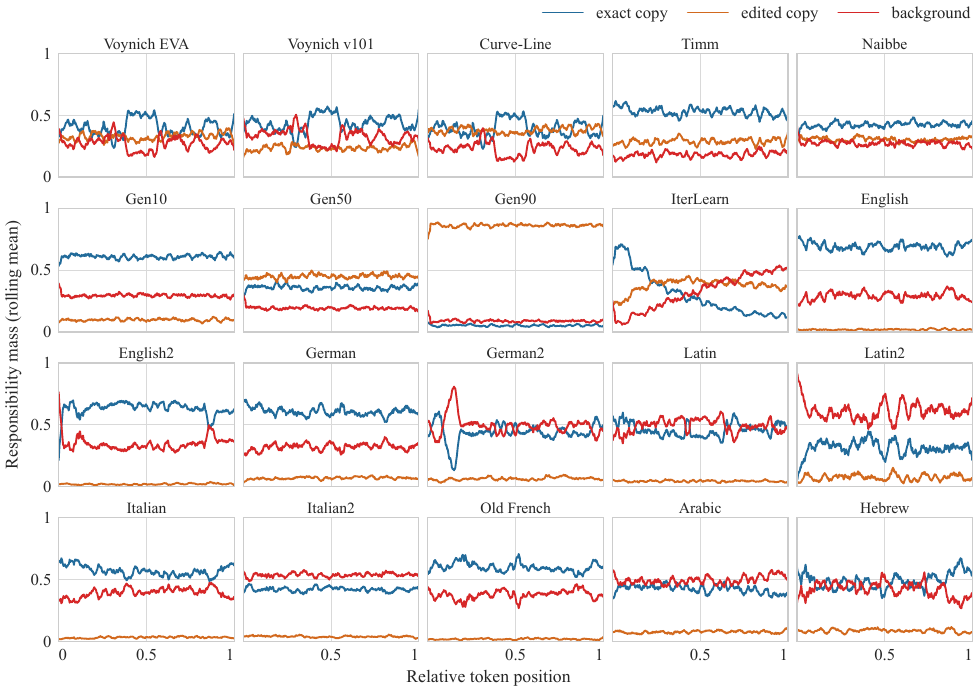}
\caption{BO=2 rolling assignment-density comparison across all capped-source rows. Each small multiple is computed on the token slice for that source and remaps token-level explanation responsibilities into exact-copy, edited-copy, and background channels. Curves are centred rolling means over 2.5\% of each source's tokens (about 1,000 tokens for a 41,000-token source); near the two ends the window shrinks to the tokens that exist. The ordering follows the source-family grouping.}
\label{fig:canonical_assignment_density_all_sources}
\end{minipage}\end{center}

\FloatBarrier
\subsection{Per-transcription and background-order stratification figures}
\label{appendix:canonical_bo2_figures}

The main-text stratification figures (Sections~\ref{sec:results} and~\ref{sec:rule_context}) present the cross-source channel decomposition and the EVA folio and rule-context views. This subsection gives the BO=2 v101 and CL counterparts and the BO=3 EVA and v101 rule-context panels, all using the IVTFF folio mapping (Appendix~\ref{sec:folio-context-mapping}); they are provided for transcription-sensitivity comparison. The blue and red curves in the folio plots mark copy-transform and background explanation responsibilities respectively.

\paragraph{Labelled points in Figure~\ref{fig:canonical_voynich_three_way_correlation}}
In panel~(b), f1r@0.00 in both comparisons with CL marks the start of the manuscript. At f1r@0.61, f33v@0.24, f44v@1.00 and f45r@0.00 in EVA-v101, and at f44v@0.96 in v101-CL, v101 scores lower than the other representation. For example, at f1r@0.61 the scores are $0.374$ in v101 and $0.635$ in EVA. The other labels are f68r2@0.20, f16r@0.78 and f80r@0.41 in EVA-CL, and f67v1@0.20 and f68r3@0.76 in v101-CL. A large residual from the fitted line can occur even when the scores are close, as at f67v1@0.20 ($0.437$ and $0.446$). In panel~(a), the largest folio-level residuals include f65r and f44v for EVA-v101 and f90r2 and f68r1 for EVA-CL.

\begin{center}
\begin{minipage}{\linewidth}\centering
\captionsetup{type=figure}
\includegraphics[width=.94\linewidth]{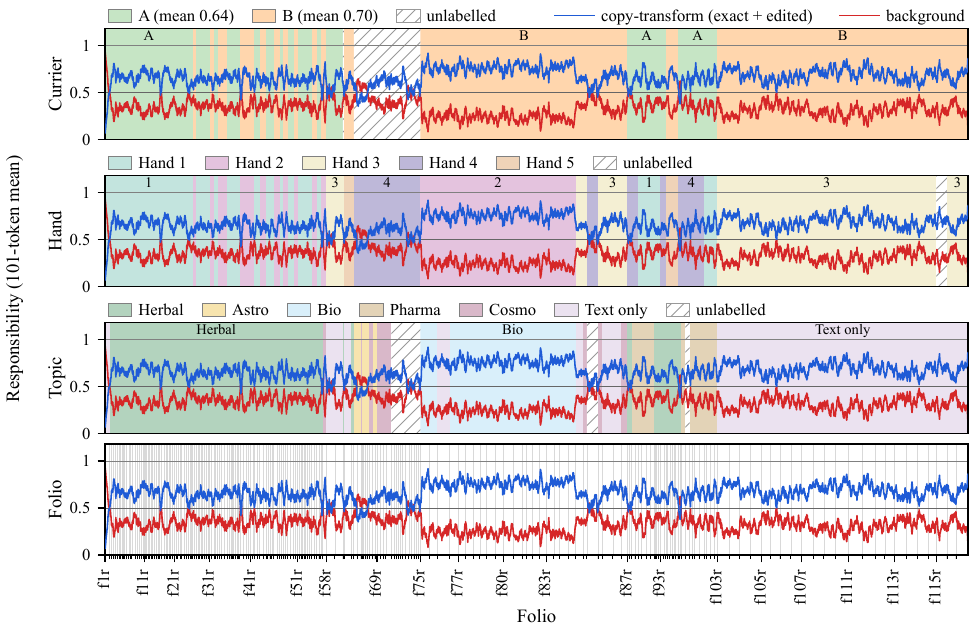}
\caption{BO=2 copy-transform and background responsibilities over Voynich v101 (centred 101-token moving average), with the same folio-aligned Currier, hand, and topic bands used for EVA. As in Figure~\ref{fig:canonical_eva_folio_channel}, these are descriptive local responsibility curves; the folio metadata are transferred from EVA, so differences reflect transcription/model behavior rather than different contextual labels.}
\label{fig:canonical_v101_folio_channel}
\end{minipage}
\end{center}

\begin{center}
\begin{minipage}{\linewidth}\centering
\captionsetup{type=figure}
\includegraphics[width=\linewidth]{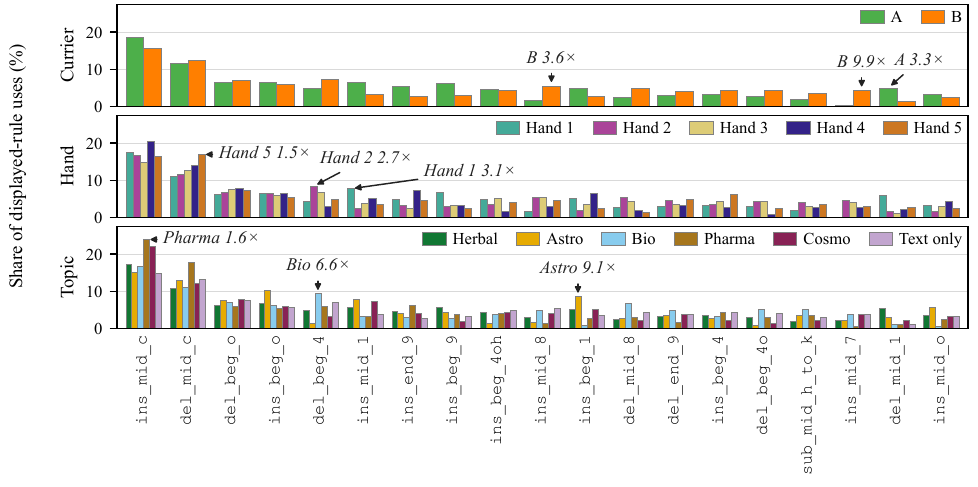}
\caption{BO=2 expected usage of the top v101 rules by manuscript context. The panels use the same folio metadata mapping as the EVA plots, enabling transcription-sensitivity comparison. Arrows follow Figure~\ref{fig:canonical_eva_rule_context}.}
\label{fig:canonical_v101_rule_context}
\end{minipage}
\end{center}

\begin{center}
\begin{minipage}{\linewidth}\centering
\captionsetup{type=figure}
\includegraphics[width=.86\linewidth]{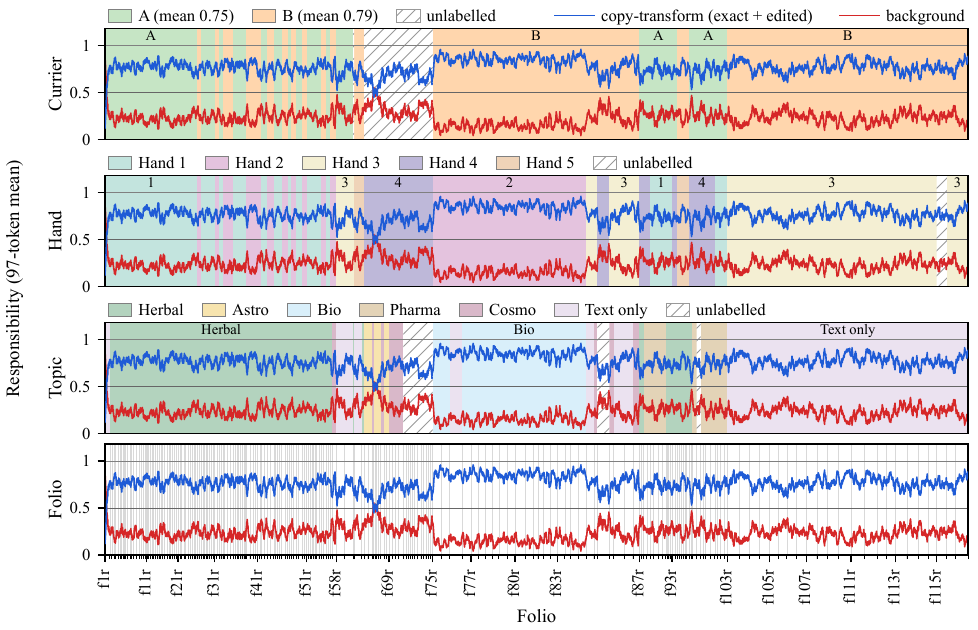}
\caption{BO=2 copy-transform and background responsibilities over Voynich Curve-Line (centred 97-token moving average), with folio-aligned Currier, hand, and topic bands inherited from the EVA folio metadata through the monotone EVA-to-Curve-Line token alignment. This provides the third Voynichese folio/context view under the same transferred metadata (cf.\ Figure~\ref{fig:canonical_eva_folio_channel}).}
\label{fig:canonical_curve_line_folio_channel}
\end{minipage}
\end{center}

\begin{center}
\begin{minipage}{\linewidth}\centering
\captionsetup{type=figure}
\includegraphics[width=.93\linewidth]{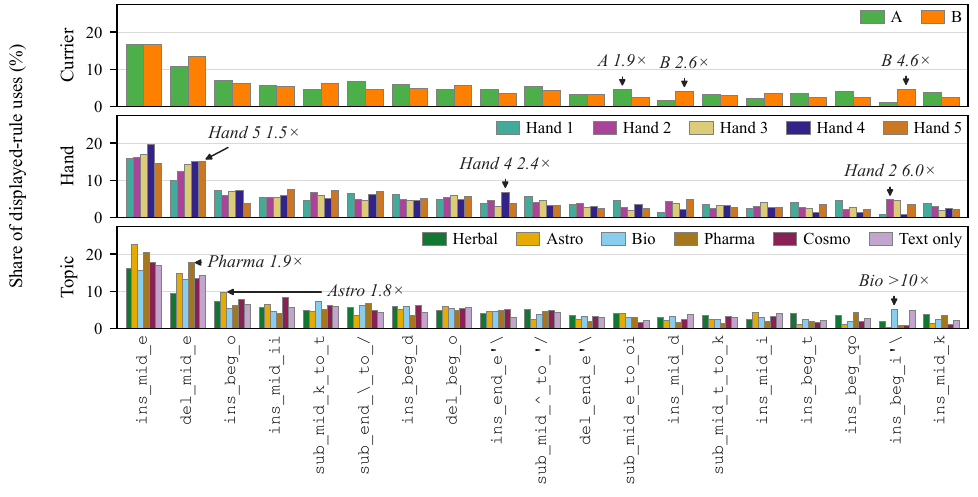}
\caption{BO=2 expected usage of the top Curve-Line rules by manuscript context. Context labels are inherited through the EVA-to-Curve-Line folio alignment; aligned tokens without an inherited label are left out, as for EVA and v101. These panels provide the corresponding contextual rule-frequency view for the derived Curve-Line representation. Arrows follow Figure~\ref{fig:canonical_eva_rule_context}.}
\label{fig:canonical_curve_line_rule_context}
\end{minipage}
\end{center}

\begin{center}
\begin{minipage}{\linewidth}\centering
\captionsetup{type=figure}
\includegraphics[width=\linewidth]{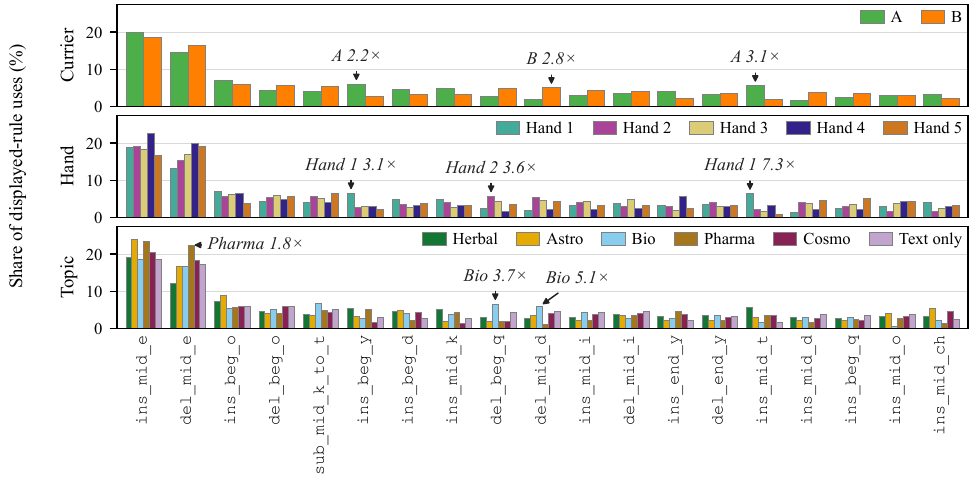}
\caption{BO=3 expected usage of the top EVA rules by manuscript context. These panels are the BO=3 counterparts to Figure~\ref{fig:canonical_eva_rule_context}, whose arrow rule they follow.}
\label{fig:canonical_eva_bo3_rule_context}
\end{minipage}
\end{center}

\begin{center}
\begin{minipage}{\linewidth}\centering
\captionsetup{type=figure}
\includegraphics[width=\linewidth]{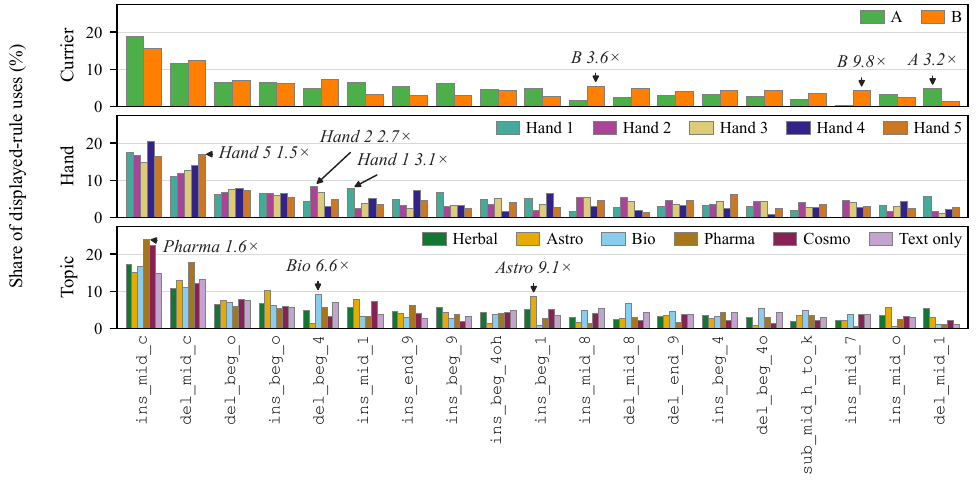}
\caption{BO=3 expected usage of the top v101 rules by manuscript context. These panels are the BO=3 counterparts to Figure~\ref{fig:canonical_v101_rule_context}. Arrows follow Figure~\ref{fig:canonical_eva_rule_context}.}
\label{fig:canonical_v101_bo3_rule_context}
\end{minipage}
\end{center}

\FloatBarrier
\subsection{Regional effects and sensitivity to block length}
\label{appendix:hypothesis_diagnostics}
Table~\ref{tab:regional_inference_full} reports folio-level effects, eligible label counts and sensitivity to block length for all six settings.
\input{useful_data/auto_regional_inference_full.tex}

\FloatBarrier
\needspace{.6\textheight}
\subsection{Rule-probability (Zipf) distribution}
\label{appendix:supp_zipf}

\begingroup
\captionsetup{font=scriptsize,skip=3pt}
\setlength{\intextsep}{5pt}
\leavevmode\par\nobreak
\noindent\begin{minipage}{\linewidth}
\centering
\captionsetup{type=figure}
\includegraphics[width=.89\linewidth]{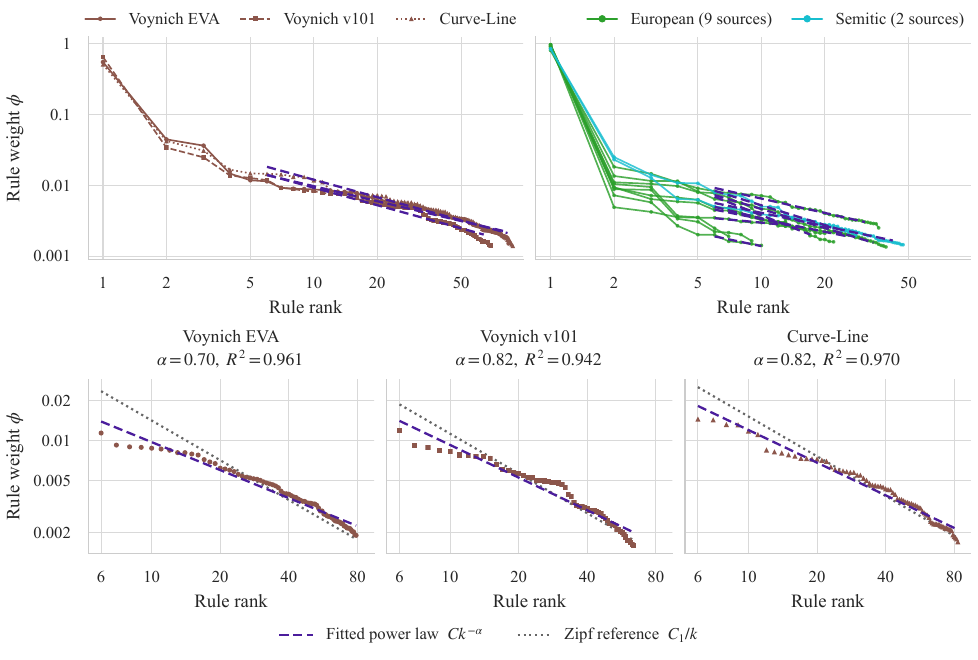}
\caption{BO=2 rule weights by rank $k$ on logarithmic axes. The upper panels show all ranks for the three Voynich representations (left) and eleven natural-language sources (right). Dashed lines show separate least-squares fits of $C k^{-\alpha}$ in log space over the ranks in Table~\ref{tab:zipf_analysis}. English2 and Old French have fewer than ten rules and are shown without fits. The lower panels enlarge the fitted ranges. Dotted lines show the classical Zipf relation $C_1/k$, with $C_1$ fitted in log space over the same ranks.}
\label{fig:zipf_rules}
\end{minipage}\par
\input{useful_data/auto_zipf_analysis_table.tex}
\endgroup

\section{Prior specifications and regularization}
\label{sec:prior-specs}

This section provides detailed specifications for the reference distributions and regularization parameters discussed in Section~\ref{sec:model}. These distributions motivate the implemented pseudo-count smoothers; the candidate-conditioned score does not establish a Bayesian posterior over historical copying events.

\subsection{Channel pseudo-counts}
The reference $\mathrm{Beta}(a,b)$ family motivates the smoothed channel update
\[
 \pi\leftarrow\frac{a+n_{\mathrm{copy}}}{a+b+T},\qquad a=b=1.
\]
The Beta distribution has probability density proportional to $\pi^{a-1}(1-\pi)^{b-1} $, yielding a uniform distribution over $[0,1]$ when $a = b = 1$.
This is the posterior-mean formula for an ordinary complete-data Bernoulli mixture. Here $n_{\mathrm{copy}}$ is fractional explanation support from a target-conditioned score, so the formula is used as a smoother, not as a literal Bayesian posterior claim. One pseudo-count per channel gives negligible shrinkage at corpus scale; the uniform reference distribution has no preferred mode.

\subsection{Dirichlet-reference smoothing of rule weights}

For $R$ rules, the weight vector $\phi = (\phi_1, \ldots, \phi_R)$ is smoothed using Dirichlet-reference pseudo-counts whose total concentration $\alpha = 0.5$ is distributed across rules by the complexity weights $w_r$ of Eq.~\eqref{eq:phi_update}, giving per-rule concentrations $\alpha_r = \alpha\, w_r$ (so $\sum_r \alpha_r = \alpha$). The reference density is proportional to $\prod_r \phi_r^{\alpha_r - 1}$.

\paragraph{Point estimate: posterior-mean form}
The M-step uses the posterior-mean form $\phi_r\propto n_r+\alpha_r$ (Eq.~\eqref{eq:phi_update}), with expected supports $n_r=\sum_t\sum_j\gamma_t(j,r)$, rather than a posterior mode. The update \emph{adds} the pseudo-mass $\alpha_r$ to every rule and therefore smooths rather than sparsifies. Consequently the smoother does not by itself thin the rule set; the effective sparsity of the reported inventory is produced by expected-support pruning and the active-rule weight threshold (Appendix~\ref{sec:algo}).

\paragraph{Role of the concentration}
With the total pseudo-mass fixed at $\alpha = 0.5$, the complexity weights $w_r$ bias this small amount toward short edits. A larger total concentration would smooth more strongly toward the complexity-weighted reference, and $\alpha \to 0$ recovers the normalized expected-count update.

\subsection{Complexity-weighted smoothing and minimum description length}

The rule-weight M-step has the complexity-weighted Dirichlet posterior-mean form of Eq.~\eqref{eq:phi_update},
\[
  \phi_r \propto n_r + \alpha\, w_r,\qquad w_r = \frac{\exp(-\lambda L_r)}{\sum_{r'}\exp(-\lambda L_{r'})},
\]
where $n_r$ is the expected count of rule $r$, $L_r = |\text{del\_str}_r| + |\text{ins\_str}_r|$ is its total edit length (sum of deleted and inserted substring lengths), $\alpha=0.5$ is the total reference pseudo-mass, and the exact-copy rule takes unnormalized unit weight ($\exp(-\lambda L_{\texttt{copy\_full}})=1$).

\paragraph{Interpretation}
The complexity term $\exp(-\lambda L_r)$ is motivated by a Minimum Description Length (MDL) preference \citep{Rissanen1978,Grunwald2007MDL} for short edits, but it enters \emph{only} through the normalized pseudo-mass weights $w_r$; it is not a multiplier on the data counts $n_r$. Its practical effect is to bias the allocation of the small pseudo-mass $\alpha = 0.5$ toward shorter rules (for example, a length-5 edit receives pseudo-mass weight $\propto \exp(-5\lambda)$, roughly $0.29$ of a length-0 rule's at $\lambda = 0.25$), which matters mainly for rules with little data support. For well-supported rules ($n_r \gg \alpha$) this smoothing barely perturbs $\phi_r$. This is not an implemented MDL objective.

\paragraph{Effect of the complexity coefficient}
With $\lambda = 0$ the pseudo-mass is spread uniformly across rules; with $\lambda > 0$ it concentrates on short edits. The coefficient is \emph{held fixed} throughout EM (it is not annealed): we use a base $\lambda$ for configuration and initialization and adopt source-specific $\lambda\in\{0.25,1.0,3.0\}$ from the sensitivity analysis (Section~\ref{sec:parameter_sensitivity}). The effective sparsity of the reported inventory comes from expected-support pruning and the reporting threshold, not from this coefficient or from the reference Dirichlet smoothing.

\subsection{Staged emission scaling and pruning}
The two stages use $\varepsilon=10^{-2}$ and $5\cdot10^{-4}$ with fixed $\lambda$. Every mined pair satisfies its rule exactly, so the change rescales copy scores relative to the background and does not introduce near-matches or a free-energy objective. Adaptive expected-support pruning and the active-rule weight threshold are applied after the intermediate stage; after the final stage, $c_{\min}=0$ and the active-rule weight threshold determines retention. The intermediate threshold is $\max(5,\min(\lfloor0.001T\rfloor,\lfloor1.25\bar{s}\rfloor))$, with $\bar{s}$ the average mined occurrence count per rule.

\section{Candidate mining and EM}
\label{sec:algo}

This appendix summarizes the main algorithmic components of the mining and EM pipeline, organized by candidate discovery and EM-style model fitting. The latter contains both fitting stages of Figure~\ref{fig:fitting_stages}.

\subsection{Single-block signature detection and candidate mining}

Single-block signature detection uses longest common prefix/suffix (LCP/LCS) computations to isolate the edited region between two tokens and classify the operation.
Identical strings receive the exact-copy rule \texttt{copy\_full}. For distinct strings $\text{src}$ and $\text{tgt}$:
\begin{enumerate}
    \item Compute LCP: the maximal prefix shared by both strings.
    \item Compute LCS: the maximal suffix of the non-overlapping parts after removing LCP.
    \item Extract middle segments: $\text{src\_mid} $ and $\text{tgt\_mid} $ are the portions between LCP and LCS.
    \item Classify: if $\text{src\_mid} $ is empty, the operation is \textit{insertion}; if $\text{tgt\_mid} $ is empty, it is \textit{deletion}; otherwise, \textit{substitution}.
    \item Classify an edit as initial if the shared prefix is empty. Otherwise it is final if the shared suffix is empty and medial if both are nonempty.
\end{enumerate}

Candidate mining performs a sliding-window search over the token sequence.
For each target token $t$, we:
\begin{enumerate}
    \item Consider earlier positions $\max(0,t-W)\le j<t$, with $W=250$ tokens in this example. In segment-partitioned fits, restrict the search to the target's segment.
    \item Apply length filtering: keep only $j$ with $|\text{len}(x_j) - \text{len}(x_t)| \le \text{max\_edist} $ where $\text{max\_edist} = 3$ (the bound ED of Section~\ref{sec:edit_rules}, a one-block bound rather than Levenshtein distance).
    \item For distinct tokens require character bigram Jaccard overlap $\ge 0.15$. Exact copies bypass this filter.
    \item Invoke signature detection. Reject a pair if the longer of the deleted and inserted blocks exceeds $\mathrm{ED}=3$ characters or their combined length exceeds $\mathrm{BL}=6$. For edits, both tokens must have length at least two. With $L$ the longer token length, the combined edit length must also be at most $0.33L$ for $L\le4$ and $0.67L$ otherwise.
    \item Register discovered rules and their occurrences in a global registry.
\end{enumerate}
Main experiments use source-specific values for $W$ from the sensitivity analysis (Table~\ref{tab:parameter_sensitivity_best}); $\text{max\_edist}=3$ and $\text{BL}=6$ are fixed across corpora, and $W=250$ above is an illustrative default.

These filters reduce the number of source-target pairs scored. Section~\ref{sec:synthetic-validation} reports rule recovery for the complete procedure.

\subsection{EM-style re-estimation and regularization}

Given mined candidate sets $C[t]$ for each token position $t$ (with distinct source set $J[t]$), we perform EM-style responsibility and re-estimation steps:
\begin{itemize}
    \item \textbf{E-step}: Compute normalized explanation responsibilities
    \[
      \gamma_t(j,r)=\frac{\pi\phi_r\kappa_t(t-j)e(x_t;r,x_j)}{S_t}
    \]
    over candidates $(j,r)\in C[t]$ and the background option. We scored all candidates in $C[t]$ with the optional top-$B$ beam ($B=50$) disabled.
    \item \textbf{M-step}: Update parameters from sufficient statistics.
    \begin{itemize}
        \item Channel weight (pseudo-count smoothing):
        \[
          \pi \leftarrow \frac{a+\sum_t\sum_{(j,r)}\gamma_t(j,r)}{a+b+T};
        \]
        with reference values $a=b=1$ this is $(1+n_{\mathrm{copy}})/(2+T)$, which is $\approx n_{\mathrm{copy}}/T$ for large $T$ and is used as a pseudo-count smoother.
        \item Rule weights (complexity-weighted pseudo-count smoothing; Eq.~\eqref{eq:phi_update}):
        \[
          \phi_r \propto \sum_t\sum_j\gamma_t(j,r) + \alpha\, w_r,
          \qquad
          w_r = \frac{\exp(-\lambda L_r)}{\sum_{r'}\exp(-\lambda L_{r'})},
          \quad \alpha=0.5.
        \]
        \item Distance kernel (regularized maximization): for the exponential kernel,
        \[
          \eta_d \leftarrow \arg\max_{\eta} \Big[\sum_t\sum_{(j,r)}\gamma_t(j,r)\,\big(\eta\,g(t-j)-\log D_t(\eta)\big) - \tfrac12\big((\log\half-\log\half^{(0)})/\sigma\big)^2\Big],
        \]
        where $\eta$ is a trial decay rate, $\half=\log(2)/\eta$, $g(d)=-d$ and the normalizer $D_t(\eta) = \sum_{j'\in J[t]} \exp(\eta\,g(t-j'))$ runs over the candidate sources; the final term is the log-normal-shaped half-life regularizer. The maximization is a 1-D bounded optimization (via \texttt{scipy.optimize.\allowbreak{}minimize\_scalar}, bounds from the half-life box constraint).
        \item Background: re-estimate character $n$-gram probabilities (order BO) from tokens weighted by $\gamma_t(\emptyset)$ using additive smoothing with $\alpha_{\mathrm{bg}}=0.25$.
    \end{itemize}
\end{itemize}

The two stages rescale exact-compatible copy scores with $\varepsilon=10^{-2}$ and $5\cdot10^{-4}$ while holding $\lambda$ fixed. The coarse stage is followed by adaptive support pruning and the active-rule weight threshold; the final stage uses $c_{\min}=0$ plus the active-rule weight threshold. This is the same procedure described in Section~\ref{sec:model}, without an entropy-annealing interpretation.

Each stage runs up to $25$ EM iterations (\texttt{MAX\_EM\_ITERS}$=25$) with a corpus-size-independent convergence criterion: the absolute change in log score per token must be below $10^{-4}$.

\section{Preprocessing}
\label{sec:preprocessing-details}

We preprocess each source deterministically to obtain a cleaned token sequence. We remove markup and empty tokens and apply source-specific rules for case and punctuation. In v101, upper- and lower-case symbols remain distinct. Corpus-specific details are listed below.

\paragraph{Voynich EVA}
Source: ZL release 3a in IVTFF 2.0 with EVA encoding. Preprocessing extracts tokens from structured format, preserving EVA characters (e.g., \texttt{ch} and \texttt{sh} remain two characters each, not atomic units).
\emph{Alternative readings}: The IVTFF format encodes transcription uncertainties using brackets: \texttt{[a:b]} indicates the transcriber is uncertain whether the glyph is `a' [\vmsExample{96}{a}] or `b' [\vmsExample{182}{b}]. We select the \emph{first} alternative in every case (e.g., \texttt{[a:b]} $\to$ `a' [\vmsExample{96}{a}], \texttt{[:y]} $\to$ empty string, \texttt{[a|b]} $\to$ `a' [\vmsExample{96}{a}]). Special patterns \texttt{[@N;:x]} are removed entirely. Selecting the first reading makes preprocessing reproducible, but does not resolve transcription uncertainty.
Question marks (\texttt{?}) indicating uncertain characters are removed from the text before bracket resolution. We remove the following IVTFF metadata tags: page markers (\texttt{<f...>}), paragraph markers (\texttt{<\%>}), dollar markers (\texttt{<\$>}), header markers (\texttt{<@H=N>}), doodle annotations (\texttt{<!doodle:...>}), bar annotations (\texttt{<!bar over ...>}), correction markers (\texttt{<!corr>}), mark annotations (\texttt{<!mark above ...>}), fold/skip markers (\texttt{\{fold\}}, \texttt{\{skip\}}), and positional codes (\texttt{@N;}). Lines containing Currier language labels (\texttt{\$Q=}, \texttt{\$P=}) or starting with comment markers (\texttt{\#}) are filtered out. Alternative reading markers (\texttt{<->}, \texttt{<~>}) are replaced with spaces. Apostrophes are treated as word separators. Tokens are split on periods, commas, and whitespace, then normalized to lowercase. Empty tokens are filtered out. Final corpus: \tokensEVA{} tokens after filtering.

\paragraph{Voynich v101}
Source: GC/v101 release 2a in IVTFF 2.0. Unlike EVA, v101 tokens preserve case: upper- and lower-case symbols are distinct transcription characters in the fitted stream. The effective allowed alphabet is \texttt{!\#\$\%\&(*+123456789\textbackslash{}\^{}abcdefghijklmnopqrstuvwxyzABCDEFGHIJKLMNOPQRSTUVWXYZ|}; the observed corpus contains every listed character except \texttt{O}. Digits and symbols such as \texttt{!}, \texttt{+}, \texttt{(}, and \texttt{|} are glyph-code characters when retained within a token, whereas only periods, commas, and whitespace are token delimiters. The IVTFF metadata and alternative-reading handling otherwise follows EVA. The corpus audit records no invalid alphabet characters and 31,001 tokens containing a non-lowercase-alphabetic symbol. Final corpus: \tokensVone{} tokens.

\paragraph{Synthetic corpora (Gen10/50/90, IterLearn, Timm)}
Source: programmatic generators and simulators used by the validation procedure (Section~\ref{sec:synthetic-details}). The generated tokens are already clean (no punctuation, consistent casing). Preprocessing applies minimal normalization: lines starting with comment markers (\texttt{\#}) are filtered out, text is split on whitespace, tokens are normalized to lowercase, and empty tokens are removed. No length-based filtering is applied (all non-empty tokens are retained). Each synthetic corpus is generated to approximately 40K tokens for comparability with Voynich EVA.

\paragraph{English}
Source: World English Bible plain text in tab-separated format (columns: ``Book Chapter:Verse'', ``Text''). Preprocessing extracts only the text column and discards verse reference metadata in the first column. Apostrophes are removed (joining possessives and contractions without creating token boundaries). We decompose accented characters using Unicode Normalization Form D (NFD) and remove the diacritical marks. Ligatures are expanded (\texttt{æ} $\to$ \texttt{ae}, \texttt{œ} $\to$ \texttt{oe}, \texttt{ß} $\to$ \texttt{ss}). All punctuation marks are replaced with spaces. Text is tokenized on whitespace, normalized to lowercase, and pure numeric tokens are filtered out. Biblical proper nouns and archaic forms (``thee'', ``thou'') are retained as-is. Final corpus: \tokenCap{} tokens (sampled from larger source).

\paragraph{German}
Source: Luther Bible (1912 revision) plain text. Section headers (``Das Alte Testament'', ``Das Neue Testament'', book names, ``Kapitel N'') are skipped. Verse number markers (\texttt{\^{}1}, \texttt{\^{}2}, etc.) are removed. Decorative lines (underscores) are filtered out. Apostrophes are removed, Unicode normalization removes diacritics, ligatures are expanded, punctuation is replaced with spaces, and text is tokenized, lowercased, and filtered (empty and pure numeric tokens removed). Modern (1912-revision) German orthography is retained as-is. Final corpus: \tokenCap{} tokens.

\paragraph{Latin}
Source: Latin Vulgate (Clementine edition) in tab-separated format (columns: Book abbreviation, Chapter, Verse, Text). Preprocessing extracts only the text column from the last tab-separated field, discarding book abbreviations (e.g., ``Gn'' for Genesis), chapter numbers, and verse numbers. Apostrophes are removed, Unicode normalization removes diacritics, ligatures are expanded, punctuation is replaced with spaces, and text is tokenized, lowercased, and filtered (empty and pure numeric tokens removed). Source orthography is otherwise preserved as-is. Final corpus: \tokenCap{} tokens.

\paragraph{Italian}
Source: Martini Bible (1828 London Bagster \& Thom edition) plain text. Preprocessing attempts the same generic Bible-style line cleaning used for English (apostrophe removal, NFD Unicode normalization with diacritic stripping, ligature expansion, punctuation replaced with spaces). If this yields no usable tokens, the pipeline falls back to a generic OCR-tolerant free-text normalizer that additionally strips bracketed annotations and web/OCR boilerplate lines before lowercasing and whitespace tokenization. An additional ASCII-only cleanup pass removes any residual non-Latin-alphabetic characters and filters degenerate tokens (single non-vowel characters, tokens with runs of $\geq 5$ repeated characters, tokens longer than 40 characters). Final corpus: \tokenCap{} tokens.

\paragraph{English2}
Source: \textit{Leechbook, no.\ 1} \citep{NLMLeechbookNo1}, an OCR-derived medieval English medical/herbal text. Sanitization retains the span beginning ``\texttt{hic incipiunt nomia herbarum Anglicana}'', removes 64 lines consisting solely of the editorial marker \texttt{[in Latin]}, and removes three duplicate ten-line windows. The fallback OCR normalizer then removes all bracketed and angle-bracketed spans before lowercasing and ASCII-only token filtering. The marker-only removals are documented, but the broader bracket/angle-bracket stripping has not been audited semantically; if lexical text occurs inside such markup, it is removed. This is a preprocessing limitation. The exact historical OCR derivative is no longer available upstream; the bundled file defines the reproducible input. Final corpus: \tokenCap{} tokens.

\paragraph{German2}
Source: Jelinek's \textit{Mittelhochdeutsches W{\"o}rterbuch} (1911) \citep{Jelinek1911MHDWorterbuch}, a Middle High German dictionary distributed as OCR-derived plain text. As with English2 and Italian, the generic Bible-style parser is attempted first and the OCR-tolerant free-text normalizer (bracket/markup stripping, NFD diacritic removal, ligature expansion, lowercasing, whitespace tokenization) is used as the fallback path, with the shared ASCII-only degenerate-token filtering applied afterward. This dictionary OCR source is included in the corpus comparisons and distinguished from continuous prose.

\paragraph{Latin2}
Source: Pliny, \textit{Naturalis Historia}, Liber XVI \citep{PlinyNH16Wikisource} plain text, the same plaintext underlying the Naibbe ciphertext control. A dedicated prose tokenizer removes lines containing only Roman numerals or line-number markers, then applies the shared Bible-style cleaning: apostrophe removal, NFD diacritic stripping, ligature expansion, punctuation replacement with spaces, lowercasing, and numeric-token filtering. It is used in full (\tokensLatinTwo{} tokens, below the \tokenCap{}-token cap).

\paragraph{Italian2}
Source: Dante, \textit{Divina Commedia} \citep{DanteDivinaCommediaWikisource} plain text. Preprocessing follows the same path as Italian and English2: the generic Bible-style parser is attempted first, with the OCR-tolerant free-text normalizer (bracket stripping, NFD diacritic removal, ligature expansion, lowercasing, whitespace tokenization) and the shared ASCII-only degenerate-token filtering as the fallback. Final corpus: \tokenCap{} tokens.

\paragraph{Old French}
Source: Froissart's \textit{Chroniques} (Book~I, first part) \citep{GutenbergFrench44453} plain text from the Project Gutenberg ebook, including its license header and boilerplate. A dedicated chronicle tokenizer first trims the text to the region between the Gutenberg ``\texttt{*** START OF}''/``\texttt{*** END OF}'' markers and drops all-caps section-heading lines and pure Roman-numeral lines. It then lowercases and applies NFD Unicode normalization to strip diacritics (retaining \oe{}/\ae{} ligature expansion) before replacing all remaining non-letter characters (including apostrophes) with spaces and tokenizing on whitespace. As in the other Latin-script natural-language baselines, only Unicode diacritics are explicitly normalized away; apostrophes are not given special elision handling, so an elided Old French form such as ``qu'il'' surfaces as two whitespace-delimited tokens rather than one. Final corpus: \tokenCap{} tokens.

\paragraph{Arabic}
Source: a bundled Quranic Arabic comparator of unverified edition and upstream provenance; the retained text does not match the Tanzil Quran edition \citep{TanzilQuran}, whose licence therefore does not establish permission for it. It skips generic boilerplate sanitization. A dedicated tokenizer removes tashkeel and related Qur'anic annotation marks under explicit Unicode ranges, normalizes common letter-shape variants, and splits on whitespace; case is not applicable. The repository does not authenticate this input as Tanzil or any other named edition. Final corpus: \tokenCap{} tokens.

\paragraph{Hebrew}
Source: Open Scriptures Hebrew Bible, Westminster Leningrad Codex base text \citep{OSHB}. Like Arabic, this source skips generic boilerplate sanitization and uses a dedicated tokenizer: cantillation marks (te`amim) and vowel points (niqqud) are removed under explicit Unicode code-point ranges. The maqaf (Hebrew hyphen) is used as a token boundary, and the source's morpheme-boundary slash markers (e.g., \hebrewtext{ה/מים}) are deleted with the surrounding morpheme parts rejoined into a single token rather than left as extra token boundaries. Final corpus: \tokenCap{} tokens.

\paragraph{Naibbe}
Source: Naibbe cipher ciphertext \citep{Greshko2025NaibbeCipher} taken directly from the reference implementation output. Ciphertext preprocessing only skips comment lines, splits on whitespace, and lowercases tokens. It does not strip diacritics, normalize punctuation, or apply other natural-language-specific cleaning. Final corpus: \tokensNaibbe{} tokens, used in full.

\paragraph{Curve-Line}
Our auxiliary CL representation is a whitespace-tokenized stroke-code diagnostic approximately reconstructable from EVA. A deterministic longest-first EVA-to-stroke mapping supports reconstruction and alignment, but the retained corpus has documented mismatches; the full recoding specification and residual accounting are given in Appendix~\ref{appendix:curve_line_transcription}.

The companion provenance records identify the available source and cleaned artifacts. Preprocessing is deterministic for fixed input bytes and a fixed code version; the historical runs did not serialize every preprocessing identity.

\section{Curve-Line transcription construction}
\label{appendix:curve_line_transcription}

The mapping table shows how stroke primitives combine into schematic glyphs. The examples illustrate the encoding and do not reproduce individual handwritten forms. Mining uses the textual stroke codes throughout.

We use CL, a stroke representation derived from EVA, to test how the copy-transform profile depends on the encoding. CL can preserve artifacts of the EVA transcription.
It starts from the general Curve-Line idea that Voynich glyphs can be decomposed into recurring stroke primitives and stroke combinations \citep{Cham2014CurveLineSystem}, but the representation used here is author-augmented for computational analysis.
In particular, the code inventory is not limited to the published two-base-shape and modifier description: it also marks horizontal-line components and records positional/trajectory information, including where a stroke begins within the glyph and the direction or endpoint toward which it proceeds.
Thus a token in the CL corpus is a sequence of stroke-code units that preserves sub-glyph distinctions visible in the manuscript but collapses away the EVA/v101 alphabet labels.

\paragraph{Stroke-code grammar}
Each stroke-code unit is built from a base shape and optional stroke markers:
\begin{itemize}
  \item \emph{Base shapes}: \texttt{e} (a solid curve) and \texttt{i} (a solid line). Glyphs that already read as unitary shapes (\texttt{d}, \texttt{f}, \texttt{j}, \texttt{k}, \texttt{o}, \texttt{p}, \texttt{q}, \texttt{t}, \texttt{v}, \texttt{x}, \texttt{z}) are carried over as their own solid symbols.
  \item \emph{Horizontal component}: \texttt{\textasciicircum{}} marks a horizontal stroke placed over or across the base shape.
  \item \emph{Start position}: \texttt{'} marks a stroke beginning at the top of the base shape; \texttt{,} marks one beginning at the bottom.
  \item \emph{Trajectory}: \texttt{/} marks a stroke travelling upward from its start point; \texttt{\textbackslash{}} marks one travelling downward.
\end{itemize}
For example, \texttt{u}$\to$\texttt{ei,/} reads as a curve plus a line whose stroke starts at the bottom and travels up; \texttt{m}$\to$\texttt{i'/\textbackslash{}} is a line with a top-start up-and-down stroke; and \texttt{h}$\to$\texttt{\textasciicircum{}e} is a horizontal stroke over a curve base.

\paragraph{EVA-to-stroke mapping}
The reconstruction mapping is applied deterministically to the lowercase EVA token stream (EVA multigraphs are \emph{not} pre-collapsed; the mapping resolves them directly). Each EVA token is scanned left to right, matching the longest EVA key first, with the benched and gallows multigraphs (\texttt{cth}, \texttt{ckh}, \texttt{cph}, \texttt{cfh}) tried before the digraphs (\texttt{ch}, \texttt{sh}, \texttt{ee}) and those before single glyphs, and emitting the corresponding stroke-code fragment and advancing by the matched length. Table~\ref{tab:curve_line_mapping} gives the deterministic EVA-to-CL mapping; it is not asserted to be invertible. As a token-level illustration, EVA \vmsExample{183}{chol} maps as \texttt{ch}$\to$\texttt{e\textasciicircum{}\textasciicircum{}e}, \texttt{o}$\to$\texttt{o}, \texttt{l}$\to$\texttt{i'\textbackslash{}}, giving \texttt{e\textasciicircum{}\textasciicircum{}eoi'\textbackslash{}}.

\begingroup
\scriptsize
\captionsetup{font=scriptsize}
\setlength{\tabcolsep}{4pt}
\setlength{\LTcapwidth}{\linewidth}
\begin{longtable}{llll>{\raggedright\arraybackslash}p{0.25\linewidth}}
\caption{Deterministic EVA-to-Curve-Line stroke-code mapping, applied longest-match-first (32 EVA keys; the ten unchanged solid glyphs are grouped in a single row). Base shapes are \texttt{e} (curve) and \texttt{i} (line); \texttt{\textasciicircum{}} is a horizontal component, \texttt{'}/\texttt{,} a top/bottom start, and \texttt{/}/\texttt{\textbackslash{}} an up/down trajectory. The Glyph column shows the EVA form. The Elements column shows the separate strokes, their composition in colour and black, and the corresponding EVA glyph. The \texttt{+} signs give the order of composition, \texttt{=} introduces the composed glyph, and $\approx$ marks the EVA form it approximates. Colours identify the stroke classes in the legend below. Grey marks a solid glyph carried over unchanged.}
\label{tab:curve_line_mapping}
\\
\toprule
EVA & Glyph & Curve-Line & Elements (primitives = composed glyph $\approx$ EVA) & Reading \\
\midrule
\endfirsthead
\multicolumn{5}{c}{\tablename~\thetable\ (continued)}\\
\toprule
EVA & Glyph & Curve-Line & Elements (primitives = composed glyph $\approx$ EVA) & Reading \\
\midrule
\endhead
\bottomrule
\endfoot
\endlastfoot
\multicolumn{5}{l}{\textit{Base shapes and solids}} \\*
\texttt{e} & \vmsExample{77}{e} & \texttt{e} & \raisebox{-0.264\height}{\includegraphics{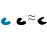}} & solid curve (base) \\
\texttt{i} & \vmsExample{95}{i} & \texttt{i} & \raisebox{-0.264\height}{\includegraphics{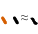}} & solid line (base) \\
\texttt{o} & \vmsExample{82}{o} & \texttt{o} & \raisebox{-0.264\height}{\includegraphics{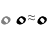}} & solid symbol \\
\texttt{d\,f\,j\,k\,p\,q\,t\,v\,x\,z} & \vmsExample{110}{d}\,\vmsExample{108}{f}\,\vmsExample{184}{j}\,\vmsExample{84}{k}\,\vmsExample{107}{p}\,\vmsExample{109}{q}\,\vmsExample{85}{t}\,\vmsExample{185}{v}\,\vmsExample{186}{x}\,\vmsExample{187}{z} & (unchanged) & (carried over, grey) & solid symbols carried over directly \\
\addlinespace
\multicolumn{5}{l}{\textit{Curve-based glyphs}} \\*
\texttt{c} & \vmsExample{128}{c} & \texttt{e\textasciicircum{}} & \raisebox{-0.264\height}{\includegraphics{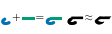}} & curve with horizontal component \\
\texttt{b} & \vmsExample{182}{b} & \texttt{e,/} & \raisebox{-0.264\height}{\includegraphics{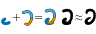}} & curve; bottom-start upward stroke \\
\texttt{s} & \vmsExample{115}{s} & \texttt{e'/} & \raisebox{-0.264\height}{\includegraphics{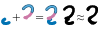}} & curve; top-start upward stroke \\
\texttt{y} & \vmsExample{88}{y} & \texttt{e'\textbackslash{}} & \raisebox{-0.264\height}{\includegraphics{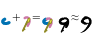}} & curve; top-start downward stroke \\
\texttt{g} & \vmsExample{188}{g} & \texttt{e'/\textbackslash{}} & \raisebox{-0.264\height}{\includegraphics{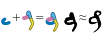}} & curve; top-start up-and-down stroke \\
\texttt{ee} & \vmsExample{113}{ee} & \texttt{ee} & \raisebox{-0.264\height}{\includegraphics{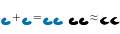}} & two curves \\
\addlinespace
\multicolumn{5}{l}{\textit{Line-based glyphs}} \\*
\texttt{r} & \vmsExample{98}{r} & \texttt{i'/} & \raisebox{-0.264\height}{\includegraphics{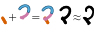}} & line; top-start upward stroke \\
\texttt{l} & \vmsExample{99}{l} & \texttt{i'\textbackslash{}} & \raisebox{-0.264\height}{\includegraphics{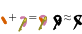}} & line; top-start downward stroke \\
\texttt{n} & \vmsExample{97}{n} & \texttt{i,/} & \raisebox{-0.264\height}{\includegraphics{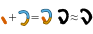}} & line; bottom-start upward stroke \\
\texttt{m} & \vmsExample{100}{m} & \texttt{i'/\textbackslash{}} & \raisebox{-0.264\height}{\includegraphics{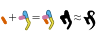}} & line; top-start up-and-down stroke \\
\addlinespace
\multicolumn{5}{l}{\textit{Combined bases}} \\*
\texttt{a} & \vmsExample{96}{a} & \texttt{ei} & \raisebox{-0.264\height}{\includegraphics{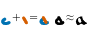}} & curve plus line \\
\texttt{u} & \vmsExample{189}{u} & \texttt{ei,/} & \raisebox{-0.264\height}{\includegraphics{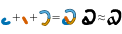}} & curve plus line; bottom-start upward stroke \\
\addlinespace
\multicolumn{5}{l}{\textit{Horizontal, benched, and gallows forms}} \\*
\texttt{h} & \vmsExample{123}{h} & \texttt{\textasciicircum{}e} & \raisebox{-0.264\height}{\includegraphics{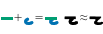}} & horizontal stroke over a curve \\
\texttt{ch} & \vmsExample{104}{ch} & \texttt{e\textasciicircum{}\textasciicircum{}e} & \raisebox{-0.264\height}{\includegraphics{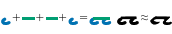}} & benched form: two curves with horizontal strokes \\
\texttt{sh} & \vmsExample{106}{sh} & \texttt{e'/\textasciicircum{}e} & \raisebox{-0.264\height}{\includegraphics{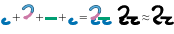}} & \texttt{s}-form plus horizontal-curve \\
\texttt{cth} & \vmsExample{127}{cth} & \texttt{e\textasciicircum{}t\textasciicircum{}e} & \raisebox{-0.264\height}{\includegraphics{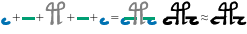}} & benched gallows \texttt{t} between curves \\
\texttt{ckh} & \vmsExample{125}{ckh} & \texttt{e\textasciicircum{}k\textasciicircum{}e} & \raisebox{-0.264\height}{\includegraphics{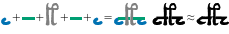}} & benched gallows \texttt{k} between curves \\
\texttt{cph} & \vmsExample{179}{cph} & \texttt{e\textasciicircum{}p\textasciicircum{}e} & \raisebox{-0.264\height}{\includegraphics{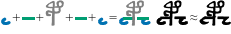}} & benched gallows \texttt{p} between curves \\
\texttt{cfh} & \vmsExample{180}{cfh} & \texttt{e\textasciicircum{}f\textasciicircum{}e} & \raisebox{-0.264\height}{\includegraphics{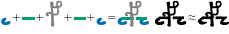}} & benched gallows \texttt{f} between curves \\
\bottomrule
\addlinespace
\multicolumn{5}{@{}l}{\footnotesize Element colours: \raisebox{-0.264\height}{\includegraphics{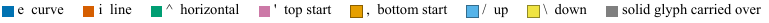}}}\\
\end{longtable}
\endgroup

\paragraph{Relation to the published system and provenance}
This inventory extends the two-base-shape and modifier description of \citet{Cham2014CurveLineSystem} by additionally marking horizontal components and stroke start/trajectory, so it draws finer sub-glyph distinctions than the original descriptive proposal. Our CL version analyzed here contains $\tokensCurveLine$ tokens. Greedy longest-first transliteration followed by monotone sequence alignment yields 38,450 exact transliteration matches (98.2245\% of 39,145 CL tokens), 671 nonexact pairwise alignments, 19 nonexact proportional alignments, and five CL tokens inserted between EVA tokens. These discrepancies reflect segmentation, filtering, and retained-reading/alignment differences; expanding stroke codes within a token does not change its token count.

We apply the same candidate mining, EM fitting and surrogate comparisons to CL as to the other corpora. Its single-segment fit has no parameter bootstrap. We assess consistency across transcriptions using the unrestricted EVA and v101 fits.

\section{Synthetic text generation}
\label{sec:synthetic-details}

This section provides an algorithmic specification for the ComplexSyntheticGenerator and IteratedLearningSimulator used to generate the synthetic corpora (\Gen{10}, \Gen{50}, \Gen{90}, IteratedLearning), enabling reproduction of the positive-control settings used in this study.

\subsection{Complex synthetic generator algorithm}

The ComplexSyntheticGenerator implements a controlled multi-rule copy-transform process with the following parameters:

\begin{itemize}
    \item Transform probabilities: $\pi_{\mathrm{gen}} \in \{0.10, 0.50, 0.90\}$ (defining \Gen{10}, \Gen{50}, \Gen{90})
    \item Rule inventory: $20$ transformation rules sampled across substitutions, insertions, and deletions
    \item Distance kernel: exponential decay with half-life $\half^{\mathrm{gen}} = 15$ tokens
    \item Background: uniform sampling from a fixed, programmatically generated vocabulary
    \item Vocabulary: base vocabulary generated programmatically with consonant-vowel alternation patterns
    \item Random seed: 42 (for reproducibility)
\end{itemize}

The generator samples a token uniformly from its fixed generated vocabulary with probability $1-\pi_{\mathrm{gen}}$, or applies an embedded rule to a kernel-selected source with probability $\pi_{\mathrm{gen}}$.

\subsection{Iterated-learning structural probe}
The retained IterLearn corpus comes from a frequency-based transmission simulator: each generation learns a frequency-weighted vocabulary from all preceding-generation tokens, samples from it, and applies eight preset transformation biases with increasing strength. Ten generations of approximately 4,000 tokens, with seed 42, produce the retained stream. This is a structural positive control for repeated transmission with imposed editing biases.

Classical Bayesian iterated-learning models can use a transmission bottleneck and posterior sampling \citep{Kirby2001,GriffithsKalish2007,KirbyCornishSmith2008}. The retained simulator implements neither that bottleneck nor Gibbs sampling over hypotheses; its biases are specified in advance. It therefore tests detection of a constructed transformation process, not the emergence of grammar or compositionality from an unbiased learner.

\paragraph{Timm Generator (SelfCitationTextgenerator)}
The Timm generator \citep{TimmSelfCitationTextgenerator} implements the self-citation text generation algorithm described in \citet{Timm2014} and \citet{TimmSchinner2020}; these explicit copy-and-modify mechanisms predate the present inference model. The retained text records its effective settings in its header: pseudo-random seed 19; 4,444 requested lines; configured minimum and maximum \emph{line lengths} 15 and 55; page source chooser; \texttt{curveline} follow mode with error rate 0; \texttt{slim} morphology; suggestion probability 40; combine/split, add/remove, replace, and reuse-last probabilities 30, 20, 50, and 10. After comment-line removal and whitespace tokenization, the corpus contains 40,128 tokens and is used in full. The local output differs from the upstream sample because it requests 4,444 rather than 1,200 lines; the bundled input and its header are the available reproduction record. It is a procedural positive control in which copy-and-transform operations are explicitly implemented; it does not calibrate fitted channel weights.

\section{Folio-aware context mapping}
\label{sec:folio-context-mapping}

We use IVTFF page identifiers as folio labels throughout the EVA, v101 and CL analyses. These include 42 separately identified panels and the composite \texttt{fRos} label. Each starts a new unit for aggregation and, where segment restrictions apply, a new segment. A folio label therefore need not correspond to a single physical folio side.

\begin{enumerate}
    \item \textbf{Uses EVA for metadata}: Folio-level annotations (Currier language, topical section, scribal hand) are parsed directly from the EVA IVTFF source file. The mapper extracts the folio header tags (e.g., \texttt{\$L=A/B}, \texttt{\$H=1/2/\dots}) and reads the descriptive comment block immediately following each folio header. When present, explicit comment statements (e.g., ``Currier's language B, hand 2'') override header defaults.
    \item \textbf{Maps tokens via folio labels}: For each transcription, we reprocess the corresponding IVTFF source file with the same line-level preprocessing used to build the corpus. We count tokens per line and assign the corresponding IVTFF label to each token. For minor token-count mismatches, we use boundary-preserving proportional alignment to keep folio changes in the correct order.
    \item \textbf{Transfers metadata to v101 and CL}: Once v101 tokens have folio labels, we look up their Currier/topic/hand values in the EVA folio-to-context map. CL tokens inherit EVA folio spans through the monotone EVA-to-stroke alignment used in the CL plots. Matching labels therefore have identical metadata across all three Voynichese representations, even when tokenization differs.
\end{enumerate}

The procedure aims to preserve folio order and assign identical Currier, topic, and hand metadata to matching folio labels. Region lengths may differ because segmentation, filtering, retained readings, and alignment differ between representations. Proportional adjustment and approximate CL alignment can still leave boundary errors. Matching metadata does not prove exact token-level alignment.

Differences in token counts affect stratified analyses in three ways:

\begin{itemize}
    \item \textbf{Rule frequency by topic/Currier/hand}: When computing rule frequencies stratified by context (e.g., ``how often does rule $r$ occur in herbal sections?''), the mapper assigns the same folio to the same topic in EVA, v101, and CL, even though the absolute token counts differ.
    \item \textbf{Local explanation responsibility correlation}: When comparing smoothed transform-channel responsibility mass among EVA, v101, and CL (e.g., in correlation analyses), we use the folio-based mapping to compare corresponding folios while accounting for different tokenization and alignment. This is separate from comparing fitted $\pitrain$ or source-level held-out $\pi^h$ components.
    \item \textbf{Visual plots}: In channel-responsibility plots and rule frequency plots, region boundaries may appear at different token indices, reflecting transliteration differences and possible residual alignment error.
\end{itemize}

The unrestricted source-level scores do not use these folio boundaries to restrict the candidate search.

\section{Parameter sensitivity analysis grids}
\label{sec:sensitivity_appendix}

The parameter sensitivity analysis (Section~\ref{sec:parameter_sensitivity}) explored \sensNumConfigs{} configurations per source (three window sizes $\times$ three complexity coefficients $\times$ two background orders) across the \sensNumSources{} sources. Table~\ref{tab:sensitivity_full} reports the selected configuration and its held-out exact/edit/total transform mass for every source at BO=2 and BO=3; Table~\ref{tab:sensitivity_grid_full} then gives the complete grid (18 configurations per source), with the selected row shown in bold.
\begingroup
\captionsetup{font=scriptsize}
\setlength{\intextsep}{4pt}
\renewcommand{\arraystretch}{1.94}
\input{useful_data/auto_sensitivity_full.tex}
\endgroup
\begingroup
\captionsetup{font=scriptsize}
\renewcommand{\arraystretch}{1.16}
\input{useful_data/auto_sensitivity_grid_tables.tex}
\endgroup

Key observations from the full sensitivity analysis:
\begin{itemize}
    \item The grid selects bounded source-specific mining configurations; final claims rest on the capped-source BO=2 and BO=3 rows (Section~\ref{sec:parameter_sensitivity}).
    \item Natural-language BO=2 rows must be interpreted through exact/edit decomposition: some retain high total transform mass through exact repeats, so edited-copy mass is the more informative comparator for copy-transform structure.
    \item Synthetic controls test sensitivity to embedded rule strength: edited-copy mass increases with that strength, without calibrating event rates.
    \item The Voynich EVA, v101, and CL selected rows retain large edited-copy mass ($\pieditheld\approx 0.28$, $0.18$, and $0.33$ respectively) across all three $\lambda$ values at fixed $W$, so their exact/edit transform decomposition is essentially insensitive to the complexity coefficient within the grid.
    \item Natural-language rows instead carry their transform mass overwhelmingly in the exact-copy component across the whole grid (e.g.\ English $\piexactheld\approx 0.78$ vs.\ $\pieditheld\approx 0.01$, Old French $\piexactheld\approx 0.57$ vs.\ $\pieditheld\approx 0.01$ at $W=400$), so their edited-copy mass stays small regardless of $W$ and $\lambda$.
\end{itemize}

\section{Held-out comparisons by source}
\label{sec:full_null_sweep}

Table~\ref{tab:full_canonical_source_table} reports the 120 main comparisons across 20 sources, two background orders and three surrogates. Each observed fit is shared across the IID token shuffle, block shuffle and first-order token-Markov comparisons. The table gives held-out exact, edited and total transform mass, the fitted gate, background mass, held-out gain and exceedance counts out of 199 draws. The main EVA and v101 fits use unrestricted windows. Section~\ref{sec:permutation_results} reports the 12 additional comparisons with segment-restricted searches in EVA and v101.
\begingroup
\captionsetup{font=footnotesize}
\renewcommand{\arraystretch}{1.5}
\input{useful_data/auto_full_canonical_source_table.tex}
\endgroup

The unrestricted EVA and v101 rows have high held-out transform mass at BO=2 and BO=3, substantial edited-match responsibility and zero exceedances for all three surrogates. Naibbe also has substantial edited responsibility, with exceedances in every comparison. These counts do not directly test differences between corpora.

\needspace{.43\textheight}
\section{Rule-inventory tables (BO=2 and BO=3)}
\label{appendix:rule_inventory_diagnostics}

The index links each source to its complete fitted rule inventory at both background orders. In these inventories, Support counts mined source-target pairs for each rule, including multiple possible sources for a single target. It differs from the expected responsibility support $n_r$ in Section~\ref{sec:model}.
\begingroup
\renewcommand{\arraystretch}{1.5}
\input{useful_data/rule_inventory_index.tex}
\endgroup

Section~\ref{appendix:bo23_inventory_comparison} compares these inventories before the full rule tables.

This appendix gives the long-form rule material supporting the comparison with Stolfi-style positional descriptions and Timm-style copy-transform mechanisms: the Stolfi-style positional grids and the Timm rule-match table, the complete per-source active rule inventories at BO=2 (the primary background order for rule interpretation), the BO=3 robustness inventories, and the CL inventories.
Appendices~\ref{appendix:canonical_bo2_timm_comparison} and~\ref{appendix:canonical_bo3_comparisons} give the Timm comparison at both orders; BO=3 positional grids and literal-rule matching appear in Tables~\ref{tab:canonical_bo3_stolfi_grid_voynicheva}, \ref{tab:canonical_bo3_stolfi_grid_voynich101}, and~\ref{tab:canonical_bo3_timm_eva_rule_match}.
The structural continuity across the Voynich tables is that exact copying carries the largest single component, while fitted edited rule weight is concentrated in compact families of positional insertions, deletions, and substitutions: for EVA, medial \vmsExample{77}{e}, boundary \vmsExample{82}{o}/\vmsExample{109}{q}/\vmsExample{88}{y}-type operations, and reversible gallows substitutions; for v101, the same pattern expressed in the v101 alphabet through the medial \vmsExample{78}{c} pair, boundary \vmsExample{118}{4}/\vmsExample{83}{o}/\vmsExample{89}{9} operations, and suffix exchanges.

\subsection{Comparison of BO=2 and BO=3 rule inventories across sources}
\label{appendix:bo23_inventory_comparison}

\paragraph{Comparison basis}
We compare the retained BO=2 and BO=3 inventories for all 20 sources using the unrounded fitted weights underlying the tables below. These are descriptive comparisons of selected fits, without additional fitting or per-rule significance tests. Within each source, the sampled token stream, selection and evaluation splits, edit limits, seed, and reporting threshold match. However, 10 pairs also differ in selected window $W$, complexity coefficient $\lambda$, or both (Tables~\ref{tab:bo23_inventory_overlap} and~\ref{tab:parameter_sensitivity_best}). Their differences therefore cannot be attributed to background order alone. The ten pairs with unchanged settings provide a more direct, still descriptive, background-order comparison.

Let $A_b$ be the retained edited-rule set at background order $b$, excluding \texttt{copy\_full}, and let $n_b=|A_b|$ and $m=|A_2\cap A_3|$. Rules are matched by their complete literal identity: operation, position, and deleted/inserted strings within the same source representation. No equivalence between different transcription alphabets is assumed. \emph{Set overlap} and \emph{conditional edited-weight overlap} are
\[
\begin{gathered}
J=\frac{m}{|A_2\cup A_3|},\qquad
q_{b,r}=\frac{\phi_{b,r}}{\sum_{u\in A_b}\phi_{b,u}},\\
O=\sum_{r\in A_2\cup A_3}\min(q_{2,r},q_{3,r})
 =1-\frac12\sum_{r\in A_2\cup A_3}|q_{2,r}-q_{3,r}|,
\end{gathered}
\]
with absent rules assigned zero weight. Every reported source has a nonempty edited inventory. $J$ weights rule identities equally; $O$ gives greater influence to edits carrying more fitted weight and cannot be inflated by the shared exact-copy rule. Both range from zero to one. Table~\ref{tab:bo23_inventory_composition} separately reports the exact-copy weight and the position/operation marginals of $q$. The retained rule vector is renormalized after pruning; these weights are distinct from the channel gate, held-out explanation masses, and historical copying frequencies. The active criterion is the stored unrounded $\phi_r>0.001$, not a test of an individual rule. Small count changes can therefore reflect threshold crossings.

\input{useful_data/auto_bo23_inventory_comparison.tex}

\paragraph{Overall continuity and its limits}
All 20 sources retain the same position class with the largest conditional edited weight. The leading individual edit, ranked by unrounded weight, is unchanged in 19 sources; German2 is the exception. The largest change in any reported position or operation marginal is 3.1 percentage points, for beginning edits in German2. Nevertheless, identical inventory sizes need not mean identical rules, and unchanged broad composition can coexist with appreciable redistribution among individual edits. Thus the observed concordance supports stability of the retained architecture under the selected pipelines, not statistical equivalence or identification of a historical mechanism.

\paragraph{Voynich representations}
EVA, v101, and CL have conditional edited-weight overlaps of 99.0\%, 99.7\%, and 98.8\%, respectively. EVA loses one retained edit, the beginning substitution \vmsExample{128}{c}$\rightarrow$\vmsExample{115}{s}; v101 retains exactly the same edited-rule set; CL loses one medial insertion and one medial substitution. Medial edits remain the largest component in all three, with shares near 50\%, 48\%, and 58\%, while insertion and deletion together carry most edited weight. The leading medial insertion is preserved in each representation. EVA and CL use unchanged $W$ and $\lambda$. The v101 comparison also changes $\lambda$, so it cannot isolate the effect of BO. CL remains a derived representation, not an independent manuscript reading.

\paragraph{Procedural and cipher controls}
Timm's inventory loses one beginning substitution but retains 99.2\% edited-weight overlap under unchanged settings. Its largest positional component remains beginning edits (45.9\%/45.6\%), unlike the medial maximum of the Voynich representations. Naibbe retains a medial maximum (55.5\%/55.0\%) and the same leading edit, but ten BO=2 edits disappear and five enter at BO=3, giving 83.7\% set overlap and 88.8\% edited-weight overlap. Its selected window also decreases from 400 to 250 tokens. Its exact-copy rule weight falls from 58.1\% to 55.2\%, while the edited repertoire remains substantial. This is a comparison of selected cipher fits, not evidence that a trigram background removes Naibbe's editing structure; inventory agreement must be read alongside the held-out decomposition and null comparisons in Table~\ref{tab:cross_corpus_bo12}.

\paragraph{Synthetic controls}
\Gen{10} loses three retained edits, including its only end-position edit, but preserves 96.7\% edited-weight overlap and a medial share near 62\%. \Gen{50}, \Gen{90}, and IterLearn retain their complete edited-rule sets and exceed 99.9\% edited-weight overlap. \Gen{50} also changes $\lambda$; the other three synthetic pairs keep their selected settings. Insertion carries most edited weight in the three embedded-rule generators, whereas IterLearn allocates more to deletion and substitution. Exact copy is not universally the largest individual rule: in \Gen{90}, its weight is about 5.6\%, below the leading medial insertion's 35.3\%. These contrasts describe the fitted inventories and do not calibrate rule weights to the configured generation rates.

\paragraph{English and German controls}
English loses two suffix insertions and has 88.7\% edited-weight overlap, while English2 retains its complete edited set and 99.6\% overlap. Both remain strongly end-weighted, with exact copy above 96\% of the complete rule vector; the relatively small edited remainder is therefore interpreted conditionally. German loses three edits while its end share rises from 84.7\% to 87.6\%. German2, the dictionary OCR control, gains a net one edit, shifts beginning weight from 15.3\% to 18.4\%, and changes its leading edit from final \texttt{n} insertion to final \texttt{en} insertion. Its window decreases from 400 to 250 tokens. This exception is specific to the retained OCR corpus and selected configuration, not a general property of German.

\paragraph{Latin, Italian, and Old French controls}
Latin keeps its inventory size but exchanges one medial insertion, yielding 90.0\% set overlap; Latin2 loses two edits and retains 96.9\% edited-weight overlap. Both remain end-weighted, while substitutions account for about one third of Latin's edited weight and 47\% of Latin2's. Italian preserves every edited rule and 99.4\% edited-weight overlap, with end-position substitutions the leading operation-position combination. Italian2 loses two edits but preserves its leading suffix insertion and 95.8\% edited-weight overlap. Old French exchanges one suffix insertion (\texttt{t} for \texttt{tte}) in a six-edit inventory: set overlap is only 71.4\%, yet edited-weight overlap is 90.5\% and all edited weight remains at token endings. Both its window and $\lambda$ change. This small-inventory example shows why count/set stability and weight/composition stability must be distinguished.

\paragraph{Arabic and Hebrew controls}
Arabic and Hebrew lose four and two retained edits, respectively, while preserving their leading prefix insertions and 95.6\%/96.9\% edited-weight overlap. Beginning edits remain the largest positional component, rising from 49.6\% to 52.0\% in Arabic and from 68.9\% to 70.9\% in Hebrew. Arabic also changes $\lambda$; Hebrew keeps its settings. The contrast with the end-weighted European controls and medial-weighted Voynich representations persists at both orders within this fitted rule family. It does not establish that every retained edit is morphological, nor that a shared positional profile implies a shared generating process.

\FloatBarrier
\begingroup
% Keep adjacent inventory tables distinct without a full blank line on either side.
\setlength{\LTpre}{6pt}
\setlength{\LTpost}{6pt}
\input{useful_data/generated_bo2_rule_appendix.tex}
\setlength{\LTpre}{4pt}
\setlength{\LTpost}{4pt}
\renewcommand{\arraystretch}{0.965}
\input{useful_data/generated_bo3_rule_appendix.tex}
\input{useful_data/auto_curve_line_rule_inventory.tex}
\endgroup

\end{document}

%% file: custom_colors.tex
\definecolor{pairA}{RGB}{246,231,198}
\definecolor{pairB}{RGB}{169,186,241}
\definecolor{pairC}{RGB}{104,203,205}
\definecolor{pairD}{RGB}{229,177,140}
\definecolor{pairE}{RGB}{204,177,229}
\definecolor{pairF}{RGB}{137,225,219}
\definecolor{pairG}{RGB}{208,185,132}
\definecolor{pairH}{RGB}{235,197,243}
\definecolor{pairI}{RGB}{134,223,241}
\definecolor{pairJ}{RGB}{181,193,137}
\definecolor{pairK}{RGB}{229,170,208}
\definecolor{pairL}{RGB}{106,200,227}
\definecolor{pairM}{RGB}{206,215,161}
\definecolor{pairN}{RGB}{255,192,223}
\definecolor{pairO}{RGB}{133,194,240}
\definecolor{pairP}{RGB}{180,220,175}
\definecolor{pairQ}{RGB}{242,167,183}
\definecolor{subA}{RGB}{187,242,249}
\definecolor{subB}{RGB}{152,199,154}
\definecolor{subC}{RGB}{242,170,158}
\definecolor{subD}{RGB}{255,223,250}
\definecolor{subE}{RGB}{123,202,179}
\definecolor{subF}{RGB}{227,236,202}
\definecolor{subG}{RGB}{192,242,231}
\definecolor{subH}{RGB}{155,224,196}
\definecolor{subI}{RGB}{207,240,214}

\definecolor{targetColor}{RGB}{255,220,200} % light orange/coral for targets
\definecolor{sourceColor}{RGB}{200,230,255} % light blue for sources
\definecolor{bgColor}{RGB}{235,235,235} % light gray for background (innovation)

\definecolor{vmsRowColor}{RGB}{232,221,219}
\definecolor{procRowColor}{RGB}{229,229,229}
\definecolor{cipherRowColor}{RGB}{246,232,214}
\definecolor{pureSynthRowColor}{RGB}{234,225,242}
\definecolor{natLangRowColor}{RGB}{213,236,213}
\definecolor{arabicHebrewRowColor}{RGB}{209,242,245}
\definecolor{exactChannelColor}{HTML}{D7ECF7}
\definecolor{editChannelColor}{HTML}{F1D5C8}
\definecolor{backgroundChannelColor}{HTML}{E7E1D3}
\definecolor{claimAllowedColor}{RGB}{224,246,224}
\definecolor{claimRejectedColor}{RGB}{255,235,215}
\definecolor{claimFutilityColor}{RGB}{246,229,255}

\definecolor{ctpair1}{RGB}{255,200,200}  % light red - kchody/kchoy
\definecolor{ctpair2}{RGB}{200,255,200}  % light green - chkoy/chky
\definecolor{ctpair3}{RGB}{200,200,255}  % light blue - oaiin/aiin (also daiin/aiin)
\definecolor{ctpair4}{RGB}{255,255,180}  % light yellow - chody/ochody
\definecolor{ctpair5}{RGB}{255,200,255}  % light magenta - dy/ody
\definecolor{ctpair6}{RGB}{200,255,255}  % cyan - ochey/chey (also chey/ochey intra)
\definecolor{ctpair7}{RGB}{255,230,180}  % peach - okey/qokey
\definecolor{ctpair8}{RGB}{180,230,255}  % sky blue - qokaiin/okaiin
\definecolor{ctpair9}{RGB}{255,180,230}  % pink - sho/cho
\definecolor{ctpair10}{RGB}{230,255,180} % lime - ckhoy/ckhy
\definecolor{ctpair11}{RGB}{255,210,160} % apricot - cthey/cthy
\definecolor{ctpair12}{RGB}{180,255,230} % mint - oka/okal
\definecolor{ctpair13}{RGB}{230,180,255} % lavender - otol/qotol
\definecolor{ctpair14}{RGB}{255,240,200} % cream - qoaiin/oaiin (intra-folio)
\definecolor{ctpair15}{RGB}{200,240,255} % ice blue - chocthy/chcthy
\definecolor{ctpair16}{RGB}{255,195,180} % salmon - otchy/qotchy
\definecolor{ctpair17}{RGB}{180,255,195} % lime - qotchody
\definecolor{ctpair18}{RGB}{195,180,255} % lilac - otain/otan
\definecolor{ctpair19}{RGB}{255,220,180} % peach2 - sheody/shody
\definecolor{ctpair20}{RGB}{180,220,255} % sky2 - chan/char
\definecolor{ctpair21}{RGB}{220,180,255} % orchid - cheor/chor
\definecolor{ctpair22}{RGB}{255,180,220} % pink2 - tchy/otchy
\definecolor{ctpair23}{RGB}{180,255,220} % mint2 - shody/sheody
\definecolor{ctpair24}{RGB}{220,255,180} % chartreuse - daiin repeat
\definecolor{ctpair25}{RGB}{255,200,180} % apricot2 - shodaiin
\definecolor{ctpair26}{RGB}{180,200,255} % periwinkle2 - cthy/cthey
\definecolor{ctpair27}{RGB}{200,180,255} % mauve2 - dy repeat
\definecolor{ctpair28}{RGB}{255,180,200} % coral2 - keey/key
\definecolor{ctpair29}{RGB}{180,255,200} % mint3 - cheo/sheo
\definecolor{ctpair30}{RGB}{200,255,180} % lime2 - kchy/chy, 1an/2an
\definecolor{ctpair31}{RGB}{255,210,210} % light coral - additional
\definecolor{ctpair32}{RGB}{210,210,255} % light lavender - 1coy/1coy9

%% file: useful_data/auto_key_numbers.tex
\newcommand{\numCorpora}{20}
\newcommand{\numNatlangBaselines}{11}

\newcommand{\piEVAboTwo}{0.725}

\newcommand{\heldoutPiTotalEVAboTwo}{0.743}
\newcommand{\heldoutPiExactEVAboTwo}{0.396}
\newcommand{\heldoutPiEditEVAboTwo}{0.347}

\newcommand{\halflifeEVAboTwo}{323}
\newcommand{\rulesEVAboTwo}{84}

\newcommand{\heldoutPiExactEVAboThree}{0.396}
\newcommand{\heldoutPiEditEVAboThree}{0.342}

\newcommand{\rulesEVAboThree}{83}

\newcommand{\piVoneBoTwo}{0.663}

\newcommand{\heldoutPiTotalVoneBoTwo}{0.692}
\newcommand{\heldoutPiExactVoneBoTwo}{0.448}
\newcommand{\heldoutPiEditVoneBoTwo}{0.245}

\newcommand{\halflifeVoneBoTwo}{423}
\newcommand{\rulesVoneBoTwo}{69}

\newcommand{\heldoutPiExactVoneBoThree}{0.448}
\newcommand{\heldoutPiEditVoneBoThree}{0.244}

\newcommand{\rulesVoneBoThree}{69}

\newcommand{\heldoutPiExactCurveLineBoTwo}{0.389}
\newcommand{\heldoutPiEditCurveLineBoTwo}{0.386}

\newcommand{\rulesCurveLineBoTwo}{88}

\newcommand{\heldoutPiTotalCurveLineBoThree}{0.770}
\newcommand{\heldoutPiExactCurveLineBoThree}{0.388}
\newcommand{\heldoutPiEditCurveLineBoThree}{0.382}

\newcommand{\rulesCurveLineBoThree}{86}

\newcommand{\piNaibbeBoTwo}{0.724}

\newcommand{\heldoutPiTotalNaibbeBoTwo}{0.737}
\newcommand{\heldoutPiExactNaibbeBoTwo}{0.429}
\newcommand{\heldoutPiEditNaibbeBoTwo}{0.309}

\newcommand{\gainTokNaibbeBoTwo}{3.16}

\newcommand{\rulesNaibbeBoTwo}{88}

\newcommand{\heldoutPiTotalNaibbeBoThree}{0.667}

\newcommand{\heldoutPiEditNaibbeBoThree}{0.300}

\newcommand{\gainTokNaibbeBoThree}{1.90}

\newcommand{\heldoutPiEditGenNinetyBoTwo}{0.860}

\newcommand{\heldoutPiEditGenFiftyBoTwo}{0.452}

\newcommand{\piTimmBoTwo}{0.823}

\newcommand{\heldoutPiTotalTimmBoTwo}{0.800}
\newcommand{\heldoutPiExactTimmBoTwo}{0.512}
\newcommand{\heldoutPiEditTimmBoTwo}{0.288}

\newcommand{\rulesTimmBoTwo}{69}

\newcommand{\piEngBoTwo}{0.690}

\newcommand{\heldoutPiTotalEngBoTwo}{0.677}
\newcommand{\heldoutPiExactEngBoTwo}{0.657}
\newcommand{\heldoutPiEditEngBoTwo}{0.020}

\newcommand{\gainTokEngBoTwo}{5.79}

\newcommand{\halflifeEngBoTwo}{107}
\newcommand{\rulesEngBoTwo}{10}

\newcommand{\heldoutPiEditGerBoTwo}{0.068}

\newcommand{\halflifeGerBoTwo}{155}
\newcommand{\rulesGerBoTwo}{22}

\newcommand{\heldoutPiEditLatBoTwo}{0.031}

\newcommand{\rulesLatBoTwo}{20}

\newcommand{\halflifeItaBoTwo}{358}
\newcommand{\rulesItaBoTwo}{17}

\newcommand{\heldoutPiEditHebBoTwo}{0.089}

\newcommand{\rulesHebBoTwo}{28}

\newcommand{\halflifeItaTwoBoTwo}{304}

\newcommand{\heldoutPiEditFreBoTwo}{0.015}

\newcommand{\rulesFreBoTwo}{7}

\newcommand{\rulesArabBoTwo}{47}

\newcommand{\heldoutPiEditGenTenBoTwo}{0.095}

\newcommand{\heldoutPiEditIterLearnBoTwo}{0.367}

\newcommand{\candVolTimm}{485K}
\newcommand{\candVolCurveLine}{444K}
\newcommand{\candVolEVA}{369K}
\newcommand{\candVolVone}{358K}
\newcommand{\candVolEng}{232K}
\newcommand{\candVolEngTwo}{217K}
\newcommand{\candVolIta}{197K}
\newcommand{\candVolArab}{98K}
\newcommand{\candVolHeb}{91K}
\newcommand{\candVolLatTwo}{19K}
\newcommand{\candVolGenTen}{46K}

\newcommand{\candVolGenNinety}{74K}
\newcommand{\tokensEVA}{39{,}131}
\newcommand{\tokensVone}{40{,}767}
\newcommand{\tokensCurveLine}{39{,}145}
\newcommand{\tokensNaibbe}{34{,}764}
\newcommand{\tokensLatinTwo}{8{,}965}
\newcommand{\tokensTimm}{40{,}128}
\newcommand{\tokensIterLearn}{39{,}926}
\newcommand{\tokenCap}{41{,}000}
\newcommand{\srcTokensEng}{761{,}164}
\newcommand{\srcTokensGer}{697{,}725}
\newcommand{\srcTokensLat}{612{,}431}
\newcommand{\srcTokensIta}{782{,}915}
\newcommand{\srcTokensEngTwo}{52{,}511}
\newcommand{\srcTokensGerTwo}{445{,}438}
\newcommand{\srcTokensItaTwo}{96{,}213}
\newcommand{\srcTokensFre}{85{,}658}
\newcommand{\srcTokensArab}{79{,}265}
\newcommand{\srcTokensHeb}{157{,}532}
\newcommand{\miningRecGenTen}{0.789}

\newcommand{\emPrecGenTen}{0.529}

\newcommand{\phiMassGenTen}{0.124}
\newcommand{\freqRecGenTen}{0.956}

\newcommand{\emPrecGenFifty}{0.667}

\newcommand{\phiMassGenFifty}{0.506}
\newcommand{\freqRecGenFifty}{0.980}
\newcommand{\miningRecGenNinety}{0.800}

\newcommand{\emPrecGenNinety}{0.722}

\newcommand{\phiMassGenNinety}{0.799}
\newcommand{\freqRecGenNinety}{0.990}

\newcommand{\emPrecGenTenBoThree}{0.643}

\newcommand{\phiMassGenTenBoThree}{0.125}

\newcommand{\sensNumConfigs}{18}
\newcommand{\sensNumSources}{20}
\newcommand{\hpHalfLifeInit}{50}
\newcommand{\hpPermBlockLen}{200}
\newcommand{\exactShareEVAboTwo}{0.533}
\newcommand{\editShareEVAboTwo}{0.467}

\newcommand{\exactShareVoneBoTwo}{0.646}
\newcommand{\editShareVoneBoTwo}{0.354}

\newcommand{\exactShareCurveLineBoTwo}{0.502}
\newcommand{\editShareCurveLineBoTwo}{0.498}

\newcommand{\copyFullWeightEVAboTwo}{0.553}
\newcommand{\copyFullWeightVoneBoTwo}{0.651}
\newcommand{\copyFullWeightEVAboThree}{0.557}
\newcommand{\copyFullWeightVoneBoThree}{0.653}
\newcommand{\editMassBegEVAboTwo}{0.369}

\newcommand{\editMassMidEVAboTwo}{0.496}

\newcommand{\editMassEndEVAboTwo}{0.134}

\newcommand{\editMassBegVoneBoTwo}{0.420}

\newcommand{\editMassMidVoneBoTwo}{0.481}

\newcommand{\editMassEndVoneBoTwo}{0.099}

\newcommand{\editMassMidCurveLineBoTwo}{0.584}

\newcommand{\editMassEndEngBoTwo}{0.939}

\newcommand{\editMassEndGerBoTwo}{0.847}

\newcommand{\editMassEndLatBoTwo}{0.944}

\newcommand{\timmRuleOverlapEditMassEVAboTwo}{0.659}
\newcommand{\timmRuleOverlapEditMassVoneBoTwo}{0.149}

\newcommand{\symPairMassEVAboTwo}{65}

\newcommand{\symNumPairsEVAboTwo}{18}
\newcommand{\symRevMassEVAboTwo}{0.288}

\newcommand{\symBalanceEVAboTwo}{0.65}

\newcommand{\symPairMassVoneBoTwo}{68}

\newcommand{\symNumPairsVoneBoTwo}{15}
\newcommand{\symRevMassVoneBoTwo}{0.239}

\newcommand{\symBalanceVoneBoTwo}{0.62}

\newcommand{\symPairMassCurveLineBoTwo}{68}

\newcommand{\symNumPairsCurveLineBoTwo}{21}
\newcommand{\symRevMassCurveLineBoTwo}{0.332}

\newcommand{\symBalanceCurveLineBoTwo}{0.60}

\newcommand{\symPairMassLatBoTwo}{84}

\newcommand{\symRevMassLatBoTwo}{0.063}

\newcommand{\symPairMassHebBoTwo}{88}

\newcommand{\symRevMassHebBoTwo}{0.131}

\newcommand{\symPairMassTimmBoTwo}{55}

\newcommand{\symPairMassNaibbeBoTwo}{56}

%% file: useful_data/auto_rule_analysis_macros.tex
\newcommand{\ruleLitCoverageEVAboTwo}{56\%}
\newcommand{\ruleLitCoverageVoneBoTwo}{49\%}

\newcommand{\stolfiLayerCrustEVAboTwo}{49\%}

\newcommand{\stolfiLayerMantleEVAboTwo}{29\%}

\newcommand{\stolfiLayerCoreEVAboTwo}{12\%}

\newcommand{\abMedialEPairShareA}{17.1\%}
\newcommand{\abMedialEPairShareB}{18.5\%}
\newcommand{\abInsBegYShareA}{3.0\%}
\newcommand{\abInsBegYShareB}{1.5\%}
\newcommand{\abDelBegQShareA}{1.4\%}
\newcommand{\abDelBegQShareB}{2.6\%}
\newcommand{\abDelMidDShareA}{0.9\%}
\newcommand{\abDelMidDShareB}{2.7\%}
\newcommand{\abExactTransformShareA}{54.3\%}
\newcommand{\abExactTransformShareB}{56.1\%}
\newcommand{\mzRealPEight}{276}
\newcommand{\mzCtHomPEight}{649}
\newcommand{\mzCtTopicPEight}{651}

\newcommand{\mzRatioMin}{1.8}
\newcommand{\mzRatioMax}{3.7}

\newcommand{\mzRealTypes}{8181}
\newcommand{\mzCtTypes}{10291}
\newcommand{\mzRealTopShare}{43\%}
\newcommand{\mzCtTopShare}{38\%}

%% file: useful_data/printed_examples.tex
\DeclareRobustCommand{\vmsExample}[2]{\csname example#1\endcsname}
\newcommand{\printedExample}[6]{%
  \makebox[#2em][l]{\hspace*{-.2em}%
    \raisebox{-#5em}[#3em][#4em]{\includegraphics[page=#1,width=#6em]{figures/examples.pdf}}}}
\expandafter\def\csname example1\endcsname{\printedExample{1}{3.601553}{1.192760}{0.441724}{0.641724}{4.001553}}
\expandafter\def\csname example2\endcsname{\printedExample{2}{3.008795}{1.192760}{0.441724}{0.641724}{3.408795}}
\expandafter\def\csname example3\endcsname{\printedExample{3}{2.945174}{1.314828}{0.441724}{0.641724}{3.345174}}
\expandafter\def\csname example4\endcsname{\printedExample{4}{3.008795}{1.192760}{0.441724}{0.641724}{3.408795}}
\expandafter\def\csname example5\endcsname{\printedExample{5}{2.470863}{1.192760}{0.441724}{0.641724}{2.870863}}
\expandafter\def\csname example6\endcsname{\printedExample{6}{2.282071}{0.879310}{0.022240}{0.222240}{2.682071}}
\expandafter\def\csname example7\endcsname{\printedExample{7}{1.744139}{0.879310}{0.022240}{0.222240}{2.144139}}
\expandafter\def\csname example8\endcsname{\printedExample{8}{1.711035}{1.043277}{0.022240}{0.222240}{2.111035}}
\expandafter\def\csname example9\endcsname{\printedExample{9}{2.159483}{1.064484}{0.441724}{0.641724}{2.559483}}
\expandafter\def\csname example10\endcsname{\printedExample{10}{1.609138}{0.530690}{0.441724}{0.641724}{2.009138}}
\expandafter\def\csname example11\endcsname{\printedExample{11}{2.995863}{0.771207}{0.441724}{0.641724}{3.395863}}
\expandafter\def\csname example12\endcsname{\printedExample{12}{3.533795}{0.771207}{0.441724}{0.641724}{3.933795}}
\expandafter\def\csname example13\endcsname{\printedExample{13}{3.019139}{1.192760}{0.441724}{0.641724}{3.419139}}
\expandafter\def\csname example14\endcsname{\printedExample{14}{1.202586}{0.771207}{0.441724}{0.641724}{1.602586}}
\expandafter\def\csname example15\endcsname{\printedExample{15}{2.974657}{0.450000}{0.441724}{0.641724}{3.374657}}
\expandafter\def\csname example16\endcsname{\printedExample{16}{2.436725}{0.450000}{0.441724}{0.641724}{2.836725}}
\expandafter\def\csname example17\endcsname{\printedExample{17}{2.325002}{1.192760}{0.441724}{0.641724}{2.725002}}
\expandafter\def\csname example18\endcsname{\printedExample{18}{1.787070}{1.192760}{0.441724}{0.641724}{2.187070}}
\expandafter\def\csname example19\endcsname{\printedExample{19}{3.520865}{1.192760}{0.236378}{0.436378}{3.920865}}
\expandafter\def\csname example20\endcsname{\printedExample{20}{2.887761}{1.192760}{0.037240}{0.237240}{3.287761}}
\expandafter\def\csname example21\endcsname{\printedExample{21}{1.748795}{1.064484}{0.017067}{0.217067}{2.148795}}
\expandafter\def\csname example22\endcsname{\printedExample{22}{3.008795}{1.192760}{0.441724}{0.641724}{3.408795}}
\expandafter\def\csname example23\endcsname{\printedExample{23}{2.470863}{1.192760}{0.441724}{0.641724}{2.870863}}
\expandafter\def\csname example24\endcsname{\printedExample{24}{3.245691}{1.275517}{0.441724}{0.641724}{3.645691}}
\expandafter\def\csname example25\endcsname{\printedExample{25}{1.693967}{1.192760}{0.037240}{0.237240}{2.093967}}
\expandafter\def\csname example26\endcsname{\printedExample{26}{1.088277}{1.064484}{0.000000}{0.200000}{1.488277}}
\expandafter\def\csname example27\endcsname{\printedExample{27}{2.346208}{1.275517}{0.278792}{0.478792}{2.746208}}
\expandafter\def\csname example28\endcsname{\printedExample{28}{2.979312}{1.275517}{0.278792}{0.478792}{3.379312}}
\expandafter\def\csname example29\endcsname{\printedExample{29}{2.915173}{0.879310}{0.236378}{0.436378}{3.315173}}
\expandafter\def\csname example30\endcsname{\printedExample{30}{3.507933}{0.879310}{0.236378}{0.436378}{3.907933}}
\expandafter\def\csname example31\endcsname{\printedExample{31}{2.481726}{1.275517}{0.022240}{0.222240}{2.881726}}
\expandafter\def\csname example32\endcsname{\printedExample{32}{1.865173}{0.450000}{0.441724}{0.641724}{2.265173}}
\expandafter\def\csname example33\endcsname{\printedExample{33}{2.336897}{0.879310}{0.054826}{0.254826}{2.736897}}
\expandafter\def\csname example34\endcsname{\printedExample{34}{3.674484}{1.275517}{0.010344}{0.210344}{4.074484}}
\expandafter\def\csname example35\endcsname{\printedExample{35}{4.467416}{1.275517}{0.441724}{0.641724}{4.867416}}
\expandafter\def\csname example36\endcsname{\printedExample{36}{3.929485}{1.275517}{0.441724}{0.641724}{4.329485}}
\expandafter\def\csname example37\endcsname{\printedExample{37}{0.441815}{0.287997}{0.013089}{0.213089}{0.841815}}
\expandafter\def\csname example38\endcsname{\printedExample{38}{0.415634}{0.341998}{0.000000}{0.200000}{0.815634}}
\expandafter\def\csname example39\endcsname{\printedExample{39}{0.471269}{0.337088}{0.000000}{0.200000}{0.871269}}
\expandafter\def\csname example40\endcsname{\printedExample{40}{0.467996}{0.921266}{0.028635}{0.228635}{0.867996}}
\expandafter\def\csname example41\endcsname{\printedExample{41}{0.625087}{0.985085}{0.003271}{0.203271}{1.025087}}
\expandafter\def\csname example42\endcsname{\printedExample{42}{0.000000}{0.232362}{0.337086}{0.537086}{0.400000}}
\expandafter\def\csname example43\endcsname{\printedExample{43}{0.000000}{0.807540}{0.000000}{0.200000}{0.400000}}
\expandafter\def\csname example44\endcsname{\printedExample{44}{0.458179}{0.595633}{0.042543}{0.242543}{0.858179}}
\expandafter\def\csname example45\endcsname{\printedExample{45}{0.471269}{0.301907}{0.335450}{0.535450}{0.871269}}
\expandafter\def\csname example46\endcsname{\printedExample{46}{0.000000}{0.335452}{0.000000}{0.200000}{0.400000}}
\expandafter\def\csname example47\endcsname{\printedExample{47}{0.000000}{0.807540}{0.000000}{0.200000}{0.400000}}
\expandafter\def\csname example48\endcsname{\printedExample{48}{0.651268}{0.341998}{0.000000}{0.200000}{1.051268}}
\expandafter\def\csname example49\endcsname{\printedExample{49}{0.235635}{0.337088}{0.000000}{0.200000}{0.635635}}
\expandafter\def\csname example50\endcsname{\printedExample{50}{0.904903}{0.536723}{0.182452}{0.382452}{1.304903}}
\expandafter\def\csname example51\endcsname{\printedExample{51}{0.356725}{0.406633}{0.230724}{0.430724}{0.756725}}
\expandafter\def\csname example52\endcsname{\printedExample{52}{1.372900}{0.921266}{0.182452}{0.382452}{1.772900}}
\expandafter\def\csname example53\endcsname{\printedExample{53}{0.489270}{0.536723}{0.182452}{0.382452}{0.889270}}
\expandafter\def\csname example54\endcsname{\printedExample{54}{0.882813}{0.287997}{0.013089}{0.213089}{1.282813}}
\expandafter\def\csname example55\endcsname{\printedExample{55}{0.873813}{0.595633}{0.042543}{0.242543}{1.273813}}
\expandafter\def\csname example56\endcsname{\printedExample{56}{0.425452}{0.350998}{0.013089}{0.213089}{0.825452}}
\expandafter\def\csname example57\endcsname{\printedExample{57}{1.040720}{0.985085}{0.003271}{0.203271}{1.440720}}
\expandafter\def\csname example58\endcsname{\printedExample{58}{0.425452}{1.029266}{0.035180}{0.235180}{0.825452}}
\expandafter\def\csname example59\endcsname{\printedExample{59}{0.510542}{0.337088}{0.013089}{0.213089}{0.910542}}
\expandafter\def\csname example60\endcsname{\printedExample{60}{0.000000}{0.568633}{0.000000}{0.200000}{0.400000}}
\expandafter\def\csname example61\endcsname{\printedExample{61}{0.471269}{0.363270}{0.019635}{0.219635}{0.871269}}
\expandafter\def\csname example62\endcsname{\printedExample{62}{1.529990}{0.985085}{0.182452}{0.382452}{1.929990}}
\expandafter\def\csname example63\endcsname{\printedExample{63}{0.841086}{1.029266}{0.035180}{0.235180}{1.241086}}
\expandafter\def\csname example64\endcsname{\printedExample{64}{0.235635}{0.363270}{0.019635}{0.219635}{0.635635}}
\expandafter\def\csname example65\endcsname{\printedExample{65}{0.899994}{0.595633}{0.042543}{0.242543}{1.299994}}
\expandafter\def\csname example66\endcsname{\printedExample{66}{0.425452}{0.823903}{0.013089}{0.213089}{0.825452}}
\expandafter\def\csname example67\endcsname{\printedExample{67}{0.441815}{0.807540}{0.013089}{0.213089}{0.841815}}
\expandafter\def\csname example68\endcsname{\printedExample{68}{0.883630}{0.921266}{0.028635}{0.228635}{1.283630}}
\expandafter\def\csname example69\endcsname{\printedExample{69}{0.909811}{0.921266}{0.028635}{0.228635}{1.309811}}
\expandafter\def\csname example70\endcsname{\printedExample{70}{0.481088}{0.800177}{0.000000}{0.200000}{0.881088}}
\expandafter\def\csname example71\endcsname{\printedExample{71}{0.441815}{0.568633}{0.337086}{0.537086}{0.841815}}
\expandafter\def\csname example72\endcsname{\printedExample{72}{1.330354}{1.029266}{0.182452}{0.382452}{1.730354}}
\expandafter\def\csname example73\endcsname{\printedExample{73}{0.441815}{0.568633}{0.337086}{0.537086}{0.841815}}
\expandafter\def\csname example74\endcsname{\printedExample{74}{1.066902}{0.985085}{0.013089}{0.213089}{1.466902}}
\expandafter\def\csname example75\endcsname{\printedExample{75}{1.315628}{0.595633}{0.042543}{0.242543}{1.715628}}
\expandafter\def\csname example76\endcsname{\printedExample{76}{1.040720}{0.985085}{0.003271}{0.203271}{1.440720}}
\expandafter\def\csname example77\endcsname{\printedExample{77}{0.571552}{0.401380}{0.000000}{0.200000}{0.971552}}
\expandafter\def\csname example78\endcsname{\printedExample{78}{0.708621}{0.428793}{0.001550}{0.201550}{1.108621}}
\expandafter\def\csname example79\endcsname{\printedExample{79}{1.774140}{0.771207}{0.441724}{0.641724}{2.174140}}
\expandafter\def\csname example80\endcsname{\printedExample{80}{1.171036}{0.694655}{0.236378}{0.436378}{1.571036}}
\expandafter\def\csname example81\endcsname{\printedExample{81}{1.445174}{0.654310}{0.354309}{0.554309}{1.845174}}
\expandafter\def\csname example82\endcsname{\printedExample{82}{0.537932}{0.442758}{0.000000}{0.200000}{0.937932}}
\expandafter\def\csname example83\endcsname{\printedExample{83}{0.592760}{0.458276}{0.000000}{0.200000}{0.992760}}
\expandafter\def\csname example84\endcsname{\printedExample{84}{0.605690}{1.192760}{0.037240}{0.237240}{1.005690}}
\expandafter\def\csname example85\endcsname{\printedExample{85}{0.808966}{1.275517}{0.004137}{0.204137}{1.208966}}
\expandafter\def\csname example86\endcsname{\printedExample{86}{0.688966}{1.202586}{0.034654}{0.234654}{1.088966}}
\expandafter\def\csname example87\endcsname{\printedExample{87}{0.714311}{1.191208}{0.028964}{0.228964}{1.114311}}
\expandafter\def\csname example88\endcsname{\printedExample{88}{0.609828}{0.450000}{0.441724}{0.641724}{1.009828}}
\expandafter\def\csname example89\endcsname{\printedExample{89}{0.485173}{0.420517}{0.508447}{0.708447}{0.885173}}
\expandafter\def\csname example90\endcsname{\printedExample{90}{1.173105}{1.043277}{0.022240}{0.222240}{1.573105}}
\expandafter\def\csname example91\endcsname{\printedExample{91}{1.160690}{1.043277}{0.022240}{0.222240}{1.560690}}
\expandafter\def\csname example92\endcsname{\printedExample{92}{1.011725}{0.530690}{0.278792}{0.478792}{1.411725}}
\expandafter\def\csname example93\endcsname{\printedExample{93}{0.999310}{0.530690}{0.278792}{0.478792}{1.399310}}
\expandafter\def\csname example94\endcsname{\printedExample{94}{1.274484}{0.769139}{0.275171}{0.475171}{1.674484}}
\expandafter\def\csname example95\endcsname{\printedExample{95}{0.304655}{0.372931}{0.004137}{0.204137}{0.704655}}
\expandafter\def\csname example96\endcsname{\printedExample{96}{0.550345}{0.437587}{0.022240}{0.222240}{0.950345}}
\expandafter\def\csname example97\endcsname{\printedExample{97}{0.584483}{0.879310}{0.000000}{0.200000}{0.984483}}
\expandafter\def\csname example98\endcsname{\printedExample{98}{0.622758}{1.043277}{0.022240}{0.222240}{1.022758}}
\expandafter\def\csname example99\endcsname{\printedExample{99}{0.461380}{0.530690}{0.278792}{0.478792}{0.861380}}
\expandafter\def\csname example100\endcsname{\printedExample{100}{0.724138}{0.769139}{0.275171}{0.475171}{1.124138}}
\expandafter\def\csname example101\endcsname{\printedExample{101}{2.070518}{1.043277}{0.054826}{0.254826}{2.470518}}
\expandafter\def\csname example102\endcsname{\printedExample{102}{1.604483}{0.771207}{0.278792}{0.478792}{2.004483}}
\expandafter\def\csname example103\endcsname{\printedExample{103}{2.032242}{0.879310}{0.054826}{0.254826}{2.432242}}
\expandafter\def\csname example104\endcsname{\printedExample{104}{1.255345}{0.445862}{0.017067}{0.217067}{1.655345}}
\expandafter\def\csname example105\endcsname{\printedExample{105}{1.045346}{0.396207}{0.019136}{0.219136}{1.445346}}
\expandafter\def\csname example106\endcsname{\printedExample{106}{1.210863}{1.064484}{0.017067}{0.217067}{1.610863}}
\expandafter\def\csname example107\endcsname{\printedExample{107}{0.550345}{1.332414}{0.045515}{0.245515}{0.950345}}
\expandafter\def\csname example108\endcsname{\printedExample{108}{0.542070}{1.314828}{0.111206}{0.311206}{0.942070}}
\expandafter\def\csname example109\endcsname{\printedExample{109}{0.633104}{0.694655}{0.236378}{0.436378}{1.033104}}
\expandafter\def\csname example110\endcsname{\printedExample{110}{0.592760}{0.771207}{0.054826}{0.254826}{0.992760}}
\expandafter\def\csname example111\endcsname{\printedExample{111}{1.776726}{1.192760}{0.236378}{0.436378}{2.176726}}
\expandafter\def\csname example112\endcsname{\printedExample{112}{1.130690}{0.771207}{0.054826}{0.254826}{1.530690}}
\expandafter\def\csname example113\endcsname{\printedExample{113}{1.143105}{0.401380}{0.000000}{0.200000}{1.543105}}
\expandafter\def\csname example114\endcsname{\printedExample{114}{1.826898}{0.445862}{0.017067}{0.217067}{2.226898}}
\expandafter\def\csname example115\endcsname{\printedExample{115}{0.550345}{1.064484}{0.000000}{0.200000}{0.950345}}
\expandafter\def\csname example116\endcsname{\printedExample{116}{1.346898}{1.275517}{0.004137}{0.204137}{1.746898}}
\expandafter\def\csname example117\endcsname{\printedExample{117}{1.980002}{1.275517}{0.236378}{0.436378}{2.380002}}
\expandafter\def\csname example118\endcsname{\printedExample{118}{0.852414}{0.654310}{0.354309}{0.554309}{1.252414}}
\expandafter\def\csname example119\endcsname{\printedExample{119}{1.149310}{0.390001}{0.062585}{0.262585}{1.549310}}
\expandafter\def\csname example120\endcsname{\printedExample{120}{2.134138}{1.202586}{0.354309}{0.554309}{2.534138}}
\expandafter\def\csname example121\endcsname{\printedExample{121}{0.626380}{0.717932}{0.005688}{0.205688}{1.026380}}
\expandafter\def\csname example122\endcsname{\printedExample{122}{1.164311}{0.771207}{0.054826}{0.254826}{1.564311}}
\expandafter\def\csname example123\endcsname{\printedExample{123}{0.660518}{0.435518}{0.017067}{0.217067}{1.060518}}
\expandafter\def\csname example124\endcsname{\printedExample{124}{1.782414}{1.064484}{0.017067}{0.217067}{2.182414}}
\expandafter\def\csname example125\endcsname{\printedExample{125}{1.861035}{1.192760}{0.037240}{0.237240}{2.261035}}
\expandafter\def\csname example126\endcsname{\printedExample{126}{1.702243}{0.771207}{0.054826}{0.254826}{2.102243}}
\expandafter\def\csname example127\endcsname{\printedExample{127}{2.064311}{1.275517}{0.017067}{0.217067}{2.464311}}
\expandafter\def\csname example128\endcsname{\printedExample{128}{0.594827}{0.445862}{0.000000}{0.200000}{0.994827}}
\expandafter\def\csname example129\endcsname{\printedExample{129}{1.109483}{0.442758}{0.000000}{0.200000}{1.509483}}
\expandafter\def\csname example130\endcsname{\printedExample{130}{0.889139}{0.879310}{0.004137}{0.204137}{1.289139}}
\expandafter\def\csname example131\endcsname{\printedExample{131}{1.193794}{0.879310}{0.004137}{0.204137}{1.593794}}
\expandafter\def\csname example132\endcsname{\printedExample{132}{1.219139}{0.717932}{0.005688}{0.205688}{1.619139}}
\expandafter\def\csname example133\endcsname{\printedExample{133}{0.626380}{0.717932}{0.007758}{0.207758}{1.026380}}
\expandafter\def\csname example134\endcsname{\printedExample{134}{0.561208}{0.454655}{0.527585}{0.727585}{0.961208}}
\expandafter\def\csname example135\endcsname{\printedExample{135}{0.567415}{1.028793}{0.020170}{0.220170}{0.967415}}
\expandafter\def\csname example136\endcsname{\printedExample{136}{2.159483}{1.191208}{0.354309}{0.554309}{2.559483}}
\expandafter\def\csname example137\endcsname{\printedExample{137}{1.153966}{0.458276}{0.527585}{0.727585}{1.553966}}
\expandafter\def\csname example138\endcsname{\printedExample{138}{0.809483}{1.156552}{0.001550}{0.201550}{1.209483}}
\expandafter\def\csname example139\endcsname{\printedExample{139}{0.686380}{1.211897}{0.026378}{0.226378}{1.086380}}
\expandafter\def\csname example140\endcsname{\printedExample{140}{1.175172}{1.033449}{0.062585}{0.262585}{1.575172}}
\expandafter\def\csname example141\endcsname{\printedExample{141}{1.857932}{0.428793}{0.062585}{0.262585}{2.257932}}
\expandafter\def\csname example142\endcsname{\printedExample{142}{1.307070}{1.191208}{0.028964}{0.228964}{1.707070}}
\expandafter\def\csname example143\endcsname{\printedExample{143}{1.742070}{0.458276}{0.062585}{0.262585}{2.142070}}
\expandafter\def\csname example144\endcsname{\printedExample{144}{1.335000}{0.717932}{0.005688}{0.205688}{1.735000}}
\expandafter\def\csname example145\endcsname{\printedExample{145}{1.417242}{0.428793}{0.001550}{0.201550}{1.817242}}
\expandafter\def\csname example146\endcsname{\printedExample{146}{1.250172}{0.470172}{0.527585}{0.727585}{1.650172}}
\expandafter\def\csname example147\endcsname{\printedExample{147}{1.798967}{1.202586}{0.086896}{0.286896}{2.198967}}
\expandafter\def\csname example148\endcsname{\printedExample{148}{1.335000}{0.717932}{0.007758}{0.207758}{1.735000}}
\expandafter\def\csname example149\endcsname{\printedExample{149}{1.545518}{1.187587}{0.017584}{0.217584}{1.945518}}
\expandafter\def\csname example150\endcsname{\printedExample{150}{1.111552}{0.717932}{0.508447}{0.708447}{1.511552}}
\expandafter\def\csname example151\endcsname{\printedExample{151}{1.256380}{1.028793}{0.031550}{0.231550}{1.656380}}
\expandafter\def\csname example152\endcsname{\printedExample{152}{2.037415}{0.816725}{0.031550}{0.231550}{2.437415}}
\expandafter\def\csname example153\endcsname{\printedExample{153}{1.088277}{1.332414}{0.045515}{0.245515}{1.488277}}
\expandafter\def\csname example154\endcsname{\printedExample{154}{1.793277}{0.445862}{0.017067}{0.217067}{2.193277}}
\expandafter\def\csname example155\endcsname{\printedExample{155}{1.143622}{1.192760}{0.037240}{0.237240}{1.543622}}
\expandafter\def\csname example156\endcsname{\printedExample{156}{1.721380}{1.332414}{0.236378}{0.436378}{2.121380}}
\expandafter\def\csname example157\endcsname{\printedExample{157}{1.215518}{1.192760}{0.441724}{0.641724}{1.615518}}
\expandafter\def\csname example158\endcsname{\printedExample{158}{1.281725}{1.202586}{0.034654}{0.234654}{1.681725}}
\expandafter\def\csname example159\endcsname{\printedExample{159}{2.131554}{1.211897}{0.354309}{0.554309}{2.531554}}
\expandafter\def\csname example160\endcsname{\printedExample{160}{1.279138}{1.211897}{0.026378}{0.226378}{1.679138}}
\expandafter\def\csname example161\endcsname{\printedExample{161}{0.416896}{0.374483}{0.000000}{0.200000}{0.816896}}
\expandafter\def\csname example162\endcsname{\printedExample{162}{2.375174}{1.043277}{0.054826}{0.254826}{2.775174}}
\expandafter\def\csname example163\endcsname{\printedExample{163}{2.946725}{0.879310}{0.441724}{0.641724}{3.346725}}
\expandafter\def\csname example164\endcsname{\printedExample{164}{3.568451}{1.202586}{0.508447}{0.708447}{3.968451}}
\expandafter\def\csname example165\endcsname{\printedExample{165}{1.806534}{0.664359}{0.042543}{0.242543}{2.206534}}
\expandafter\def\csname example166\endcsname{\printedExample{166}{2.786382}{1.275517}{0.022240}{0.222240}{3.186382}}
\expandafter\def\csname example167\endcsname{\printedExample{167}{2.879485}{1.033449}{0.508447}{0.708447}{3.279485}}
\expandafter\def\csname example168\endcsname{\printedExample{168}{1.908104}{1.191208}{0.508447}{0.708447}{2.308104}}
\expandafter\def\csname example169\endcsname{\printedExample{169}{3.353278}{1.191208}{0.508447}{0.708447}{3.753278}}
\expandafter\def\csname example170\endcsname{\printedExample{170}{2.343105}{0.428793}{0.508447}{0.708447}{2.743105}}
\expandafter\def\csname example171\endcsname{\printedExample{171}{2.368967}{1.033449}{0.508447}{0.708447}{2.768967}}
\expandafter\def\csname example172\endcsname{\printedExample{172}{2.913623}{1.211897}{0.508447}{0.708447}{3.313623}}
\expandafter\def\csname example173\endcsname{\printedExample{173}{1.849140}{1.028793}{0.031550}{0.231550}{2.249140}}
\expandafter\def\csname example174\endcsname{\printedExample{174}{1.143105}{0.771207}{0.054826}{0.254826}{1.543105}}
\expandafter\def\csname example175\endcsname{\printedExample{175}{0.855000}{0.437587}{0.022240}{0.222240}{1.255000}}
\expandafter\def\csname example176\endcsname{\printedExample{176}{1.447760}{0.771207}{0.054826}{0.254826}{1.847760}}
\expandafter\def\csname example177\endcsname{\printedExample{177}{2.874829}{0.879310}{0.054826}{0.254826}{3.274829}}
\expandafter\def\csname example178\endcsname{\printedExample{178}{2.641553}{0.879310}{0.054826}{0.254826}{3.041553}}
\expandafter\def\csname example179\endcsname{\printedExample{179}{1.805690}{1.332414}{0.045515}{0.245515}{2.205690}}
\expandafter\def\csname example180\endcsname{\printedExample{180}{1.797415}{1.314828}{0.111206}{0.311206}{2.197415}}
\expandafter\def\csname example181\endcsname{\printedExample{181}{2.853622}{0.717932}{0.508447}{0.708447}{3.253622}}
\expandafter\def\csname example182\endcsname{\printedExample{182}{0.612932}{0.870518}{0.010344}{0.210344}{1.012932}}
\expandafter\def\csname example183\endcsname{\printedExample{183}{2.254657}{0.530690}{0.278792}{0.478792}{2.654657}}
\expandafter\def\csname example184\endcsname{\printedExample{184}{0.569482}{0.746896}{0.000000}{0.200000}{0.969482}}
\expandafter\def\csname example185\endcsname{\printedExample{185}{0.542070}{0.390001}{0.000000}{0.200000}{0.942070}}
\expandafter\def\csname example186\endcsname{\printedExample{186}{0.603621}{0.536897}{0.000000}{0.200000}{1.003621}}
\expandafter\def\csname example187\endcsname{\printedExample{187}{0.606725}{0.634656}{0.000000}{0.200000}{1.006725}}
\expandafter\def\csname example188\endcsname{\printedExample{188}{0.784656}{0.770172}{0.416379}{0.616379}{1.184656}}
\expandafter\def\csname example189\endcsname{\printedExample{189}{0.628966}{0.843105}{0.022240}{0.222240}{1.028966}}

%% file: useful_data/auto_copy_transform_examples_eva_f5r.tex
% Auto-generated by extras/generate_copy_transform_intuition_figure.py
\begin{table}[!htbp]
\centering
\caption{Highest-responsibility explanation of each of the first 25 tokens of EVA folio f5r under the bigram (BO=2) character background. Pos (f5r): position of the target token in f5r, the number printed beside it in Figure~\ref{fig:copy_transform_intuition_eva}; Rule: rule of the best copy-transform explanation; Source: the earlier token that it transforms; Folio and SrcPos: folio of the source and its position in that folio; Dist: distance from the source to the target in the token stream, in tokens. Row colors match Figure~\ref{fig:copy_transform_intuition_eva}; beige rows mark innovation tokens, that is, tokens whose highest responsibility falls on the bigram character background. Across the full 55-token f5r folio, the fitted model assigns 40 targets to copy-transform and 15 to innovation.}\label{tab:copy_transform_examples_eva_f5r}
\begingroup
\footnotesize
\setlength{\tabcolsep}{2pt}
\renewcommand{\arraystretch}{1.0}
\begin{tabular}{@{}r l l >{\raggedright\arraybackslash}p{4.65cm} l r r@{}}
\toprule
Pos (f5r) & Target & Rule & Source & Folio & SrcPos & Dist \\
\midrule
1 & \cellcolor[HTML]{FAA8A8}\texttt{kchody} [\vmsExample{1}{kchody}] & \texttt{ins\_mid\_d} & \cellcolor[HTML]{FAA8A8}\texttt{kchoy} [\vmsExample{2}{kchoy}] & f4v & 3 & 82 \\
2 & \cellcolor[HTML]{EEEAE0}\texttt{fchoy} [\vmsExample{3}{fchoy}] & \cellcolor[HTML]{EEEAE0}- & \cellcolor[HTML]{EEEAE0}Innovation (bigram background) & \cellcolor[HTML]{EEEAE0}- & \cellcolor[HTML]{EEEAE0}- & \cellcolor[HTML]{EEEAE0}- \\
3 & \cellcolor[HTML]{F5A2EA}\texttt{chkoy} [\vmsExample{4}{chkoy}] & \texttt{ins\_mid\_o} & \cellcolor[HTML]{F5A2EA}\texttt{chky} [\vmsExample{5}{chky}] & f3v & 81 & 155 \\
4 & \cellcolor[HTML]{F5A2BD}\texttt{oaiin} [\vmsExample{6}{oaiin}] & \texttt{ins\_beg\_o} & \cellcolor[HTML]{F5A2BD}\texttt{aiin} [\vmsExample{7}{aiin}] & f4r & 52 & 100 \\
5 & \cellcolor[HTML]{EEEAE0}\texttt{oar} [\vmsExample{8}{oar}] & \cellcolor[HTML]{EEEAE0}- & \cellcolor[HTML]{EEEAE0}Innovation (bigram background) & \cellcolor[HTML]{EEEAE0}- & \cellcolor[HTML]{EEEAE0}- & \cellcolor[HTML]{EEEAE0}- \\
6 & \cellcolor[HTML]{F5A2A2}\texttt{olsy} [\vmsExample{9}{olsy}] & \texttt{ins\_mid\_s} & \cellcolor[HTML]{F5A2A2}\texttt{oly} [\vmsExample{10}{oly}] & f3v & 8 & 231 \\
7 & \cellcolor[HTML]{A2C4F5}\texttt{chody} [\vmsExample{11}{chody}] & \texttt{del\_beg\_o} & \cellcolor[HTML]{A2C4F5}\texttt{ochody} [\vmsExample{12}{ochody}] & f4v & 81 & 10 \\
8 & \cellcolor[HTML]{EEEAE0}\texttt{dkshy} [\vmsExample{13}{dkshy}] & \cellcolor[HTML]{EEEAE0}- & \cellcolor[HTML]{EEEAE0}Innovation (bigram background) & \cellcolor[HTML]{EEEAE0}- & \cellcolor[HTML]{EEEAE0}- & \cellcolor[HTML]{EEEAE0}- \\
9 & \cellcolor[HTML]{B6A2F5}\texttt{dy} [\vmsExample{14}{dy}] & \texttt{copy\_full} & \cellcolor[HTML]{B6A2F5}\texttt{dy} [\vmsExample{14}{dy}] & f4r & 34 & 123 \\
10 & \cellcolor[HTML]{A2D6F5}\texttt{ochey} [\vmsExample{15}{ochey}] & \texttt{ins\_beg\_o} & \cellcolor[HTML]{A2D6F5}\texttt{chey} [\vmsExample{16}{chey}] & f4v & 8 & 86 \\
11 & \cellcolor[HTML]{F5A2F5}\texttt{okey} [\vmsExample{17}{okey}] & \texttt{ins\_beg\_o} & \cellcolor[HTML]{F5A2F5}\texttt{key} [\vmsExample{18}{key}] & f4v & 83 & 12 \\
12 & \cellcolor[HTML]{A2F5E7}\texttt{qokaiin} [\vmsExample{19}{qokaiin}] & \texttt{ins\_beg\_q} & \cellcolor[HTML]{A2F5E7}\texttt{okaiin} [\vmsExample{20}{okaiin}] & f4r & 30 & 130 \\
13 & \cellcolor[HTML]{F5A2D9}\texttt{sho} [\vmsExample{21}{sho}] & \texttt{copy\_full} & \cellcolor[HTML]{F5A2D9}\texttt{sho} [\vmsExample{21}{sho}] & f4v & 68 & 29 \\
14 & \cellcolor[HTML]{D2F5A2}\texttt{ckhoy} [\vmsExample{22}{ckhoy}] & \texttt{ins\_mid\_o} & \cellcolor[HTML]{D2F5A2}\texttt{ckhy} [\vmsExample{23}{ckhy}] & f3v & 66 & 181 \\
15 & \cellcolor[HTML]{A2F5CB}\texttt{cthey} [\vmsExample{24}{cthey}] & \texttt{copy\_full} & \cellcolor[HTML]{A2F5CB}\texttt{cthey} [\vmsExample{24}{cthey}] & f4v & 27 & 72 \\
16 & \cellcolor[HTML]{A2D6F5}\texttt{chey} [\vmsExample{16}{chey}] & \texttt{copy\_full} & \cellcolor[HTML]{A2D6F5}\texttt{chey} [\vmsExample{16}{chey}] & f4v & 8 & 92 \\
17 & \cellcolor[HTML]{A2BAF5}\texttt{oka} [\vmsExample{25}{oka}] & \texttt{copy\_full} & \cellcolor[HTML]{A2BAF5}\texttt{oka} [\vmsExample{25}{oka}] & f3v & 52 & 198 \\
18 & \cellcolor[HTML]{EEEAE0}\texttt{os} [\vmsExample{26}{os}] & \cellcolor[HTML]{EEEAE0}- & \cellcolor[HTML]{EEEAE0}Innovation (bigram background) & \cellcolor[HTML]{EEEAE0}- & \cellcolor[HTML]{EEEAE0}- & \cellcolor[HTML]{EEEAE0}- \\
19 & \cellcolor[HTML]{A2A9F5}\texttt{otol} [\vmsExample{27}{otol}] & \texttt{del\_beg\_q} & \cellcolor[HTML]{A2A9F5}\texttt{qotol} [\vmsExample{28}{qotol}] & f4v & 65 & 38 \\
20 & \cellcolor[HTML]{E3A2F5}\texttt{qoaiin} [\vmsExample{29}{qoaiin}] & \texttt{del\_mid\_d} & \cellcolor[HTML]{E3A2F5}\texttt{qodaiin} [\vmsExample{30}{qodaiin}] & f4v & 20 & 84 \\
21 & \cellcolor[HTML]{EEEAE0}\texttt{otan} [\vmsExample{31}{otan}] & \cellcolor[HTML]{EEEAE0}- & \cellcolor[HTML]{EEEAE0}Innovation (bigram background) & \cellcolor[HTML]{EEEAE0}- & \cellcolor[HTML]{EEEAE0}- & \cellcolor[HTML]{EEEAE0}- \\
22 & \cellcolor[HTML]{DDF5A2}\texttt{chy} [\vmsExample{32}{chy}] & \texttt{copy\_full} & \cellcolor[HTML]{DDF5A2}\texttt{chy} [\vmsExample{32}{chy}] & f4v & 82 & 24 \\
23 & \cellcolor[HTML]{C1F5A2}\texttt{daiin} [\vmsExample{33}{daiin}] & \texttt{copy\_full} & \cellcolor[HTML]{C1F5A2}\texttt{daiin} [\vmsExample{33}{daiin}] & f4v & 66 & 41 \\
24 & \cellcolor[HTML]{EEEAE0}\texttt{oteeeb} [\vmsExample{34}{oteeeb}] & \cellcolor[HTML]{EEEAE0}- & \cellcolor[HTML]{EEEAE0}Innovation (bigram background) & \cellcolor[HTML]{EEEAE0}- & \cellcolor[HTML]{EEEAE0}- & \cellcolor[HTML]{EEEAE0}- \\
25 & \cellcolor[HTML]{F5B3A2}\texttt{chocthy} [\vmsExample{35}{chocthy}] & \texttt{ins\_mid\_o} & \cellcolor[HTML]{F5B3A2}\texttt{chcthy} [\vmsExample{36}{chcthy}] & f4v & 53 & 56 \\
\bottomrule
\end{tabular}
\endgroup
\end{table}

%% file: useful_data/auto_parameter_sensitivity_best.tex
\begin{table}[htbp]
\centering
\footnotesize
\setlength{\tabcolsep}{5pt}
\caption{Configurations selected at BO=2 and BO=3 on five blocks of 4,100 tokens each (1,434 for Latin2). $W$ is the history window in tokens and $\lambda$ the complexity coefficient. The edit bounds are the same for all rows: ED=3 bounds the larger deleted/inserted block and BL=6 bounds their combined length. The main EVA and v101 comparisons use unrestricted windows. Surrogate refits use the selected settings shown here.}\label{tab:parameter_sensitivity_best}
\begin{tabular}{lrrrrclrrrr}
\toprule
 & \multicolumn{2}{c}{BO=2} & \multicolumn{2}{c}{BO=3} & & & \multicolumn{2}{c}{BO=2} & \multicolumn{2}{c}{BO=3} \\
\cmidrule(lr){2-3}\cmidrule(lr){4-5}\cmidrule(lr){8-9}\cmidrule(l){10-11}
Source & $W$ & $\lambda$ & $W$ & $\lambda$ & & Source & $W$ & $\lambda$ & $W$ & $\lambda$ \\
\midrule
\multicolumn{5}{l}{\textit{Voynich}} & & \multicolumn{5}{l}{\textit{European}} \\
\cellcolor{vmsRowColor}Voynich EVA & \cellcolor{vmsRowColor}250 & \cellcolor{vmsRowColor}3.00 & \cellcolor{vmsRowColor}250 & \cellcolor{vmsRowColor}3.00 & & \cellcolor{natLangRowColor}English & \cellcolor{natLangRowColor}250 & \cellcolor{natLangRowColor}3.00 & \cellcolor{natLangRowColor}250 & \cellcolor{natLangRowColor}0.25 \\
\cellcolor{vmsRowColor}Voynich v101 & \cellcolor{vmsRowColor}400 & \cellcolor{vmsRowColor}0.25 & \cellcolor{vmsRowColor}400 & \cellcolor{vmsRowColor}3.00 & & \cellcolor{natLangRowColor}English2 & \cellcolor{natLangRowColor}250 & \cellcolor{natLangRowColor}3.00 & \cellcolor{natLangRowColor}250 & \cellcolor{natLangRowColor}3.00 \\
\cellcolor{vmsRowColor}Curve-Line & \cellcolor{vmsRowColor}250 & \cellcolor{vmsRowColor}1.00 & \cellcolor{vmsRowColor}250 & \cellcolor{vmsRowColor}1.00 & & \cellcolor{natLangRowColor}German & \cellcolor{natLangRowColor}250 & \cellcolor{natLangRowColor}3.00 & \cellcolor{natLangRowColor}250 & \cellcolor{natLangRowColor}3.00 \\
\multicolumn{5}{l}{\textit{Procedural}} & & \cellcolor{natLangRowColor}German2 & \cellcolor{natLangRowColor}400 & \cellcolor{natLangRowColor}3.00 & \cellcolor{natLangRowColor}250 & \cellcolor{natLangRowColor}3.00 \\
\cellcolor{procRowColor}Timm & \cellcolor{procRowColor}250 & \cellcolor{procRowColor}3.00 & \cellcolor{procRowColor}250 & \cellcolor{procRowColor}3.00 & & \cellcolor{natLangRowColor}Latin & \cellcolor{natLangRowColor}250 & \cellcolor{natLangRowColor}1.00 & \cellcolor{natLangRowColor}400 & \cellcolor{natLangRowColor}1.00 \\
\multicolumn{5}{l}{\textit{Cipher}} & & \cellcolor{natLangRowColor}Latin2 & \cellcolor{natLangRowColor}400 & \cellcolor{natLangRowColor}1.00 & \cellcolor{natLangRowColor}400 & \cellcolor{natLangRowColor}3.00 \\
\cellcolor{cipherRowColor}Naibbe & \cellcolor{cipherRowColor}400 & \cellcolor{cipherRowColor}3.00 & \cellcolor{cipherRowColor}250 & \cellcolor{cipherRowColor}3.00 & & \cellcolor{natLangRowColor}Italian & \cellcolor{natLangRowColor}400 & \cellcolor{natLangRowColor}3.00 & \cellcolor{natLangRowColor}400 & \cellcolor{natLangRowColor}3.00 \\
\multicolumn{5}{l}{\textit{Synthetic}} & & \cellcolor{natLangRowColor}Italian2 & \cellcolor{natLangRowColor}250 & \cellcolor{natLangRowColor}1.00 & \cellcolor{natLangRowColor}250 & \cellcolor{natLangRowColor}3.00 \\
\cellcolor{pureSynthRowColor}Gen10 & \cellcolor{pureSynthRowColor}250 & \cellcolor{pureSynthRowColor}3.00 & \cellcolor{pureSynthRowColor}250 & \cellcolor{pureSynthRowColor}3.00 & & \cellcolor{natLangRowColor}Old French & \cellcolor{natLangRowColor}400 & \cellcolor{natLangRowColor}3.00 & \cellcolor{natLangRowColor}250 & \cellcolor{natLangRowColor}1.00 \\
\cellcolor{pureSynthRowColor}Gen50 & \cellcolor{pureSynthRowColor}400 & \cellcolor{pureSynthRowColor}1.00 & \cellcolor{pureSynthRowColor}400 & \cellcolor{pureSynthRowColor}3.00 & & \multicolumn{5}{l}{\textit{Semitic}} \\
\cellcolor{pureSynthRowColor}Gen90 & \cellcolor{pureSynthRowColor}400 & \cellcolor{pureSynthRowColor}3.00 & \cellcolor{pureSynthRowColor}400 & \cellcolor{pureSynthRowColor}3.00 & & \cellcolor{arabicHebrewRowColor}Arabic & \cellcolor{arabicHebrewRowColor}400 & \cellcolor{arabicHebrewRowColor}3.00 & \cellcolor{arabicHebrewRowColor}400 & \cellcolor{arabicHebrewRowColor}0.25 \\
\cellcolor{pureSynthRowColor}IterLearn & \cellcolor{pureSynthRowColor}400 & \cellcolor{pureSynthRowColor}0.25 & \cellcolor{pureSynthRowColor}400 & \cellcolor{pureSynthRowColor}0.25 & & \cellcolor{arabicHebrewRowColor}Hebrew & \cellcolor{arabicHebrewRowColor}250 & \cellcolor{arabicHebrewRowColor}3.00 & \cellcolor{arabicHebrewRowColor}250 & \cellcolor{arabicHebrewRowColor}3.00 \\
\bottomrule
\end{tabular}
\end{table}

%% file: useful_data/auto_cross_corpus_bo12_table.tex
\begin{table}[tp]
\centering
\footnotesize
\setlength{\tabcolsep}{2.8pt}
\caption{Held-out comparisons at BO=2 and BO=3, panel A, Voynich and constructed controls. $\pi^h_{\mathrm{exact}}$ and $\pi^h_{\mathrm{edit}}$ are held-out exact-copy and edited-copy responsibility masses. Exact share $=\pi^h_{\mathrm{exact}}/(\pi^h_{\mathrm{exact}}+\pi^h_{\mathrm{edit}})$ and edit share $=1-{}$exact share are their shares within the copy-transform channel. $W$ is the selected history window and $h_{1/2}=\log(2)/\eta_d$ is the fitted exponential-kernel half-life in tokens; $\dagger$ marks an estimate at the configured bound of 500 tokens. Gain is the held-out log-score gain per token. EVA and v101 use unrestricted windows. Counts give the number of draws out of 199 with full-score gain at least as high as observed, in IID, block and token-Markov order. Counts are descriptive at the selected settings.}\label{tab:cross_corpus_bo12}
\begin{tabular}{llrrrrrrrr}
\toprule
Source & BO & $\pi^h_{\mathrm{exact}}$ & $\pi^h_{\mathrm{edit}}$ & Exact share & Edit share & $W$ & $h_{1/2}$ & Gain (nats/tok) & Counts \\
\midrule
\addlinespace[5pt]
\multicolumn{10}{l}{\textbf{A. Voynich and constructed controls}} \\
\addlinespace[4pt]
\multicolumn{10}{l}{\textit{Voynich}} \\
\rowcolor{vmsRowColor}Voynich EVA & 2 & 0.396 & 0.347 & 0.533 & 0.467 & 250 & 323 & 3.03 & 0/0/0 \\
\rowcolor{vmsRowColor} & 3 & 0.396 & 0.342 & 0.536 & 0.464 & 250 & 320 & 2.36 & 0/0/0 \\
\rowcolor{vmsRowColor}Voynich v101 & 2 & 0.448 & 0.245 & 0.646 & 0.354 & 400 & 423 & 2.85 & 0/0/0 \\
\rowcolor{vmsRowColor} & 3 & 0.448 & 0.244 & 0.648 & 0.352 & 400 & 435 & 2.56 & 0/0/0 \\
\rowcolor{vmsRowColor}Curve-Line & 2 & 0.389 & 0.386 & 0.502 & 0.498 & 250 & 282 & 5.18 & 0/0/0 \\
\rowcolor{vmsRowColor} & 3 & 0.388 & 0.382 & 0.504 & 0.496 & 250 & 278 & 3.16 & 0/0/0 \\
\addlinespace[2pt]
\multicolumn{10}{l}{\textit{Procedural}} \\
\rowcolor{procRowColor}Timm & 2 & 0.512 & 0.288 & 0.640 & 0.360 & 250 & 159 & 3.78 & 0/0/0 \\
\rowcolor{procRowColor} & 3 & 0.512 & 0.285 & 0.642 & 0.358 & 250 & 158 & 3.35 & 0/0/0 \\
\addlinespace[2pt]
\multicolumn{10}{l}{\textit{Cipher}} \\
\rowcolor{cipherRowColor}Naibbe & 2 & 0.429 & 0.309 & 0.581 & 0.419 & 400 & 500\rlap{$^{\dagger}$} & 3.16 & 42/35/128 \\
\rowcolor{cipherRowColor} & 3 & 0.367 & 0.300 & 0.550 & 0.450 & 250 & 500\rlap{$^{\dagger}$} & 1.90 & 39/29/105 \\
\addlinespace[2pt]
\multicolumn{10}{l}{\textit{Synthetic}} \\
\rowcolor{pureSynthRowColor}Gen10 & 2 & 0.616 & 0.095 & 0.866 & 0.134 & 250 & 269 & 14.08 & 0/1/0 \\
\rowcolor{pureSynthRowColor} & 3 & 0.615 & 0.092 & 0.870 & 0.130 & 250 & 452 & 6.87 & 0/1/0 \\
\rowcolor{pureSynthRowColor}Gen50 & 2 & 0.360 & 0.452 & 0.444 & 0.556 & 400 & 471 & 17.99 & 0/0/0 \\
\rowcolor{pureSynthRowColor} & 3 & 0.360 & 0.452 & 0.444 & 0.556 & 400 & 472 & 11.25 & 0/0/0 \\
\rowcolor{pureSynthRowColor}Gen90 & 2 & 0.053 & 0.860 & 0.058 & 0.942 & 400 & 500\rlap{$^{\dagger}$} & 36.77 & 0/0/0 \\
\rowcolor{pureSynthRowColor} & 3 & 0.053 & 0.860 & 0.058 & 0.942 & 400 & 500\rlap{$^{\dagger}$} & 30.77 & 0/0/0 \\
\rowcolor{pureSynthRowColor}IterLearn & 2 & 0.137 & 0.367 & 0.272 & 0.728 & 400 & 500\rlap{$^{\dagger}$} & 8.61 & 199/199/199 \\
\rowcolor{pureSynthRowColor} & 3 & 0.137 & 0.367 & 0.272 & 0.728 & 400 & 500\rlap{$^{\dagger}$} & 6.96 & 199/199/199 \\
\bottomrule
\end{tabular}
\end{table}

\begin{table}[tp]
\centering
\footnotesize
\setlength{\tabcolsep}{2.8pt}
\caption{Held-out comparisons at BO=2 and BO=3, panel B, natural-language controls. Columns and marks as in Table~\ref{tab:cross_corpus_bo12}.}\label{tab:cross_corpus_bo12_b}
\begin{tabular}{llrrrrrrrr}
\toprule
Source & BO & $\pi^h_{\mathrm{exact}}$ & $\pi^h_{\mathrm{edit}}$ & Exact share & Edit share & $W$ & $h_{1/2}$ & Gain (nats/tok) & Counts \\
\midrule
\addlinespace[5pt]
\multicolumn{10}{l}{\textbf{B. Natural-language controls}} \\
\addlinespace[4pt]
\multicolumn{10}{l}{\textit{European}} \\
\rowcolor{natLangRowColor}English & 2 & 0.657 & 0.020 & 0.970 & 0.030 & 250 & 107 & 5.79 & 0/0/0 \\
\rowcolor{natLangRowColor} & 3 & 0.657 & 0.016 & 0.976 & 0.024 & 250 & 105 & 4.38 & 0/0/0 \\
\rowcolor{natLangRowColor}English2 & 2 & 0.611 & 0.021 & 0.966 & 0.034 & 250 & 132 & 4.18 & 0/0/0 \\
\rowcolor{natLangRowColor} & 3 & 0.611 & 0.021 & 0.966 & 0.034 & 250 & 132 & 3.12 & 0/0/0 \\
\rowcolor{natLangRowColor}German & 2 & 0.567 & 0.068 & 0.893 & 0.107 & 250 & 155 & 5.32 & 0/0/0 \\
\rowcolor{natLangRowColor} & 3 & 0.567 & 0.065 & 0.897 & 0.103 & 250 & 159 & 3.79 & 0/0/0 \\
\rowcolor{natLangRowColor}German2 & 2 & 0.405 & 0.059 & 0.872 & 0.128 & 400 & 162 & 3.70 & 0/0/0 \\
\rowcolor{natLangRowColor} & 3 & 0.363 & 0.055 & 0.869 & 0.131 & 250 & 91 & 2.52 & 0/0/0 \\
\rowcolor{natLangRowColor}Latin & 2 & 0.516 & 0.031 & 0.943 & 0.057 & 250 & 135 & 5.07 & 0/0/0 \\
\rowcolor{natLangRowColor} & 3 & 0.558 & 0.033 & 0.943 & 0.057 & 400 & 195 & 4.38 & 0/0/0 \\
\rowcolor{natLangRowColor}Latin2 & 2 & 0.312 & 0.075 & 0.807 & 0.193 & 400 & 282 & 3.49 & 0/14/28 \\
\rowcolor{natLangRowColor} & 3 & 0.312 & 0.073 & 0.811 & 0.189 & 400 & 305 & 2.58 & 0/4/16 \\
\rowcolor{natLangRowColor}Italian & 2 & 0.540 & 0.036 & 0.937 & 0.063 & 400 & 358 & 4.39 & 0/0/0 \\
\rowcolor{natLangRowColor} & 3 & 0.541 & 0.036 & 0.938 & 0.062 & 400 & 359 & 3.54 & 0/0/0 \\
\rowcolor{natLangRowColor}Italian2 & 2 & 0.432 & 0.045 & 0.906 & 0.094 & 250 & 304 & 2.59 & 0/0/0 \\
\rowcolor{natLangRowColor} & 3 & 0.433 & 0.041 & 0.913 & 0.087 & 250 & 377 & 1.95 & 0/0/0 \\
\rowcolor{natLangRowColor}Old French & 2 & 0.586 & 0.015 & 0.975 & 0.025 & 400 & 262 & 4.51 & 0/0/0 \\
\rowcolor{natLangRowColor} & 3 & 0.538 & 0.013 & 0.976 & 0.024 & 250 & 152 & 3.05 & 0/0/0 \\
\addlinespace[2pt]
\multicolumn{10}{l}{\textit{Semitic}} \\
\rowcolor{arabicHebrewRowColor}Arabic & 2 & 0.384 & 0.072 & 0.842 & 0.158 & 400 & 259 & 3.64 & 0/0/0 \\
\rowcolor{arabicHebrewRowColor} & 3 & 0.384 & 0.068 & 0.850 & 0.150 & 400 & 251 & 2.52 & 0/0/0 \\
\rowcolor{arabicHebrewRowColor}Hebrew & 2 & 0.429 & 0.089 & 0.828 & 0.172 & 250 & 125 & 4.76 & 0/0/0 \\
\rowcolor{arabicHebrewRowColor} & 3 & 0.428 & 0.087 & 0.831 & 0.169 & 250 & 127 & 4.00 & 0/0/0 \\
\bottomrule
\end{tabular}
\end{table}

%% file: useful_data/auto_regional_inference_table.tex
\begin{table}[htbp]
\centering
\scriptsize
\setlength{\tabcolsep}{4pt}
\caption{Regional fixed-fit summary for normalized candidate-conditioned explanation responsibility (not a calibrated copy probability). Panel (a) gives adjusted responsibility differences and 95\% selected-block intervals. Every contrast in panel (a) has globally Holm-adjusted $p_H=0.0060$, the smallest value the Holm adjustment over 60 tests allows with 9{,}999 bootstrap replicates. Panel (b) gives $p_H$ for the three separately fitted external-label associations. All 60 tests, availability counts, block lengths, and half/double-block sensitivity results appear in Table~\ref{tab:regional_inference_full}.}\label{tab:regional_inference}
\textit{(a) Stable positional contrasts}\par\smallskip
\begin{tabular}{@{}lccc@{}}
\toprule
Setting & Folio end$-$beginning & Line initial$-$medial & Line final$-$medial \\
\midrule
EVA BO=2 & $+0.053$ $[+0.034,+0.070]$ & $-0.122$ $[-0.140,-0.102]$ & $-0.162$ $[-0.181,-0.141]$ \\
EVA BO=3 & $+0.053$ $[+0.035,+0.070]$ & $-0.122$ $[-0.141,-0.102]$ & $-0.160$ $[-0.179,-0.139]$ \\
v101 BO=2 & $+0.050$ $[+0.030,+0.065]$ & $-0.102$ $[-0.123,-0.080]$ & $-0.144$ $[-0.167,-0.119]$ \\
v101 BO=3 & $+0.050$ $[+0.031,+0.066]$ & $-0.103$ $[-0.125,-0.081]$ & $-0.143$ $[-0.166,-0.119]$ \\
Curve-Line BO=2 & $+0.051$ $[+0.034,+0.065]$ & $-0.120$ $[-0.139,-0.101]$ & $-0.116$ $[-0.133,-0.099]$ \\
Curve-Line BO=3 & $+0.051$ $[+0.035,+0.066]$ & $-0.118$ $[-0.135,-0.099]$ & $-0.119$ $[-0.136,-0.102]$ \\
\bottomrule
\end{tabular}
\par\medskip
\textit{(b) External-label associations: globally adjusted $p_H$}\par\smallskip
\begin{tabular}{@{}lccc@{}}
\toprule
Setting & Currier B$-$A ($p_H$) & Hand ($p_H$) & Topic ($p_H$) \\
\midrule
EVA BO=2 & $0.1026$ & $0.0105$ & $0.0432$ \\
EVA BO=3 & $0.0931$ & $0.0210$ & $0.0437$ \\
v101 BO=2 & $0.1778$ & $0.0160$ & $0.0074$ \\
v101 BO=3 & $0.1778$ & $0.0261$ & $0.0132$ \\
Curve-Line BO=2 & $0.1026$ & $0.0060$ & $0.0325$ \\
Curve-Line BO=3 & $0.0920$ & $0.0060$ & $0.0261$ \\
\bottomrule
\end{tabular}
\end{table}

%% file: useful_data/auto_montemurro_surrogate_table.tex
\begin{table}[htbp]
\centering
\footnotesize
\setlength{\tabcolsep}{4pt}
\caption{Montemurro-Zanette keyword information $I(P)$ (millibits/token; shuffle-corrected spatial-entropy reduction summed over word types) for the real EVA stream and length-matched surrogates, across part counts $P$ (part length in tokens). Each stream and its shuffle references use the same first $P\lfloor n/P\rfloor$ tokens. CT (fitted): copy-transform surrogates using fitted unrestricted EVA BO=2 components and a background refit on the full source (mean $\pm$ sd over 5 seeds). CT (topic-$\phi$): the same process with rule weights reweighted per real topic segment by the measured per-topic recruitment ratios (the topic analogue of Table~\ref{tab:rule_usage_by_currier}, from the same derived responsibility extraction). Background: the full-source refitted character $n$-gram alone ($\pi=0$). Shuffled: random permutations of the real stream. The background-only and shuffled controls remain close to zero at every scale. Both copy-transform surrogates \emph{exceed} the real manuscript's keyword information at every scale.}\label{tab:montemurro_surrogates}
\begin{tabular}{@{}rrrr@{${}\pm{}$}lr@{${}\pm{}$}lr@{${}\pm{}$}lr@{${}\pm{}$}l@{}}
\toprule
$P$ & Part length & Real & \multicolumn{2}{c}{CT (fitted)} & \multicolumn{2}{c}{CT (topic-$\phi$)} & \multicolumn{2}{c}{Background} & \multicolumn{2}{c}{Shuffled} \\
\midrule
2 & 19{,}565 & $72$ & $266$ & 3 & $266$ & 3 & $2$ & 2 & $0$ & 1 \\
4 & 9{,}782 & $185$ & $484$ & 6 & $484$ & 5 & $1$ & 2 & $0$ & 2 \\
8 & 4{,}891 & $276$ & $649$ & 11 & $651$ & 5 & $-1$ & 3 & $0$ & 2 \\
16 & 2{,}445 & $307$ & $765$ & 11 & $769$ & 6 & $0$ & 2 & $-1$ & 3 \\
32 & 1{,}222 & $323$ & $824$ & 11 & $830$ & 6 & $0$ & 3 & $-2$ & 2 \\
64 & 611 & $309$ & $804$ & 9 & $810$ & 5 & $-1$ & 2 & $-1$ & 3 \\
128 & 305 & $295$ & $671$ & 8 & $672$ & 5 & $-1$ & 4 & $1$ & 3 \\
256 & 152 & $255$ & $452$ & 7 & $453$ & 5 & $-1$ & 2 & $-1$ & 5 \\
\bottomrule
\end{tabular}
\end{table}

%% file: useful_data/auto_top_canonical_vms_rules.tex
\begingroup
\scriptsize
\setlength{\tabcolsep}{4pt}
\renewcommand{\arraystretch}{0.96}
\begin{longtable}{rlp{0.22\linewidth}p{0.22\linewidth}rr}
\caption{Fifteen highest-weight retained BO=2 rules for each Voynich representation, including exact copy. Rank resets within representation and is determined by the unrounded fitted weight $\phi_r$; Support counts mined source-target pairs for the rule. A target may contribute several pairs. Rule names and patterns use transcription codes. Glyphs illustrate the corresponding codes. Colors mark reversible pairs (a rule and its active inverse, which may rank below the rows shown), one color per pair within each representation; exact copy and rules without an active inverse are uncolored.}\label{tab:top_canonical_vms_rules}\\
\toprule
Rank & Rule & Pattern & Glyph & $\phi_r$ & Support \\
\midrule
\endfirsthead
\caption[]{Fifteen highest-weight retained BO=2 rules for each Voynich representation (continued).}\\
\toprule
Rank & Rule & Pattern & Glyph & $\phi_r$ & Support \\
\midrule
\endhead
\bottomrule
\endfoot
\multicolumn{6}{l}{\textit{Voynich EVA}} \\*
1 & \texttt{copy\_full} & exact copy & exact copy & 0.553 & 47{,}792 \\*
\rowcolor{pairA}2 & \texttt{ins\_mid\_e} & $\varnothing \rightarrow$ \texttt{e} & $\varnothing \rightarrow$ \vmsExample{77}{e} & 0.045 & 6{,}778 \\*
\rowcolor{pairA}3 & \texttt{del\_mid\_e} & \texttt{e} $\rightarrow \varnothing$ & \vmsExample{77}{e} $\rightarrow \varnothing$ & 0.036 & 6{,}962 \\*
\rowcolor{pairB}4 & \texttt{ins\_beg\_o} & $\varnothing \rightarrow$ \texttt{o} & $\varnothing \rightarrow$ \vmsExample{82}{o} & 0.015 & 1{,}982 \\*
\rowcolor{pairB}5 & \texttt{del\_beg\_o} & \texttt{o} $\rightarrow \varnothing$ & \vmsExample{82}{o} $\rightarrow \varnothing$ & 0.012 & 1{,}971 \\*
\rowcolor{subA}6 & \texttt{sub\_mid\_k\_to\_t} & \texttt{k} $\rightarrow$ \texttt{t} & \vmsExample{84}{k} $\rightarrow$ \vmsExample{85}{t} & 0.011 & 2{,}800 \\*
7 & \texttt{ins\_beg\_y} & $\varnothing \rightarrow$ \texttt{y} & $\varnothing \rightarrow$ \vmsExample{88}{y} & 0.009 & 918 \\*
\rowcolor{pairE}8 & \texttt{del\_beg\_q} & \texttt{q} $\rightarrow \varnothing$ & \vmsExample{109}{q} $\rightarrow \varnothing$ & 0.009 & 3{,}267 \\*
\rowcolor{pairH}9 & \texttt{ins\_beg\_d} & $\varnothing \rightarrow$ \texttt{d} & $\varnothing \rightarrow$ \vmsExample{110}{d} & 0.009 & 2{,}995 \\*
\rowcolor{pairG}10 & \texttt{ins\_mid\_k} & $\varnothing \rightarrow$ \texttt{k} & $\varnothing \rightarrow$ \vmsExample{84}{k} & 0.009 & 1{,}041 \\*
\rowcolor{pairF}11 & \texttt{del\_mid\_d} & \texttt{d} $\rightarrow \varnothing$ & \vmsExample{110}{d} $\rightarrow \varnothing$ & 0.009 & 4{,}429 \\*
\rowcolor{pairC}12 & \texttt{ins\_mid\_i} & $\varnothing \rightarrow$ \texttt{i} & $\varnothing \rightarrow$ \vmsExample{95}{i} & 0.008 & 3{,}526 \\*
\rowcolor{pairD}13 & \texttt{del\_end\_y} & \texttt{y} $\rightarrow \varnothing$ & \vmsExample{88}{y} $\rightarrow \varnothing$ & 0.008 & 1{,}086 \\*
\rowcolor{pairD}14 & \texttt{ins\_end\_y} & $\varnothing \rightarrow$ \texttt{y} & $\varnothing \rightarrow$ \vmsExample{88}{y} & 0.008 & 1{,}108 \\*
\rowcolor{pairC}15 & \texttt{del\_mid\_i} & \texttt{i} $\rightarrow \varnothing$ & \vmsExample{95}{i} $\rightarrow \varnothing$ & 0.008 & 3{,}601 \\
\addlinespace[2pt]
\multicolumn{6}{l}{\textit{Voynich v101}} \\*
1 & \texttt{copy\_full} & exact copy & exact copy & 0.651 & 66{,}503 \\*
\rowcolor{pairA}2 & \texttt{ins\_mid\_c} & $\varnothing \rightarrow$ \texttt{c} & $\varnothing \rightarrow$ \vmsExample{78}{c} & 0.034 & 4{,}247 \\*
\rowcolor{pairA}3 & \texttt{del\_mid\_c} & \texttt{c} $\rightarrow \varnothing$ & \vmsExample{78}{c} $\rightarrow \varnothing$ & 0.025 & 4{,}326 \\*
\rowcolor{pairB}4 & \texttt{del\_beg\_o} & \texttt{o} $\rightarrow \varnothing$ & \vmsExample{83}{o} $\rightarrow \varnothing$ & 0.014 & 2{,}156 \\*
\rowcolor{pairB}5 & \texttt{ins\_beg\_o} & $\varnothing \rightarrow$ \texttt{o} & $\varnothing \rightarrow$ \vmsExample{83}{o} & 0.013 & 2{,}131 \\*
\rowcolor{pairC}6 & \texttt{del\_beg\_4} & \texttt{4} $\rightarrow \varnothing$ & \vmsExample{118}{4} $\rightarrow \varnothing$ & 0.012 & 3{,}566 \\*
\rowcolor{pairF}7 & \texttt{ins\_mid\_1} & $\varnothing \rightarrow$ \texttt{1} & $\varnothing \rightarrow$ \vmsExample{119}{1} & 0.009 & 983 \\*
\rowcolor{pairD}8 & \texttt{ins\_end\_9} & $\varnothing \rightarrow$ \texttt{9} & $\varnothing \rightarrow$ \vmsExample{89}{9} & 0.009 & 1{,}196 \\*
\rowcolor{pairL}9 & \texttt{ins\_beg\_9} & $\varnothing \rightarrow$ \texttt{9} & $\varnothing \rightarrow$ \vmsExample{89}{9} & 0.008 & 960 \\*
\rowcolor{pairI}10 & \texttt{ins\_beg\_4oh} & $\varnothing \rightarrow$ \texttt{4oh} & $\varnothing \rightarrow$ \vmsExample{120}{4oh} & 0.008 & 4{,}259 \\*
\rowcolor{pairE}11 & \texttt{ins\_mid\_8} & $\varnothing \rightarrow$ \texttt{8} & $\varnothing \rightarrow$ \vmsExample{121}{8} & 0.008 & 3{,}375 \\*
\rowcolor{pairG}12 & \texttt{ins\_beg\_1} & $\varnothing \rightarrow$ \texttt{1} & $\varnothing \rightarrow$ \vmsExample{119}{1} & 0.008 & 738 \\*
\rowcolor{pairE}13 & \texttt{del\_mid\_8} & \texttt{8} $\rightarrow \varnothing$ & \vmsExample{121}{8} $\rightarrow \varnothing$ & 0.008 & 3{,}451 \\*
\rowcolor{pairD}14 & \texttt{del\_end\_9} & \texttt{9} $\rightarrow \varnothing$ & \vmsExample{89}{9} $\rightarrow \varnothing$ & 0.008 & 1{,}221 \\*
\rowcolor{pairC}15 & \texttt{ins\_beg\_4} & $\varnothing \rightarrow$ \texttt{4} & $\varnothing \rightarrow$ \vmsExample{118}{4} & 0.007 & 3{,}450 \\
\addlinespace[2pt]
\multicolumn{6}{l}{\textit{Curve-Line}} \\*
1 & \texttt{copy\_full} & exact copy & exact copy & 0.512 & 47{,}749 \\*
\rowcolor{pairA}2 & \texttt{ins\_mid\_e} & $\varnothing \rightarrow$ \texttt{e} & $\varnothing \rightarrow$ {\hspace{0.3em}\fontsize{8}{8}\selectfont \vmsExample{37}{e}\,} & 0.042 & 6{,}834 \\*
\rowcolor{pairA}3 & \texttt{del\_mid\_e} & \texttt{e} $\rightarrow \varnothing$ & {\hspace{0.3em}\fontsize{8}{8}\selectfont \vmsExample{37}{e}\,} $\rightarrow \varnothing$ & 0.031 & 7{,}033 \\*
\rowcolor{pairB}4 & \texttt{ins\_beg\_o} & $\varnothing \rightarrow$ \texttt{o} & $\varnothing \rightarrow$ {\hspace{0.3em}\fontsize{8}{8}\selectfont \vmsExample{38}{o}\,} & 0.017 & 3{,}151 \\*
\rowcolor{pairD}5 & \texttt{ins\_mid\_ii} & $\varnothing \rightarrow$ \texttt{ii} & $\varnothing \rightarrow$ {\hspace{0.3em}\fontsize{8}{8}\selectfont \vmsExample{39}{ii}\,} & 0.015 & 3{,}352 \\*
\rowcolor{subA}6 & \texttt{sub\_mid\_k\_to\_t} & \texttt{k} $\rightarrow$ \texttt{t} & {\hspace{0.3em}\fontsize{8}{8}\selectfont \vmsExample{40}{k}\,} $\rightarrow$ {\hspace{0.3em}\fontsize{8}{8}\selectfont \vmsExample{41}{t}\,} & 0.015 & 3{,}447 \\*
\rowcolor{subB}7 & \texttt{sub\_end\_\textbackslash{}\_to\_/} & \texttt{\textbackslash{}} $\rightarrow$ \texttt{/} & {\hspace{0.3em}\fontsize{8}{8}\selectfont \vmsExample{42}{\textbackslash{}}\,} $\rightarrow$ {\hspace{0.3em}\fontsize{8}{8}\selectfont \vmsExample{43}{/}\,} & 0.014 & 4{,}231 \\*
\rowcolor{pairE}8 & \texttt{ins\_beg\_d} & $\varnothing \rightarrow$ \texttt{d} & $\varnothing \rightarrow$ {\hspace{0.3em}\fontsize{8}{8}\selectfont \vmsExample{44}{d}\,} & 0.013 & 5{,}392 \\*
\rowcolor{pairB}9 & \texttt{del\_beg\_o} & \texttt{o} $\rightarrow \varnothing$ & {\hspace{0.3em}\fontsize{8}{8}\selectfont \vmsExample{38}{o}\,} $\rightarrow \varnothing$ & 0.013 & 3{,}137 \\*
\rowcolor{pairC}10 & \texttt{ins\_end\_e'\textbackslash{}} & $\varnothing \rightarrow$ \texttt{e'\textbackslash{}} & $\varnothing \rightarrow$ {\hspace{0.3em}\fontsize{8}{8}\selectfont \vmsExample{45}{e'\textbackslash{}}\,} & 0.012 & 1{,}886 \\*
\rowcolor{subC}11 & \texttt{sub\_mid\_\textasciicircum{}\_to\_'/} & \texttt{\textasciicircum{}} $\rightarrow$ \texttt{'/} & {\hspace{0.3em}\fontsize{8}{8}\selectfont \vmsExample{46}{\textasciicircum{}}\,} $\rightarrow$ {\hspace{0.3em}\fontsize{8}{8}\selectfont \vmsExample{47}{'/}\,} & 0.011 & 5{,}466 \\*
\rowcolor{pairC}12 & \texttt{del\_end\_e'\textbackslash{}} & \texttt{e'\textbackslash{}} $\rightarrow \varnothing$ & {\hspace{0.3em}\fontsize{8}{8}\selectfont \vmsExample{45}{e'\textbackslash{}}\,} $\rightarrow \varnothing$ & 0.008 & 1{,}864 \\*
\rowcolor{subD}13 & \texttt{sub\_mid\_e\_to\_oi} & \texttt{e} $\rightarrow$ \texttt{oi} & {\hspace{0.3em}\fontsize{8}{8}\selectfont \vmsExample{37}{e}\,} $\rightarrow$ {\hspace{0.3em}\fontsize{8}{8}\selectfont \vmsExample{48}{oi}\,} & 0.008 & 2{,}709 \\*
\rowcolor{pairF}14 & \texttt{ins\_mid\_d} & $\varnothing \rightarrow$ \texttt{d} & $\varnothing \rightarrow$ {\hspace{0.3em}\fontsize{8}{8}\selectfont \vmsExample{44}{d}\,} & 0.008 & 4{,}305 \\*
\rowcolor{subA}15 & \texttt{sub\_mid\_t\_to\_k} & \texttt{t} $\rightarrow$ \texttt{k} & {\hspace{0.3em}\fontsize{8}{8}\selectfont \vmsExample{41}{t}\,} $\rightarrow$ {\hspace{0.3em}\fontsize{8}{8}\selectfont \vmsExample{40}{k}\,} & 0.008 & 3{,}483 \\
\end{longtable}
\endgroup

%% file: useful_data/auto_stolfi_layer_mass.tex
\begin{table}[H]
\centering
\footnotesize
\caption{Share of edited rule mass (exact copy excluded) under our simplified operational grouping inspired by Stolfi's (2000) crust-mantle-core description, classified from the characters each rule inserts, deletes, or substitutes, for the unrestricted EVA inventories. Blocks are tokenized longest-match-first over the EVA multigraphs (benched gallows count as mixed by construction); a rule whose block mixes layers is counted as mixed. The split is a deterministic classification convention, not a fitted quantity, and complements the \emph{positional} decomposition of Table~\ref{tab:stolfi_style_layers}: position classes describe where in the token an edit falls, while these glyph classes describe which of the operational layers the edited material belongs to.}\label{tab:stolfi_layer_mass}
\begin{tabular}{lrr}
\toprule
Operational glyph layer (after Stolfi) & EVA BO=2 (\%) & EVA BO=3 (\%) \\
\midrule
Mantle (\vmsExample{77}{e}-strings and benches: \vmsExample{77}{e}, \vmsExample{113}{ee}, \vmsExample{104}{ch}, \vmsExample{106}{sh}) & 29.3 & 29.7 \\
Crust (circles, finals, \vmsExample{109}{q}/\vmsExample{82}{o}/\vmsExample{88}{y}/\vmsExample{110}{d}, minims, \ldots) & 48.7 & 48.8 \\
Core (gallows: \vmsExample{84}{k}, \vmsExample{85}{t}, \vmsExample{107}{p}, \vmsExample{108}{f}) & 11.9 & 12.0 \\
Mixed (block spans more than one layer) & 10.1 & 9.5 \\
\bottomrule
\end{tabular}
\end{table}

%% file: useful_data/auto_rule_literature_map.tex
\begingroup
\scriptsize
\setlength{\tabcolsep}{3pt}
\renewcommand{\arraystretch}{1.15}
\begin{longtable}{@{}>{\raggedright\arraybackslash}p{0.14\linewidth}>{\raggedright\arraybackslash}p{0.22\linewidth}>{\raggedright\arraybackslash}p{0.22\linewidth}>{\raggedright\arraybackslash}p{0.34\linewidth}@{}}
\caption{Correspondence between mined BO=2 rule families and previously catalogued Voynich regularities. Mining is unsupervised, but the rule$\leftrightarrow$literature \emph{alignment} shown here is a post-hoc, hand-curated interpretive mapping with $\phi_r$ weights and family totals filled in from the canonical fitted inventories; it is not an automated match. The residual row reports the active edited mass covered by no catalogued family, and the final rows list catalogued families with no active mined counterpart, so coverage can be read in both directions. Mapped families cover \ruleLitCoverageEVAboTwo{} of the EVA and \ruleLitCoverageVoneBoTwo{} of the v101 edited $\phi$-mass. Family totals are computed from unrounded weights.}\label{tab:rule_literature_map}\\
\toprule
Family & EVA BO=2 rules ($\phi_r$) & v101 BO=2 rules ($\phi_r$) & Prior description of the same regularity \\
\midrule
\endfirsthead
\caption[]{Correspondence between mined BO=2 rule families and previously catalogued Voynich regularities (continued).}\\
\toprule
Family & EVA BO=2 rules ($\phi_r$) & v101 BO=2 rules ($\phi_r$) & Prior description of the same regularity \\
\midrule
\endhead
\bottomrule
\endfoot
Exact token repetition & \texttt{copy\_full} 0.553\newline \emph{(total 0.553)} & \texttt{copy\_full} 0.651\newline \emph{(total 0.651)} & Dense neighborhoods of exact repeats within short spans; the copy step of the self-citation process \citep{Timm2014,TimmSchinner2020}. \\
\addlinespace[2pt]
Medial filler \vmsExample{77}{e}/\vmsExample{78}{c} insertion/deletion & \texttt{ins\_mid\_e} 0.045\newline \texttt{del\_mid\_e} 0.036\newline \texttt{ins\_mid\_ee} 0.005\newline \emph{(total 0.086)} & \texttt{ins\_mid\_c} 0.034\newline \texttt{del\_mid\_c} 0.025\newline \texttt{ins\_mid\_cc} 0.002\newline \emph{(total 0.061)} & Timm's \vmsExample{77}{e}-series filler family \citep{Timm2014}; optional mantle material in Stolfi's word grammar \citep{Stolfi2000}; the \vmsExample{79}{edy}-rich profile of Currier~B \citep{Currier1976,ZandbergenCurrierExt}. \\
\addlinespace[2pt]
\vmsExample{80}{qo}/\vmsExample{81}{4o}-prefix attachment/detachment & \texttt{del\_beg\_q} 0.009\newline \texttt{ins\_beg\_q} 0.007\newline \texttt{ins\_beg\_qok} 0.006\newline \texttt{ins\_beg\_qo} 0.006\newline \texttt{del\_beg\_qo} 0.005\newline \texttt{ins\_beg\_qot} 0.004\newline \texttt{del\_beg\_qok} 0.002\newline \emph{(total 0.039)} & \texttt{del\_beg\_4} 0.012\newline \texttt{ins\_beg\_4oh} 0.008\newline \texttt{ins\_beg\_4} 0.007\newline \texttt{del\_beg\_4o} 0.007\newline \texttt{ins\_beg\_4ok} 0.005\newline \texttt{ins\_beg\_4o} 0.005\newline \texttt{del\_beg\_4oh} 0.003\newline \emph{(total 0.047)} & The detachable \vmsExample{80}{qo}-prefix (v101 \vmsExample{81}{4o}) of Voynichese word paradigms \citep{Stolfi1997,ZandbergenA3}; prefix operations in Timm's generation rules \citep{Timm2014,TimmSchinner2020}. \\
\addlinespace[2pt]
Boundary \vmsExample{82}{o}/\vmsExample{83}{o} attachment/detachment & \texttt{ins\_beg\_o} 0.015\newline \texttt{del\_beg\_o} 0.012\newline \emph{(total 0.026)} & \texttt{del\_beg\_o} 0.014\newline \texttt{ins\_beg\_o} 0.013\newline \emph{(total 0.027)} & Optional word-initial \vmsExample{82}{o} in the crust slot of positional word models \citep{Stolfi1997,Zattera2022}; Timm's \vmsExample{82}{o}-prefix group \citep{Timm2014}. \\
\addlinespace[2pt]
Gallows \vmsExample{84}{k}/\vmsExample{85}{t}; \vmsExample{86}{h}/\vmsExample{87}{k} interchange & \texttt{sub\_mid\_k\_to\_t} 0.011\newline \texttt{sub\_mid\_t\_to\_k} 0.005\newline \emph{(total 0.017)} & \texttt{sub\_mid\_h\_to\_k} 0.006\newline \emph{(total 0.006)} & Interchangeability of the gallows glyphs \vmsExample{84}{k}/\vmsExample{85}{t} within otherwise identical words: Timm's gallows similarity group \citep{Timm2014}; the core slot of Stolfi's grammar \citep{Stolfi2000}. \\
\addlinespace[2pt]
Final \vmsExample{88}{y}/\vmsExample{89}{9} exchange with a-series endings & \texttt{del\_end\_y} 0.008\newline \texttt{ins\_end\_y} 0.008\newline \texttt{sub\_end\_y\_to\_ar} 0.005\newline \texttt{sub\_end\_y\_to\_ol} 0.004\newline \texttt{sub\_end\_y\_to\_al} 0.004\newline \texttt{sub\_end\_y\_to\_or} 0.004\newline \texttt{sub\_end\_y\_to\_am} 0.002\newline \emph{(total 0.034)} & \texttt{ins\_end\_9} 0.009\newline \texttt{del\_end\_9} 0.008\newline \texttt{sub\_end\_9\_to\_ay} 0.003\newline \texttt{sub\_end\_9\_to\_am} 0.003\newline \texttt{sub\_end\_9\_to\_ae} 0.002\newline \emph{(total 0.025)} & The word-final paradigm \vmsExample{88}{y} $\leftrightarrow$ \vmsExample{90}{ar}/\vmsExample{91}{or}/\vmsExample{92}{al}/\vmsExample{93}{ol}/\vmsExample{94}{am} (v101 \vmsExample{89}{9}-finals) of Stolfi's suffix slots \citep{Stolfi1997} and the word-paradigm tabulations at voynich.nu \citep{ZandbergenA3}; \vmsExample{88}{y}-deletion noted in community analyses \citep{Agnostic2015}. \\
\addlinespace[2pt]
Minim-series final exchange (\vmsExample{95}{i}) & \texttt{sub\_end\_in\_to\_r} 0.003\newline \texttt{sub\_end\_iin\_to\_l} 0.003\newline \texttt{sub\_end\_iin\_to\_m} 0.002\newline \texttt{sub\_end\_iin\_to\_r} 0.002\newline \emph{(total 0.010)} & - & The \vmsExample{96}{a}+\vmsExample{95}{i}$^{*}$+\{\vmsExample{97}{n},\vmsExample{98}{r},\vmsExample{99}{l},\vmsExample{100}{m}\} final series (\vmsExample{33}{daiin}/\vmsExample{101}{dair}/\vmsExample{102}{dal} families) \citep{Stolfi1997,Timm2014}; not separable in v101, whose alphabet transcribes the minim series as unitary glyphs \citep{Zandbergen2022TransliterationVoynich}. \\
\addlinespace[2pt]
Medial minim-length variation (\vmsExample{95}{i}) & \texttt{ins\_mid\_i} 0.008\newline \texttt{del\_mid\_i} 0.008\newline \emph{(total 0.016)} & - & Length variation inside the \vmsExample{95}{i}-series (\vmsExample{33}{daiin} vs.\ \vmsExample{103}{dain}) \citep{Timm2014}; mirrored at stroke level by the Curve-Line \texttt{ins\_mid\_ii} rule (Appendix~\ref{appendix:canonical_curve_line_rules}). \\
\addlinespace[2pt]
Bench/\vmsExample{77}{e}-series similarity; \vmsExample{104}{ch}/\vmsExample{105}{C} & \texttt{ins\_mid\_ch} 0.006\newline \texttt{del\_mid\_ch} 0.005\newline \texttt{sub\_mid\_e\_to\_ch} 0.004\newline \emph{(total 0.015)} & \texttt{sub\_mid\_c\_to\_C} 0.002\newline \emph{(total 0.002)} & Similarity group linking \vmsExample{77}{e}-strings and the bench glyphs \vmsExample{104}{ch}/\vmsExample{106}{sh} \citep{Timm2014}; sub-glyph composition of benches from curve strokes \citep{Cham2014CurveLineSystem}. \\
\addlinespace[2pt]
\vmsExample{96}{a}/\vmsExample{82}{o} alternation & \texttt{sub\_mid\_a\_to\_o} 0.002\newline \emph{(total 0.002)} & - & Timm's \vmsExample{96}{a}/\vmsExample{82}{o} interchange group \citep{Timm2014}; only the \vmsExample{96}{a}$\to$\vmsExample{82}{o} direction is active above threshold in EVA. \\
\addlinespace[2pt]
Initial \vmsExample{82}{o}/\vmsExample{80}{qo} exchange with \vmsExample{88}{y}; \vmsExample{81}{4o}/\vmsExample{89}{9} & \texttt{sub\_beg\_o\_to\_y} 0.003\newline \texttt{sub\_beg\_qo\_to\_y} 0.003\newline \emph{(total 0.006)} & \texttt{sub\_beg\_4o\_to\_9} 0.005\newline \emph{(total 0.005)} & Positional complementarity of \vmsExample{88}{y} with \vmsExample{82}{o}/\vmsExample{80}{qo} at word boundaries, a role asymmetry documented in slot and symbol-role analyses \citep{Stolfi1997,Matlach2022SymbolRolesRevisited}. \\
\addlinespace[2pt]
\midrule
\emph{Residual (unmapped)} & 50 further active edited rules (total 0.195); largest:\newline \texttt{ins\_beg\_y} 0.009\newline \texttt{ins\_beg\_d} 0.009\newline \texttt{ins\_mid\_k} 0.009\newline \texttt{del\_mid\_d} 0.009\newline \texttt{ins\_mid\_t} 0.008 & 48 further active edited rules (total 0.176) & Active edited rules not covered by any catalogued family above. \\
\addlinespace[2pt]
Gallows \vmsExample{107}{p}/\vmsExample{108}{f} interchange & - & - & Timm's second gallows pair \vmsExample{107}{p}/\vmsExample{108}{f} \citep{Timm2014}: no direct \vmsExample{107}{p}$\leftrightarrow$\vmsExample{108}{f} substitution is active above threshold in either transcription (\vmsExample{107}{p}/\vmsExample{108}{f} occur mainly in paragraph-initial lines, limiting within-window support). \\
\addlinespace[2pt]
Direct \vmsExample{104}{ch}/\vmsExample{106}{sh} substitution & - & - & The bench pair \vmsExample{104}{ch}$\leftrightarrow$\vmsExample{106}{sh} \citep{Timm2014}: related insertions and \vmsExample{77}{e}$\to$\vmsExample{104}{ch} are active, but no active rule is literally encoded as a direct medial \vmsExample{104}{ch}$\leftrightarrow$\vmsExample{106}{sh} substitution under the present LCP/LCS representation. This does not establish absence of \vmsExample{104}{ch}/\vmsExample{106}{sh}-related source-target relations. \\
\addlinespace[2pt]
\end{longtable}
\endgroup

%% file: useful_data/auto_rule_usage_by_currier.tex
\begingroup
\scriptsize
\setlength{\tabcolsep}{2.4pt}
\begin{longtable}{@{}rllrlrrr@{}}
\caption{The 45 highest-weight retained EVA BO=2 edited rules, ranked by unrounded fitted $\phi_r$. A/B entries divide each rule's expected responsibility count by all expected edited-transform uses in that variety; the final exact-copy row instead uses all transform uses. Known-form labels link operations to the B-rich \texttt{qo-}/\texttt{-dy} and A-rich \texttt{ol}/\texttt{or} motifs described in Currier research \citep{Currier1976,BowernLinguistics,ZandbergenCurrierExt}. Bold A/B values mark this correspondence, not significance or agreement in direction. $^\ddagger$ marks a broader single-glyph proxy whose connection requires an appropriate surrounding context. Rules act from source to target; usage shares are not motif frequencies, and even literal motif operations can have a different A/B ordering. Aggregate inference remains separate (Table~\ref{tab:regional_inference}).}\label{tab:rule_usage_by_currier}\\
\toprule
Rank & EVA BO=2 rule & Glyph & $\phi_r$ & Known form & Currier A (\%) & Currier B (\%) & B/A \\
\midrule
\endfirsthead
\caption[]{The 45 highest-weight retained EVA BO=2 edited rules (continued).}\\
\toprule
Rank & EVA BO=2 rule & Glyph & $\phi_r$ & Known form & Currier A (\%) & Currier B (\%) & B/A \\
\midrule
\endhead
1 & \texttt{ins\_mid\_e} & $\varnothing \rightarrow$ \vmsExample{77}{e} & 0.045 & - & 9.9 & 9.8 & 1.00 \\
2 & \texttt{del\_mid\_e} & \vmsExample{77}{e} $\rightarrow \varnothing$ & 0.036 & - & 7.3 & 8.7 & 1.20 \\
3 & \texttt{ins\_beg\_o} & $\varnothing \rightarrow$ \vmsExample{82}{o} & 0.015 & - & 3.5 & 3.1 & 0.88 \\
4 & \texttt{del\_beg\_o} & \vmsExample{82}{o} $\rightarrow \varnothing$ & 0.012 & - & 2.1 & 3.0 & 1.40 \\
5 & \texttt{sub\_mid\_k\_to\_t} & \vmsExample{84}{k} $\rightarrow$ \vmsExample{85}{t} & 0.011 & - & 2.1 & 2.8 & 1.38 \\
6 & \texttt{ins\_beg\_y} & $\varnothing \rightarrow$ \vmsExample{88}{y} & 0.009 & - & 3.0 & 1.5 & 0.48 \\
7 & \texttt{del\_beg\_q} & \vmsExample{109}{q} $\rightarrow \varnothing$ & 0.009 & \texttt{qo-}$^\ddagger$ [\vmsExample{80}{qo}] & \textbf{1.4} & \textbf{2.6} & 1.85 \\
8 & \texttt{ins\_beg\_d} & $\varnothing \rightarrow$ \vmsExample{110}{d} & 0.009 & - & 2.3 & 1.7 & 0.76 \\
9 & \texttt{ins\_mid\_k} & $\varnothing \rightarrow$ \vmsExample{84}{k} & 0.009 & - & 2.4 & 1.7 & 0.73 \\
10 & \texttt{del\_mid\_d} & \vmsExample{110}{d} $\rightarrow \varnothing$ & 0.009 & \texttt{-dy}$^\ddagger$ [\vmsExample{14}{dy}] & \textbf{0.9} & \textbf{2.7} & 2.99 \\
11 & \texttt{ins\_mid\_i} & $\varnothing \rightarrow$ \vmsExample{95}{i} & 0.008 & - & 1.4 & 2.3 & 1.60 \\
12 & \texttt{del\_end\_y} & \vmsExample{88}{y} $\rightarrow \varnothing$ & 0.008 & - & 1.6 & 1.8 & 1.10 \\
13 & \texttt{ins\_end\_y} & $\varnothing \rightarrow$ \vmsExample{88}{y} & 0.008 & - & 2.0 & 1.2 & 0.60 \\
14 & \texttt{del\_mid\_i} & \vmsExample{95}{i} $\rightarrow \varnothing$ & 0.008 & - & 1.8 & 2.1 & 1.19 \\
15 & \texttt{ins\_mid\_t} & $\varnothing \rightarrow$ \vmsExample{85}{t} & 0.008 & - & 2.8 & 1.0 & 0.35 \\
16 & \texttt{ins\_mid\_d} & $\varnothing \rightarrow$ \vmsExample{110}{d} & 0.007 & \texttt{-dy}$^\ddagger$ [\vmsExample{14}{dy}] & \textbf{0.8} & \textbf{2.1} & 2.64 \\
17 & \texttt{ins\_beg\_q} & $\varnothing \rightarrow$ \vmsExample{109}{q} & 0.007 & \texttt{qo-}$^\ddagger$ [\vmsExample{80}{qo}] & \textbf{1.2} & \textbf{1.9} & 1.50 \\
18 & \texttt{ins\_mid\_o} & $\varnothing \rightarrow$ \vmsExample{82}{o} & 0.007 & - & 1.5 & 1.5 & 1.02 \\
19 & \texttt{ins\_mid\_ch} & $\varnothing \rightarrow$ \vmsExample{104}{ch} & 0.006 & - & 1.7 & 1.2 & 0.70 \\
20 & \texttt{ins\_beg\_qok} & $\varnothing \rightarrow$ \vmsExample{111}{qok} & 0.006 & \texttt{qo-} [\vmsExample{80}{qo}] & \textbf{1.5} & \textbf{1.4} & 0.95 \\
21 & \texttt{ins\_beg\_ch} & $\varnothing \rightarrow$ \vmsExample{104}{ch} & 0.006 & - & 1.7 & 1.2 & 0.70 \\
22 & \texttt{ins\_beg\_qo} & $\varnothing \rightarrow$ \vmsExample{80}{qo} & 0.006 & \texttt{qo-} [\vmsExample{80}{qo}] & \textbf{1.7} & \textbf{1.1} & 0.66 \\
23 & \texttt{ins\_beg\_t} & $\varnothing \rightarrow$ \vmsExample{85}{t} & 0.006 & - & 1.6 & 1.1 & 0.66 \\
24 & \texttt{ins\_beg\_l} & $\varnothing \rightarrow$ \vmsExample{99}{l} & 0.005 & - & 0.4 & 2.1 & 5.88 \\
25 & \texttt{ins\_mid\_od} & $\varnothing \rightarrow$ \vmsExample{112}{od} & 0.005 & - & 1.3 & 1.0 & 0.78 \\
26 & \texttt{ins\_mid\_ee} & $\varnothing \rightarrow$ \vmsExample{113}{ee} & 0.005 & - & 1.4 & 0.9 & 0.65 \\
27 & \texttt{ins\_beg\_ol} & $\varnothing \rightarrow$ \vmsExample{93}{ol} & 0.005 & - & 0.9 & 1.3 & 1.43 \\
28 & \texttt{sub\_mid\_t\_to\_k} & \vmsExample{85}{t} $\rightarrow$ \vmsExample{84}{k} & 0.005 & - & 1.1 & 1.1 & 1.02 \\
29 & \texttt{del\_mid\_ch} & \vmsExample{104}{ch} $\rightarrow \varnothing$ & 0.005 & - & 2.0 & 0.6 & 0.28 \\
30 & \texttt{ins\_end\_dy} & $\varnothing \rightarrow$ \vmsExample{14}{dy} & 0.005 & \texttt{-dy} [\vmsExample{14}{dy}] & \textbf{1.3} & \textbf{0.7} & 0.53 \\
31 & \texttt{ins\_beg\_k} & $\varnothing \rightarrow$ \vmsExample{84}{k} & 0.005 & - & 1.8 & 0.7 & 0.41 \\
32 & \texttt{sub\_end\_y\_to\_ar} & \vmsExample{88}{y} $\rightarrow$ \vmsExample{90}{ar} & 0.005 & - & 0.9 & 1.2 & 1.31 \\
33 & \texttt{del\_beg\_qo} & \vmsExample{80}{qo} $\rightarrow \varnothing$ & 0.005 & \texttt{qo-} [\vmsExample{80}{qo}] & \textbf{0.8} & \textbf{1.3} & 1.63 \\
34 & \texttt{ins\_beg\_che} & $\varnothing \rightarrow$ \vmsExample{114}{che} & 0.005 & - & 0.7 & 1.2 & 1.82 \\
35 & \texttt{ins\_beg\_s} & $\varnothing \rightarrow$ \vmsExample{115}{s} & 0.004 & - & 1.1 & 0.9 & 0.82 \\
36 & \texttt{ins\_beg\_ot} & $\varnothing \rightarrow$ \vmsExample{116}{ot} & 0.004 & - & 1.3 & 0.6 & 0.49 \\
37 & \texttt{sub\_end\_y\_to\_ol} & \vmsExample{88}{y} $\rightarrow$ \vmsExample{93}{ol} & 0.004 & \texttt{ol} [\vmsExample{93}{ol}] & \textbf{1.1} & \textbf{0.8} & 0.65 \\
38 & \texttt{ins\_beg\_p} & $\varnothing \rightarrow$ \vmsExample{107}{p} & 0.004 & - & 0.9 & 1.0 & 1.12 \\
39 & \texttt{ins\_beg\_qot} & $\varnothing \rightarrow$ \vmsExample{117}{qot} & 0.004 & \texttt{qo-} [\vmsExample{80}{qo}] & \textbf{1.2} & \textbf{0.8} & 0.71 \\
40 & \texttt{ins\_mid\_l} & $\varnothing \rightarrow$ \vmsExample{99}{l} & 0.004 & - & 0.4 & 1.2 & 3.37 \\
41 & \texttt{sub\_end\_y\_to\_al} & \vmsExample{88}{y} $\rightarrow$ \vmsExample{92}{al} & 0.004 & - & 0.6 & 1.0 & 1.72 \\
42 & \texttt{sub\_mid\_e\_to\_ch} & \vmsExample{77}{e} $\rightarrow$ \vmsExample{104}{ch} & 0.004 & - & 0.5 & 0.9 & 1.89 \\
43 & \texttt{sub\_end\_dy\_to\_s} & \vmsExample{14}{dy} $\rightarrow$ \vmsExample{115}{s} & 0.004 & \texttt{-dy} [\vmsExample{14}{dy}] & \textbf{0.6} & \textbf{0.8} & 1.46 \\
44 & \texttt{sub\_end\_y\_to\_or} & \vmsExample{88}{y} $\rightarrow$ \vmsExample{91}{or} & 0.004 & \texttt{or} [\vmsExample{91}{or}] & \textbf{1.2} & \textbf{0.7} & 0.58 \\
45 & \texttt{del\_mid\_o} & \vmsExample{82}{o} $\rightarrow \varnothing$ & 0.003 & - & 1.0 & 0.7 & 0.66 \\
\midrule
- & \texttt{copy\_full} & - & - & - & 54.3 & 56.1 & 1.03 \\
\bottomrule
\end{longtable}
\endgroup

%% file: useful_data/auto_symmetry_table.tex
\begin{table}[htbp]
\centering
\scriptsize
\caption{Directional symmetry of the BO=2 and BO=3 edited-rule inventories. A \emph{reversible pair} is a rule and its exact inverse both active above threshold: an insertion and the matching deletion at the same position (e.g.\ \texttt{ins\_mid\_e} with \texttt{del\_mid\_e}), or a substitution and its reverse (e.g.\ \texttt{sub\_end\_n\_to\_r} with \texttt{sub\_end\_r\_to\_n}). ``Edited'' is the number of active edited rules (excluding exact copy); ``Pairs'' counts distinct reversible pairs (insertion-deletion / substitution); ``Paired~\%'' is the share of edited rules that lie in some pair; ``Reversible weight'' is the summed fitted weight of paired rules; ``Weight~\%'' is that weight as a fraction of total edited fitted rule weight.}\label{tab:rule_symmetry}
\begin{tabular}{lrrcrrr}
\toprule
Source & BO & Edited & Pairs & Paired \% & Reversible weight & Weight \% \\
\midrule
\multicolumn{7}{l}{\textit{Voynich}} \\
\rowcolor{vmsRowColor}Voynich EVA & 2 & 83 & 18 (17/1) & 43 & 0.288 & 65 \\
\rowcolor{vmsRowColor} & 3 & 82 & 18 (17/1) & 44 & 0.288 & 65 \\
\rowcolor{vmsRowColor}Voynich v101 & 2 & 68 & 15 (15/0) & 44 & 0.239 & 68 \\
\rowcolor{vmsRowColor} & 3 & 68 & 15 (15/0) & 44 & 0.238 & 68 \\
\rowcolor{vmsRowColor}Curve-Line & 2 & 87 & 21 (12/9) & 48 & 0.332 & 68 \\
\rowcolor{vmsRowColor} & 3 & 85 & 20 (12/8) & 47 & 0.322 & 66 \\
\addlinespace[2pt]
\multicolumn{7}{l}{\textit{Procedural}} \\
\rowcolor{procRowColor}Timm & 2 & 68 & 14 (12/2) & 41 & 0.193 & 55 \\
\rowcolor{procRowColor} & 3 & 67 & 14 (12/2) & 42 & 0.193 & 55 \\
\addlinespace[2pt]
\multicolumn{7}{l}{\textit{Cipher}} \\
\rowcolor{cipherRowColor}Naibbe & 2 & 87 & 15 (14/1) & 34 & 0.234 & 56 \\
\rowcolor{cipherRowColor} & 3 & 82 & 13 (12/1) & 32 & 0.245 & 55 \\
\addlinespace[2pt]
\multicolumn{7}{l}{\textit{European}} \\
\rowcolor{natLangRowColor}English & 2 & 9 & 1 (1/0) & 22 & 0.013 & 50 \\
\rowcolor{natLangRowColor} & 3 & 7 & 1 (1/0) & 29 & 0.013 & 57 \\
\rowcolor{natLangRowColor}German & 2 & 21 & 6 (6/0) & 57 & 0.078 & 80 \\
\rowcolor{natLangRowColor} & 3 & 18 & 5 (5/0) & 56 & 0.073 & 79 \\
\rowcolor{natLangRowColor}Latin & 2 & 19 & 7 (4/3) & 74 & 0.063 & 84 \\
\rowcolor{natLangRowColor} & 3 & 19 & 7 (4/3) & 74 & 0.062 & 85 \\
\rowcolor{natLangRowColor}Italian & 2 & 16 & 6 (3/3) & 75 & 0.040 & 79 \\
\rowcolor{natLangRowColor} & 3 & 16 & 6 (3/3) & 75 & 0.039 & 79 \\
\addlinespace[2pt]
\multicolumn{7}{l}{\textit{Semitic}} \\
\rowcolor{arabicHebrewRowColor}Hebrew & 2 & 27 & 10 (10/0) & 74 & 0.131 & 88 \\
\rowcolor{arabicHebrewRowColor} & 3 & 25 & 10 (10/0) & 80 & 0.130 & 91 \\
\bottomrule
\end{tabular}
\end{table}

%% file: useful_data/auto_synthetic_validation_table.tex
\begin{center}
\captionsetup{type=table}
\scriptsize
\setlength{\tabcolsep}{3pt}
\caption{Rule recovery of the synthetic positive controls at BO=2 and BO=3. \Gen{10}, \Gen{50} and \Gen{90} use their selected history windows $W$ and complexity coefficients $\lambda$. These corpora embed ground-truth single-block edit rules at configured rates $\pi_{\mathrm{gen}}\in\{0.10,0.50,0.90\}$. $\pi_{\mathrm{train}}$ is the EM-fitted training-set transform gate. MiningRec/MiningPrec are exact-match recall/precision of the candidate mining stage against the embedded ground-truth rule set (before EM pruning); they do not depend on BO. EMPrec/EMRec are the same after EM selection. True-rule $\phi$ is the fitted rule-probability weight on correctly detected ground-truth rules. FreqRec is the frequency-weighted recall of embedded rule occurrences, with rule frequencies counted over the 40{,}000-token generated corpus. These rule-recovery quantities are not held-out channel masses. $^{\S}$IterLearn uses a separate BO=2 validation fit with $W=400$, $\lambda=3.00$ (499 permutation and 100 bootstrap replicates), with rule frequencies counted over its training split.}\label{tab:synthetic_validation}
\begin{tabular}{@{}lrrrrrrrrrrr@{}}
\toprule
Corpus & BO & $W$ & $\lambda$ & $\pi_{\mathrm{gen}}$ & $\pi_{\mathrm{train}}$ & MiningRec & MiningPrec & EMPrec & EMRec & True-rule $\phi$ & FreqRec \\
\midrule
Gen10 & 2 & 250 & 3.00 & 0.100 & 0.704 & 0.789 & 0.066 & 0.529 & 0.474 & 0.124 & 0.956 \\
 & 3 & 250 & 3.00 & 0.100 & 0.701 & 0.789 & 0.066 & 0.643 & 0.474 & 0.125 & 0.956 \\
Gen50 & 2 & 400 & 1.00 & 0.500 & 0.806 & 0.800 & 0.014 & 0.667 & 0.600 & 0.506 & 0.980 \\
 & 3 & 400 & 3.00 & 0.500 & 0.806 & 0.800 & 0.014 & 0.667 & 0.600 & 0.506 & 0.980 \\
Gen90 & 2 & 400 & 3.00 & 0.900 & 0.911 & 0.800 & 0.009 & 0.722 & 0.650 & 0.799 & 0.990 \\
 & 3 & 400 & 3.00 & 0.900 & 0.911 & 0.800 & 0.009 & 0.722 & 0.650 & 0.799 & 0.990 \\
IterLearn$^{\S}$ & 2 & 400 & 3.00 & - & 0.719 & 1.000 & 0.003 & 0.219 & 0.875 & 0.267 & 0.990 \\
\bottomrule
\end{tabular}
\end{center}

%% file: useful_data/auto_regional_inference_full.tex
\begingroup
\scriptsize
\setlength{\tabcolsep}{3pt}
\renewcommand{\arraystretch}{1.51}
\hyphenpenalty=10000
\begin{longtable}{@{}>{\raggedright\arraybackslash}p{2.35cm}rl>{\raggedright\arraybackslash}p{4.6cm}c@{\hspace{1em}}r@{\hspace{1em}}r@{}}
\caption{Complete regional fixed-fit inference for normalized candidate-conditioned explanation responsibility, grouped by transcription and background order. Effect is an adjusted coefficient except for the hand/topic omnibus partial $R^2$ rows. Currier, hand, and topic are separate associations, not independent or causal effects. CI uses the selected block; $L_{1/2}/L/L_2$ gives half/selected/double-block sensitivity, and raw $p_{sens}$ is the corresponding unadjusted $p$-value range (one value when all three agree). $p_H$ applies only to the selected-block value and is Holm-adjusted across the 60-test family.}\label{tab:regional_inference_full}\\
\toprule
Test & Effect & 95\% CI & Availability & $L_{1/2}/L/L_2$ & $p_H$ & raw $p_{sens}$ \\
\midrule
\endfirsthead
\caption[]{Complete regional fixed-fit inference (continued).}\\
\toprule
Test & Effect & 95\% CI & Availability & $L_{1/2}/L/L_2$ & $p_H$ & raw $p_{sens}$ \\
\midrule
\endhead
\bottomrule
\endfoot
\multicolumn{7}{@{}l}{\textit{EVA BO=2}} \\*
Currier B$-$A & $+0.043$ & $[+0.015,+0.071]$ & A=114, B=84, unknown=29 & 7/15/30 & $0.1026$ & $0.0045$ to $0.0090$ \\*
Hand partial $R^2$ & $0.204$ & $[0.110,0.384]$ & 1=98, 2=46, 3=33, 4=41, 5=8, unknown=1 & 12/24/48 & $0.0105$ & $0.0003$ to $0.0008$ \\*
Topic partial $R^2$ & $0.241$ & $[0.151,0.406]$ & astro=8, bio=19, cosmo=10, herbal=129, pharma=15, text-only=31, unknown=15 & 12/24/48 & $0.0432$ & $0.0009$ to $0.0032$ \\*
Folio end$-$beginning & $+0.053$ & $[+0.034,+0.070]$ & beginning=227, end=225, paired=225 & 4/9/18 & $0.0060$ & $0.0001$ \\*
Folio middle$-$edge mean & $+0.004$ & $[-0.007,+0.014]$ & beginning=227, middle=227, end=225, paired=225 & 1/3/6 & $1.0000$ & $0.5024$ to $0.5318$ \\*
Line initial$-$medial & $-0.122$ & $[-0.140,-0.102]$ & initial-minus-medial=226, lines=4219, paired=226 & 1/3/6 & $0.0060$ & $0.0001$ \\*
Line final$-$medial & $-0.162$ & $[-0.181,-0.141]$ & final-minus-medial=226, lines=4219, paired=226 & 1/3/6 & $0.0060$ & $0.0001$ \\*
Folio length ($\beta_{1\,\mathrm{SD}}$) & $+0.039$ & $[+0.020,+0.057]$ & labels=227 & 12/24/48 & $0.0312$ & $0.0006$ to $0.0085$ \\*
Mean token length ($\beta_{1\,\mathrm{SD}}$) & $-0.029$ & $[-0.041,-0.016]$ & labels=227 & 12/24/48 & $0.0074$ & $0.0001$ to $0.0002$ \\*
Text-only$-$illustrated & $+0.014$ & $[-0.051,+0.079]$ & illustrated=181, text-only=31, unknown=15 & 12/24/48 & $1.0000$ & $0.6446$ to $0.6705$ \\
\addlinespace[0.12cm]
\multicolumn{7}{@{}l}{\textit{EVA BO=3}} \\*
Currier B$-$A & $+0.043$ & $[+0.015,+0.071]$ & A=114, B=84, unknown=29 & 7/15/30 & $0.0931$ & $0.0041$ to $0.0103$ \\*
Hand partial $R^2$ & $0.203$ & $[0.112,0.380]$ & 1=98, 2=46, 3=33, 4=41, 5=8, unknown=1 & 12/24/48 & $0.0210$ & $0.0003$ to $0.0007$ \\*
Topic partial $R^2$ & $0.240$ & $[0.151,0.406]$ & astro=8, bio=19, cosmo=10, herbal=129, pharma=15, text-only=31, unknown=15 & 12/24/48 & $0.0437$ & $0.0013$ to $0.0023$ \\*
Folio end$-$beginning & $+0.053$ & $[+0.035,+0.070]$ & beginning=227, end=225, paired=225 & 4/9/18 & $0.0060$ & $0.0001$ \\*
Folio middle$-$edge mean & $+0.003$ & $[-0.007,+0.014]$ & beginning=227, middle=227, end=225, paired=225 & 1/3/6 & $1.0000$ & $0.5202$ to $0.5501$ \\*
Line initial$-$medial & $-0.122$ & $[-0.141,-0.102]$ & initial-minus-medial=226, lines=4219, paired=226 & 1/3/6 & $0.0060$ & $0.0001$ \\*
Line final$-$medial & $-0.160$ & $[-0.179,-0.139]$ & final-minus-medial=226, lines=4219, paired=226 & 1/3/6 & $0.0060$ & $0.0001$ \\*
Folio length ($\beta_{1\,\mathrm{SD}}$) & $+0.039$ & $[+0.020,+0.057]$ & labels=227 & 12/24/48 & $0.0261$ & $0.0005$ to $0.0089$ \\*
Mean token length ($\beta_{1\,\mathrm{SD}}$) & $-0.029$ & $[-0.042,-0.017]$ & labels=227 & 12/24/48 & $0.0060$ & $0.0001$ to $0.0002$ \\*
Text-only$-$illustrated & $+0.013$ & $[-0.053,+0.079]$ & illustrated=181, text-only=31, unknown=15 & 12/24/48 & $1.0000$ & $0.6714$ to $0.6924$ \\
\addlinespace[0.12cm]
\multicolumn{7}{@{}l}{\textit{v101 BO=2}} \\*
Currier B$-$A & $+0.038$ & $[+0.010,+0.066]$ & A=114, B=84, unknown=28 & 4/9/18 & $0.1778$ & $0.0089$ to $0.0263$ \\*
Hand partial $R^2$ & $0.221$ & $[0.134,0.383]$ & 1=98, 2=46, 3=32, 4=41, 5=8, unknown=1 & 13/27/54 & $0.0160$ & $0.0002$ to $0.0028$ \\*
Topic partial $R^2$ & $0.297$ & $[0.230,0.431]$ & astro=8, bio=19, cosmo=10, herbal=129, pharma=15, text-only=31, unknown=14 & 13/27/54 & $0.0074$ & $0.0002$ to $0.0032$ \\*
Folio end$-$beginning & $+0.050$ & $[+0.030,+0.065]$ & beginning=226, end=225, paired=225 & 3/6/12 & $0.0060$ & $0.0001$ \\*
Folio middle$-$edge mean & $+0.008$ & $[-0.004,+0.022]$ & beginning=226, middle=226, end=225, paired=225 & 1/3/6 & $1.0000$ & $0.1875$ to $0.2667$ \\*
Line initial$-$medial & $-0.102$ & $[-0.123,-0.080]$ & initial-minus-medial=226, lines=4212, paired=226 & 1/3/6 & $0.0060$ & $0.0001$ \\*
Line final$-$medial & $-0.144$ & $[-0.167,-0.119]$ & final-minus-medial=226, lines=4212, paired=226 & 1/3/6 & $0.0060$ & $0.0001$ \\*
Folio length ($\beta_{1\,\mathrm{SD}}$) & $+0.038$ & $[+0.016,+0.060]$ & labels=226 & 13/27/54 & $0.1026$ & $0.0032$ to $0.0138$ \\*
Mean token length ($\beta_{1\,\mathrm{SD}}$) & $-0.029$ & $[-0.043,-0.014]$ & labels=226 & 13/27/54 & $0.0186$ & $0.0003$ to $0.0006$ \\*
Text-only$-$illustrated & $-0.005$ & $[-0.078,+0.064]$ & illustrated=181, text-only=31, unknown=14 & 13/27/54 & $1.0000$ & $0.8751$ to $0.9001$ \\
\addlinespace[0.12cm]
\multicolumn{7}{@{}l}{\textit{v101 BO=3}} \\*
Currier B$-$A & $+0.038$ & $[+0.010,+0.065]$ & A=114, B=84, unknown=28 & 4/9/18 & $0.1778$ & $0.0097$ to $0.0294$ \\*
Hand partial $R^2$ & $0.222$ & $[0.137,0.381]$ & 1=98, 2=46, 3=32, 4=41, 5=8, unknown=1 & 13/27/54 & $0.0261$ & $0.0002$ to $0.0029$ \\*
Topic partial $R^2$ & $0.298$ & $[0.231,0.434]$ & astro=8, bio=19, cosmo=10, herbal=129, pharma=15, text-only=31, unknown=14 & 13/27/54 & $0.0132$ & $0.0003$ to $0.0040$ \\*
Folio end$-$beginning & $+0.050$ & $[+0.031,+0.066]$ & beginning=226, end=225, paired=225 & 3/6/12 & $0.0060$ & $0.0001$ \\*
Folio middle$-$edge mean & $+0.008$ & $[-0.005,+0.022]$ & beginning=226, middle=226, end=225, paired=225 & 1/3/6 & $1.0000$ & $0.1947$ to $0.2630$ \\*
Line initial$-$medial & $-0.103$ & $[-0.125,-0.081]$ & initial-minus-medial=226, lines=4212, paired=226 & 1/3/6 & $0.0060$ & $0.0001$ \\*
Line final$-$medial & $-0.143$ & $[-0.166,-0.119]$ & final-minus-medial=226, lines=4212, paired=226 & 1/3/6 & $0.0060$ & $0.0001$ \\*
Folio length ($\beta_{1\,\mathrm{SD}}$) & $+0.038$ & $[+0.016,+0.060]$ & labels=226 & 13/27/54 & $0.1026$ & $0.0037$ to $0.0149$ \\*
Mean token length ($\beta_{1\,\mathrm{SD}}$) & $-0.029$ & $[-0.043,-0.015]$ & labels=226 & 13/27/54 & $0.0105$ & $0.0003$ to $0.0005$ \\*
Text-only$-$illustrated & $-0.005$ & $[-0.076,+0.066]$ & illustrated=181, text-only=31, unknown=14 & 13/27/54 & $1.0000$ & $0.8715$ to $0.8983$ \\
\addlinespace[0.12cm]
\multicolumn{7}{@{}l}{\textit{Curve-Line BO=2}} \\*
Currier B$-$A & $+0.038$ & $[+0.014,+0.063]$ & A=114, B=84, unknown=29 & 7/15/30 & $0.1026$ & $0.0031$ to $0.0079$ \\*
Hand partial $R^2$ & $0.258$ & $[0.163,0.433]$ & 1=98, 2=46, 3=33, 4=41, 5=8, unknown=1 & 12/24/48 & $0.0060$ & $0.0001$ to $0.0002$ \\*
Topic partial $R^2$ & $0.303$ & $[0.201,0.452]$ & astro=8, bio=19, cosmo=10, herbal=129, pharma=15, text-only=31, unknown=15 & 12/24/48 & $0.0325$ & $0.0010$ to $0.0013$ \\*
Folio end$-$beginning & $+0.051$ & $[+0.034,+0.065]$ & beginning=227, end=225, paired=225 & 1/3/6 & $0.0060$ & $0.0001$ \\*
Folio middle$-$edge mean & $+0.010$ & $[-0.001,+0.020]$ & beginning=227, middle=227, end=225, paired=225 & 1/3/6 & $0.8736$ & $0.0728$ to $0.1040$ \\*
Line initial$-$medial & $-0.120$ & $[-0.139,-0.101]$ & initial-minus-medial=226, lines=4219, paired=226 & 1/3/6 & $0.0060$ & $0.0001$ \\*
Line final$-$medial & $-0.116$ & $[-0.133,-0.099]$ & final-minus-medial=226, lines=4219, paired=226 & 1/3/6 & $0.0060$ & $0.0001$ \\*
Folio length ($\beta_{1\,\mathrm{SD}}$) & $+0.038$ & $[+0.018,+0.057]$ & labels=227 & 12/24/48 & $0.0440$ & $0.0012$ to $0.0149$ \\*
Mean token length ($\beta_{1\,\mathrm{SD}}$) & $-0.035$ & $[-0.046,-0.025]$ & labels=227 & 12/24/48 & $0.0060$ & $0.0001$ \\*
Text-only$-$illustrated & $+0.003$ & $[-0.060,+0.066]$ & illustrated=181, text-only=31, unknown=15 & 12/24/48 & $1.0000$ & $0.9202$ to $0.9287$ \\
\addlinespace[0.12cm]
\multicolumn{7}{@{}l}{\textit{Curve-Line BO=3}} \\*
Currier B$-$A & $+0.040$ & $[+0.015,+0.065]$ & A=114, B=84, unknown=29 & 7/15/30 & $0.0920$ & $0.0019$ to $0.0096$ \\*
Hand partial $R^2$ & $0.261$ & $[0.166,0.437]$ & 1=98, 2=46, 3=33, 4=41, 5=8, unknown=1 & 12/24/48 & $0.0060$ & $0.0001$ to $0.0005$ \\*
Topic partial $R^2$ & $0.304$ & $[0.205,0.453]$ & astro=8, bio=19, cosmo=10, herbal=129, pharma=15, text-only=31, unknown=15 & 12/24/48 & $0.0261$ & $0.0005$ to $0.0009$ \\*
Folio end$-$beginning & $+0.051$ & $[+0.035,+0.066]$ & beginning=227, end=225, paired=225 & 1/3/6 & $0.0060$ & $0.0001$ \\*
Folio middle$-$edge mean & $+0.010$ & $[-0.002,+0.022]$ & beginning=227, middle=227, end=225, paired=225 & 3/6/12 & $0.9724$ & $0.0523$ to $0.1110$ \\*
Line initial$-$medial & $-0.118$ & $[-0.135,-0.099]$ & initial-minus-medial=226, lines=4219, paired=226 & 1/3/6 & $0.0060$ & $0.0001$ \\*
Line final$-$medial & $-0.119$ & $[-0.136,-0.102]$ & final-minus-medial=226, lines=4219, paired=226 & 1/3/6 & $0.0060$ & $0.0001$ \\*
Folio length ($\beta_{1\,\mathrm{SD}}$) & $+0.038$ & $[+0.018,+0.057]$ & labels=227 & 12/24/48 & $0.0441$ & $0.0014$ to $0.0153$ \\*
Mean token length ($\beta_{1\,\mathrm{SD}}$) & $-0.035$ & $[-0.045,-0.025]$ & labels=227 & 12/24/48 & $0.0060$ & $0.0001$ \\*
Text-only$-$illustrated & $+0.003$ & $[-0.061,+0.067]$ & illustrated=181, text-only=31, unknown=15 & 12/24/48 & $1.0000$ & $0.9182$ to $0.9220$ \\
\end{longtable}
\endgroup

%% file: useful_data/auto_zipf_analysis_table.tex
\begin{table}[H]
\centering
\scriptsize
\caption{Concentration of fitted rule weights at BO=2. The active-rule count includes only finally retained rules with unrounded $\phi_r>0.001$. Top-$k$ columns report the cumulative $\phi$-weight share of the $k$ largest rules (top-1 is almost always \texttt{copy\_full}). Zipf $\alpha$ is minus the OLS slope of $\log \phi_r$ on $\log(\mathrm{rank})$ fit over an interior rank window (ranks 6 through $\min(n,\max(11,n-5))$ for $n$ active rules), matching the fit used for Figure~\ref{fig:zipf_rules}; $R^2$ is the fit's coefficient of determination on that window. Sources with fewer than 10 active rules do not support a stable interior-window fit and are marked ``-''.}\label{tab:zipf_analysis}
\begin{tabular}{lrrrrrr}
\toprule
Source & Active rules & Top-1 share & Top-5 cum.\ & Top-10 cum.\ & Zipf $\alpha$ & $R^2$ \\
\midrule
\multicolumn{7}{l}{\textit{Voynich}} \\
\rowcolor{vmsRowColor}Voynich EVA & 84 & 0.553 & 0.661 & 0.708 & 0.70 & 0.961 \\
\rowcolor{vmsRowColor}Voynich v101 & 69 & 0.651 & 0.737 & 0.784 & 0.82 & 0.942 \\
\rowcolor{vmsRowColor}Curve-Line & 88 & 0.512 & 0.617 & 0.684 & 0.82 & 0.970 \\
\addlinespace[2pt]
\multicolumn{7}{l}{\textit{Procedural}} \\
\rowcolor{procRowColor}Timm & 69 & 0.649 & 0.716 & 0.775 & 0.98 & 0.966 \\
\addlinespace[2pt]
\multicolumn{7}{l}{\textit{Cipher}} \\
\rowcolor{cipherRowColor}Naibbe & 88 & 0.581 & 0.667 & 0.717 & 0.75 & 0.968 \\
\addlinespace[2pt]
\multicolumn{7}{l}{\textit{Synthetic}} \\
\rowcolor{pureSynthRowColor}Gen10 & 18 & 0.861 & 0.963 & 0.987 & 1.99 & 0.947 \\
\rowcolor{pureSynthRowColor}Gen50 & 19 & 0.444 & 0.857 & 0.963 & 2.48 & 0.958 \\
\rowcolor{pureSynthRowColor}Gen90 & 19 & 0.353 & 0.691 & 0.924 & 2.34 & 0.741 \\
\rowcolor{pureSynthRowColor}IterLearn & 33 & 0.475 & 0.764 & 0.905 & 1.93 & 0.976 \\
\addlinespace[2pt]
\multicolumn{7}{l}{\textit{European}} \\
\rowcolor{natLangRowColor}English & 10 & 0.974 & 0.992 & 1.000 & 0.62 & 0.890 \\
\rowcolor{natLangRowColor}English2 & 9 & 0.968 & 0.992 & 1.000 & - & - \\
\rowcolor{natLangRowColor}German & 22 & 0.903 & 0.947 & 0.974 & 1.18 & 0.947 \\
\rowcolor{natLangRowColor}German2 & 39 & 0.865 & 0.904 & 0.934 & 0.89 & 0.988 \\
\rowcolor{natLangRowColor}Latin & 20 & 0.924 & 0.954 & 0.974 & 0.73 & 0.965 \\
\rowcolor{natLangRowColor}Latin2 & 36 & 0.807 & 0.860 & 0.898 & 0.67 & 0.980 \\
\rowcolor{natLangRowColor}Italian & 17 & 0.950 & 0.966 & 0.982 & 0.28 & 0.930 \\
\rowcolor{natLangRowColor}Italian2 & 30 & 0.907 & 0.935 & 0.955 & 0.60 & 0.963 \\
\rowcolor{natLangRowColor}Old French & 7 & 0.968 & 0.996 & 1.000 & - & - \\
\addlinespace[2pt]
\multicolumn{7}{l}{\textit{Semitic}} \\
\rowcolor{arabicHebrewRowColor}Arabic & 47 & 0.844 & 0.892 & 0.915 & 0.63 & 0.975 \\
\rowcolor{arabicHebrewRowColor}Hebrew & 28 & 0.852 & 0.912 & 0.946 & 0.93 & 0.970 \\
\bottomrule
\end{tabular}
\end{table}

%% file: useful_data/auto_sensitivity_full.tex
\begin{table}[H]
\centering
\scriptsize
\caption{Selected mining configurations by source and background order. Selection used five blocks of 4,100 tokens each (1,434 for Latin2). Columns report the selected window $W$ and complexity-weighted smoothing coefficient $\lambda$, and the resulting held-out exact/edit/total responsibility masses on the selection sample. The single-block ED and combined-block BL bounds were held fixed at ED=3 and BL=6 throughout the sensitivity grid, so they are not shown as separate columns.}\label{tab:sensitivity_full}
\begin{tabular}{lrrrrrrclrrrrrr}
\toprule
Source & BO & $W$ & $\lambda$ & $\pi^h_{\mathrm{exact}}$ & $\pi^h_{\mathrm{edit}}$ & $\pi^h_{\mathrm{tot}}$ & & Source & BO & $W$ & $\lambda$ & $\pi^h_{\mathrm{exact}}$ & $\pi^h_{\mathrm{edit}}$ & $\pi^h_{\mathrm{tot}}$ \\
\midrule
\multicolumn{7}{l}{\textit{Voynich}} & & \multicolumn{7}{l}{\textit{European}} \\
\cellcolor{vmsRowColor}Voynich EVA & \cellcolor{vmsRowColor}2 & \cellcolor{vmsRowColor}250 & \cellcolor{vmsRowColor}3.00 & \cellcolor{vmsRowColor}0.434 & \cellcolor{vmsRowColor}0.276 & \cellcolor{vmsRowColor}0.710 & & \cellcolor{natLangRowColor}English & \cellcolor{natLangRowColor}2 & \cellcolor{natLangRowColor}250 & \cellcolor{natLangRowColor}3.00 & \cellcolor{natLangRowColor}0.710 & \cellcolor{natLangRowColor}0.021 & \cellcolor{natLangRowColor}0.730 \\
\cellcolor{vmsRowColor} & \cellcolor{vmsRowColor}3 & \cellcolor{vmsRowColor}250 & \cellcolor{vmsRowColor}3.00 & \cellcolor{vmsRowColor}0.435 & \cellcolor{vmsRowColor}0.274 & \cellcolor{vmsRowColor}0.709 & & \cellcolor{natLangRowColor} & \cellcolor{natLangRowColor}3 & \cellcolor{natLangRowColor}250 & \cellcolor{natLangRowColor}0.25 & \cellcolor{natLangRowColor}0.712 & \cellcolor{natLangRowColor}0.018 & \cellcolor{natLangRowColor}0.730 \\
\cellcolor{vmsRowColor}Voynich v101 & \cellcolor{vmsRowColor}2 & \cellcolor{vmsRowColor}400 & \cellcolor{vmsRowColor}0.25 & \cellcolor{vmsRowColor}0.441 & \cellcolor{vmsRowColor}0.178 & \cellcolor{vmsRowColor}0.619 & & \cellcolor{natLangRowColor}English2 & \cellcolor{natLangRowColor}2 & \cellcolor{natLangRowColor}250 & \cellcolor{natLangRowColor}3.00 & \cellcolor{natLangRowColor}0.645 & \cellcolor{natLangRowColor}0.021 & \cellcolor{natLangRowColor}0.666 \\
\bottomrule
\end{tabular}
\end{table}

%% file: useful_data/auto_sensitivity_grid_tables.tex
\begingroup
\scriptsize
\setlength{\tabcolsep}{3pt}
\begin{longtable}{@{}lrrrrrr@{\hspace{8pt}}lrrrrrr@{\hspace{8pt}}lrrrrrr@{}}
\caption{Full sensitivity grid for all 20 sources (18 configurations per source: $W\in\{100,250,400\}\times\lambda\in\{0.25,1.00,3.00\}\times\mathrm{BO}\in\{2,3\}$; ED=3 and BL=6 held fixed throughout), set as three source panels per row. Values $\pi^h_{\mathrm{exact}}$, $\pi^h_{\mathrm{edit}}$, $\pi^h_{\mathrm{tot}}$ are held-out responsibility exact/edit/total transform masses on five selection blocks of 4,100 tokens each (1,434 for Latin2); $\pi_{\mathrm{train}}$ is the fitted training-set gate parameter. \textbf{Bold} rows mark the configuration selected for that source/BO and reported in Table~\ref{tab:sensitivity_full}.}\label{tab:sensitivity_grid_full}\\
\toprule
BO & $W$ & $\lambda$ & $\pi^h_{\mathrm{exact}}$ & $\pi^h_{\mathrm{edit}}$ & $\pi^h_{\mathrm{tot}}$ & $\pi_{\mathrm{train}}$ & BO & $W$ & $\lambda$ & $\pi^h_{\mathrm{exact}}$ & $\pi^h_{\mathrm{edit}}$ & $\pi^h_{\mathrm{tot}}$ & $\pi_{\mathrm{train}}$ & BO & $W$ & $\lambda$ & $\pi^h_{\mathrm{exact}}$ & $\pi^h_{\mathrm{edit}}$ & $\pi^h_{\mathrm{tot}}$ & $\pi_{\mathrm{train}}$ \\
\midrule
\endfirsthead
\caption[]{Full sensitivity grid (continued).}\\
\toprule
BO & $W$ & $\lambda$ & $\pi^h_{\mathrm{exact}}$ & $\pi^h_{\mathrm{edit}}$ & $\pi^h_{\mathrm{tot}}$ & $\pi_{\mathrm{train}}$ & BO & $W$ & $\lambda$ & $\pi^h_{\mathrm{exact}}$ & $\pi^h_{\mathrm{edit}}$ & $\pi^h_{\mathrm{tot}}$ & $\pi_{\mathrm{train}}$ & BO & $W$ & $\lambda$ & $\pi^h_{\mathrm{exact}}$ & $\pi^h_{\mathrm{edit}}$ & $\pi^h_{\mathrm{tot}}$ & $\pi_{\mathrm{train}}$ \\
\midrule
\endhead
\bottomrule
\endfoot
\multicolumn{7}{@{}l}{\textbf{Voynich EVA}} & \multicolumn{7}{@{}l}{\textbf{Voynich v101}} & \multicolumn{7}{@{}l}{\textbf{Curve-Line}} \\*
2 & 100 & 0.25 & 0.318 & 0.247 & 0.565 & 0.556 & 2 & 100 & 0.25 & 0.279 & 0.149 & 0.428 & 0.429 & 2 & 100 & 0.25 & 0.310 & 0.339 & 0.649 & 0.641 \\*
2 & 100 & 1.00 & 0.318 & 0.247 & 0.565 & 0.556 & 2 & 100 & 1.00 & 0.279 & 0.149 & 0.428 & 0.429 & 2 & 100 & 1.00 & 0.310 & 0.339 & 0.649 & 0.640 \\*
2 & 100 & 3.00 & 0.318 & 0.247 & 0.566 & 0.556 & 2 & 100 & 3.00 & 0.279 & 0.149 & 0.428 & 0.428 & 2 & 100 & 3.00 & 0.310 & 0.339 & 0.649 & 0.639 \\*
2 & 250 & 0.25 & 0.434 & 0.276 & 0.710 & 0.694 & 2 & 250 & 0.25 & 0.391 & 0.167 & 0.558 & 0.573 & 2 & 250 & 0.25 & 0.424 & 0.327 & 0.752 & 0.732 \\*
2 & 250 & 1.00 & 0.434 & 0.276 & 0.710 & 0.694 & 2 & 250 & 1.00 & 0.391 & 0.167 & 0.558 & 0.573 & \textbf{2} & \textbf{250} & \textbf{1.00} & \textbf{0.424} & \textbf{0.328} & \textbf{0.752} & \textbf{0.733} \\*
\textbf{2} & \textbf{250} & \textbf{3.00} & \textbf{0.434} & \textbf{0.276} & \textbf{0.710} & \textbf{0.694} & 2 & 250 & 3.00 & 0.391 & 0.167 & 0.558 & 0.573 & 2 & 250 & 3.00 & 0.424 & 0.328 & 0.752 & 0.734 \\*
2 & 400 & 0.25 & 0.477 & 0.278 & 0.755 & 0.753 & \textbf{2} & \textbf{400} & \textbf{0.25} & \textbf{0.441} & \textbf{0.178} & \textbf{0.619} & \textbf{0.636} & 2 & 400 & 0.25 & 0.481 & 0.309 & 0.790 & 0.772 \\
\end{longtable}
\endgroup

%% file: useful_data/auto_full_canonical_source_table.tex
\begingroup
\scriptsize
\setlength{\tabcolsep}{3pt}
\begin{longtable}{lrrrrrrrrrr}
\caption{Held-out results for 40 source and background-order combinations (120 main comparisons). EVA and v101 use unrestricted windows. Each observed fit is shared across the three surrogate comparisons. Notation: $\pi^h_{\mathrm{exact}}$, $\pi^h_{\mathrm{edit}}$, $\pi^h_{\mathrm{tot}}$, and $\pi^h_{\mathrm{bg}}$ denote held-out exact-copy, edit-copy, total-transform, and background responsibility mass; $\pi_{\mathrm{train}}$ is the fitted training-set gate parameter; Gain is the held-out log-score gain in nats per token. The last three columns count draws out of 199 with gain at least as high as observed for the IID token shuffle, block shuffle and token-Markov surrogate. Section~\ref{sec:evaluation_protocol} describes the fixed settings.}\label{tab:full_canonical_source_table}\\
\toprule
Source & BO & $\pi^h_{\mathrm{exact}}$ & $\pi^h_{\mathrm{edit}}$ & $\pi^h_{\mathrm{tot}}$ & $\pi_{\mathrm{train}}$ & $\pi^h_{\mathrm{bg}}$ & Gain & IID & Block & Markov \\
\midrule
\endfirsthead
\caption[]{Held-out comparisons (continued).}\\
\toprule
Source & BO & $\pi^h_{\mathrm{exact}}$ & $\pi^h_{\mathrm{edit}}$ & $\pi^h_{\mathrm{tot}}$ & $\pi_{\mathrm{train}}$ & $\pi^h_{\mathrm{bg}}$ & Gain & IID & Block & Markov \\
\midrule
\endhead
\bottomrule
\endfoot
\multicolumn{11}{l}{\textit{Voynich}} \\
\rowcolor{vmsRowColor}Voynich EVA & 2 & 0.396 & 0.347 & 0.743 & 0.725 & 0.257 & 3.03 & 0 & 0 & 0 \\*
\rowcolor{vmsRowColor} & 3 & 0.396 & 0.342 & 0.738 & 0.721 & 0.262 & 2.36 & 0 & 0 & 0 \\
\rowcolor{vmsRowColor}Voynich v101 & 2 & 0.448 & 0.245 & 0.692 & 0.663 & 0.308 & 2.85 & 0 & 0 & 0 \\*
\rowcolor{vmsRowColor} & 3 & 0.448 & 0.244 & 0.692 & 0.663 & 0.308 & 2.56 & 0 & 0 & 0 \\
\rowcolor{vmsRowColor}Curve-Line & 2 & 0.389 & 0.386 & 0.776 & 0.768 & 0.224 & 5.18 & 0 & 0 & 0 \\*
\rowcolor{vmsRowColor} & 3 & 0.388 & 0.382 & 0.770 & 0.761 & 0.230 & 3.16 & 0 & 0 & 0 \\
\addlinespace[2pt]
\multicolumn{11}{l}{\textit{Procedural}} \\
\rowcolor{procRowColor}Timm & 2 & 0.512 & 0.288 & 0.800 & 0.823 & 0.200 & 3.78 & 0 & 0 & 0 \\*
\rowcolor{procRowColor} & 3 & 0.512 & 0.285 & 0.797 & 0.820 & 0.203 & 3.35 & 0 & 0 & 0 \\
\addlinespace[2pt]
\multicolumn{11}{l}{\textit{Cipher}} \\
\rowcolor{cipherRowColor}Naibbe & 2 & 0.429 & 0.309 & 0.737 & 0.724 & 0.263 & 3.16 & 42 & 35 & 128 \\*
\rowcolor{cipherRowColor} & 3 & 0.367 & 0.300 & 0.667 & 0.657 & 0.333 & 1.90 & 39 & 29 & 105 \\
\addlinespace[2pt]
\multicolumn{11}{l}{\textit{Synthetic}} \\
\rowcolor{pureSynthRowColor}Gen10 & 2 & 0.616 & 0.095 & 0.711 & 0.704 & 0.289 & 14.08 & 0 & 1 & 0 \\*
\rowcolor{pureSynthRowColor} & 3 & 0.615 & 0.092 & 0.708 & 0.701 & 0.292 & 6.87 & 0 & 1 & 0 \\
\rowcolor{pureSynthRowColor}Gen50 & 2 & 0.360 & 0.452 & 0.812 & 0.806 & 0.188 & 17.99 & 0 & 0 & 0 \\*
\rowcolor{pureSynthRowColor} & 3 & 0.360 & 0.452 & 0.812 & 0.806 & 0.188 & 11.25 & 0 & 0 & 0 \\
\rowcolor{pureSynthRowColor}Gen90 & 2 & 0.053 & 0.860 & 0.914 & 0.911 & 0.086 & 36.77 & 0 & 0 & 0 \\*
\rowcolor{pureSynthRowColor} & 3 & 0.053 & 0.860 & 0.914 & 0.911 & 0.086 & 30.77 & 0 & 0 & 0 \\
\rowcolor{pureSynthRowColor}IterLearn & 2 & 0.137 & 0.367 & 0.504 & 0.719 & 0.496 & 8.61 & 199 & 199 & 199 \\*
\rowcolor{pureSynthRowColor} & 3 & 0.137 & 0.367 & 0.504 & 0.719 & 0.496 & 6.96 & 199 & 199 & 199 \\
\addlinespace[2pt]
\multicolumn{11}{l}{\textit{European}} \\
\rowcolor{natLangRowColor}English & 2 & 0.657 & 0.020 & 0.677 & 0.690 & 0.323 & 5.79 & 0 & 0 & 0 \\*
\rowcolor{natLangRowColor} & 3 & 0.657 & 0.016 & 0.674 & 0.688 & 0.326 & 4.38 & 0 & 0 & 0 \\
\rowcolor{natLangRowColor}English2 & 2 & 0.611 & 0.021 & 0.633 & 0.653 & 0.367 & 4.18 & 0 & 0 & 0 \\*
\rowcolor{natLangRowColor} & 3 & 0.611 & 0.021 & 0.633 & 0.653 & 0.367 & 3.12 & 0 & 0 & 0 \\
\rowcolor{natLangRowColor}German & 2 & 0.567 & 0.068 & 0.635 & 0.661 & 0.365 & 5.32 & 0 & 0 & 0 \\*
\rowcolor{natLangRowColor} & 3 & 0.567 & 0.065 & 0.631 & 0.658 & 0.369 & 3.79 & 0 & 0 & 0 \\
\rowcolor{natLangRowColor}German2 & 2 & 0.405 & 0.059 & 0.465 & 0.491 & 0.535 & 3.70 & 0 & 0 & 0 \\*
\rowcolor{natLangRowColor} & 3 & 0.363 & 0.055 & 0.417 & 0.442 & 0.583 & 2.52 & 0 & 0 & 0 \\
\rowcolor{natLangRowColor}Latin & 2 & 0.516 & 0.031 & 0.547 & 0.511 & 0.453 & 5.07 & 0 & 0 & 0 \\*
\rowcolor{natLangRowColor} & 3 & 0.558 & 0.033 & 0.591 & 0.553 & 0.409 & 4.38 & 0 & 0 & 0 \\
\rowcolor{natLangRowColor}Latin2 & 2 & 0.312 & 0.075 & 0.387 & 0.390 & 0.613 & 3.49 & 0 & 14 & 28 \\*
\rowcolor{natLangRowColor} & 3 & 0.312 & 0.073 & 0.385 & 0.388 & 0.615 & 2.58 & 0 & 4 & 16 \\
\rowcolor{natLangRowColor}Italian & 2 & 0.540 & 0.036 & 0.576 & 0.602 & 0.424 & 4.39 & 0 & 0 & 0 \\*
\rowcolor{natLangRowColor} & 3 & 0.541 & 0.036 & 0.576 & 0.603 & 0.424 & 3.54 & 0 & 0 & 0 \\
\rowcolor{natLangRowColor}Italian2 & 2 & 0.432 & 0.045 & 0.477 & 0.455 & 0.523 & 2.59 & 0 & 0 & 0 \\*
\rowcolor{natLangRowColor} & 3 & 0.433 & 0.041 & 0.474 & 0.453 & 0.526 & 1.95 & 0 & 0 & 0 \\
\rowcolor{natLangRowColor}Old French & 2 & 0.586 & 0.015 & 0.600 & 0.612 & 0.400 & 4.51 & 0 & 0 & 0 \\*
\rowcolor{natLangRowColor} & 3 & 0.538 & 0.013 & 0.551 & 0.558 & 0.449 & 3.05 & 0 & 0 & 0 \\
\addlinespace[2pt]
\multicolumn{11}{l}{\textit{Semitic}} \\
\rowcolor{arabicHebrewRowColor}Arabic & 2 & 0.384 & 0.072 & 0.456 & 0.485 & 0.544 & 3.64 & 0 & 0 & 0 \\*
\rowcolor{arabicHebrewRowColor} & 3 & 0.384 & 0.068 & 0.452 & 0.481 & 0.548 & 2.52 & 0 & 0 & 0 \\
\rowcolor{arabicHebrewRowColor}Hebrew & 2 & 0.429 & 0.089 & 0.518 & 0.523 & 0.482 & 4.76 & 0 & 0 & 0 \\*
\rowcolor{arabicHebrewRowColor} & 3 & 0.428 & 0.087 & 0.516 & 0.519 & 0.484 & 4.00 & 0 & 0 & 0 \\
\end{longtable}
\endgroup

%% file: useful_data/rule_inventory_index.tex
\begin{center}
\small
\begin{tabular}{@{}lcc c lcc@{}}
\toprule
Source & BO=2 inventory & BO=3 inventory & & Source & BO=2 inventory & BO=3 inventory \\
\midrule
\multicolumn{3}{@{}l}{\textit{Voynich}} & & \multicolumn{3}{l}{\textit{European}} \\
Voynich EVA & \ref{tab:canonical_bo2_rules_voynicheva} & \ref{tab:canonical_bo3_rules_voynicheva} & & English & \ref{tab:canonical_bo2_rules_english} & \ref{tab:canonical_bo3_rules_english} \\
Voynich v101 & \ref{tab:canonical_bo2_rules_voynich101} & \ref{tab:canonical_bo3_rules_voynich101} & & English2 & \ref{tab:canonical_bo2_rules_english2} & \ref{tab:canonical_bo3_rules_english2} \\
Curve-Line & \ref{tab:canonical_bo2_rules_voynich_curve_line_clean} & \ref{tab:canonical_bo3_rules_voynich_curve_line_clean} & & German & \ref{tab:canonical_bo2_rules_german} & \ref{tab:canonical_bo3_rules_german} \\
\multicolumn{3}{@{}l}{\textit{Procedural}} & & German2 & \ref{tab:canonical_bo2_rules_german2} & \ref{tab:canonical_bo3_rules_german2} \\
Timm & \ref{tab:canonical_bo2_rules_timm} & \ref{tab:canonical_bo3_rules_timm} & & Latin & \ref{tab:canonical_bo2_rules_latin} & \ref{tab:canonical_bo3_rules_latin} \\
\multicolumn{3}{@{}l}{\textit{Cipher}} & & Latin2 & \ref{tab:canonical_bo2_rules_latin2} & \ref{tab:canonical_bo3_rules_latin2} \\
Naibbe & \ref{tab:canonical_bo2_rules_naibbe} & \ref{tab:canonical_bo3_rules_naibbe} & & Italian & \ref{tab:canonical_bo2_rules_italian} & \ref{tab:canonical_bo3_rules_italian} \\
\multicolumn{3}{@{}l}{\textit{Synthetic}} & & Italian2 & \ref{tab:canonical_bo2_rules_italian2} & \ref{tab:canonical_bo3_rules_italian2} \\
Gen10 & \ref{tab:canonical_bo2_rules_generated010} & \ref{tab:canonical_bo3_rules_generated010} & & Old French & \ref{tab:canonical_bo2_rules_french} & \ref{tab:canonical_bo3_rules_french} \\
Gen50 & \ref{tab:canonical_bo2_rules_generated050} & \ref{tab:canonical_bo3_rules_generated050} & & \multicolumn{3}{l}{\textit{Semitic}} \\
Gen90 & \ref{tab:canonical_bo2_rules_generated090} & \ref{tab:canonical_bo3_rules_generated090} & & Arabic & \ref{tab:canonical_bo2_rules_arabic} & \ref{tab:canonical_bo3_rules_arabic} \\
IterLearn & \ref{tab:canonical_bo2_rules_iteratedlearning} & \ref{tab:canonical_bo3_rules_iteratedlearning} & & Hebrew & \ref{tab:canonical_bo2_rules_hebrew} & \ref{tab:canonical_bo3_rules_hebrew} \\
\bottomrule
\end{tabular}
\end{center}

%% file: useful_data/auto_bo23_inventory_comparison.tex
\begin{table}[!htbp]
\centering\scriptsize
\setlength{\tabcolsep}{4pt}
\renewcommand{\arraystretch}{1.13}
\caption{Descriptive concordance of the retained BO=2 and BO=3 edited-rule inventories for every source. Counts $n_2,n_3$ exclude \texttt{copy\_full}; $m$ counts shared literal edited rules. $J$ is set Jaccard overlap and $O$ is conditional edited-weight overlap. The full inventory count is $n_b+1$. Changed settings identify additional differences between the selected fits; their values are in Table~\ref{tab:parameter_sensitivity_best}. Values are rounded only for display; 100.0\% need not imply identical unrounded weights.}\label{tab:bo23_inventory_overlap}
\begin{tabular}{@{}lrrrrrlclrrrrrl@{}}
\toprule
Source & $n_2$ & $n_3$ & $m$ & $J$ (\%) & $O$ (\%) & Changed settings & & Source & $n_2$ & $n_3$ & $m$ & $J$ (\%) & $O$ (\%) & Changed settings \\
\midrule
\multicolumn{7}{@{}l}{\textit{Voynich}} & & \multicolumn{7}{l}{\textit{European}} \\
Voynich EVA & 83 & 82 & 82 & 98.8 & 99.0 & none & & English & 9 & 7 & 7 & 77.8 & 88.7 & $\lambda$ \\
Voynich v101 & 68 & 68 & 68 & 100.0 & 99.7 & $\lambda$ & & English2 & 8 & 8 & 8 & 100.0 & 99.6 & none \\
Curve-Line & 87 & 85 & 85 & 97.7 & 98.8 & none & & German & 21 & 18 & 18 & 85.7 & 94.9 & none \\
\multicolumn{7}{@{}l}{\textit{Procedural}} & & German2 & 38 & 39 & 36 & 87.8 & 93.4 & $W$ \\
Timm & 68 & 67 & 67 & 98.5 & 99.2 & none & & Latin & 19 & 19 & 18 & 90.0 & 93.4 & $W$ \\
\multicolumn{7}{@{}l}{\textit{Cipher}} & & Latin2 & 35 & 33 & 33 & 94.3 & 96.9 & $\lambda$ \\
Naibbe & 87 & 82 & 77 & 83.7 & 88.8 & $W$ & & Italian & 16 & 16 & 16 & 100.0 & 99.4 & none \\
\multicolumn{7}{@{}l}{\textit{Synthetic}} & & Italian2 & 29 & 27 & 27 & 93.1 & 95.8 & $\lambda$ \\
Gen10 & 17 & 14 & 14 & 82.4 & 96.7 & none & & Old French & 6 & 6 & 5 & 71.4 & 90.5 & $W$, $\lambda$ \\
Gen50 & 18 & 18 & 18 & 100.0 & 100.0 & $\lambda$ & & \multicolumn{7}{l}{\textit{Semitic}} \\
Gen90 & 18 & 18 & 18 & 100.0 & 100.0 & none & & Arabic & 46 & 42 & 42 & 91.3 & 95.6 & $\lambda$ \\
IterLearn & 32 & 32 & 32 & 100.0 & 100.0 & none & & Hebrew & 27 & 25 & 25 & 92.6 & 96.9 & none \\
\bottomrule
\end{tabular}
\end{table}

\begin{table}[!htbp]
\centering\scriptsize
\setlength{\tabcolsep}{4pt}
\renewcommand{\arraystretch}{1.13}
\caption{BO=2/BO=3 fitted rule-weight composition (percentages; BO=2 before the slash). The exact-copy column is $100\phi_{\rm copy}$ within the retained rule vector. Every other entry conditions on edited-rule weight, excluding exact copy: beginning/middle/end sum to 100\%, as do insertion/deletion/substitution, apart from rounding. These are fitted rule weights, not held-out explanation masses or historical event frequencies.}\label{tab:bo23_inventory_composition}
\begin{tabular}{@{}lrrrrrrr@{}}
\toprule
Source & $100\phi_{\rm copy}$ & Beginning & Middle & End & Insertion & Deletion & Substitution \\
\midrule
\multicolumn{8}{@{}l}{\textit{Voynich}} \\
Voynich EVA & 55.3/55.7 & 36.9/36.6 & 49.6/49.9 & 13.4/13.5 & 58.2/58.7 & 27.3/27.4 & 14.5/13.9 \\
Voynich v101 & 65.1/65.3 & 42.0/42.1 & 48.1/48.0 & 9.9/9.9 & 62.0/62.0 & 30.6/30.5 & 7.4/7.4 \\
Curve-Line & 51.2/51.5 & 30.0/30.2 & 58.4/58.2 & 11.5/11.6 & 53.9/54.3 & 19.5/19.3 & 26.6/26.3 \\
\midrule
\multicolumn{8}{@{}l}{\textit{Procedural}} \\
Timm & 64.9/65.2 & 45.9/45.6 & 32.5/32.6 & 21.7/21.8 & 64.5/65.0 & 21.2/21.2 & 14.3/13.8 \\
\midrule
\multicolumn{8}{@{}l}{\textit{Cipher}} \\
Naibbe & 58.1/55.2 & 28.7/31.1 & 55.5/55.0 & 15.7/13.8 & 46.1/44.2 & 28.6/29.8 & 25.4/26.0 \\
\midrule
\multicolumn{8}{@{}l}{\textit{Synthetic}} \\
Gen10 & 86.1/86.5 & 36.7/38.0 & 62.0/62.0 & 1.3/0.0 & 84.4/86.3 & 3.5/2.5 & 12.1/11.2 \\
Gen50 & 44.4/44.4 & 31.9/31.9 & 66.3/66.3 & 1.7/1.7 & 88.3/88.4 & 2.7/2.7 & 8.9/8.9 \\
Gen90 & 5.6/5.6 & 19.3/19.3 & 80.2/80.2 & 0.6/0.6 & 84.9/84.9 & 3.2/3.2 & 12.0/12.0 \\
IterLearn & 47.5/47.6 & 32.6/32.6 & 65.5/65.5 & 1.9/1.9 & 52.3/52.3 & 31.2/31.2 & 16.5/16.5 \\
\midrule
\multicolumn{8}{@{}l}{\textit{European}} \\
English & 97.4/97.7 & 0.0/0.0 & 6.1/6.9 & 93.9/93.1 & 77.7/75.3 & 22.3/24.7 & 0.0/0.0 \\
English2 & 96.8/96.8 & 6.3/6.1 & 13.7/13.8 & 80.0/80.1 & 43.3/43.4 & 43.0/42.8 & 13.7/13.8 \\
German & 90.3/90.7 & 13.3/10.4 & 2.0/2.1 & 84.7/87.6 & 62.1/63.7 & 33.6/33.6 & 4.3/2.6 \\
German2 & 86.5/86.1 & 15.3/18.4 & 14.0/13.5 & 70.7/68.1 & 62.8/61.9 & 29.3/29.2 & 7.9/8.8 \\
Latin & 92.4/92.7 & 0.0/0.0 & 5.6/6.2 & 94.4/93.8 & 40.6/40.5 & 25.9/25.4 & 33.5/34.1 \\
Latin2 & 80.7/81.2 & 0.0/0.0 & 9.8/10.1 & 90.2/89.9 & 28.6/29.5 & 24.4/23.5 & 47.0/47.0 \\
Italian & 95.0/95.1 & 4.9/4.6 & 0.0/0.0 & 95.1/95.4 & 23.2/23.1 & 28.4/28.0 & 48.4/48.9 \\
Italian2 & 90.7/91.3 & 16.8/17.8 & 0.0/0.0 & 83.2/82.2 & 49.6/49.8 & 19.1/19.3 & 31.4/30.9 \\
Old French & 96.8/97.1 & 0.0/0.0 & 0.0/0.0 & 100.0/100.0 & 58.3/58.3 & 41.7/41.7 & 0.0/0.0 \\
\midrule
\multicolumn{8}{@{}l}{\textit{Semitic}} \\
Arabic & 84.4/85.1 & 49.6/52.0 & 11.8/10.2 & 38.6/37.8 & 56.6/58.7 & 36.0/33.5 & 7.4/7.8 \\
Hebrew & 85.2/85.7 & 68.9/70.9 & 12.4/11.4 & 18.8/17.7 & 62.6/63.9 & 37.4/36.1 & 0.0/0.0 \\
\bottomrule
\end{tabular}
\end{table}

%% file: useful_data/generated_bo2_rule_appendix.tex
% Auto-generated from canonical BO=2 rules_selected_*_final.json artifacts.
\needspace{0.35\textheight}
\subsection{BO=2 Stolfi-style positional grids}
\label{appendix:canonical_bo2_stolfi_grids}
These BO=2 tables summarize the positional structure of the active edited-rule inventories for comparison with Stolfi-style descriptions of Voynich token templates. They are the unrestricted Voynich EVA/v101 fitted rules at the same background order as the primary result tables.
\begingroup
\scriptsize
\setlength{\tabcolsep}{3pt}
\renewcommand{\arraystretch}{1.15}
\begin{longtable}{@{}l p{0.29\linewidth} p{0.29\linewidth} p{0.29\linewidth}@{}}
\caption{BO=2 Stolfi-style positional grid for Voynich EVA. Cells list active edited rules by operation and position; numbers are EM rule weights $\phi_r$. Cells shaded alike are reversible inverses: an insertion and the matching deletion at the same position, or a substitution and its reverse.}\label{tab:canonical_bo2_stolfi_grid_voynicheva}\\
\toprule
Operation & Beginning & Middle & End \\
\midrule
\endfirsthead
\multicolumn{4}{l}{Table \thetable\ (continued)} \\
\toprule
Operation & Beginning & Middle & End \\
\midrule
\endhead
\textbf{DEL} & \colorbox{pairB}{\vmsExample{82}{o} $\rightarrow \varnothing$ {\tiny 0.0118}}, \colorbox{pairE}{\vmsExample{109}{q} $\rightarrow \varnothing$ {\tiny 0.0090}}, \colorbox{pairJ}{\vmsExample{80}{qo} $\rightarrow \varnothing$ {\tiny 0.0046}}, \colorbox{pairH}{\vmsExample{110}{d} $\rightarrow \varnothing$ {\tiny 0.0031}}, \colorbox{pairL}{\vmsExample{104}{ch} $\rightarrow \varnothing$ {\tiny 0.0026}}, \colorbox{pairP}{\vmsExample{114}{che} $\rightarrow \varnothing$ {\tiny 0.0024}}, \colorbox{pairM}{\vmsExample{111}{qok} $\rightarrow \varnothing$ {\tiny 0.0022}} & \colorbox{pairA}{\vmsExample{77}{e} $\rightarrow \varnothing$ {\tiny 0.0365}}, \colorbox{pairF}{\vmsExample{110}{d} $\rightarrow \varnothing$ {\tiny 0.0086}}, \colorbox{pairC}{\vmsExample{95}{i} $\rightarrow \varnothing$ {\tiny 0.0079}}, \colorbox{pairI}{\vmsExample{104}{ch} $\rightarrow \varnothing$ {\tiny 0.0050}}, \colorbox{pairK}{\vmsExample{82}{o} $\rightarrow \varnothing$ {\tiny 0.0035}}, \colorbox{pairG}{\vmsExample{84}{k} $\rightarrow \varnothing$ {\tiny 0.0034}}, \colorbox{pairQ}{\vmsExample{122}{ed} $\rightarrow \varnothing$ {\tiny 0.0028}}, \colorbox{pairN}{\vmsExample{113}{ee} $\rightarrow \varnothing$ {\tiny 0.0027}}, \colorbox{white}{\vmsExample{123}{h} $\rightarrow \varnothing$ {\tiny 0.0023}} & \colorbox{pairD}{\vmsExample{88}{y} $\rightarrow \varnothing$ {\tiny 0.0081}}, \colorbox{white}{\vmsExample{99}{l} $\rightarrow \varnothing$ {\tiny 0.0034}}, \colorbox{pairO}{\vmsExample{14}{dy} $\rightarrow \varnothing$ {\tiny 0.0021}} \\
\bottomrule
\end{longtable}
\endgroup
\begingroup
\scriptsize
\setlength{\tabcolsep}{3pt}
\renewcommand{\arraystretch}{1.15}
\begin{longtable}{@{}l p{0.29\linewidth} p{0.29\linewidth} p{0.29\linewidth}@{}}
\caption{BO=2 Stolfi-style positional grid for Voynich v101. Cells list active edited rules by operation and position; numbers are EM rule weights $\phi_r$. Cells shaded alike are reversible inverses: an insertion and the matching deletion at the same position, or a substitution and its reverse.}\label{tab:canonical_bo2_stolfi_grid_voynich101}\\
\toprule
Operation & Beginning & Middle & End \\
\midrule
\endfirsthead
\multicolumn{4}{l}{Table \thetable\ (continued)} \\
\toprule
Operation & Beginning & Middle & End \\
\midrule
\endhead
\textbf{DEL} & \colorbox{pairB}{\vmsExample{83}{o} $\rightarrow \varnothing$ {\tiny 0.0138}}, \colorbox{pairC}{\vmsExample{118}{4} $\rightarrow \varnothing$ {\tiny 0.0119}}, \colorbox{pairH}{\vmsExample{81}{4o} $\rightarrow \varnothing$ {\tiny 0.0066}}, \colorbox{pairG}{\vmsExample{119}{1} $\rightarrow \varnothing$ {\tiny 0.0044}}, \colorbox{pairI}{\vmsExample{120}{4oh} $\rightarrow \varnothing$ {\tiny 0.0030}}, \colorbox{pairN}{\vmsExample{121}{8} $\rightarrow \varnothing$ {\tiny 0.0017}}, \colorbox{pairL}{\vmsExample{89}{9} $\rightarrow \varnothing$ {\tiny 0.0015}} & \colorbox{pairA}{\vmsExample{78}{c} $\rightarrow \varnothing$ {\tiny 0.0249}}, \colorbox{pairE}{\vmsExample{121}{8} $\rightarrow \varnothing$ {\tiny 0.0076}}, \colorbox{pairF}{\vmsExample{119}{1} $\rightarrow \varnothing$ {\tiny 0.0057}}, \colorbox{pairK}{\vmsExample{86}{h} $\rightarrow \varnothing$ {\tiny 0.0048}}, \colorbox{pairJ}{\vmsExample{83}{o} $\rightarrow \varnothing$ {\tiny 0.0046}}, \colorbox{pairO}{\vmsExample{132}{o8} $\rightarrow \varnothing$ {\tiny 0.0019}}, \colorbox{pairM}{\vmsExample{133}{7} $\rightarrow \varnothing$ {\tiny 0.0017}} & \colorbox{pairD}{\vmsExample{89}{9} $\rightarrow \varnothing$ {\tiny 0.0076}}, \colorbox{white}{\vmsExample{134}{e} $\rightarrow \varnothing$ {\tiny 0.0032}}, \colorbox{white}{\vmsExample{135}{y} $\rightarrow \varnothing$ {\tiny 0.0016}} \\
\bottomrule
\end{longtable}
\endgroup
\needspace{0.23\textheight}
\subsection{BO=2 comparison with Timm}
\label{appendix:canonical_bo2_timm_comparison}
The following comparison uses the BO=2 fitted rules for both Timm and unrestricted Voynich EVA. It relates the inferred Voynich rule families to the explicit copy-transform operations in Timm's self-citation generator under the same background order used for the primary rule interpretation.
\begingroup
\scriptsize
\setlength{\tabcolsep}{3pt}
\begin{longtable}{@{}llrrlrr@{}}
\caption{BO=2 comparison between the highest-weight edited rules in Timm's self-citation generator and matching rule names in unrestricted Voynich EVA. Exact rule-name matches indicate that the same single-block edit family is active in both fitted inventories; non-matches indicate generator-specific edits or edits not active above threshold in EVA. Shaded rows have their reversible inverse (matching insertion or deletion, or reversed substitution) in the same table; inverse rows share a colour.}\label{tab:canonical_bo2_timm_eva_rule_match}\\
\toprule
Timm BO=2 rule & Pos & $\phi_{Timm}$ & Supp. & EVA BO=2 counterpart & $\phi_{EVA}$ & Supp. \\
\midrule
\endfirsthead
\multicolumn{7}{l}{Table \thetable\ (continued)} \\
\toprule
Timm BO=2 rule & Pos & $\phi_{Timm}$ & Supp. & EVA BO=2 counterpart & $\phi_{EVA}$ & Supp. \\
\midrule
\endhead
\rowcolor{pairA}\texttt{ins\_beg\_o} & beg & 0.0248 & 5{,}376 & \texttt{ins\_beg\_o} & 0.0147 & 1{,}982 \\
\texttt{ins\_beg\_y} & beg & 0.0149 & 2{,}547 & \texttt{ins\_beg\_y} & 0.0092 & 918 \\
\rowcolor{pairB}\texttt{del\_mid\_i} & mid & 0.0141 & 10{,}334 & \texttt{del\_mid\_i} & 0.0079 & 3{,}601 \\
\rowcolor{pairC}\texttt{del\_beg\_ch} & beg & 0.0133 & 5{,}715 & \texttt{del\_beg\_ch} & 0.0026 & 688 \\
\rowcolor{pairB}\texttt{ins\_mid\_i} & mid & 0.0129 & 10{,}009 & \texttt{ins\_mid\_i} & 0.0085 & 3{,}526 \\
\texttt{ins\_end\_ar} & end & 0.0117 & 2{,}817 & - & - & - \\
\texttt{ins\_end\_ol} & end & 0.0114 & 2{,}441 & - & - & - \\
\texttt{ins\_mid\_k} & mid & 0.0114 & 2{,}151 & \texttt{ins\_mid\_k} & 0.0088 & 1{,}041 \\
\bottomrule
\end{longtable}
\endgroup
\needspace{0.25\textheight}
\subsection{BO=2 active rule inventories}
\label{appendix:canonical_bo2_rule_inventories}
These inventories report the BO=2 fits used in the main held-out comparisons. EVA and v101 use unrestricted windows. Each observed fit is shared across the three surrogate comparisons.
\begingroup\scriptsize
\begin{longtable}{@{}lllp{0.24\linewidth}p{0.16\linewidth}rr@{}}
\caption{BO=2 active rule inventory for Voynich EVA. Active rules=84; window=250; $\lambda=3.0$. Rules are sorted with exact copy first and edited rules by decreasing EM weight.}\label{tab:canonical_bo2_rules_voynicheva} \\
\toprule
Rule & Op & Pos & Pattern & Glyph/Display & $\phi_r$ & Support \\
\midrule
\endfirsthead
\caption[]{BO=2 active rule inventory for Voynich EVA (continued).} \\
\toprule
Rule & Op & Pos & Pattern & Glyph/Display & $\phi_r$ & Support \\
\midrule
\endhead
\texttt{copy\_full} & copy & full & exact copy & exact copy & 0.5533 & 47{,}792 \\
\rowcolor{pairA}\texttt{ins\_mid\_e} & ins & mid & $\varnothing \rightarrow$ e & $\varnothing \rightarrow$ \vmsExample{77}{e} & 0.0447 & 6{,}778 \\
\rowcolor{pairA}\texttt{del\_mid\_e} & del & mid & e $\rightarrow \varnothing$ & \vmsExample{77}{e} $\rightarrow \varnothing$ & 0.0365 & 6{,}962 \\
\rowcolor{pairB}\texttt{ins\_beg\_o} & ins & beg & $\varnothing \rightarrow$ o & $\varnothing \rightarrow$ \vmsExample{82}{o} & 0.0147 & 1{,}982 \\
\rowcolor{pairB}\texttt{del\_beg\_o} & del & beg & o $\rightarrow \varnothing$ & \vmsExample{82}{o} $\rightarrow \varnothing$ & 0.0118 & 1{,}971 \\
\rowcolor{subA}\texttt{sub\_mid\_k\_to\_t} & sub & mid & k $\rightarrow$ t & \vmsExample{84}{k} $\rightarrow$ \vmsExample{85}{t} & 0.0114 & 2{,}800 \\
\texttt{ins\_beg\_y} & ins & beg & $\varnothing \rightarrow$ y & $\varnothing \rightarrow$ \vmsExample{88}{y} & 0.0092 & 918 \\
\rowcolor{pairE}\texttt{del\_beg\_q} & del & beg & q $\rightarrow \varnothing$ & \vmsExample{109}{q} $\rightarrow \varnothing$ & 0.0090 & 3{,}267 \\
\bottomrule
\end{longtable}
\endgroup

\begingroup\scriptsize
\begin{longtable}{@{}lllp{0.24\linewidth}p{0.16\linewidth}rr@{}}
\caption{BO=2 active rule inventory for Voynich v101. Active rules=69; window=400; $\lambda=0.25$. Rules are sorted with exact copy first and edited rules by decreasing EM weight.}\label{tab:canonical_bo2_rules_voynich101} \\
\toprule
Rule & Op & Pos & Pattern & Glyph/Display & $\phi_r$ & Support \\
\midrule
\endfirsthead
\caption[]{BO=2 active rule inventory for Voynich v101 (continued).} \\
\toprule
Rule & Op & Pos & Pattern & Glyph/Display & $\phi_r$ & Support \\
\midrule
\endhead
\texttt{copy\_full} & copy & full & exact copy & exact copy & 0.6512 & 66{,}503 \\
\rowcolor{pairA}\texttt{ins\_mid\_c} & ins & mid & $\varnothing \rightarrow$ c & $\varnothing \rightarrow$ \vmsExample{78}{c} & 0.0341 & 4{,}247 \\
\rowcolor{pairA}\texttt{del\_mid\_c} & del & mid & c $\rightarrow \varnothing$ & \vmsExample{78}{c} $\rightarrow \varnothing$ & 0.0249 & 4{,}326 \\
\rowcolor{pairB}\texttt{del\_beg\_o} & del & beg & o $\rightarrow \varnothing$ & \vmsExample{83}{o} $\rightarrow \varnothing$ & 0.0138 & 2{,}156 \\
\rowcolor{pairB}\texttt{ins\_beg\_o} & ins & beg & $\varnothing \rightarrow$ o & $\varnothing \rightarrow$ \vmsExample{83}{o} & 0.0127 & 2{,}131 \\
\rowcolor{pairC}\texttt{del\_beg\_4} & del & beg & 4 $\rightarrow \varnothing$ & \vmsExample{118}{4} $\rightarrow \varnothing$ & 0.0119 & 3{,}566 \\
\rowcolor{pairF}\texttt{ins\_mid\_1} & ins & mid & $\varnothing \rightarrow$ 1 & $\varnothing \rightarrow$ \vmsExample{119}{1} & 0.0092 & 983 \\
\rowcolor{pairD}\texttt{ins\_end\_9} & ins & end & $\varnothing \rightarrow$ 9 & $\varnothing \rightarrow$ \vmsExample{89}{9} & 0.0089 & 1{,}196 \\
\bottomrule
\end{longtable}
\endgroup

\begingroup\scriptsize
\begin{longtable}{@{}lllp{0.24\linewidth}p{0.16\linewidth}rr@{}}
\caption{BO=2 active rule inventory for Timm. Active rules=69; window=250; $\lambda=3.0$. Rules are sorted with exact copy first and edited rules by decreasing EM weight.}\label{tab:canonical_bo2_rules_timm} \\
\toprule
Rule & Op & Pos & Pattern & Glyph/Display & $\phi_r$ & Support \\
\midrule
\endfirsthead
\caption[]{BO=2 active rule inventory for Timm (continued).} \\
\toprule
Rule & Op & Pos & Pattern & Glyph/Display & $\phi_r$ & Support \\
\midrule
\endhead
\texttt{copy\_full} & copy & full & exact copy & exact copy & 0.6494 & 73{,}873 \\
\rowcolor{pairA}\texttt{ins\_beg\_o} & ins & beg & $\varnothing \rightarrow$ o & $\varnothing \rightarrow$ o & 0.0248 & 5{,}376 \\
\rowcolor{pairD}\texttt{ins\_beg\_y} & ins & beg & $\varnothing \rightarrow$ y & $\varnothing \rightarrow$ y & 0.0149 & 2{,}547 \\
\rowcolor{pairB}\texttt{del\_mid\_i} & del & mid & i $\rightarrow \varnothing$ & i $\rightarrow \varnothing$ & 0.0141 & 10{,}334 \\
\rowcolor{pairC}\texttt{del\_beg\_ch} & del & beg & ch $\rightarrow \varnothing$ & ch $\rightarrow \varnothing$ & 0.0133 & 5{,}715 \\
\rowcolor{pairB}\texttt{ins\_mid\_i} & ins & mid & $\varnothing \rightarrow$ i & $\varnothing \rightarrow$ i & 0.0129 & 10{,}009 \\
\texttt{ins\_end\_ar} & ins & end & $\varnothing \rightarrow$ ar & $\varnothing \rightarrow$ ar & 0.0117 & 2{,}817 \\
\texttt{ins\_end\_ol} & ins & end & $\varnothing \rightarrow$ ol & $\varnothing \rightarrow$ ol & 0.0114 & 2{,}441 \\
\bottomrule
\end{longtable}
\endgroup

\begingroup\scriptsize
\begin{longtable}{@{}lllp{0.24\linewidth}p{0.16\linewidth}rr@{}}
\caption{BO=2 active rule inventory for Naibbe ciphertext. Active rules=88; window=400; $\lambda=3.0$. Rules are sorted with exact copy first and edited rules by decreasing EM weight.}\label{tab:canonical_bo2_rules_naibbe} \\
\toprule
Rule & Op & Pos & Pattern & Glyph/Display & $\phi_r$ & Support \\
\midrule
\endfirsthead
\caption[]{BO=2 active rule inventory for Naibbe ciphertext (continued).} \\
\toprule
Rule & Op & Pos & Pattern & Glyph/Display & $\phi_r$ & Support \\
\midrule
\endhead
\texttt{copy\_full} & copy & full & exact copy & exact copy & 0.5811 & 45{,}972 \\
\rowcolor{pairA}\texttt{ins\_mid\_e} & ins & mid & $\varnothing \rightarrow$ e & $\varnothing \rightarrow$ e & 0.0321 & 8{,}553 \\
\rowcolor{pairA}\texttt{del\_mid\_e} & del & mid & e $\rightarrow \varnothing$ & e $\rightarrow \varnothing$ & 0.0293 & 8{,}429 \\
\rowcolor{pairB}\texttt{del\_mid\_d} & del & mid & d $\rightarrow \varnothing$ & d $\rightarrow \varnothing$ & 0.0125 & 8{,}010 \\
\rowcolor{pairD}\texttt{del\_beg\_q} & del & beg & q $\rightarrow \varnothing$ & q $\rightarrow \varnothing$ & 0.0117 & 5{,}570 \\
\texttt{sub\_mid\_k\_to\_t} & sub & mid & k $\rightarrow$ t & k $\rightarrow$ t & 0.0111 & 4{,}191 \\
\rowcolor{pairC}\texttt{del\_beg\_o} & del & beg & o $\rightarrow \varnothing$ & o $\rightarrow \varnothing$ & 0.0101 & 1{,}245 \\
\rowcolor{pairC}\texttt{ins\_beg\_o} & ins & beg & $\varnothing \rightarrow$ o & $\varnothing \rightarrow$ o & 0.0099 & 1{,}295 \\
\bottomrule
\end{longtable}
\endgroup

\begingroup\scriptsize
\begin{longtable}{@{}lllp{0.24\linewidth}p{0.16\linewidth}rr@{}}
\caption{BO=2 active rule inventory for English. Active rules=10; window=250; $\lambda=3.0$. Rules are sorted with exact copy first and edited rules by decreasing EM weight.}\label{tab:canonical_bo2_rules_english} \\
\toprule
Rule & Op & Pos & Pattern & Glyph/Display & $\phi_r$ & Support \\
\midrule
\endfirsthead
\caption[]{BO=2 active rule inventory for English (continued).} \\
\toprule
Rule & Op & Pos & Pattern & Glyph/Display & $\phi_r$ & Support \\
\midrule
\endhead
\texttt{copy\_full} & copy & full & exact copy & exact copy & 0.9742 & 164{,}719 \\
\rowcolor{pairA}\texttt{ins\_end\_s} & ins & end & $\varnothing \rightarrow$ s & $\varnothing \rightarrow$ s & 0.0072 & 926 \\
\rowcolor{pairA}\texttt{del\_end\_s} & del & end & s $\rightarrow \varnothing$ & s $\rightarrow \varnothing$ & 0.0058 & 914 \\
\texttt{ins\_end\_m} & ins & end & $\varnothing \rightarrow$ m & $\varnothing \rightarrow$ m & 0.0027 & 5{,}352 \\
\texttt{ins\_end\_ir} & ins & end & $\varnothing \rightarrow$ ir & $\varnothing \rightarrow$ ir & 0.0020 & 3{,}667 \\
\texttt{ins\_end\_y} & ins & end & $\varnothing \rightarrow$ y & $\varnothing \rightarrow$ y & 0.0020 & 6{,}305 \\
\texttt{ins\_end\_re} & ins & end & $\varnothing \rightarrow$ re & $\varnothing \rightarrow$ re & 0.0016 & 2{,}522 \\
\texttt{ins\_mid\_os} & ins & mid & $\varnothing \rightarrow$ os & $\varnothing \rightarrow$ os & 0.0016 & 977 \\
\texttt{ins\_end\_n} & ins & end & $\varnothing \rightarrow$ n & $\varnothing \rightarrow$ n & 0.0015 & 1{,}604 \\
\texttt{ins\_end\_r} & ins & end & $\varnothing \rightarrow$ r & $\varnothing \rightarrow$ r & 0.0014 & 1{,}742 \\
\bottomrule
\end{longtable}
\endgroup

\begingroup\scriptsize
\begin{longtable}{@{}lllp{0.24\linewidth}p{0.16\linewidth}rr@{}}
\caption{BO=2 active rule inventory for English 2. Active rules=9; window=250; $\lambda=3.0$. Rules are sorted with exact copy first and edited rules by decreasing EM weight.}\label{tab:canonical_bo2_rules_english2} \\
\toprule
Rule & Op & Pos & Pattern & Glyph/Display & $\phi_r$ & Support \\
\midrule
\endfirsthead
\caption[]{BO=2 active rule inventory for English 2 (continued).} \\
\toprule
Rule & Op & Pos & Pattern & Glyph/Display & $\phi_r$ & Support \\
\midrule
\endhead
\texttt{copy\_full} & copy & full & exact copy & exact copy & 0.9681 & 173{,}731 \\
\rowcolor{pairA}\texttt{ins\_end\_e} & ins & end & $\varnothing \rightarrow$ e & $\varnothing \rightarrow$ e & 0.0088 & 546 \\
\rowcolor{pairA}\texttt{del\_end\_e} & del & end & e $\rightarrow \varnothing$ & e $\rightarrow \varnothing$ & 0.0086 & 588 \\
\rowcolor{pairB}\texttt{ins\_end\_s} & ins & end & $\varnothing \rightarrow$ s & $\varnothing \rightarrow$ s & 0.0034 & 500 \\
\rowcolor{pairB}\texttt{del\_end\_s} & del & end & s $\rightarrow \varnothing$ & s $\rightarrow \varnothing$ & 0.0031 & 596 \\
\rowcolor{subA}\texttt{sub\_mid\_y\_to\_i} & sub & mid & y $\rightarrow$ i & y $\rightarrow$ i & 0.0022 & 117 \\
\rowcolor{subA}\texttt{sub\_mid\_i\_to\_y} & sub & mid & i $\rightarrow$ y & i $\rightarrow$ y & 0.0021 & 123 \\
\texttt{del\_beg\_t} & del & beg & t $\rightarrow \varnothing$ & t $\rightarrow \varnothing$ & 0.0020 & 249 \\
\texttt{ins\_end\_i} & ins & end & $\varnothing \rightarrow$ i & $\varnothing \rightarrow$ i & 0.0016 & 2{,}120 \\
\bottomrule
\end{longtable}
\endgroup

\begingroup\scriptsize
\begin{longtable}{@{}lllp{0.24\linewidth}p{0.16\linewidth}rr@{}}
\caption{BO=2 active rule inventory for German. Active rules=22; window=250; $\lambda=3.0$. Rules are sorted with exact copy first and edited rules by decreasing EM weight.}\label{tab:canonical_bo2_rules_german} \\
\toprule
Rule & Op & Pos & Pattern & Glyph/Display & $\phi_r$ & Support \\
\midrule
\endfirsthead
\caption[]{BO=2 active rule inventory for German (continued).} \\
\toprule
Rule & Op & Pos & Pattern & Glyph/Display & $\phi_r$ & Support \\
\midrule
\endhead
\texttt{copy\_full} & copy & full & exact copy & exact copy & 0.9025 & 101{,}282 \\
\rowcolor{pairA}\texttt{ins\_end\_n} & ins & end & $\varnothing \rightarrow$ n & $\varnothing \rightarrow$ n & 0.0136 & 2{,}467 \\
\rowcolor{pairB}\texttt{ins\_end\_s} & ins & end & $\varnothing \rightarrow$ s & $\varnothing \rightarrow$ s & 0.0116 & 2{,}039 \\
\rowcolor{pairA}\texttt{del\_end\_n} & del & end & n $\rightarrow \varnothing$ & n $\rightarrow \varnothing$ & 0.0115 & 2{,}438 \\
\rowcolor{pairC}\texttt{ins\_end\_en} & ins & end & $\varnothing \rightarrow$ en & $\varnothing \rightarrow$ en & 0.0082 & 1{,}145 \\
\rowcolor{pairC}\texttt{del\_end\_en} & del & end & en $\rightarrow \varnothing$ & en $\rightarrow \varnothing$ & 0.0064 & 1{,}146 \\
\rowcolor{pairB}\texttt{del\_end\_s} & del & end & s $\rightarrow \varnothing$ & s $\rightarrow \varnothing$ & 0.0060 & 2{,}011 \\
\rowcolor{pairD}\texttt{ins\_end\_e} & ins & end & $\varnothing \rightarrow$ e & $\varnothing \rightarrow$ e & 0.0057 & 666 \\
\bottomrule
\end{longtable}
\endgroup

\begingroup\scriptsize
\begin{longtable}{@{}lllp{0.24\linewidth}p{0.16\linewidth}rr@{}}
\caption{BO=2 active rule inventory for German 2. Active rules=39; window=400; $\lambda=3.0$. Rules are sorted with exact copy first and edited rules by decreasing EM weight.}\label{tab:canonical_bo2_rules_german2} \\
\toprule
Rule & Op & Pos & Pattern & Glyph/Display & $\phi_r$ & Support \\
\midrule
\endfirsthead
\caption[]{BO=2 active rule inventory for German 2 (continued).} \\
\toprule
Rule & Op & Pos & Pattern & Glyph/Display & $\phi_r$ & Support \\
\midrule
\endhead
\texttt{copy\_full} & copy & full & exact copy & exact copy & 0.8650 & 66{,}167 \\
\rowcolor{pairA}\texttt{ins\_end\_n} & ins & end & $\varnothing \rightarrow$ n & $\varnothing \rightarrow$ n & 0.0111 & 569 \\
\rowcolor{pairB}\texttt{ins\_end\_en} & ins & end & $\varnothing \rightarrow$ en & $\varnothing \rightarrow$ en & 0.0105 & 812 \\
\rowcolor{pairC}\texttt{ins\_end\_e} & ins & end & $\varnothing \rightarrow$ e & $\varnothing \rightarrow$ e & 0.0098 & 533 \\
\rowcolor{pairA}\texttt{del\_end\_n} & del & end & n $\rightarrow \varnothing$ & n $\rightarrow \varnothing$ & 0.0080 & 494 \\
\rowcolor{pairB}\texttt{del\_end\_en} & del & end & en $\rightarrow \varnothing$ & en $\rightarrow \varnothing$ & 0.0078 & 719 \\
\rowcolor{pairE}\texttt{ins\_end\_er} & ins & end & $\varnothing \rightarrow$ er & $\varnothing \rightarrow$ er & 0.0068 & 1{,}017 \\
\rowcolor{pairC}\texttt{del\_end\_e} & del & end & e $\rightarrow \varnothing$ & e $\rightarrow \varnothing$ & 0.0055 & 504 \\
\bottomrule
\end{longtable}
\endgroup

\begingroup\scriptsize
\begin{longtable}{@{}lllp{0.24\linewidth}p{0.16\linewidth}rr@{}}
\caption{BO=2 active rule inventory for Latin. Active rules=20; window=250; $\lambda=1.0$. Rules are sorted with exact copy first and edited rules by decreasing EM weight.}\label{tab:canonical_bo2_rules_latin} \\
\toprule
Rule & Op & Pos & Pattern & Glyph/Display & $\phi_r$ & Support \\
\midrule
\endfirsthead
\caption[]{BO=2 active rule inventory for Latin (continued).} \\
\toprule
Rule & Op & Pos & Pattern & Glyph/Display & $\phi_r$ & Support \\
\midrule
\endhead
\texttt{copy\_full} & copy & full & exact copy & exact copy & 0.9244 & 117{,}266 \\
\rowcolor{pairA}\texttt{ins\_end\_s} & ins & end & $\varnothing \rightarrow$ s & $\varnothing \rightarrow$ s & 0.0093 & 583 \\
\rowcolor{pairA}\texttt{del\_end\_s} & del & end & s $\rightarrow \varnothing$ & s $\rightarrow \varnothing$ & 0.0072 & 550 \\
\rowcolor{pairB}\texttt{ins\_end\_m} & ins & end & $\varnothing \rightarrow$ m & $\varnothing \rightarrow$ m & 0.0067 & 436 \\
\rowcolor{pairB}\texttt{del\_end\_m} & del & end & m $\rightarrow \varnothing$ & m $\rightarrow \varnothing$ & 0.0063 & 427 \\
\rowcolor{subA}\texttt{sub\_end\_s\_to\_m} & sub & end & s $\rightarrow$ m & s $\rightarrow$ m & 0.0048 & 264 \\
\rowcolor{pairC}\texttt{ins\_end\_que} & ins & end & $\varnothing \rightarrow$ que & $\varnothing \rightarrow$ que & 0.0048 & 323 \\
\rowcolor{subA}\texttt{sub\_end\_m\_to\_s} & sub & end & m $\rightarrow$ s & m $\rightarrow$ s & 0.0041 & 282 \\
\bottomrule
\end{longtable}
\endgroup

\begingroup\scriptsize
\begin{longtable}{@{}lllp{0.24\linewidth}p{0.16\linewidth}rr@{}}
\caption{BO=2 active rule inventory for Latin 2. Active rules=36; window=400; $\lambda=1.0$. Rules are sorted with exact copy first and edited rules by decreasing EM weight.}\label{tab:canonical_bo2_rules_latin2} \\
\toprule
Rule & Op & Pos & Pattern & Glyph/Display & $\phi_r$ & Support \\
\midrule
\endfirsthead
\caption[]{BO=2 active rule inventory for Latin 2 (continued).} \\
\toprule
Rule & Op & Pos & Pattern & Glyph/Display & $\phi_r$ & Support \\
\midrule
\endhead
\texttt{copy\_full} & copy & full & exact copy & exact copy & 0.8069 & 11{,}090 \\
\rowcolor{pairA}\texttt{ins\_end\_s} & ins & end & $\varnothing \rightarrow$ s & $\varnothing \rightarrow$ s & 0.0183 & 97 \\
\rowcolor{pairA}\texttt{del\_end\_s} & del & end & s $\rightarrow \varnothing$ & s $\rightarrow \varnothing$ & 0.0146 & 81 \\
\rowcolor{pairB}\texttt{del\_end\_e} & del & end & e $\rightarrow \varnothing$ & e $\rightarrow \varnothing$ & 0.0110 & 98 \\
\rowcolor{pairD}\texttt{ins\_end\_m} & ins & end & $\varnothing \rightarrow$ m & $\varnothing \rightarrow$ m & 0.0091 & 45 \\
\rowcolor{pairC}\texttt{ins\_end\_que} & ins & end & $\varnothing \rightarrow$ que & $\varnothing \rightarrow$ que & 0.0083 & 48 \\
\rowcolor{subA}\texttt{sub\_end\_a\_to\_is} & sub & end & a $\rightarrow$ is & a $\rightarrow$ is & 0.0078 & 83 \\
\rowcolor{subB}\texttt{sub\_end\_a\_to\_um} & sub & end & a $\rightarrow$ um & a $\rightarrow$ um & 0.0075 & 42 \\
\bottomrule
\end{longtable}
\endgroup

\begingroup\scriptsize
\begin{longtable}{@{}lllp{0.24\linewidth}p{0.16\linewidth}rr@{}}
\caption{BO=2 active rule inventory for Italian. Active rules=17; window=400; $\lambda=3.0$. Rules are sorted with exact copy first and edited rules by decreasing EM weight.}\label{tab:canonical_bo2_rules_italian} \\
\toprule
Rule & Op & Pos & Pattern & Glyph/Display & $\phi_r$ & Support \\
\midrule
\endfirsthead
\caption[]{BO=2 active rule inventory for Italian (continued).} \\
\toprule
Rule & Op & Pos & Pattern & Glyph/Display & $\phi_r$ & Support \\
\midrule
\endhead
\texttt{copy\_full} & copy & full & exact copy & exact copy & 0.9500 & 140{,}701 \\
\rowcolor{subA}\texttt{sub\_end\_o\_to\_i} & sub & end & o $\rightarrow$ i & o $\rightarrow$ i & 0.0049 & 438 \\
\rowcolor{subA}\texttt{sub\_end\_i\_to\_o} & sub & end & i $\rightarrow$ o & i $\rightarrow$ o & 0.0042 & 438 \\
\rowcolor{pairA}\texttt{del\_end\_o} & del & end & o $\rightarrow \varnothing$ & o $\rightarrow \varnothing$ & 0.0035 & 249 \\
\rowcolor{pairB}\texttt{ins\_end\_i} & ins & end & $\varnothing \rightarrow$ i & $\varnothing \rightarrow$ i & 0.0035 & 279 \\
\rowcolor{subB}\texttt{sub\_end\_i\_to\_e} & sub & end & i $\rightarrow$ e & i $\rightarrow$ e & 0.0035 & 361 \\
\texttt{sub\_end\_a\_to\_e} & sub & end & a $\rightarrow$ e & a $\rightarrow$ e & 0.0033 & 424 \\
\rowcolor{pairC}\texttt{ins\_end\_e} & ins & end & $\varnothing \rightarrow$ e & $\varnothing \rightarrow$ e & 0.0031 & 328 \\
\bottomrule
\end{longtable}
\endgroup

\begingroup\scriptsize
\begin{longtable}{@{}lllp{0.24\linewidth}p{0.16\linewidth}rr@{}}
\caption{BO=2 active rule inventory for Italian 2. Active rules=30; window=250; $\lambda=1.0$. Rules are sorted with exact copy first and edited rules by decreasing EM weight.}\label{tab:canonical_bo2_rules_italian2} \\
\toprule
Rule & Op & Pos & Pattern & Glyph/Display & $\phi_r$ & Support \\
\midrule
\endfirsthead
\caption[]{BO=2 active rule inventory for Italian 2 (continued).} \\
\toprule
Rule & Op & Pos & Pattern & Glyph/Display & $\phi_r$ & Support \\
\midrule
\endhead
\texttt{copy\_full} & copy & full & exact copy & exact copy & 0.9074 & 63{,}733 \\
\rowcolor{pairA}\texttt{ins\_end\_o} & ins & end & $\varnothing \rightarrow$ o & $\varnothing \rightarrow$ o & 0.0094 & 380 \\
\rowcolor{pairB}\texttt{del\_end\_e} & del & end & e $\rightarrow \varnothing$ & e $\rightarrow \varnothing$ & 0.0064 & 212 \\
\rowcolor{pairA}\texttt{del\_end\_o} & del & end & o $\rightarrow \varnothing$ & o $\rightarrow \varnothing$ & 0.0059 & 386 \\
\rowcolor{pairB}\texttt{ins\_end\_e} & ins & end & $\varnothing \rightarrow$ e & $\varnothing \rightarrow$ e & 0.0057 & 223 \\
\rowcolor{subA}\texttt{sub\_end\_a\_to\_o} & sub & end & a $\rightarrow$ o & a $\rightarrow$ o & 0.0045 & 119 \\
\rowcolor{subA}\texttt{sub\_end\_o\_to\_a} & sub & end & o $\rightarrow$ a & o $\rightarrow$ a & 0.0044 & 101 \\
\rowcolor{pairD}\texttt{ins\_end\_i} & ins & end & $\varnothing \rightarrow$ i & $\varnothing \rightarrow$ i & 0.0039 & 165 \\
\bottomrule
\end{longtable}
\endgroup

\begingroup\scriptsize
\begin{longtable}{@{}lllp{0.24\linewidth}p{0.16\linewidth}rr@{}}
\caption{BO=2 active rule inventory for Old French. Active rules=7; window=400; $\lambda=3.0$. Rules are sorted with exact copy first and edited rules by decreasing EM weight.}\label{tab:canonical_bo2_rules_french} \\
\toprule
Rule & Op & Pos & Pattern & Glyph/Display & $\phi_r$ & Support \\
\midrule
\endfirsthead
\caption[]{BO=2 active rule inventory for Old French (continued).} \\
\toprule
Rule & Op & Pos & Pattern & Glyph/Display & $\phi_r$ & Support \\
\midrule
\endhead
\texttt{copy\_full} & copy & full & exact copy & exact copy & 0.9685 & 147{,}320 \\
\rowcolor{pairA}\texttt{ins\_end\_s} & ins & end & $\varnothing \rightarrow$ s & $\varnothing \rightarrow$ s & 0.0105 & 621 \\
\rowcolor{pairA}\texttt{del\_end\_s} & del & end & s $\rightarrow \varnothing$ & s $\rightarrow \varnothing$ & 0.0095 & 729 \\
\rowcolor{pairB}\texttt{del\_end\_e} & del & end & e $\rightarrow \varnothing$ & e $\rightarrow \varnothing$ & 0.0037 & 255 \\
\rowcolor{pairB}\texttt{ins\_end\_e} & ins & end & $\varnothing \rightarrow$ e & $\varnothing \rightarrow$ e & 0.0035 & 238 \\
\texttt{ins\_end\_tre} & ins & end & $\varnothing \rightarrow$ tre & $\varnothing \rightarrow$ tre & 0.0025 & 354 \\
\texttt{ins\_end\_t} & ins & end & $\varnothing \rightarrow$ t & $\varnothing \rightarrow$ t & 0.0019 & 197 \\
\bottomrule
\end{longtable}
\endgroup

\begingroup\scriptsize
\begin{longtable}{@{}lllp{0.24\linewidth}p{0.16\linewidth}rr@{}}
\caption{BO=2 active rule inventory for Arabic. Active rules=47; window=400; $\lambda=3.0$. Rules are sorted with exact copy first and edited rules by decreasing EM weight.}\label{tab:canonical_bo2_rules_arabic} \\
\toprule
Rule & Op & Pos & Pattern & Glyph/Display & $\phi_r$ & Support \\
\midrule
\endfirsthead
\caption[]{BO=2 active rule inventory for Arabic (continued).} \\
\toprule
Rule & Op & Pos & Pattern & Glyph/Display & $\phi_r$ & Support \\
\midrule
\endhead
\texttt{copy\_full} & copy & full & exact copy & exact copy & 0.8436 & 60{,}945 \\
\rowcolor{pairA}\texttt{ins\_beg\_U+0648} & ins & beg & $\varnothing \rightarrow$ \arabictext{و} & $\varnothing \rightarrow$ \arabictext{و} & 0.0231 & 2{,}311 \\
\rowcolor{pairA}\texttt{del\_beg\_U+0648} & del & beg & \arabictext{و} $\rightarrow \varnothing$ & \arabictext{و} $\rightarrow \varnothing$ & 0.0127 & 2{,}273 \\
\rowcolor{pairB}\texttt{ins\_end\_U+0645} & ins & end & $\varnothing \rightarrow$ \arabictext{م} & $\varnothing \rightarrow$ \arabictext{م} & 0.0064 & 335 \\
\rowcolor{pairC}\texttt{ins\_beg\_U+0641} & ins & beg & $\varnothing \rightarrow$ \arabictext{ف} & $\varnothing \rightarrow$ \arabictext{ف} & 0.0063 & 295 \\
\rowcolor{pairF}\texttt{ins\_beg\_U+0628} & ins & beg & $\varnothing \rightarrow$ \arabictext{ب} & $\varnothing \rightarrow$ \arabictext{ب} & 0.0050 & 840 \\
\rowcolor{pairB}\texttt{del\_end\_U+0645} & del & end & \arabictext{م} $\rightarrow \varnothing$ & \arabictext{م} $\rightarrow \varnothing$ & 0.0047 & 331 \\
\rowcolor{pairD}\texttt{ins\_end\_U+0627} & ins & end & $\varnothing \rightarrow$ \arabictext{ا} & $\varnothing \rightarrow$ \arabictext{ا} & 0.0045 & 246 \\
\bottomrule
\end{longtable}
\endgroup

\begingroup\scriptsize
\begin{longtable}{@{}lllp{0.24\linewidth}p{0.16\linewidth}rr@{}}
\caption{BO=2 active rule inventory for Hebrew. Active rules=28; window=250; $\lambda=3.0$. Rules are sorted with exact copy first and edited rules by decreasing EM weight.}\label{tab:canonical_bo2_rules_hebrew} \\
\toprule
Rule & Op & Pos & Pattern & Glyph/Display & $\phi_r$ & Support \\
\midrule
\endfirsthead
\caption[]{BO=2 active rule inventory for Hebrew (continued).} \\
\toprule
Rule & Op & Pos & Pattern & Glyph/Display & $\phi_r$ & Support \\
\midrule
\endhead
\texttt{copy\_full} & copy & full & exact copy & exact copy & 0.8516 & 59{,}734 \\
\rowcolor{pairA}\texttt{ins\_beg\_U+05D5} & ins & beg & $\varnothing \rightarrow$ \hebrewtext{ו} & $\varnothing \rightarrow$ \hebrewtext{ו} & 0.0251 & 1{,}491 \\
\rowcolor{pairA}\texttt{del\_beg\_U+05D5} & del & beg & \hebrewtext{ו} $\rightarrow \varnothing$ & \hebrewtext{ו} $\rightarrow \varnothing$ & 0.0141 & 1{,}307 \\
\rowcolor{pairC}\texttt{ins\_beg\_U+05DC} & ins & beg & $\varnothing \rightarrow$ \hebrewtext{ל} & $\varnothing \rightarrow$ \hebrewtext{ל} & 0.0108 & 1{,}063 \\
\rowcolor{pairB}\texttt{ins\_beg\_U+05D4} & ins & beg & $\varnothing \rightarrow$ \hebrewtext{ה} & $\varnothing \rightarrow$ \hebrewtext{ה} & 0.0107 & 758 \\
\rowcolor{pairD}\texttt{ins\_end\_U+05D5} & ins & end & $\varnothing \rightarrow$ \hebrewtext{ו} & $\varnothing \rightarrow$ \hebrewtext{ו} & 0.0080 & 473 \\
\rowcolor{pairE}\texttt{ins\_beg\_U+05D1} & ins & beg & $\varnothing \rightarrow$ \hebrewtext{ב} & $\varnothing \rightarrow$ \hebrewtext{ב} & 0.0074 & 445 \\
\rowcolor{pairB}\texttt{del\_beg\_U+05D4} & del & beg & \hebrewtext{ה} $\rightarrow \varnothing$ & \hebrewtext{ה} $\rightarrow \varnothing$ & 0.0071 & 671 \\
\bottomrule
\end{longtable}
\endgroup

\begingroup\scriptsize
\begin{longtable}{@{}lllp{0.24\linewidth}p{0.16\linewidth}rr@{}}
\caption{BO=2 active rule inventory for Gen10. Active rules=18; window=250; $\lambda=3.0$. Rules are sorted with exact copy first and edited rules by decreasing EM weight.}\label{tab:canonical_bo2_rules_generated010} \\
\toprule
Rule & Op & Pos & Pattern & Glyph/Display & $\phi_r$ & Support \\
\midrule
\endfirsthead
\caption[]{BO=2 active rule inventory for Gen10 (continued).} \\
\toprule
Rule & Op & Pos & Pattern & Glyph/Display & $\phi_r$ & Support \\
\midrule
\endhead
\texttt{copy\_full} & copy & full & exact copy & exact copy & 0.8611 & 32{,}248 \\
\texttt{ins\_mid\_ch} & ins & mid & $\varnothing \rightarrow$ ch & $\varnothing \rightarrow$ ch & 0.0478 & 2{,}309 \\
\texttt{ins\_beg\_o} & ins & beg & $\varnothing \rightarrow$ o & $\varnothing \rightarrow$ o & 0.0255 & 1{,}217 \\
\texttt{ins\_beg\_er} & ins & beg & $\varnothing \rightarrow$ er & $\varnothing \rightarrow$ er & 0.0172 & 772 \\
\texttt{ins\_mid\_s} & ins & mid & $\varnothing \rightarrow$ s & $\varnothing \rightarrow$ s & 0.0114 & 532 \\
\texttt{ins\_mid\_y} & ins & mid & $\varnothing \rightarrow$ y & $\varnothing \rightarrow$ y & 0.0074 & 354 \\
\texttt{sub\_beg\_s\_to\_z} & sub & beg & s $\rightarrow$ z & s $\rightarrow$ z & 0.0067 & 296 \\
\texttt{sub\_mid\_o\_to\_a} & sub & mid & o $\rightarrow$ a & o $\rightarrow$ a & 0.0036 & 156 \\
\bottomrule
\end{longtable}
\endgroup

\begingroup\scriptsize
\begin{longtable}{@{}lllp{0.24\linewidth}p{0.16\linewidth}rr@{}}
\caption{BO=2 active rule inventory for Gen50. Active rules=19; window=400; $\lambda=1.0$. Rules are sorted with exact copy first and edited rules by decreasing EM weight.}\label{tab:canonical_bo2_rules_generated050} \\
\toprule
Rule & Op & Pos & Pattern & Glyph/Display & $\phi_r$ & Support \\
\midrule
\endfirsthead
\caption[]{BO=2 active rule inventory for Gen50 (continued).} \\
\toprule
Rule & Op & Pos & Pattern & Glyph/Display & $\phi_r$ & Support \\
\midrule
\endhead
\texttt{copy\_full} & copy & full & exact copy & exact copy & 0.4437 & 18{,}170 \\
\rowcolor{pairA}\texttt{ins\_mid\_ch} & ins & mid & $\varnothing \rightarrow$ ch & $\varnothing \rightarrow$ ch & 0.2084 & 9{,}468 \\
\texttt{ins\_beg\_o} & ins & beg & $\varnothing \rightarrow$ o & $\varnothing \rightarrow$ o & 0.0878 & 4{,}111 \\
\texttt{ins\_beg\_er} & ins & beg & $\varnothing \rightarrow$ er & $\varnothing \rightarrow$ er & 0.0707 & 3{,}195 \\
\texttt{ins\_mid\_s} & ins & mid & $\varnothing \rightarrow$ s & $\varnothing \rightarrow$ s & 0.0466 & 2{,}116 \\
\texttt{ins\_mid\_y} & ins & mid & $\varnothing \rightarrow$ y & $\varnothing \rightarrow$ y & 0.0330 & 1{,}389 \\
\texttt{ins\_mid\_o} & ins & mid & $\varnothing \rightarrow$ o & $\varnothing \rightarrow$ o & 0.0267 & 1{,}078 \\
\texttt{sub\_mid\_y\_to\_i} & sub & mid & y $\rightarrow$ i & y $\rightarrow$ i & 0.0175 & 774 \\
\bottomrule
\end{longtable}
\endgroup

\begingroup\scriptsize
\begin{longtable}{@{}lllp{0.24\linewidth}p{0.16\linewidth}rr@{}}
\caption{BO=2 active rule inventory for Gen90. Active rules=19; window=400; $\lambda=3.0$. Rules are sorted with exact copy first and edited rules by decreasing EM weight.}\label{tab:canonical_bo2_rules_generated090} \\
\toprule
Rule & Op & Pos & Pattern & Glyph/Display & $\phi_r$ & Support \\
\midrule
\endfirsthead
\caption[]{BO=2 active rule inventory for Gen90 (continued).} \\
\toprule
Rule & Op & Pos & Pattern & Glyph/Display & $\phi_r$ & Support \\
\midrule
\endhead
\texttt{copy\_full} & copy & full & exact copy & exact copy & 0.0561 & 5{,}181 \\
\texttt{ins\_mid\_ch} & ins & mid & $\varnothing \rightarrow$ ch & $\varnothing \rightarrow$ ch & 0.3533 & 13{,}472 \\
\texttt{ins\_beg\_o} & ins & beg & $\varnothing \rightarrow$ o & $\varnothing \rightarrow$ o & 0.0932 & 3{,}899 \\
\texttt{ins\_mid\_o} & ins & mid & $\varnothing \rightarrow$ o & $\varnothing \rightarrow$ o & 0.0839 & 3{,}659 \\
\texttt{ins\_beg\_er} & ins & beg & $\varnothing \rightarrow$ er & $\varnothing \rightarrow$ er & 0.0827 & 3{,}410 \\
\texttt{ins\_mid\_s} & ins & mid & $\varnothing \rightarrow$ s & $\varnothing \rightarrow$ s & 0.0777 & 3{,}222 \\
\texttt{ins\_mid\_y} & ins & mid & $\varnothing \rightarrow$ y & $\varnothing \rightarrow$ y & 0.0527 & 2{,}097 \\
\texttt{sub\_mid\_o\_to\_a} & sub & mid & o $\rightarrow$ a & o $\rightarrow$ a & 0.0479 & 2{,}020 \\
\bottomrule
\end{longtable}
\endgroup

\begingroup\scriptsize
\begin{longtable}{@{}lllp{0.24\linewidth}p{0.16\linewidth}rr@{}}
\caption{BO=2 active rule inventory for IterLearn. Active rules=33; window=400; $\lambda=0.25$. Rules are sorted with exact copy first and edited rules by decreasing EM weight.}\label{tab:canonical_bo2_rules_iteratedlearning} \\
\toprule
Rule & Op & Pos & Pattern & Glyph/Display & $\phi_r$ & Support \\
\midrule
\endfirsthead
\caption[]{BO=2 active rule inventory for IterLearn (continued).} \\
\toprule
Rule & Op & Pos & Pattern & Glyph/Display & $\phi_r$ & Support \\
\midrule
\endhead
\texttt{copy\_full} & copy & full & exact copy & exact copy & 0.4755 & 24{,}032 \\
\rowcolor{pairA}\texttt{ins\_mid\_e} & ins & mid & $\varnothing \rightarrow$ e & $\varnothing \rightarrow$ e & 0.0973 & 5{,}427 \\
\rowcolor{pairB}\texttt{ins\_mid\_a} & ins & mid & $\varnothing \rightarrow$ a & $\varnothing \rightarrow$ a & 0.0682 & 3{,}600 \\
\rowcolor{pairC}\texttt{ins\_beg\_a} & ins & beg & $\varnothing \rightarrow$ a & $\varnothing \rightarrow$ a & 0.0655 & 4{,}487 \\
\rowcolor{pairA}\texttt{del\_mid\_e} & del & mid & e $\rightarrow \varnothing$ & e $\rightarrow \varnothing$ & 0.0574 & 5{,}239 \\
\rowcolor{pairB}\texttt{del\_mid\_a} & del & mid & a $\rightarrow \varnothing$ & a $\rightarrow \varnothing$ & 0.0443 & 3{,}391 \\
\rowcolor{pairC}\texttt{del\_beg\_a} & del & beg & a $\rightarrow \varnothing$ & a $\rightarrow \varnothing$ & 0.0395 & 4{,}431 \\
\rowcolor{subA}\texttt{sub\_mid\_e\_to\_a} & sub & mid & e $\rightarrow$ a & e $\rightarrow$ a & 0.0232 & 2{,}024 \\
\bottomrule
\end{longtable}
\endgroup

%% file: useful_data/generated_bo3_rule_appendix.tex
% Auto-generated from canonical BO=3 rules_selected_*_final.json artifacts.
\needspace{0.35\textheight}
\subsection{BO=3 positional and Timm robustness comparisons}
\label{appendix:canonical_bo3_comparisons}
These BO=3 tables repeat the positional and procedural-control comparisons reported for BO=2, using the matched capped-source BO=3 fitted inventories.
\begingroup
\scriptsize
\setlength{\tabcolsep}{3pt}
\renewcommand{\arraystretch}{1.15}
\begin{longtable}{@{}l p{0.29\linewidth} p{0.29\linewidth} p{0.29\linewidth}@{}}
\caption{BO=3 Stolfi-style positional grid for Voynich EVA. Cells list active edited rules by operation and position; numbers are fitted rule weights $\phi_r$. Cells shaded alike are reversible inverses: an insertion and the matching deletion at the same position, or a substitution and its reverse.}\label{tab:canonical_bo3_stolfi_grid_voynicheva}\\
\toprule
Operation & Beginning & Middle & End \\
\midrule
\endfirsthead
\multicolumn{4}{l}{Table \thetable\ (continued)} \\
\toprule
Operation & Beginning & Middle & End \\
\midrule
\endhead
\textbf{DEL} & \colorbox{pairB}{\vmsExample{82}{o} $\rightarrow \varnothing$ {\tiny 0.0118}}, \colorbox{pairF}{\vmsExample{109}{q} $\rightarrow \varnothing$ {\tiny 0.0087}}, \colorbox{pairJ}{\vmsExample{80}{qo} $\rightarrow \varnothing$ {\tiny 0.0046}}, \colorbox{pairO}{\vmsExample{114}{che} $\rightarrow \varnothing$ {\tiny 0.0032}}, \colorbox{pairH}{\vmsExample{110}{d} $\rightarrow \varnothing$ {\tiny 0.0030}}, \colorbox{pairL}{\vmsExample{104}{ch} $\rightarrow \varnothing$ {\tiny 0.0026}}, \colorbox{pairM}{\vmsExample{111}{qok} $\rightarrow \varnothing$ {\tiny 0.0020}} & \colorbox{pairA}{\vmsExample{77}{e} $\rightarrow \varnothing$ {\tiny 0.0364}}, \colorbox{pairE}{\vmsExample{110}{d} $\rightarrow \varnothing$ {\tiny 0.0086}}, \colorbox{pairC}{\vmsExample{95}{i} $\rightarrow \varnothing$ {\tiny 0.0082}}, \colorbox{pairI}{\vmsExample{104}{ch} $\rightarrow \varnothing$ {\tiny 0.0047}}, \colorbox{pairK}{\vmsExample{82}{o} $\rightarrow \varnothing$ {\tiny 0.0035}}, \colorbox{pairG}{\vmsExample{84}{k} $\rightarrow \varnothing$ {\tiny 0.0034}}, \colorbox{pairQ}{\vmsExample{122}{ed} $\rightarrow \varnothing$ {\tiny 0.0027}}, \colorbox{pairN}{\vmsExample{113}{ee} $\rightarrow \varnothing$ {\tiny 0.0025}}, \colorbox{white}{\vmsExample{123}{h} $\rightarrow \varnothing$ {\tiny 0.0021}} & \colorbox{pairD}{\vmsExample{88}{y} $\rightarrow \varnothing$ {\tiny 0.0081}}, \colorbox{white}{\vmsExample{99}{l} $\rightarrow \varnothing$ {\tiny 0.0033}}, \colorbox{pairP}{\vmsExample{14}{dy} $\rightarrow \varnothing$ {\tiny 0.0020}} \\
\bottomrule
\end{longtable}
\endgroup
\begingroup
\scriptsize
\setlength{\tabcolsep}{3pt}
\renewcommand{\arraystretch}{1.15}
\begin{longtable}{@{}l p{0.29\linewidth} p{0.29\linewidth} p{0.29\linewidth}@{}}
\caption{BO=3 Stolfi-style positional grid for Voynich v101. Cells list active edited rules by operation and position; numbers are fitted rule weights $\phi_r$. Cells shaded alike are reversible inverses: an insertion and the matching deletion at the same position, or a substitution and its reverse.}\label{tab:canonical_bo3_stolfi_grid_voynich101}\\
\toprule
Operation & Beginning & Middle & End \\
\midrule
\endfirsthead
\multicolumn{4}{l}{Table \thetable\ (continued)} \\
\toprule
Operation & Beginning & Middle & End \\
\midrule
\endhead
\textbf{DEL} & \colorbox{pairB}{\vmsExample{83}{o} $\rightarrow \varnothing$ {\tiny 0.0138}}, \colorbox{pairC}{\vmsExample{118}{4} $\rightarrow \varnothing$ {\tiny 0.0117}}, \colorbox{pairI}{\vmsExample{81}{4o} $\rightarrow \varnothing$ {\tiny 0.0066}}, \colorbox{pairG}{\vmsExample{119}{1} $\rightarrow \varnothing$ {\tiny 0.0045}}, \colorbox{pairH}{\vmsExample{120}{4oh} $\rightarrow \varnothing$ {\tiny 0.0033}}, \colorbox{pairN}{\vmsExample{121}{8} $\rightarrow \varnothing$ {\tiny 0.0017}}, \colorbox{pairL}{\vmsExample{89}{9} $\rightarrow \varnothing$ {\tiny 0.0015}} & \colorbox{pairA}{\vmsExample{78}{c} $\rightarrow \varnothing$ {\tiny 0.0248}}, \colorbox{pairE}{\vmsExample{121}{8} $\rightarrow \varnothing$ {\tiny 0.0076}}, \colorbox{pairF}{\vmsExample{119}{1} $\rightarrow \varnothing$ {\tiny 0.0055}}, \colorbox{pairK}{\vmsExample{86}{h} $\rightarrow \varnothing$ {\tiny 0.0048}}, \colorbox{pairJ}{\vmsExample{83}{o} $\rightarrow \varnothing$ {\tiny 0.0046}}, \colorbox{pairO}{\vmsExample{132}{o8} $\rightarrow \varnothing$ {\tiny 0.0017}}, \colorbox{pairM}{\vmsExample{133}{7} $\rightarrow \varnothing$ {\tiny 0.0016}} & \colorbox{pairD}{\vmsExample{89}{9} $\rightarrow \varnothing$ {\tiny 0.0075}}, \colorbox{white}{\vmsExample{134}{e} $\rightarrow \varnothing$ {\tiny 0.0031}}, \colorbox{white}{\vmsExample{135}{y} $\rightarrow \varnothing$ {\tiny 0.0015}} \\
\bottomrule
\end{longtable}
\endgroup
\begingroup
\scriptsize
\setlength{\tabcolsep}{3pt}
\begin{longtable}{@{}llrrlrr@{}}
\caption{BO=3 comparison between the highest-weight edited rules in Timm's procedural self-citation generator and exact rule-name counterparts in unrestricted Voynich EVA. Values are fitted rule weights and candidate supports. Shaded rows have their reversible inverse (matching insertion or deletion, or reversed substitution) in the same table; inverse rows share a colour.}\label{tab:canonical_bo3_timm_eva_rule_match}\\
\toprule
Timm BO=3 rule & Pos & $\phi_{Timm}$ & Supp. & EVA BO=3 counterpart & $\phi_{EVA}$ & Supp. \\
\midrule
\endfirsthead
\multicolumn{7}{l}{Table \thetable\ (continued)} \\
\toprule
Timm BO=3 rule & Pos & $\phi_{Timm}$ & Supp. & EVA BO=3 counterpart & $\phi_{EVA}$ & Supp. \\
\midrule
\endhead
\rowcolor{pairA}\texttt{ins\_beg\_o} & beg & 0.0249 & 5{,}376 & \texttt{ins\_beg\_o} & 0.0147 & 1{,}982 \\
\texttt{ins\_beg\_y} & beg & 0.0149 & 2{,}547 & \texttt{ins\_beg\_y} & 0.0092 & 918 \\
\rowcolor{pairB}\texttt{del\_mid\_i} & mid & 0.0141 & 10{,}334 & \texttt{del\_mid\_i} & 0.0082 & 3{,}601 \\
\rowcolor{pairC}\texttt{del\_beg\_ch} & beg & 0.0133 & 5{,}715 & \texttt{del\_beg\_ch} & 0.0026 & 688 \\
\rowcolor{pairB}\texttt{ins\_mid\_i} & mid & 0.0129 & 10{,}009 & \texttt{ins\_mid\_i} & 0.0084 & 3{,}526 \\
\texttt{ins\_end\_ar} & end & 0.0118 & 2{,}817 & - & - & - \\
\texttt{ins\_end\_ol} & end & 0.0115 & 2{,}441 & - & - & - \\
\texttt{ins\_mid\_k} & mid & 0.0114 & 2{,}151 & \texttt{ins\_mid\_k} & 0.0088 & 1{,}041 \\
\bottomrule
\end{longtable}
\endgroup
\subsection{BO=3 active rule inventories}
\label{appendix:canonical_bo3_rule_inventories}
These tables are robustness inventories for the same capped-source protocol under a BO=3 background. They are included to let the BO=2 and BO=3 stability claim be checked at the level of individual rules; BO=2 remains the primary rule inventory in Appendix~\ref{appendix:canonical_bo2_rule_inventories}.
\begingroup\scriptsize
\begin{longtable}{@{}lllp{0.24\linewidth}p{0.16\linewidth}rr@{}}
\caption{BO=3 active rule inventory for Voynich EVA. Active rules=83; window=250; $\lambda=3.0$. Rules are sorted with exact copy first and edited rules by decreasing EM weight.}\label{tab:canonical_bo3_rules_voynicheva} \\
\toprule
Rule & Op & Pos & Pattern & Glyph/Display & $\phi_r$ & Support \\
\midrule
\endfirsthead
\caption[]{BO=3 active rule inventory for Voynich EVA (continued).} \\
\toprule
Rule & Op & Pos & Pattern & Glyph/Display & $\phi_r$ & Support \\
\midrule
\endhead
\texttt{copy\_full} & copy & full & exact copy & exact copy & 0.5568 & 47{,}792 \\
\rowcolor{pairA}\texttt{ins\_mid\_e} & ins & mid & $\varnothing \rightarrow$ e & $\varnothing \rightarrow$ \vmsExample{77}{e} & 0.0449 & 6{,}778 \\
\rowcolor{pairA}\texttt{del\_mid\_e} & del & mid & e $\rightarrow \varnothing$ & \vmsExample{77}{e} $\rightarrow \varnothing$ & 0.0364 & 6{,}962 \\
\rowcolor{pairB}\texttt{ins\_beg\_o} & ins & beg & $\varnothing \rightarrow$ o & $\varnothing \rightarrow$ \vmsExample{82}{o} & 0.0147 & 1{,}982 \\
\rowcolor{pairB}\texttt{del\_beg\_o} & del & beg & o $\rightarrow \varnothing$ & \vmsExample{82}{o} $\rightarrow \varnothing$ & 0.0118 & 1{,}971 \\
\rowcolor{subA}\texttt{sub\_mid\_k\_to\_t} & sub & mid & k $\rightarrow$ t & \vmsExample{84}{k} $\rightarrow$ \vmsExample{85}{t} & 0.0114 & 2{,}800 \\
\texttt{ins\_beg\_y} & ins & beg & $\varnothing \rightarrow$ y & $\varnothing \rightarrow$ \vmsExample{88}{y} & 0.0092 & 918 \\
\rowcolor{pairH}\texttt{ins\_beg\_d} & ins & beg & $\varnothing \rightarrow$ d & $\varnothing \rightarrow$ \vmsExample{110}{d} & 0.0088 & 2{,}995 \\
\bottomrule
\end{longtable}%
\endgroup

%% file: useful_data/auto_curve_line_rule_inventory.tex
% Auto-generated from canonical Curve-Line BO=2/BO=3 selected-rule artifacts.
\subsection{Curve-Line rule inventories}
\label{appendix:canonical_curve_line_rules}

The Curve-Line analysis uses all 39{,}145 tokens of the derived transcription, below the 41{,}000-token cap.

\begingroup\scriptsize
\setlength{\tabcolsep}{3pt}
%
\endgroup